\documentclass{article}

\usepackage[T1]{fontenc}
\usepackage[utf8]{inputenc}
\usepackage[margin=1in, marginparwidth=0pt]{geometry}
\usepackage{placeins}
\usepackage{graphicx}
\usepackage[english]{babel}

\usepackage{amsmath}
\usepackage{amsthm}
\usepackage{amssymb}
\usepackage{mathtools}
\usepackage{bbm}
\usepackage[colorlinks=true, allcolors=blue]{hyperref}
\usepackage{xcolor}
\usepackage{cleveref}
\usepackage{subcaption}
\usepackage{apxproof}
\usepackage{xspace}
\usepackage{booktabs}
\usepackage[ruled,linesnumbered]{algorithm2e}
\SetKwInput{KwParam}{Parameters}

\renewcommand{\arraystretch}{1.8}
\newtheorem{theorem}{Theorem}
\newtheorem{definition}{Definition}
\newtheorem{corollary}{Corollary}
\newtheorem{lemma}{Lemma}

\newtheorem{remark}{Remark}

\newcommand{\Var}{\operatorname{Var}}
\newcommand{\SubGaussian}{\mathcal{G}}
\newcommand{\sgn}{\operatorname{sgn}}
\newcommand{\pos}[1]{\left(#1\right)^{+}}
\newcommand{\DeficitPast}{D_{\mathrm{past}}}
\newcommand{\DeficitOpt}{\mathcal{T}}
\newcommand{\ellt}{\min(k, t)}
\newcommand{\bits}{\{0,1\}}
\newcommand{\npad}{n_{\text{pad}}}
\newcommand{\alphabetsize}{d}
\newcommand{\codebits}{b}

\newcommand{\calX}{\mathcal{X}}
\newcommand{\calY}{\mathcal{Y}}
\newcommand{\calZ}{\mathcal{Z}
}
\newcommand{\Past}{\mathsf{Past}}
\newcommand{\oursbin}{\textsf{Ours-Bin}\xspace}
\newcommand{\ourscat}{\textsf{Ours-Cat}\xspace}
\newcommand{\bgnzbin}{\textsf{BGNZ-Bin}\xspace}
\newcommand{\bgnzred}{\textsf{BGNZ-Reduce}\xspace}
\newcommand{\bgnzdir}{\textsf{BGNZ-Direct}\xspace}

\usepackage{natbib}
\usepackage{url}
\usepackage{hyperref}

\begin{document}

\title{Cardinality-Preserving Continual Release of Private Synthetic Longitudinal Data}

\author{Negar Babashah\textsuperscript{1}, Anamay Chaturvedi\textsuperscript{1},
  Monika Henzinger\textsuperscript{1}, Teresa Anna Steiner\textsuperscript{2}}

\maketitle
{\renewcommand\thefootnote{}%
 \footnotetext{\textsuperscript{1}Institute of Science and Technology Austria (ISTA), Klosterneuburg, Austria.
   \texttt{\{\href{mailto:negar.babashah@ist.ac.at}{negar.babashah},
   \href{mailto:anamay.chaturvedi@ist.ac.at}{anamay.chaturvedi},
   \href{mailto:monika.henzinger@ist.ac.at}{monika.henzinger}\}@ist.ac.at}.}%
 \footnotetext{\textsuperscript{2}University of Southern Denmark, Denmark.
   \href{mailto:steiner@imada.sdu.dk}{\texttt{steiner@imada.sdu.dk}}.}}

\maketitle

\begin{abstract}
Longitudinal data consists of repeated observations of the same individuals over time and thus allows us to learn trajectories, trends, and potential causal relations between events.
We study the continual release of differentially private synthetic data in a longitudinal data collection setting of $n$ users. At every time step each user reports a private bit and the synthetic dataset must be updated in a differentially private manner (with regard to each user's data), such that desired statistics are close between the original and the synthetic dataset. 
Prior work by Bun, Gaboardi, Neunhoeffer, and Zhang (PODS 2024) studies as statistics the frequency of every pattern $s\in \{0,1\}^k$ occurring in the dataset of  $n$ users in the last $k$ time steps. We introduce a new differentially private mechanism for continually generating synthetic data which improves upon prior work in three directions. 
(1) It maintains the same number of individuals as the original dataset, avoiding an exponential in $k$ blow up in the size of the generated synthetic dataset of Bun et al.
(2) Our mechanism simultaneously achieves lower worst-case asymptotic error for the class of queries considered by Bun et al.~when the pattern frequencies are normalized by dataset size, and lower error for answering queries corresponding to shorter patterns $s\in\{0,1\}^{\ell}$ for $\ell\leq k$, avoiding an exponential dependence on $k-\ell$.  
(3) We extend our results from binary data to categorical data, with error that scales only polylogarithmically with the number of categories, giving the first such continual algorithm. 
Finally, we corroborate our theoretical findings with an empirical evaluation showing that our algorithm outperforms all other algorithms along multiple axes on real-world datasets.
\end{abstract}

\section{Introduction}

Data sharing is an important enabler for scientific progress. It allows, for example, the collection of large datasets for training machine learning models. However, privacy and regulatory concerns limit the sharing of sensitive data. One solution to address these objections is the generation and sharing of \emph{synthetic data} with very similar statistical properties as the original data. 
\emph{Differentially private} (DP) mechanisms for the generation of synthetic data provide a principled approach to this end. 
Differential privacy is the de-facto standard in private aggregate data analysis and differentially private algorithms for the generation of synthetic (batch) data have received considerable attention (see e.g.~\cite{DBLP:conf/nips/HardtLM12,jordon2018pate,DBLP:conf/colt/HeVZ23,DBLP:conf/iclr/0001GKNY24,DBLP:journals/jair/PonomarevaXMKRCGMABYKZV26}). 

An important class of datasets are those generated in longitudinal studies, which observe research subjects regularly over an extended period of time. They are used, for example, in medicine and public health, developmental psychology, business studies, and economics and facilitate the study of trajectories, trends, and potential causal relations. 
In these studies data is collected repeatedly, namely once per observation event, and after each data item has been received, the data is processed ``on-the-fly'' by an algorithm which generates the desired output (e.g. a specific statistic on the dataset). 
To protect information about sensitive research subjects a differentially private mechanism can be used. Such mechanisms that can process dynamically changing data are called \emph{continual} mechanisms or alternatively mechanisms for the continual release/observation setting~\citep{dwork2010differentially,chan2011private}. Such mechanisms can also be used to generate synthetic data items ``on-the-fly''. This is a particularly challenging problem as the mechanism cannot modify previously published synthetic data values.

More specifically, in the case of synthetic tabular data in longitudinal studies, the data consists of $n$ rows, each corresponding to a sensitive research subject, which we call a \emph{user} for simplicity, and $T$ columns, each corresponding to the data of all users at this \emph{time step}. Columns arrive in an online manner and after each column has arrived, the mechanism has to output a new column of the synthetic dataset. Ideally, the number $n$ of users is the same in the original and the synthetic dataset. One can consider many statistics of interest that the synthetic dataset should strive to preserve. 

For longitudinal studies, maintaining counts of patterns is of special interest. For example, if the data records whether the income of a user was above or below the poverty threshold in a given year, then the counts of the $2^k$ different binary strings of length $k$ allow a detailed analysis of users' changing poverty states during any $k$-year time period. Maintaining counts of patterns is especially challenging in the setting where we generate synthetic data “on the fly”, since they depend on several time steps simultaneously. Thus, wrong decisions made at one timestep can significantly hurt the accuracy of future time steps.

The study of this problem was initiated by Bun, Gaboardi, Neunhoeffer, and Zhang~\citep{bun2024continual} (see Appendix~\ref{sec:Related} for more related work).
They give a private mechanism for the continual setting such that the $\ell_\infty$ error, i.e., the maximum absolute difference between the counts of any length-$k$ pattern for the original and the synthetic datasets 
is at most $O(\sqrt{(T-k+1) k \log (T-k)})$, where 
$T$ is the total number of time steps. 
Their solution, however, requires blowing up the size of the synthetic dataset significantly compared to the original one: the new dataset consists of $n' = n + O(2^k\sqrt{k (T-k+1) \log (T-k)})$ users.

Note that $n'$ is much larger than $n$ and the exact value of $n'$ depends on the random choices made by the mechanism. Both can be undesirable for multiple reasons: (a) The running time of subsequent processing of the dataset is increased - a direct implementation of their mechanism has running time scaling exponentially in $k$; (b) The dataset requires more space; 
(c) The increase in dataset size leads to an additional $O(2^k)$ factor in the \emph{proportions} error (i.e.~, the discrepancy between the fraction of records with this pattern in the original dataset and the fraction in the synthetic dataset) when there are patterns with count $\Theta(n)$; and (d) different runs of the same mechanism on the same input can lead to synthetic datasets of different sizes. 

The main question we ask in this paper is the following: 
\begin{center}
    \emph{Can we generate a private synthetic dataset while maintaining the size of the original dataset and similar pattern count error bounds as \citeauthor{bun2024continual}?}   
\end{center}

\subsection{Our contributions}

In this paper, we answer our main question in the affirmative by introducing a new private algorithm that constructs a synthetic dataset with size identical to the original, and with $\ell_\infty$ error bound within a $k^2$ factor of that of \citeauthor{bun2024continual}

\begin{theorem}[Informal version of \Cref{thm:accuracy,thm:privacy}]
    Given any privacy parameter $\rho>0$ and window length $k\geq1$, there exists a $\rho$-zCDP algorithm (Algorithm~\ref{alg:continual}) that solves the private synthetic data generation problem in the longitudinal setting for binary datasets. With probability $1-\beta$ over all time steps, and for all strings of length $\ell \in \{1,2,\dots,k\}$ it incurs $\ell_\infty$ error $O(\ell^2 \sqrt{kT/\rho} \ln(nkT/\beta))$. The size of the generated dataset equals the size of the input dataset; there is \emph{no} inflation in the user count.
\end{theorem}

We can summarize our theoretical comparison with the methods of \citeauthor{bun2024continual} as follows:
\begin{enumerate}
    \item For length $k$-suffix strings, our $\ell_\infty$ error term is larger, with a factor of $k^{2.5}$ compared to a factor of $\sqrt{k}$. However, as we do not have any inflation in the user count, our worst-case proportions error bound is asymptotically \emph{less} (\Cref{rem:comparison}). 
    \item The inflation of user count in prior work is a significant technical hurdle as it scales exponentially with the window length; since we have no such inflation, our method remains feasible for larger window lengths.
    \item As an inherent property of our approach, we gain an additional advantage over the methods of \citeauthor{bun2024continual}: our mechanism maintains the count for all patterns of length \emph{up to} $k$, i.e., for all lengths $\ell$ with $1 \le \ell \le k$. With high probability, the error for length $\ell$ patterns is $O(\ell^2 \sqrt{kT} \ln(nkT))$. In comparison, the error incurred by the algorithm of \citeauthor{bun2024continual} for answering a length $\ell$ pattern query is at least $\Omega(\sqrt{2^{k-\ell}(T-k+1)})$ with constant probability (\Cref{thm:shorter-window-probability-lower-bound}).
\end{enumerate}

We expect this last property of our mechanism to maintain accuracy over smaller string lengths to be especially useful for machine learning applications, where it is desirable to keep as many statistics as possible close to the original dataset, since it is not necessarily known a priori which pattern lengths carry important information.
In contrast, the mechanism of \citeauthor{bun2024continual} does not maintain the counts of patterns of length less than $k$, and we do not see an obvious way to modify their algorithm to maintain these counts. 

An important consequence of getting strong accuracy bounds for shorter string lengths is that we can develop a concrete reduction for the non-binary case to the binary case discussed up to this point. Concretely, when given a categorical dataset with values drawn from an alphabet $\Sigma$ of size $d$, we can show the following:
\begin{theorem}[Informal version of \Cref{thm:categorical-accuracy}]
    When given as input a dataset drawn from an alphabet $\Sigma$ of size $d$, with probability $1-\beta$, for all time steps $t\in [T]$ and string length $\ell\in\{1,2,\dots k\}$, the maximum error incurred over all strings is at most $O\left(\ell(\ln\alphabetsize)^3(\ell+\ln\alphabetsize)\sqrt{\frac{kT}{\rho}}
\ln\left(\frac{nkT \ln\alphabetsize}{\beta}
\right)\right)$.
\end{theorem}

We complement our theoretical findings with an extensive empirical evaluation. When compared on multiple real-world and artificial datasets, our main findings are as follows:
\begin{enumerate}
    \item Our algorithm achieves $\ell_\infty$ error that is competitive with the method of \citeauthor{bun2024continual}
    \item Although we do not analyze the normalized $\ell_1$ error (i.e., cumulative error across strings) theoretically, when evaluated empirically, our algorithm performs several orders of magnitude better in this metric.
    \item In practice the inflation of the dataset size of \citeauthor{bun2024continual} turns out to be highly variable; ranging from small constant factors to order-of-magnitude inflations in empirical evaluations, see \Cref{fig:datasetsize}.
\end{enumerate}

We refer the reader to Section~\ref{sec:Empirical} for an exposition of our experimental set-up and findings, and we give all relevant detail and evaluation summaries in Appendix~\ref{sec:empirical_full}.

\section{Technical Overview}

In this section, we describe our methods for designing an 
algorithm for continual synthetic data generation at a high level. See Algorithm~\ref{alg:continual} for the pseudocode, and Appendices~\ref{sec:Mechanism}, \ref{sec:Accuracy}, \ref{sec:Privacy} and \ref{sec:categorical} for a formal description with complete proofs of the stated accuracy and privacy guarantees.

At each time step $t\in [T]$, we receive a column of user updates $D^t \in \bits^n$ and aim to release a synthetic update $\widehat{D}^t\in \bits^n$. This new synthetic update is appended to the previously published synthetic columns to form the synthetic dataset reported at time step $t$. For all patterns $s\in \bits^*$ with $\vert s \vert \le k$, we want the synthetic dataset to be accurate in estimating the count of users whose row up to time $t$ has $s$ as a suffix.

The main challenge in this setting is that we cannot simply generate independent integer counts for different patterns, as they will not necessarily correspond to any synthetic dataset. For example, if at time step $t-1$ there were $100$ users whose rows ended in pattern $z$,
the counts for patterns $z0$ and $z1$ at time step $t$ must necessarily sum to $100$.

\paragraph{Binary Data.}
Assume that we have generated the synthetic dataset up to time $t-1$, received the update column $D^t$ for the true dataset at time $t$, and want to construct the $t$-th column of the synthetic dataset $\widehat{D}^t$. For every pattern $s\in\bits^\ell$ and time step $t\ge\ell$, let $C_s^t$ denote the number of rows in $D$ whose length $\ell$ suffix at time $t$ is $s$, and let $p_s^t$ denote the corresponding number of rows in $\widehat{D}$. Our algorithm works in two steps; first, it privately generates a set of \emph{consistent} counts $p_s^t$ in increasing order of the pattern length via a private recursive greedy process, starting from length $1$ to $\ellt$. Second, it uses this set of counts to construct a column with the unique values of synthetic data corresponding to these counts, which is then published.

The private count generation proceeds as follows. We first decide how many zeros and ones to include in the $t$-th column of the synthetic dataset, i.e., we determine $p_0^t$ and $p_1^t$. Because we want to be accurate for patterns of length $1$, these counts should be close to $C_0^t$ and $C_1^t$, respectively. 
At the second step, we split $p_0^t$, the count of rows whose new bit is zero between rows whose previous bit is zero or one, forming counts for patterns $00$ and $10$. Similarly, we split $p_1^t$, the count of rows whose new bit is one between rows whose previous bit is zero or one, forming counts for patterns $01$ and $11$.

The counts of synthetic rows whose previous bits are zero and one are given by $p_0^{t-1}$ and $p_1^{t-1}$. Therefore, the counts $p_0^{t-1}$, $p_1^{t-1}$, $p_0^t$, and $p_1^t$, \emph{constrain} the counts $p_{00}^t$, $p_{10}^t$, $p_{01}^t$, and $p_{11}^t$, which we need to generate in the second split. Every subsequent split repeats this procedure for longer patterns. For every $\ell\in\{2,3,\dots,\min(k,t)\}$, once we have determined $p_s^t$ for all patterns $s$ of length $\ell-1$, we combine these counts with $p_s^{t-1}$ for all patterns $s$ of length $\ell-1$ to determine the synthetic counts for patterns of length $\ell$ at time step $t$.

We need the counts $p_s^t$ to be consistent and accurate for every pattern $s$ with length $1\le \vert s \vert \le k$. One natural approach at the outset could have been to use the \emph{exponential mechanism}, a fundamental DP primitive, to choose $\widehat{D}^t \in \{0,1\}^n$ with a score function that penalizes discrepancy with the true pattern counts. However, the exponentially large domain $\{0,1\}^n$ creates two problems; (1) the iteration of the exponential mechanism over the candidate domain takes time linear in the domain size, i.e. exponential in $n$; and (2) the error bound of the exponential mechanism scales logarithmically with the size of its output domain, which in turn leads to error scaling linearly in $n$, i.e., on the same order as the size of the dataset itself. 

Instead, we apply the exponential mechanism inside our recursive greedy count generation process. For every pattern length $j\ge 2$, we partition the patterns of length $j$ into groups of size $4$ that have the same middle block of length $j-2$. That is, for any $z\in \bits^{j-2}$, the patterns $0z0, 0z1, 1z0, 1z1$ are grouped together, forming a \textit{subproblem}. Their consistency constraints are determined by the estimated counts for patterns $0z$ and $1z$ at time $t-1$, and patterns $z0$ and $z1$ at time $t$. We can represent each subproblem by a table as illustrated in \Cref{tab:consistency}. Once the row and column margins in \Cref{tab:consistency} are fixed, the consistency constraints and the domain for different subproblems share no variables. Therefore, we can solve the subproblems independently.

\begin{table}
    \centering
    {
    \[
    \begin{array}{c|c|c|}
    \multicolumn{1}{c}{} & \multicolumn{1}{c}{p_{z0}^t} & \multicolumn{1}{c}{p_{z1}^t} \\
    \cline{2-3}
    p_{0z}^{t-1} & p_{0z0}^t & p_{0z1}^t \\
    \cline{2-3}
    p_{1z}^{t-1} & p_{1z0}^t & p_{1z1}^t \\
    \cline{2-3}
    \end{array}
    \]
    }
    \caption{Consistency constraints for a subproblem at time $t$ based on the middle block $z \in \bits^{j-2}$. The outer variables denote the target marginal sums for the counts in each corresponding row and column.}
    \label{tab:consistency}
\end{table} 

Algorithm \ref{alg:continual} processes only middle blocks $z$ with $p_z^{t-1}\ge 1$. Since $\sum_z p_z^{t-1}=n$, there are at most $n$ subproblems for each pattern length $j$. Within each subproblem, choosing $u=p_{0z0}^t$ uniquely determines the other three counts through the fixed margins. Note that the feasible domain for $u$ is contained in $\{0,1,\ldots,n\}$, so it has size at most $n+1$. We therefore run one exponential mechanism for each subproblem to select $u$. It remains to define the score function used by these exponential mechanisms.

The exponential mechanism assigns higher probability to outputs with larger scores, while we want to minimize the error. Therefore, a natural choice for the score function is the negative of the maximum absolute value of the error among the patterns in a subproblem. However, if we track only the absolute error in the recursive analysis, the error bound may double from one subproblem to the next.
See the example in \Cref{tab:counterexample-true,tab:counterexample-synthetic} which illustrates this issue. \Cref{tab:counterexample-true} contains the true cell counts and their true margins. \Cref{tab:counterexample-synthetic} contains synthetic margins whose errors have absolute value $\alpha$, together with the unique nonnegative table consistent with these margins.

\begin{table}[t]
    \centering
    \begin{subtable}[t]{0.48\textwidth}
        \centering
        {
        \[
        \begin{array}{c|c|c|}
        \multicolumn{1}{c}{} & \multicolumn{1}{c}{C_{z0}^t=\alpha} & \multicolumn{1}{c}{C_{z1}^t=\alpha} \\
        \cline{2-3}
        C_{0z}^{t-1}=\alpha & C_{0z0}^t=\alpha & C_{0z1}^t=0 \\
        \cline{2-3}
        C_{1z}^{t-1}=\alpha & C_{1z0}^t=0 & C_{1z1}^t=\alpha \\
        \cline{2-3}
        \end{array}
        \]
        }
        \caption{True counts and margins for time step $t$ and middle block $z\in \bits^{j-2}$.}
        \label{tab:counterexample-true}
    \end{subtable}
    \hfill
    \begin{subtable}[t]{0.48\textwidth}
        \centering
        {
        \[
        \begin{array}{c|c|c|}
        \multicolumn{1}{c}{} & \multicolumn{1}{c}{p_{z0}^t=2\alpha} & \multicolumn{1}{c}{p_{z1}^t=0} \\
        \cline{2-3}
        p_{0z}^{t-1}=0 & p_{0z0}^t=0 & p_{0z1}^t=0 \\
        \cline{2-3}
        p_{1z}^{t-1}=2\alpha & p_{1z0}^t=2\alpha & p_{1z1}^t=0 \\
        \cline{2-3}
        \end{array}
        \]
        }
        \caption{Synthetic margins and forced synthetic cell counts for time step $t$ and middle block $z\in \bits^{j-2}$.}
        \label{tab:counterexample-synthetic}
    \end{subtable}
    \caption{An example in which the absolute value of the error of every synthetic margin is $\alpha$, but the absolute value of the error of one synthetic cell is $2\alpha$.}
    \label{tab:counterexample}
\end{table}

In \Cref{tab:counterexample-synthetic}, the row margin $p_{0z}^{t-1}=0$ forces $p_{0z0}^t=p_{0z1}^t=0$, while the column margin $p_{z1}^t=0$ forces $p_{1z1}^t=0$. The remaining cell must then satisfy the column margin $p_{z0}^t=2\alpha$, which forces $p_{1z0}^t=2\alpha$. However, \Cref{tab:counterexample-true} shows that $C_{1z0}^t=0$, so the absolute value of the error in this cell is $2\alpha$. Therefore, although every synthetic margin differs from its corresponding true margin by at most $\alpha$, \emph{every} nonnegative table consistent with these margins has maximum cell error $2\alpha$.
In principle, if this were to happen at each pattern length, the bound doubles at every level.
Although this does not rule out alternative analyses which prove that this situation is atypical, this example suggests that we look for a different score function.

For any real number $a$, let $\pos{a}:=\max\{a,0\}$. For a pattern $s$ at time step $t$, we define its \textit{deficit} as $\pos{C_s^t-p_s^t}$ and its \textit{surplus} as $\pos{p_s^t-C_s^t}$.
Our strategy is to measure the maximum deficit among the patterns in the subproblem and use its negative as the score function:
$$q_z(u) \,:=\, -\max_{x, b \in \{0,1\}} \pos{C_{xzb}^t - p_{xzb}^t(u)}.$$
This score only penalizes deficits and is insensitive to surpluses.

The accuracy guarantee of the exponential mechanism compares the score of the selected answer with the largest score among all feasible answers. Because our score is the negative maximum deficit, lower bounding the optimal score is equivalent to upper bounding the smallest achievable maximum deficit.
We obtain this bound by showing that there is a feasible way to fill the cells in \Cref{tab:consistency} for which the maximum deficit is no larger than the maximum marginal deficit (\Cref{lem:opt-deficit}).

The exponential mechanism then gives us a bound on the deficit, but our final guarantee is on the maximum absolute value of the error. Therefore, we also need to bound the surplus. For every time step $t$, let $S_j^t$ be the maximum surplus over all patterns of length $j$, and $D_j^t$ be the maximum deficit over all patterns of length $j$. In Lemma~\ref{lem:surplus-bound} we show that we can bound the maximum surplus at iteration $j$ with the maximum surplus from the previous iteration plus the maximum deficit at the current iteration; that is, we show
$$
S_j^t\le S_{j-1}^t+D_j^t.
$$

The deficit increases by at most the error bound of the exponential mechanism at each pattern length, and the surplus is bounded by the sum of these deficit bounds. In \Cref{thm:accuracy} we resolve these recursions and prove that for all time steps and all patterns, the maximum absolute value of the error for patterns of length $\ell$ is $O\left(\ell^2 \sqrt{kT}\ln (nkT)\right)$.

Next, we give an overview of the privacy analysis of the algorithm. All privacy loss comes from the exponential mechanism calls. Since each user contributes by at most $1$ to each count $C_s^t$, we can show that the sensitivity of the score function is $1$. Fix neighboring datasets $D,D'$ and condition on the past being a fixed sequence $h$. Under this conditioning, the previous synthetic counts and the feasible domain of the current call are the same under $D$ and $D'$. If all true counts used by the score are also the same, the two conditional output distributions are identical. Otherwise, the call is $\varepsilon_0$-DP and therefore $(\varepsilon_0^2/2)$-zCDP. At level $1$, the changed user can affect at most one call. At any given length $j \ge 2$, the user contributes to one length-$j$ pattern in each of $D$ and $D'$, affecting at most two middle blocks at that time step. Therefore, a user's data affects at most $2\min(k, t) - 1 < 2k$ exponential mechanism calls at time $t$, and at most $2kT$ calls across all time steps. We then apply adaptive composition with $\varepsilon_0=\sqrt{\rho/(kT)}$ to obtain $2kT\cdot (\varepsilon_0^2/2) = \rho.$
All subsequent operations are post-processing, so Algorithm \ref{alg:continual} is $\rho$-zCDP as stated in \Cref{thm:privacy}.

\paragraph{Categorical Data.}
We also show how to extend our algorithm to generate private synthetic datasets when the input data consists of categorical values drawn from an alphabet $\Sigma$ of size $\alphabetsize$ - the binary case discussed above is the special case where $|\Sigma| = 2$. Let $\codebits=\lceil\log_2\alphabetsize\rceil$. We encode every category as a block of $\codebits$ bits and run one instance of Algorithm \ref{alg:continual} with binary window length $\codebits k$ and horizon $\codebits T$, processing the $\codebits$ bit columns of each categorical update consecutively. Encoding maps neighboring categorical datasets to neighboring binary datasets, and decoding is post-processing. Therefore, there is no additional composition over the bits within a category, and the categorical mechanism remains $\rho$-zCDP.

For accuracy, a categorical pattern of length $\ell$ corresponds to a binary pattern of length $\codebits\ell$. When $\alphabetsize$ is a power of two, every binary block represents a category, and we can directly apply the binary accuracy guarantee. Otherwise, the binary mechanism may generate unused codewords. We decompose the set of unused codewords into disjoint classes of binary strings that share the same suffix and use the accuracy guarantee of Algorithm~\ref{alg:continual} for shorter strings $\ell \in \{1,2,\dots, k\}$ to bound the number of synthetic rows containing such a codeword. As shown in \Cref{thm:categorical-accuracy}, this gives an error of
$$
O\left(
\ell\codebits^3(\ell+\codebits)
\sqrt{\frac{kT}{\rho}}
\ln\left(\frac{n(n+1)kT\codebits^2}{\beta}\right)
\right).
$$

Since the method of \citeauthor{bun2024continual} doesn't give strong accuracy bounds for shorter strings, we cannot use this reduction in conjunction with their method and prove a similar error bound for categorical datasets.

\paragraph{Comparison with Prior Work.}
The fixed time window mechanism of \citeauthor{bun2024continual} gives a continual synthetic data mechanism for length-$k$ patterns. The proof of its accuracy bound, however, is not entirely correct. In \Cref{thm:upperBound}, we give a revised proof and obtain the same asymptotic upper bound claimed in that paper.

At every time step, the mechanism of \citeauthor{bun2024continual} first generates synthetic counts that are consistent across patterns and prior time steps, but potentially negative-valued. To generate a synthetic column, they pad the count of each bin to achieve private, consistent, and nonnegative values that can then be realized by a synthetic column. The number of records added for each bin is a public value $\npad$; this leads to an additive inflation of $2^k\npad$ records in the number of user records, where $\npad = O(\sqrt{(T-k+1)k\log(T-k)})$ is the smallest value that achieves non-negativity in counts. Thus, the size of the padded synthetic dataset grows exponentially with $k$.

Our mechanism achieves a different set of guarantees. It releases a synthetic update starting from time step $t=1$ and always maintains exactly $n$ synthetic users with nonnegative counts, without any padding. Moreover, our accuracy event holds simultaneously for every time step $t$ and every pattern length $1\le\ell\le\min(k,t)$, as opposed to only for $\ell = k$. In contrast, the mechanism of \citeauthor{bun2024continual} starts releasing at time $t=k$ and is designed for the histogram of length-$k$ patterns. Answering a shorter pattern requires summing length-$k$ bins. When $\rho\le T-k+1$, this creates a constant-probability error with an additional factor $2^{(k-\ell)/2}$ (see \Cref{thm:shorter-window-probability-lower-bound}).
\section{Empirical evaluation}
\label{sec:Empirical}

All code used to generate our empirical results is publicly available~\citep{code}.

\paragraph{Binary Data Mechanisms.}
On binary datasets, we compare our mechanism
denoted by \oursbin, with the fixed time window mechanism of \cite{bun2024continual}, denoted by \bgnzbin.

Both \oursbin and \bgnzbin generate a synthetic update at every time step. 
\oursbin  maintains $n$ synthetic users and generates consistent counts for every pattern length $1\le \ell\le \min(k,t)$. \bgnzbin  adds discrete Gaussian noise and nonnegative padding to the histogram bins and uses randomized rounding. To obtain the counts of a pattern $s$ of length $\ell<k$ we sum the released counts of the $2^{k-\ell}$ length $k$ patterns that have $s$ as a suffix. \footnote{One may argue that to have a fair comparison, the padding should be subtracted from the counts of \bgnzbin before measuring the error. However, since the goal of this work is to generate synthetic datasets which can directly be used in downstream applications, we care about measuring the quality of the synthetic dataset. Depending on the application, it may be enough to compute accurate counts of the suffixes without generating a synthetic dataset, but this is a different and potentially easier problem.}  

\paragraph{Categorical Data Mechanisms.}
Let $\Sigma$ be an alphabet of size $\alphabetsize>2$, and let $\codebits=\lceil\log_2\alphabetsize\rceil$. On categorical datasets, our mechanism, denoted by \ourscat, encodes each category as $\codebits$ bits,
resulting in a bitstream of length $bT$, and runs one instance of \oursbin  with binary window length $k'=\codebits k$, binary horizon $t' = \codebits T$, and privacy budget $\rho$. After the $\codebits$ binary microsteps corresponding to one categorical time step, it decodes the new synthetic bits and releases a categorical synthetic update. 

The mechanism in \cite{bun2024continual} works on binary input. For categorical data we extend it in two ways: (1) \bgnzdir: We implement the direct extension, i.e., counting all $\alphabetsize^k$ patterns in $\Sigma^k$:
At each release $t=k,\ldots,T$, we add independent discrete Gaussian noise and padding to each histogram bin. For each $z\in\Sigma^{k-1}$, we then make the new counts consistent with the number of existing synthetic users ending in $z$. We distribute the discrepancy equally among the $\alphabetsize$ possible next categories and apply randomized rounding to preserve the required sum. Finally, we extend the corresponding synthetic users according to these integer counts.
As in the binary case, we sum for every pattern $s\in\Sigma^\ell$ with $\ell <k$ the released counts of the $\alphabetsize^{k-\ell}$ length $k$ patterns that have $s$ as a suffix. See Algorithm \ref{algo:bunetal-categorical} for the pseudocode.
(2) \bgnzred: As a second extension of \bgnzbin we apply the same reduction to \bgnzbin that we used to turn \oursbin into \ourscat.

\paragraph{Datasets.} We created three artificial datasets (two binary, one categorical) and four real-world datasets, namely SIPP (from the 2021 Survey of Income and Program Participation), London (from the SmartMeter Energy Consumption Data in London Households), ASSISTments (from the ASSISTment 2009-2010 skill-builder dataset), and SEC (from the 2025 releases of the U.S. Securities and Exchange Commission's Insider Transactions datasets). See Appendix~\ref{subsec:datasets} for more details.

\paragraph{Metrics}
For a mechanism $\mathcal M$, trial $r$, and pattern $s$,
$e_{\mathcal M,r,s}^t=C_s^t-p_{\mathcal M,r,s}^t,$
where $C_s^t$ is the count of suffix $s$ in the original dataset at time $t$ and $p_{\mathcal M,r,s}^t$ is the resulting count in the synthetic dataset generated by $\mathcal{M}$ in trial $r.$
We define for each $\ell=1,\ldots,k$ the standard metrics
\[
\ell_{\infty}(\ell) :=\frac{1}{R}\sum_{r=1}^R
\max_{k\le t\le T} \frac{1}{n}\max_{s, |s|=\ell}|e_{r,s}^t|
\qquad \text{ and } \qquad
\ell_1(\ell) := \frac{1}{R}\sum_{r=1}^R
\max_{k\le t\le T}\frac{1}{n}\sum_{s,\,|s|=\ell}|e_{r,s}^t|
\]
The mechanism in~\cite{bun2024continual} generates a number $n'_r > n$ of users for each
 trial $r$ as they need to use padding. Thus, one of the metrics used in their empirical evaluation is the following.
\begin{align*}
\widetilde \ell_{\infty}(\ell) :=\frac{1}{R}\sum_{r=1}^R
\max_{k\le t\le T}\max_{s:|s|=\ell}\left|\frac{p_{r,s}^t}{n'_r}-\frac{C_s^t}{n}\right|,\qquad
\widetilde \ell_1(\ell) := \frac{1}{R}\sum_{r=1}^R
\max_{k\le t\le T} \sum_{s:|s|=\ell}\left|\frac{p_{r,s}^t}{n'_r}-\frac{C_s^t}{n}\right|.
\end{align*}
For \oursbin and \ourscat, $n'_r=n$ and thus their errors coincide with the errors we defined above. However this is not the case for \bgnzbin, \bgnzdir, and \bgnzred.
We give a comparison with this metric in Appendix~\ref{subsec:results}.

\paragraph{Experimental results.}

\emph{Dataset size inflation for \citeauthor{bun2024continual}} We run each mechanism for 50 trials and average the results, giving violin plots to show the resulting distribution.
\Cref{fig:datasetsize} shows that the synthetic dataset sizes of \bgnzbin differ over different trials. For $k=4$, they are up to a factor of 200 larger than $n$, and for $k=16$, they are up to a factor of $10^5$ larger.

\emph{Comparison of error incurred.} \Cref{tab:experiments-binary-ratios-short} compares the errors incurred by our method with that of \citeauthor{bun2024continual} In the appendix, we also give more detailed tables (\Cref{tab:experiments-binary-ratios,tab:experiments-categorical-ratios}), which summarize the normalized $\ell_\infty$ and $\ell_1$ errors for various dataset configurations using $\ell = k$, $\ell = k/2$, or the maximum over all pattern lengths $1\le\ell\le k$. The ratio columns report our error divided by the error of the corresponding baseline. \Cref{tab:experiments-binary-ratios-short} shows the following:
\begin{enumerate}
    \item For binary datasets and $\ell = k$ the $\ell_\infty$ error of \oursbin varies between being up to a factor of 50 better than \bgnzbin (ASSISTments dataset with $k=16$), to a factor $2.8$ worse (Skewed artificial dataset with $k=16$).
    \item For the $\ell_1$ error, \oursbin always clearly outperforms \bgnzbin and can be up to 6 orders of magnitude better (ASSISTments dataset with $k=16$).
    \item We also evaluated the $\ell_\infty$ error for smaller values of $\ell$: For $\ell = k/2$ and when taking the maximum $\ell_\infty$ error over all pattern length, \oursbin always clearly outperforms \bgnzbin and can be up to 4, resp.~6, orders of magnitude better (ASSISTments dataset with $k=16$).
\end{enumerate}

 For categorical datasets, \Cref{tab:experiments-categorical-ratios} in the appendix shows that \ourscat always outperforms \bgnzred and \bgnzdir for both the $\ell_\infty$ and the $\ell_1$ error. The improvement for the $\ell_\infty$  error is up to a factor of 20 for $\ell = k$, up to three orders of magnitude for $\ell = k/2$ and for the maximum over all pattern lengths. For the $\ell_1$ error it is up to three orders of magnitude smaller.

In summary, the $\ell_{\infty}$ and $\ell_1$ errors of our new mechanism are comparable to or smaller than the mechanisms of \cite{bun2024continual}. We next try to understand the differences in more detail.

\begin{table*}[h]
\centering
\small
\setlength{\tabcolsep}{6pt}
\renewcommand{\arraystretch}{1.15}
\begin{tabular}{@{}lrrr rrrr@{}}
\toprule
\multicolumn{4}{c}{} & \multicolumn{4}{c}{Ours/BGNZ} \\
\cmidrule(lr){5-8}
Dataset & $n$ & $k$ & $T$
& \shortstack{$\ell_\infty$\\$\ell=k$}
& \shortstack{$\ell_\infty$\\$\ell=k/2$}
& \shortstack{$\ell_\infty$\\$1\le\ell\le k$}
& \shortstack{$\ell_1$\\$\ell=k$} \\
\midrule
ASSISTments & 100 & 16 & 548 & 0.02 & $1.53\times 10^{-4}$ & $1.73\times 10^{-6}$ & $1.99\times 10^{-6}$ \\
Uniform artificial & 10000 & 16 & 500 & 0.60 & $6.56\times 10^{-3}$ & $9.95\times 10^{-5}$ & $2.07\times 10^{-4}$ \\
Skewed artificial & 10000 & 16 & 500 & 2.82 & 0.02 & $1.41\times 10^{-4}$ & $2.00\times 10^{-4}$ \\
London & 200 & 16 & 500 & 0.04 & $3.73\times 10^{-4}$ & $3.77\times 10^{-6}$ & $4.18\times 10^{-6}$ \\
SEC & 200 & 16 & 50 & 0.31 & $1.55\times 10^{-3}$ & $1.25\times 10^{-5}$ & $1.38\times 10^{-5}$ \\
\bottomrule
\end{tabular}
\caption{Binary datasets: ratios of the \textbf{normalized errors} of \oursbin to those of \bgnzbin for $k=16$. The column for $1\le\ell\le k$ maximizes over pattern lengths. (The two datasets with $T=12$ cannot be analyzed with $k=16$.)}
\label{tab:experiments-binary-ratios-short}
\end{table*}


\begin{figure*}[t]
\centering
\begin{subfigure}[t]{0.32\textwidth}
\centering
\includegraphics[width=\linewidth]
{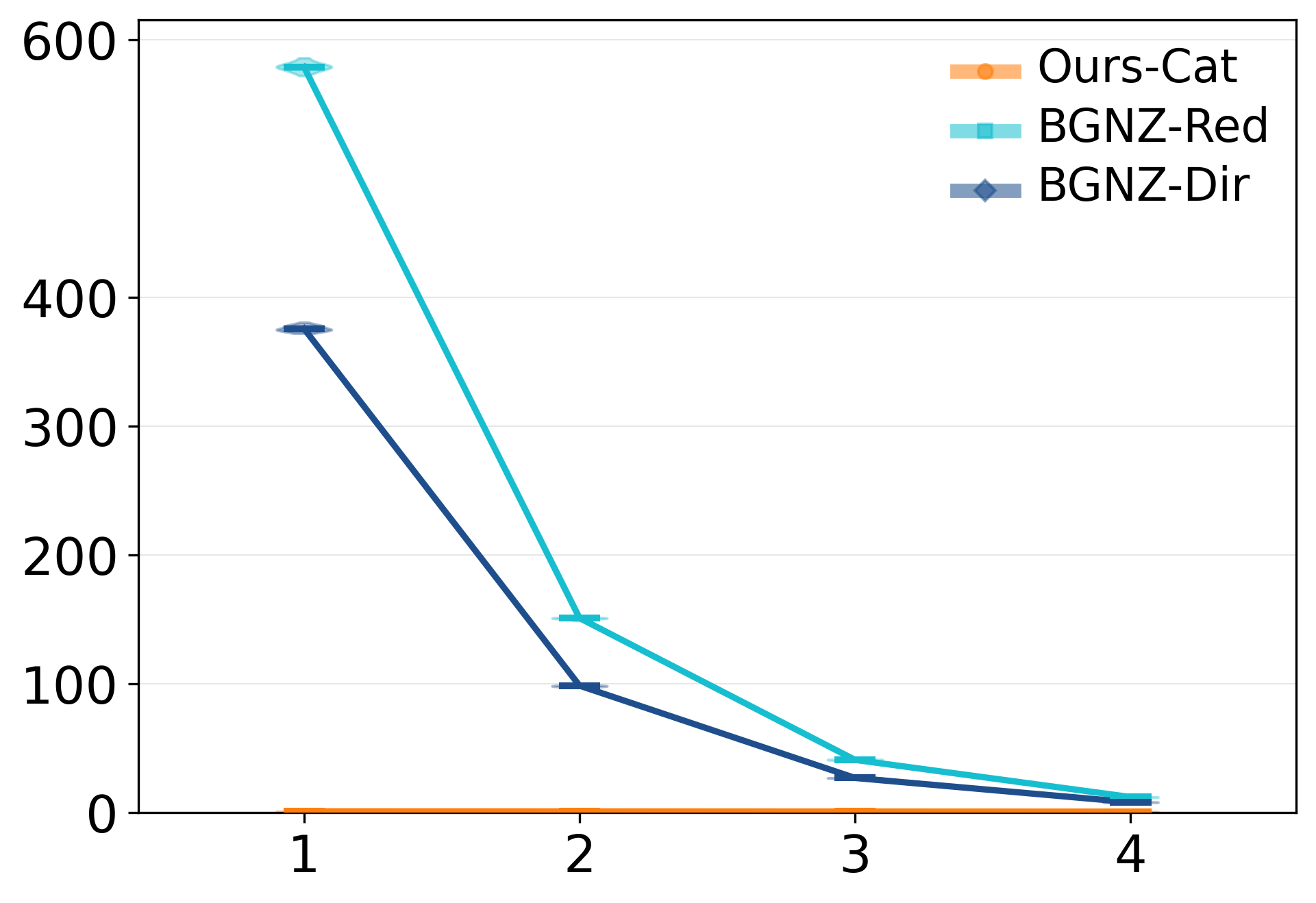}
\caption{}
\label{fig:linf-length-categorical-k4-intro}
\end{subfigure}
\hfill
\begin{subfigure}[t]{0.32\textwidth}
\centering
\includegraphics[width=\linewidth]
{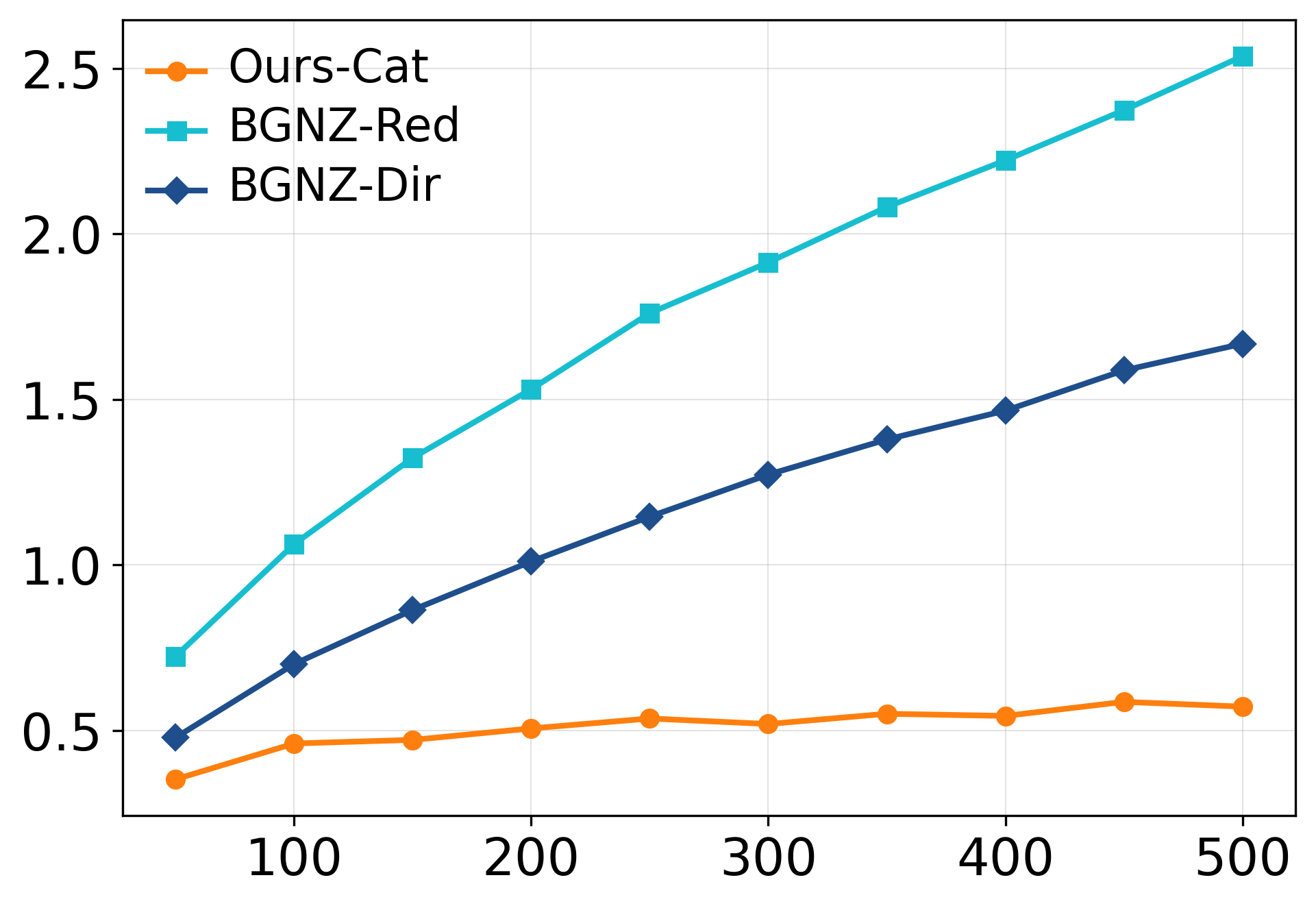}
\caption{}
\label{fig:horizon-london-categorical-intro}
\end{subfigure}
\hfill
\begin{subfigure}[t]{0.32\textwidth}
\centering
\includegraphics[width=\linewidth]
{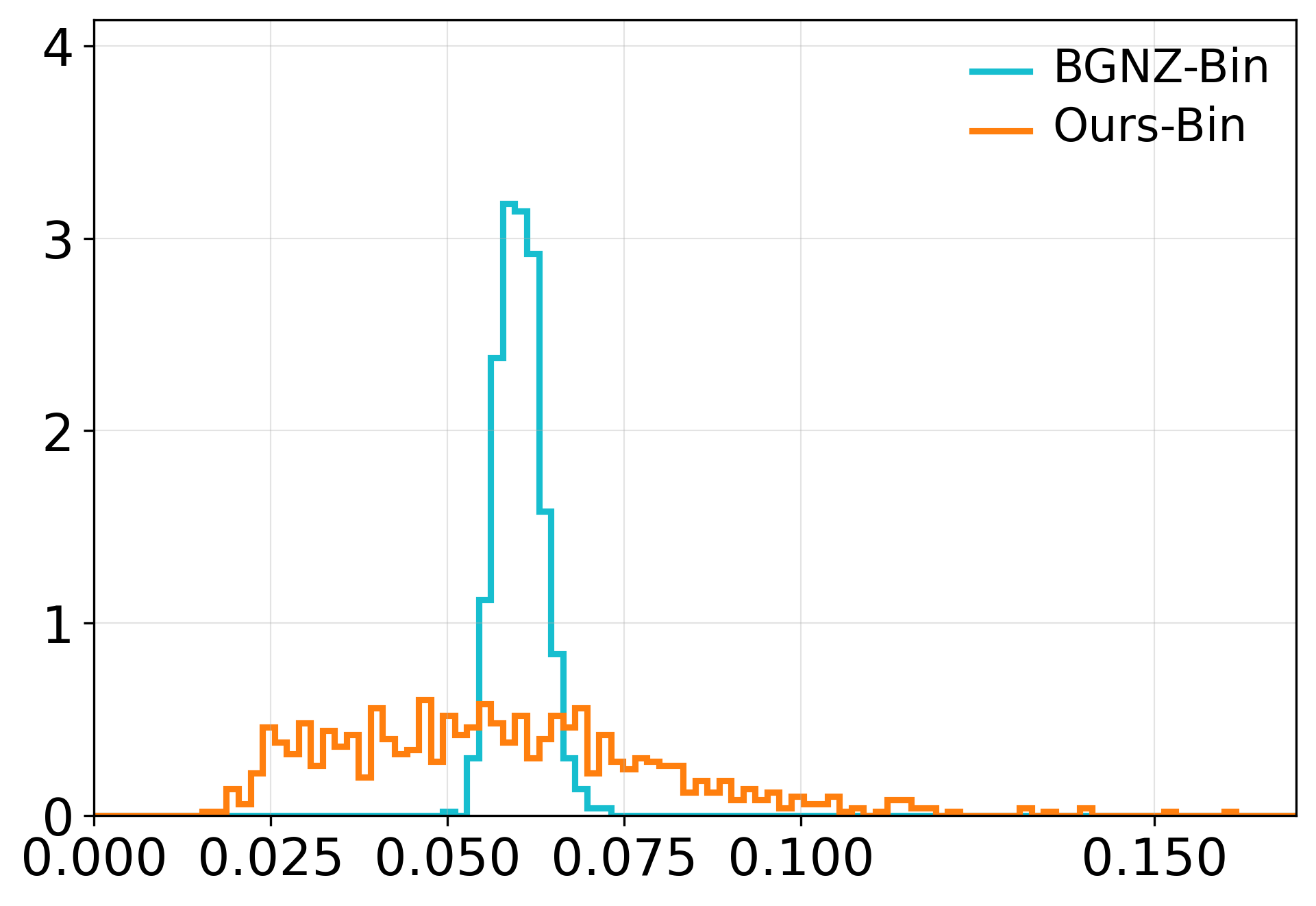}
\caption{}
\label{fig:dist-assist-intro}
\end{subfigure}
\caption[Error comparisons with $k=4$.]{Error comparisons with $k=4$.
(a) London categorical data with $|\Sigma|=4$, $n=200$, and $T=500$. The horizontal axis is the pattern length $\ell$. The vertical axis is $\max_{k\le t\le T}\frac{1}{n}\max_{s,\,|s|=\ell}|e_{r,s}^t|$.
(b) London categorical data with $|\Sigma|=4$ and $n=946$. The horizontal axis is the horizon $T$. The vertical axis is $\ell_{\infty}(4)$ for a configuration with $T$ time steps.
(c) ASSISTments binary data with $n=2755$, $T=12$, and $\ell=4$. The horizontal axis gives intervals of $\max_{k\le t\le T}|e_{r,s}^t|/n$. The vertical axis is the mean number of patterns in each interval across trials.}
\label{fig:experiments-overview}
\end{figure*}

\paragraph{$\ell_\infty$ error for different  pattern  lengths $\ell$.}
Our theoretical analysis shows that one  of the advantages of our mechanism is that it also has error guarantees for patterns of length $\ell < k$, while there is no such guarantee for the mechanisms of~\citeauthor{bun2024continual} To evaluate these errors empirically we plot $\ell_{\infty}(\ell)$ for all $1 \le \ell \le k.$ 
In the appendices, \Cref{fig:app-pattern-length,fig:app-pattern-length-k4}
show the results on binary datasets. We group datasets with the same window length $k$ in the same figure and use the same metric and trial aggregation in each of these figures. 
Across all datasets, the $\ell_\infty$ error of \oursbin is much smaller than the error of \bgnzbin for shorter strings, but the error of \bgnzbin decreases as the pattern length $\ell$ approaches $k$.
The error of \oursbin changes much less with $\ell$ and, thus, the two curves become close for $\ell=k$. Note that the separation is especially large at shorter pattern lengths and that a complete comparison for $\ell = k$ is given in \Cref{tab:experiments-binary-ratios}. 
\Cref{fig:linf-length-categorical-k4-intro} gives the corresponding comparison on the categorical London data. As can be seen \ourscat has significantly lower error than \bgnzred (up to two orders of magnitude) and \bgnzdir (up to one order of magnitude) for all pattern lengths less than $k$.

\paragraph{Dependence on the time horizon $T$.}
In the appendices, \Cref{fig:horizon-demo-binary,fig:horizon-london-binary,fig:horizon-assistments} compare the $\ell_\infty$ error for $\ell = k$ of \oursbin and \bgnzbin across horizons.
\Cref{fig:horizon-demo-categorical,fig:horizon-london-categorical}
show the corresponding comparison of \ourscat, \bgnzred, and \bgnzdir. 
\Cref{fig:horizon-london-categorical-intro} shows one of these plots, namely for London categorical data with $|\Sigma|=4$, $n=946$, and $k=4$.
Each plot shows the mean across trials of the maximum error over release times for patterns of length $k$ for a specific $n$ and $k$. In both settings the error of our algorithm increases only slowly with $T$ and flattens off as $T$ becomes larger, while the errors of \bgnzbin, \bgnzred, and \bgnzdir increase much faster. Thus, the larger $T$ is, the better our mechanisms perform. The reason is that our $\ell_{\infty}$ error is always bounded by 1, which leads to an asymptotic error growth of about $\min\{n,k\sqrt{T}\}$. 
In contrast, \bgnzbin, \bgnzred, and \bgnzdir add padding which grows with $\sqrt{T}$, which in turn is an additional source of error.

\paragraph{Error distribution over patterns.}
\label{sec:pattern-distribution-results}
To better understand the much better performance of our algorithms than the algorithms of~\citeauthor{bun2024continual} we next look at the errors of the individual patterns. For each pattern $s$, we first compute its maximum normalized absolute value of the error, partition the error range into intervals, and count the number of patterns for each error interval. The vertical axis gives the number of patterns with error falling in each interval (averaged across trials).
\Cref{fig:dist-demo-main,fig:dist-sipp-main,fig:dist-london-bin-main,fig:dist-assist-main,fig:dist-sec-main} 
display the resulting distribution of the number of patterns per error interval for the binary datasets. 
\Cref{fig:dist-assist-intro} shows one of these plots, namely for ASSISTments binary data with $n=2755$, $T=12$, and $\ell=k=4$.
They show that the errors of \oursbin are concentrated at much smaller error values than those of \bgnzbin. This is true for all datasets studied here.
\Cref{fig:dist-demo-cat-main,fig:dist-london-cat-main} show the corresponding distributions for the artificial and London categorical datasets. For both the pattern errors of \ourscat are concentrated at smaller values than those of both categorical baselines. The distribution of \bgnzbin, \bgnzdir, and \bgnzred is very spiky as most patterns have an error close to the padding value $\npad$, which shows up in $\ell_{\infty}$ as spike at the value $\npad/n.$
This explains the strong performance of our mechanisms for the $\ell_1$ error metric. 

\paragraph{Running time.}
\label{sec:running-time-experiments}
The asymptotic running time of our mechanism is $O(nkT)$, while the one of~\citeauthor{bun2024continual} is $O(nT + 2^k \sqrt{k} T^{1.5} \log T).$ As none clearly dominates the other, it is especially interesting to measure the running time of the mechanisms on the real world datasets. 
\Cref{fig:runtime-binary-k16} shows that the value of $k$ is essential in determining which mechanism is faster: with binary data for $k=4$ and $k=8$ \bgnzbin is up to a factor of 24 faster, while for $k=16$ \oursbin is up to a factor of 3 faster.
For categorical data with $k=2$ \bgnzred and \ourscat are close and \bgnzdir is faster. For $k=3$, \bgnzdir and \ourscat are close and \bgnzred is slower, and for $k=4$, \ourscat is faster than both (by up to a factor of $15$ over \bgnzred and $3$ over \bgnzdir). This is not surprising: The mechanisms of~\citeauthor{bun2024continual} consider all patterns at each time step and, thus, their running time grows linearly in $2^k$. Our algorithm only iterates over patterns that actually exist in the original dataset and, thus, its running time for each time step only grows at most linearly in $\min(n,2^k)$. 
\section{Conclusion}
The new mechanisms Algorithm~\ref{alg:continual} (\oursbin) and Algorithm~\ref{alg:categorical} (\ourscat) presented in this paper have various advantages over the mechanism of~\cite{bun2024continual}: (1) The main advantage is that the synthetic dataset that it creates only contains as many users as the original dataset and that this is the same number if the algorithm is run repeatedly on the same dataset. (2) It produces small additive error not just for patterns of length $k$, but also for patterns of smaller length. (3) Empirically, for the evaluated datasets, the sum of the absolute values of the errors over all patterns is up to six orders of magnitude smaller than that of the mechanism in~\cite{bun2024continual}. The reason is that (almost) all patterns have smaller additive error in \oursbin and \ourscat.

\subsection*{Acknowledgements}
    \noindent\begin{minipage}[t]{\dimexpr\linewidth-5.5cm\relax}%
    \vspace{0pt}%
    \indent This research was supported by the European Research Council (ERC) under the European Union's Horizon 2020 research and innovation programme (Grant agreement No.\ 101019564), and the Austrian Science Fund (FWF) under grant DOI 10.55776/Z422.
    \end{minipage}
    \begin{minipage}[t]{5cm}%
    \vspace{0pt}%
    \includegraphics[width=5cm]{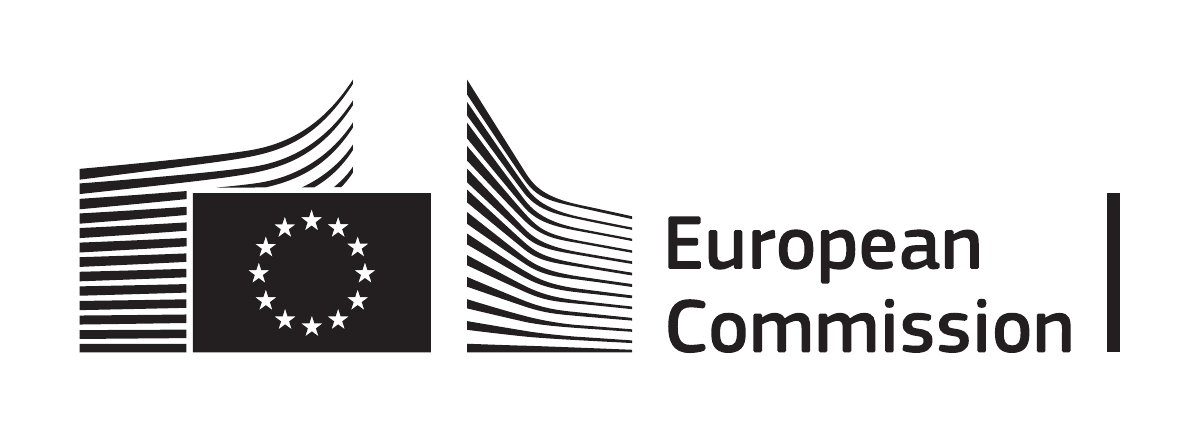}%
    \end{minipage}

  \medskip
  \noindent For open access purposes, the authors have applied a CC BY public copyright license to any author-accepted manuscript version arising from this submission. Views and opinions expressed are however those of the authors only and do not necessarily reflect those of the European Union or the European Research Council Executive Agency. Neither the European Union nor the granting authority can be held responsible for them.

  \medskip
  \noindent Anamay Chaturvedi was supported by an ISTA-Fellowship.

\subsection*{AI use statement}

In this work, we used generative AI tools for ideation. Although the algorithm and main structural insights were those of the authors, Claude Fable 5 made important suggestions regarding the precise form of the score function for the exponential mechanism, as well as an initial draft of the analysis. All proofs in this paper are written directly by the authors.
Generative AI tools (GPT 5.6 Sol and 6 Astra) were also used to assist in code-writing. Claude Opus 4.8, Opus 5, and the other OpenAI models mentioned here were also used for general feedback on presentation.
We have not used generative AI tools for any other tasks.

\bibliography{references}
\bibliographystyle{plainnat}

\appendix

\section{Other Related Work}
\label{sec:Related}

There are two models of private synthetic data generation that have been studied in the continual setting. Our paper deals with the \emph{longitudinal} setting wherein there is a fixed set of users, and each user generates data over time. This setting was introduced and first studied by \cite{bun2024continual}; to the best of our knowledge, this is the only other work in this setting. The alternative setting where the users themselves are processed in an online stream was studied by \cite{DBLP:journals/corr/abs-2401-14577}, \cite{he2024online} and \cite{DBLP:journals/corr/abs-2409-00322}.

In other related work in the continual setting, the works \cite{cardoso2021differentially} and \cite{DBLP:conf/aistats/HenzingerSS25} study the private construction of histograms when users are streamed over time. They do not construct synthetic data, but maintain a private summary histogram in the continual setting.

In the batch model of differential privacy, where all data is available to the analyst and there is no stream to be processed, the problem of constructing private synthetic data was first studied by \cite{DBLP:conf/pods/BarakCDKMT07}. There has since been extensive subsequent work on this problem; we refer the reader to \cite{DBLP:journals/jair/PonomarevaXMKRCGMABYKZV26} for a comprehensive review.
\section{Preliminaries}

We study a dynamic synthetic data generation problem. In this problem setting:
\begin{enumerate}
    \item Private data is collected over a sequence of \emph{time steps} $t\in\{1,\dots,T\}$, where $T$ is some known time-horizon.
    \item There are $n$ users, and at each time step $t$, for each user $i\in[n]$, we receive one bit of data $x_i^t\in\{0,1\}$.
    \item We denote the vector of updates received at time step $t$ by $D^t := (x_1^t,\dots ,x_n^t)$, and the complete dataset over all time steps by $D := (D^1,\dots,D^T)$.
\end{enumerate}
Our goal is to construct a synthetic dataset $\widehat{D}$ in the \emph{continual observation} (CO) setting such that the synthetic data is an accurate proxy when compared with respect to the \emph{counting statistics} (defined below) of the true data. Concretely, after receiving the data vector $D^t$ at time step $t$, we must publish an update vector $\widehat{D}^t = (\widehat{x}_1^t,\dots,\widehat{x}_n^t)$ such that the sequence of outputs $\widehat{D} = (\widehat{D}^1,\dots,\widehat{D}^T)$ is DP under CO with respect to the input data stream $D$. Here, two data streams $D$ and $D'$ are considered neighboring
if they differ in the sequence of updates of at most one user,
i.e.,
\[
D \sim D' \quad\Longleftrightarrow\quad
\left|\left\{i\in[n]:
(x_i^1,\dots,x_i^T)\neq({x'}_i^1,\dots,{x'}_i^T)
\right\}\right| \leq 1.
\]

To describe the desired accuracy guarantees for the synthetic dataset, we make the following definitions:
\begin{enumerate}
    \item For each binary pattern $s\in\{0,1\}^*$, we define the \emph{counting statistic for the pattern $s$ at time step $t$} as the number of users for which the sequence of the past $\ell = |s|$ updates equals the pattern $s$. We denote this statistic by $C_s^t$, and have that formally
    \[ C_s^t :=\left|\left\{i\in[n]:(x_i^{t-\ell+1},\ldots,x_i^t)=s\right\}\right|.\]
    \item We denote the value of the counting statistic for the pattern $s$ at time step $t$ on the \emph{synthetic dataset} by $p_s^t$, i.e.
    \[ p_s^t:=\left|\left\{i\in[n]:(\widehat{x}_i^{t-\ell+1},\ldots,\widehat{x}_i^t)=s\right\}\right|.\]
    \item For every time step $t$ and any pattern $s$ of length $1\le \vert s\vert \le \ellt$, we define the signed error as 
    \[e_s^t := C_s^t - p_s^t.\]
\end{enumerate}

Given a \textit{time window length} parameter $k$, we say that a synthetic data generation algorithm $M$ is \textit{$(\alpha,\beta)$-accurate} if, for every input dataset $X$, with probability at least $1-\beta$ over the draw of $\widehat{X} \gets M(X)$, 
    \[ \max_{\substack{t\in[T],\ \ell \in [\ellt],\\ s\in \{0,1\}^\ell} } |C_s^t - p_s^t| \leq \alpha.\]

\subsection{Differential Privacy fundamentals} 

We start by recalling the definition of differential privacy.

\begin{definition}[Differential Privacy (DP). \cite{dwork2006calibrating} \cite{dwork2006our}] Given a symmetric and reflexive \emph{neighborhood} relation on the collection of all datasets drawn from some data record universe $\calX$, we say that a randomized mechanism $\mathcal{M}: \calX^* \to \calY$ satisfies $(\varepsilon, \delta)$-differential privacy if for all neighboring inputs $D, D'\in\calX^*$ and all sets $S\subset\calY$ of outputs
$$\Pr[\mathcal{M}(D) \in S] \le e^{\varepsilon} \Pr[\mathcal{M}(D') \in S] + \delta.$$
If $\delta = 0$, then we say that the mechanism satisfies \emph{pure} DP, and if $\delta\not=0$, then we say that it satisfies \emph{approximate} DP.
\end{definition}

We will find it convenient to reason about privacy loss using a slightly different but closely related formulation, \emph{zero-Concentrated DP}. To state this definition, we first recall the notion of \emph{R\'{e}nyi divergence}.

\begin{definition}[R\'{e}nyi divergence, \cite{renyi1961measures}, see \cite{DBLP:journals/tit/ErvenH14} for a complete treatment]
    For probability distributions $P, Q$ on a common support where $P$ is absolutely continuous with respect to $Q$ ($P \ll Q \Leftrightarrow Q(E) = 0\Rightarrow P(E) = 0$) and $\alpha \in (1, \infty)$, the R\'{e}nyi divergence of order $\alpha$ is defined as
        $$D_\alpha(P \parallel Q) = \frac{1}{\alpha - 1} \log \mathbb{E}_{y \sim Q} \left[ \left(\frac{P(y)}{Q(y)}\right)^{\alpha} \right].$$
    If $P$ is not absolutely continuous with respect to $Q$, then $D_\alpha (P \| Q) = \infty$.
\end{definition} 

\begin{definition}[Zero-concentrated DP \cite{bun2016concentrated}.] A randomized mechanism $\mathcal{M}$ satisfies $\rho$-zCDP if for all neighboring inputs $D, D'$ and all $\alpha \in (1, \infty)$, the divergence satisfies $D_\alpha(\mathcal{M}(D) \parallel \mathcal{M}(D')) \le \rho\alpha$.
\end{definition}

\begin{lemma}[Properties of zCDP, \cite{bun2016concentrated}]\noindent
\begin{enumerate}
    \item Conversion: If a mechanism satisfies $\varepsilon$-DP, then it satisfies $(\varepsilon^2/2)$-zCDP. If a mechanism satisfies $\rho$-zCDP, then, for every $\delta>0$, it satisfies $(\varepsilon,\delta)$-DP with
$\varepsilon = \rho + 2\sqrt{\rho \log(1/\delta)}$.
    \item Adaptive composition: Let $\mathcal{M}_1:\calX^*\to\calY$ be a $\rho_1$-zCDP mechanism. For each $y\in\calY$, let $\mathcal{M}_2(\cdot, y):\calX^*\to\calZ$ be a $\rho_2$-zCDP mechanism. Then the joint mechanism $$\left(y_1, \mathcal{M}_2\left(D,y_1\right)\right),\qquad y_1 \gets \mathcal{M}_1(D)$$
satisfies $(\rho_1 + \rho_2)$-zCDP.
    \item Post-processing: If $\mathcal{M}:\calX^*\to\calY$ is $\rho$-zCDP, and $f:\calY\to\calZ$ is any function without access to private data, then $f \circ \mathcal{M}$ is $\rho$-zCDP.
\end{enumerate}
\end{lemma}

We now recall some fundamental DP primitives.

\begin{definition}[Exponential mechanism, \cite{DBLP:conf/focs/McSherryT07}] Let $F$ be a finite public set and let $q_D : F \to \mathbb{R}$ be a private score function with sensitivity
$$\Delta = \max_{u \in F} \max_{D \sim D'} \vert q_D(u) - q_{D'}(u)\vert.$$
The exponential mechanism with privacy parameter $\varepsilon_0$ outputs $u \in F$ with probability proportional to $\exp(\varepsilon_0 q_D(u) / (2\Delta))$. This mechanism satisfies $\varepsilon_0$-DP. For every dataset and every $\tau \ge 0$, over the randomness of the draw $\hat{u}$ from the mechanism,
$$\Pr\left[ q_D(\hat{u}) < \max_{u \in F} q_D(u) - \frac{2\Delta}{\varepsilon_0}(\ln \vert F\vert + \tau) \right] \le e^{-\tau}.$$
\end{definition}

\begin{definition}[Discrete Gaussian mechanism, \cite{canonne2020discrete}] The discrete Gaussian distribution $\mathcal{N}_{\mathbb{Z}}(0, \sigma^2)$ is the distribution on $\mathbb{Z}$ with $\Pr[Y = y] \propto \exp(-y^2 / 2\sigma^2)$. For a function $f$ mapping datasets to $\mathbb{Z}^{d}$ with $\ell_2$-sensitivity $\Delta_2$, releasing noisy counts $\hat{C}_v^k = f(D) + (X_1^k, \dots, X_d^k)$ with independent noise variables $X_v^k \sim \mathcal{N}_{\mathbb{Z}}(0, \sigma^2)$ satisfies $(\Delta_2^2 / 2\sigma^2)$-zCDP. For all $\lambda \ge 0$, the tail bound is $\Pr[\vert X_v^k\vert \ge \lambda] \le 2 e^{-\lambda^2/2\sigma^2}$.
\end{definition}

\begin{definition}[Sub-Gaussian random variables, see \cite{rivasplata2012subgaussian} for a more complete treatment.]A mean-zero random variable $X$ is \textit{sub-Gaussian} with \textit{variance proxy} $\nu$, written $X\in\SubGaussian(\nu)$, if for every $\lambda\in\mathbb R$,
$$\ln\mathbb E[e^{\lambda X}]\le\frac{\lambda^2\nu}{2}.$$
For every $a\ge0$,
$$
\Pr[|X|\ge a]\le2\exp\left(-\frac{a^2}{2\nu}\right).
$$
If $X_1,\dots,X_m$ are independent and $X_i\in\SubGaussian(\nu_i)$, then
$$
\sum_{i=1}^m c_iX_i\in\SubGaussian\left(\sum_{i=1}^m c_i^2\nu_i\right).
$$
\end{definition}
\section{The Mechanism}
\label{sec:Mechanism}

In this section, we introduce Algorithm \ref{alg:continual}, which updates the synthetic dataset at each time step $t\ge 1$. It generates the counts for patterns at time step $t$ starting from pattern length $1$ up to $\ellt$. At the first level, the algorithm chooses counts for user rows ending in suffixes ``0'' and ``1'' using the exponential mechanism. 

For subsequent levels $j \ge 2$, we decompose the problem of finding counts for all $2^j$ patterns of length $j$ into smaller subproblems. In each subproblem, we find counts for four patterns of the form $0z0$, $0z1$, $1z0$, and $1z1$, where $z$ is a middle block of length $j-2$ (for the base case $j=2$, $z$ denotes the empty string, and the four patterns are simply $00, 01, 10,$ and $11$). These subproblems are independent and do not affect each other, as long as the estimated counts are consistent with:

\begin{enumerate}
    \item  The counts from the previous time step $t-1$, i.e., $p_{0z}^{t-1}$ and $p_{1z}^{t-1}$.
    \item The counts for the shorter length patterns at the current time step $t$, i.e., $p_{z0}^t$ and $p_{z1}^t$.
\end{enumerate}

We parameterize the four counts by a single variable $u = p_{0z0}^t$. ‌Because of the consistency constraints, once $u$ is chosen, the remaining three counts will be uniquely determined. Therefore, $u$ must be in a feasible interval where all four counts remain nonnegative. We solve each subproblem by sampling $u$ from this interval using the exponential mechanism. For a pattern $w$, its \textit{deficit} is
$$\pos{C_w^t-p_w^t} := \max\{C_w^t-p_w^t,0\},$$
which measures how much the estimated count underestimates its true count. The score function penalizes the largest deficit among the four patterns. This is a one-sided objective. In the accuracy analysis, we bound the absolute value of the error using the deficits and the consistency errors inherited from shorter patterns.

Once all estimated counts for patterns of length up to $\ellt$ are determined, the algorithm uses them to assign the new bits among the synthetic rows from the previous time steps.

\begin{definition}
In Algorithm \ref{alg:continual}, the \textit{pattern length} $j \in \{1, \dots, \ellt\}$ is the length of the patterns being evaluated. Pattern length $j=1$ corresponds to the initial sampling of counts for the 1-bit patterns $0$ and $1$ (lines \ref{algline:level1-start}-\ref{algline:level1-end}). Pattern lengths $j \ge 2$ correspond to the main outer loop (lines \ref{algline:levelj-start}-\ref{algline:levelj-end}). For a given pattern length $j$, we define the \textit{middle block} $z \in \bits^{j-2}$ as the fixed inner string processed during the inner loop (line \ref{algline:blockz}). A pattern length $j$ and middle block $z$ form an independent \emph{subproblem} to estimate the synthetic counts $p_{xzb}^t$ for the four patterns $0z0, 0z1, 1z0$, and $1z1$, where $x, b \in \bits$. 

For each pattern length $j\ge 2$, $A_j^t$ is the set of middle blocks $z$ with $\vert z\vert = j-2$ and $p_z^{t-1}\ge 1$ that are processed by the outer loop in line \ref{algline:levelj-start}. For each $z\in A_j^t$, $F_z^t$ is the feasible set of integer values of $u=p_{0z0}^t$ for which all four counts in the subproblem are nonnegative. For each $w\in\bits^{\ellt-1}$, $S_w$ is the collection of rows in $\widehat D^{t-1}$ whose suffix is $w$.
\end{definition}

The rest of this section is organized as follows. Algorithm \ref{alg:continual} gives the complete procedure. \Cref{lem:mechanism-consistency} shows that the algorithm is well-defined. Finally, \Cref{lem:running-time} bounds the running time of the algorithm.

\begin{center}
\begin{algorithm}[H]
\caption{Continual Recursive Synthetic Data Generation}
\label{alg:continual}
\SetAlgoLined
\KwIn{Time step $t$, true data stream $D^t$ arriving (yielding true counts $C_s^t$), and previous synthetic counts $p_w^{t-1}$.}
\KwOut{Synthetic data stream $\widehat{D}^t$ consistent with the previous time steps.}
\KwParam{User count $n$, time window $k$, horizon $T$, zCDP privacy parameter $\rho$.}
\BlankLine

$\varepsilon_0 \leftarrow \sqrt{\frac{\rho}{kT}}$\;
\BlankLine
Sample $u \in \{0, 1, \dots, n\}$ via exponential mechanism with parameter $\varepsilon_0$ and score function \label{algline:level1-start}
\hspace*{\fill}$q(u) = -\max\Big( \pos{C_0^t - u},\ \pos{C_1^t - (n - u)} \Big)$\;

$p_0^t \leftarrow u$, and $p_1^t \leftarrow n - u$\;
\label{algline:level1-end}
\BlankLine

\For{$j = 2, 3, \dots, \ellt$}{\label{algline:levelj-start} 
$A_j^t \leftarrow  \{ z\in \bits^{j-2}: p_z^{t-1}\ge 1\}$
\tcp{For $j=2$, $z$ is the empty string}
\For{ $z \in A_j^t$}{\label{algline:blockz}
$ F_z^t \leftarrow \big[ \max(0, p_{z0}^t - p_{1z}^{t-1}),\ \min(p_{0z}^{t-1}, p_{z0}^t) \big] \cap \mathbb{Z}$\; \label{algline:define-fz}
    For $u \in F_z^t$, define \label{algline:u}
    \begin{align*}
            p_{0z0}^t(u)&=u,
            &p_{0z1}^t(u)&=p_{0z}^{t-1}-u,\\
            p_{1z0}^t(u)&=p_{z0}^t-u,
            &p_{1z1}^t(u)&=p_{1z}^{t-1}-p_{z0}^t+u.
            \end{align*}
    \BlankLine
    Sample $u \in F_z^t$ via exponential mechanism with parameter $\varepsilon_0$ and score function
    \hspace*{\fill}$q_z(u) = -\max_{x, b \in \bits} \pos{C_{xzb}^t - p_{xzb}^t(u)}$\;
    $p_{xzb}^t \leftarrow p_{xzb}^t(u)$ for all $x, b \in \bits$\;
    
}
}
    
\label{algline:levelj-end}

\eIf{$t = 1$}{
$\widehat{D}^1 \leftarrow$ multiset containing $p_0^1$ copies of bit $0$ and $p_1^1$ copies of bit $1$;
}{\For{ $w\in\bits^{\ellt-1}\text{ such that }p_w^{t-1}>0$}{\label{algline:append-start}
    $S_w \leftarrow$ the $p_w^{t-1}$ rows in $\widehat{D}^{t-1}$ with suffix $w$\;
    Append bit $0$ to $p_{w0}^t$ arbitrarily chosen rows in $S_w$\;
    Append bit $1$ to the remaining $p_{w1}^t$ rows in $S_w$\;
}
\label{algline:append-end}
$\widehat{D}^t \leftarrow$ the updated synthetic dataset\;
}
\Return $\widehat{D}^t$\;
\end{algorithm}
\end{center}

\begin{lemma}\label{lem:mechanism-consistency}
At every time step $t$, all sets $F_z^t$ defined in line \ref{algline:define-fz} of Algorithm \ref{alg:continual} are nonempty and public. The append step in lines \ref{algline:append-start}-\ref{algline:append-end} is well-defined and generates a synthetic dataset with $p_s^t$ rows with suffix $s$ at time $t$ for $1\le \vert s \vert \le \ellt$.
\end{lemma}

\begin{proof}
We prove the lemma by induction on the time step $t$. For the base case at time step $t=1$, we only have patterns of length $1$. Therefore no sets $F_z^t$ are used. The sampled value $u$ in line \ref{algline:level1-start} of Algorithm \ref{alg:continual} belongs to $\{0, 1, \dots , n\}$. Thus, $p_0^1 = u, p_1^1 = n- u$ are non-negative integers and sum up to $n$. The algorithm creates $p_0^1$ copies of $0$ and $p_1^1$ copies of $1$. Therefore, the claim holds at time step $t=1$.

Now fix $t\ge 2$, and assume that the lemma statement holds at time step $t-1$. 
In particular, $\widehat{D}^{t-1}$ has $n$ rows and $p_s^{t-1}$ rows with suffix $s$ for every pattern $s$ such that $1\le |s| \le \min(k, t-1)$.

To prove the claim at time step $t$, we first induct on pattern length $j$. After processing lengths $1, 2, \dots , j$, we claim that:
\begin{align}
    &\text{1. All feasible sets used so far (i.e., } \{ F_z^{t'}: t'\le t, 1\le |z|\le j-2\}\text{) are nonempty and public.} \label{eq:feasible}\\
    &\text{2. For all patterns } s \text{ with } 1\le |s| \le j, \ p_s^t \in \mathbb{Z},  \ p_s^t \ge 0. \label{eq:positive}\\
    &\text{3. For every pattern }w  \text{ with } 0\le |w| \le j-1, \ p_{w0}^t+p_{w1}^t=p_w^{t-1}. \label{eq:consistency-time}
\end{align}

For the base case of this inner induction on $j\in [\ellt]$, we should consider $j=1$. Note that for $j=1$ no feasibility sets $F_z^{t'}$ have been used. Moreover, the counts $p_0^t$ and $p_1^t$ are nonnegative integers and satisfy $p_0^t+p_1^t=n$. Since $p_{\emptyset}^{t-1}=n$, this proves \Cref{eq:consistency-time} for the empty string. 

For the induction step, fix $2\le j \le \ellt$, and assume that the three properties \Cref{eq:feasible,eq:positive,eq:consistency-time} 
hold after processing pattern length $j-1$. Recall that 
$$A_j^t = \{z \in \bits^{j-2}: p_z^{t-1} \ge 1\}$$
is the set of middle blocks processed for pattern length $j$.
For $j=2$, the middle block is the empty string. 
Fix $z\in A_j^t$. Define 
\begin{equation*}
r_0:=p_{0z}^{t-1},\quad
r_1:=p_{1z}^{t-1},\quad
c_0:=p_{z0}^t,\quad
c_1:=p_{z1}^t.
\end{equation*}
Note that the length of the above patterns is $j-1$. Therefore, by the induction hypotheses on $t$ and $j$, the above counts are non-negative integers.
By the induction hypothesis on $t$, we have $r_0+r_1=p_z^{t-1}$. 
Applying \Cref{eq:consistency-time} from the induction hypothesis for pattern length $j-1$ with $w=z$ gives $c_0+c_1=p_z^{t-1}$. Therefore, $r_0+r_1=c_0+c_1$.

We first prove \Cref{eq:feasible}. We need to show that 
$F_z^t = [\max(0,c_0-r_1),\min(r_0,c_0)]\cap\mathbb Z$
is nonempty. 
Since $c_0\le r_0+r_1$, we have $c_0-r_1\le r_0$. Also, $c_0-r_1\le c_0$. Since $r_0,c_0\ge0$, 
$$\max(0,c_0-r_1) \le \min(r_0,c_0).$$
Both endpoints are integers. Therefore, $F_z^t\neq\emptyset$. Moreover, since $F_z^t$ 
depends only on previously generated synthetic counts and does not use the true counts, by the post-processing property of DP, it is public information as well.

For every $u\in F_z^t$, the four generated counts are nonnegative integers. In particular,
\begin{align*}
p_{0z0}^t(u)&=u\ge0,\\
p_{0z1}^t(u)&=r_0-u\ge0,\\
p_{1z0}^t(u)&=c_0-u\ge0,\\
p_{1z1}^t(u)&=r_1-c_0+u\ge0.
\end{align*}
The last three inequalities follow from $u\le r_0$, $u\le c_0$, and $u\ge c_0-r_1$. The four counts also satisfy 
\begin{equation}\label{eq:subproblem-margins}
\begin{aligned}
p_{0z0}^t(u)+p_{0z1}^t(u)&=u+(r_0-u) =r_0=p_{0z}^{t-1},\\
p_{1z0}^t(u)+p_{1z1}^t(u)&=(c_0-u)+(r_1-c_0+u)=r_1=p_{1z}^{t-1},\\
p_{0z0}^t(u)+p_{1z0}^t(u)&=u+(c_0-u)=c_0=p_{z0}^t,\\
p_{0z1}^t(u)+p_{1z1}^t(u)&=(r_0-u)+(r_1-c_0+u)=r_0+r_1-c_0=c_1=p_{z1}^t.
\end{aligned}
\end{equation}
The first two equalities in \Cref{eq:subproblem-margins} prove \Cref{eq:consistency-time} for $w=0z$ and $w=1z$. The last two equalities in \Cref{eq:subproblem-margins} also show that the new length $j$ counts at time step $t$ are consistent with the counts generated for pattern length $j-1$ at time step $t$. 

If $z\notin A_j^t$, then $p_z^{t-1}=0$. The induction hypothesis on $t$ gives $p_{0z}^{t-1}=p_{1z}^{t-1}=0$.
The induction hypothesis on $j$ gives $p_{z0}^t+p_{z1}^t=p_z^{t-1}=0$,
so both counts are zero by nonnegativity. Thus, setting all four counts $p_{xzb}^t$ to zero satisfies the same properties for this unprocessed block.
Therefore, all three properties \Cref{eq:feasible,eq:positive,eq:consistency-time} hold through pattern length $j$. This completes the induction on $j$.

We have now proved the three properties \Cref{eq:feasible,eq:positive,eq:consistency-time} for pattern length $j=\ellt$.
Fix $w\in\bits^{\ellt-1}$. By the induction hypothesis on $t$, the set $S_w$ of rows in $\widehat D^{t-1}$ ending in $w$ has size $p_w^{t-1}$. This also holds when $w$ is empty, in which case $S_w$ contains all $n$ rows.
By \Cref{eq:consistency-time} at level $\ellt$,
$$
p_{w0}^t+p_{w1}^t=p_w^{t-1}=|S_w|.
$$
Since both counts are nonnegative integers, the algorithm can append $0$ to $p_{w0}^t$ rows in $S_w$ and $1$ to the remaining $p_{w1}^t$ rows. If $S_w$ is empty, both counts are zero and no update is needed. The groups partition the previous synthetic dataset, so the append step produces $n$ rows with the correct counts $p_s^t$ for patterns $s\in \bits^{\ellt}$.

Finally, as the last two equalities in \Cref{eq:subproblem-margins} prove,
for every $s\in\bits^q$ with $1\le q<\ellt$,
\[
\sum_{v\in\bits^{\ellt-q}}p_{vs}^t=p_s^t.
\]
The left hand side is also the number of synthetic rows ending in $s$. Therefore $\widehat D^t$ has $p_s^t$ rows ending in $s$ at time step $t$ for every $1\le |s|\le\ellt$, completing the induction on $t$.
\end{proof}

\begin{lemma}\label{lem:running-time}
The running time of Algorithm \ref{alg:continual} across all time steps is $O(nkT)$.
\end{lemma}

\begin{proof}
The counts $C_z^t$ for $|z|\leq\min(k,t)$ and $t\leq T$ can be computed in time $O(nkT)$ using standard string indexing techniques: at every time step, we construct a trie of the reversed suffixes of length $\min(k,t)$, maintaining counts on the fly. The count of each pattern $z$ at time $t$ can then be queried in time $O(|z|)$ by pattern matching in the trie. However, since in Algorithm~\ref{alg:continual}, whenever we need a count for a pattern $z$ at time $t$, we already computed the count of its length-$(|z|-1)$ suffix, we can do it in constant time per pattern considered by the algorithm.

For patterns of length $1$, the algorithm solves one subproblem with domain $\{0,1,\dots,n\}$, which takes $O(n)$ time. For pattern length $j\ge2$, every nonempty subproblem corresponds to a block $z\in A_j^t$ such that $p_z^{t-1}\ge1$. Note that $\sum_{z\in A_j^t}p_z^{t-1}=n$ and $|A_j^t|\le n$.
\begin{align*}
&F_z^t = \big[ \max(0, p_{z0}^t - p_{1z}^{t-1}),\ \min(p_{0z}^{t-1}, p_{z0}^t) \big] \cap \mathbb{Z} \\
&\Rightarrow|F_z^t|\le p_{0z}^{t-1}+1\le p_z^{t-1}+1\\
&\Rightarrow \sum_{z\in A_j^t}|F_z^t| \le \sum_{z\in A_j^t}(p_z^{t-1}+1)=n+|A_j^t|\le 2n.
\end{align*}
Each candidate score can be evaluated in constant time. Since sampling from the exponential mechanism takes time proportional to the size of its domain, all subproblems at one pattern length together take $O(n)$ time. Summing over at most $k$ pattern lengths gives $O(nk)$ time per time step. Therefore, the overall running time will be $O(nkT)$.
\end{proof}
\section{Accuracy Analysis}
\label{sec:Accuracy}

The main result proved in this section is the following theorem.

\begin{theorem}\label{thm:accuracy}
When run with privacy parameter $\rho>0$, with probability $1-\beta$ over the random coins of Algorithm~\ref{alg:continual},
across all time steps $t \in [T]$, and all pattern lengths $\ell \in [\ellt]$, the following error bound holds:
$$
\underset{s\in\bits^\ell}{\max}\left|p_s^t-C_s^t\right|
\le
\ell(\ell+1)
\sqrt{\frac{kT}{\rho}}
\ln\frac{n(n+1)kT}{\beta}.
$$
\end{theorem}

Note that in particular, for patterns of length $\ell$, the above error scales as
\[
O\left(
\ell^2
\sqrt{\frac{kT}{\rho}}
\ln\left(\frac{nkT}{\beta}\right)
\right).
\]

We start by formally defining the deficit and surplus error terms, which track the signed error in the discrepancy between reported suffix counts, and the ground truth. 

\begin{definition}\label{def:deficit-surplus}
For a given length $j$ and time step $t$, we define the maximum deficit $D_j^t$ and maximum surplus $S_j^t$ across all patterns of length $j$ as:
\begin{align*}
D_j^t & = \max_{\vert s\vert = j} \pos{e_s^t}=  \max_{\vert s\vert = j} \pos{C_s^t - p_s^t} \\
S_j^t &= \max_{\vert s\vert = j} \pos{-e_s^t}=  \max_{\vert s\vert = j} \pos{p_s^t - C_s^t} 
\end{align*}
\end{definition}

We make the following technical definition to ease our proof description.

\begin{definition}\label{def:past-synthetic-counts}
For every time step $t$, let $\Past_1^t$ denote the random vector of all synthetic counts published before the exponential mechanism call in Algorithm \ref{alg:continual} for patterns of length $1$. For every pattern length $j\ge 2$ and middle block $z\in\bits^{j-2}$, let $\Past_{j,z}^t$ denote the random vector of all synthetic counts published before the subproblem corresponding to $j$ and $z$. For any such random vector $\Past$ and any $r\in\operatorname{supp}(\Past)$, the notation $\Past=r$ denotes the event that these previously published synthetic counts equal $r$.
\end{definition}

We start our analysis by first bounding the sensitivity of the score function used in the exponential mechanism.

\begin{lemma}\label{lem:score-sensitivity}
Fix an exponential mechanism call in Algorithm \ref{alg:continual}, and let $\Past$ denote its corresponding vector for counts of patterns from \Cref{def:past-synthetic-counts}. For every $r\in\operatorname{supp}(\Past)$, conditioned on $\Past=r$, the score function has a global sensitivity of $\Delta = 1$.
\end{lemma}
\begin{proof}
 Let $D$ and $D'$ be two neighboring datasets differing in the stream of at most one user. At any time step $t$, for any given length $j$, a user's stream matches exactly one pattern of length $j$, which is the suffix of length $j$ in that user's row. Therefore, swapping one user's stream changes any true count $C_s^t$ by at most $1$. 

Fix $r\in\operatorname{supp}(\Past)$. Conditioned on $\Past=r$, the domain of the exponential mechanism is the same for both $D$ and $D'$. The score functions are defined as the negative maximum of deficit terms of the form $\pos{C_s^t - p_s^t}$. Swapping a user's stream modifies each deficit term by at most $1$. 
Thus, the sensitivity is at most $1$.
\end{proof}

We will derive bounds on the surplus and deficit terms in an inductive manner. We start by first bounding the surplus and deficit terms for strings of length $1$, i.e., the suffixes $0$ and $1$.

\begin{lemma}\label{lem:level-1-bounds}
For any $\beta' \in (0, 1)$, every time step $t \ge 1$, and every $r\in\operatorname{supp}(\Past_1^t)$, conditioned on $\Past_1^t=r$, with probability at least $1 - \beta'$, the maximum deficit and surplus for patterns of length $1$ in Algorithm \ref{alg:continual} satisfy 
$$S_1^t = D_1^t \le \eta,$$
where $ \eta = 2\sqrt{\frac{kT}{\rho}}\ln\frac{n+1}{\beta'}$.
\end{lemma}
\begin{proof}
For patterns of length $1$, the exponential mechanism selects $u \in \{0, 1, \dots, n\}$ with score 
$$q(u) = -\max(\pos{C_0^t - u}, \pos{C_1^t - (n-u)}).$$
The true count $u = C_0^t$ is in the domain and has a score of $0$ because $C_0^t + C_1^t = n$. 
By \Cref{lem:score-sensitivity}, the score function has sensitivity of $\Delta=1$. 
Applying the exponential mechanism accuracy guarantee, the returned count $p_0^t$ achieves a score of at least $-\eta$ with probability at least $1-\beta'$.
Conditioned on this event,
$$\pos{C_0^t - p_0^t} \le \eta, \ \pos{C_1^t - p_1^t} \le \eta \Rightarrow D_1^t \le \eta $$
Since $p_0^t + p_1^t = n$ and $C_0^t + C_1^t = n$, we have that 
$p_0^t - C_0^t = C_1^t - p_1^t$. Thus, any deficit in one pattern is equal to the surplus in the other. Therefore, $S_1^t = D_1^t \le \eta$.
\end{proof}

\begin{lemma}\label{lem:opt-deficit}
For every time step $t \ge 2$, consider the subproblem in Algorithm \ref{alg:continual} for a pattern length $2 \le j \le \ellt$ with middle block $z \in \bits^{j-2}$ outputting the synthetic counts $p_{xzb}^t$ for all $x, b\in\bits$. There exists a feasible solution to the subproblem $u^*\in F_z^t$ for which 
$$\max_{x, b\in \bits}\pos{C_{xzb}^t - p_{xzb}^t(u^*)} \le \max(D_{j-1}^t, D_{j-1}^{t-1}).$$
\end{lemma}

\begin{proof}
Fix a choice of $z$. By definition of the maximum deficit at lengths $j-1$, for all $x, b\in \bits$ the margin errors of the previously estimated counts for patterns $xz$ and $zb$ satisfy 
\begin{align*}
\begin{rcases}
\pos{e_{xz}^{t-1}}\le D_{j-1}^{t-1}\\
\pos{e_{zb}^t}\le D_{j-1}^t
\end{rcases}
\Rightarrow \max\left(\pos{e_{xz}^{t-1}} , \pos{e_{zb}^t}\right) \le \max(D_{j-1}^t, D_{j-1}^{t-1}).
\end{align*}
Define the maximum deficit of the previous pattern lengths as 
\begin{equation}\label{eq:deficitpast}    
\DeficitPast :=\max_{x, b\in \bits}\left\{\max\left(\pos{e_{xz}^{t-1}} ,  \pos{e_{zb}^t} \right) \right\}.
\end{equation}
Therefore, it suffices to prove that 
\begin{equation}\label{eq:opt-deficit-equivalent}
\exists u^*\in F_{z}^t,\ \forall x, b\in\bits:\ \pos{C_{xzb}^t - p_{xzb}^t(u^*)} \le \DeficitPast .
\end{equation}
By definitions in Algorithm \ref{alg:continual}, 
\begin{align*}
&F_z^t = \biggl[\max(0, p_{z0}^t - p_{1z}^{t-1}), \min(p_{0z}^{t-1}, p_{z0}^t)\biggr]\cap \mathbb{Z},\\
&p_{0z0}^t(u^*) = u^*, \quad  p_{0z1}^t(u^*) = p_{0z}^{t-1} - u^*, \quad p_{1z0}^t(u^*) = p_{z0}^t - u^*, \quad p_{1z1}^t(u^*) = p_{1z}^{t-1} - p_{z0}^t + u^*.
\end{align*}
Note that for any $a, D$ if $D\ge0$, in order to prove $\pos{a} \le D$ it suffices to prove $a\le D$. Therefore, to prove \Cref{eq:opt-deficit-equivalent} it suffices to prove these four inequalities:
\begin{align*}
C_{0z0}^t - u^* \le \DeficitPast &\iff u^* \ge C_{0z0}^t - \DeficitPast \\
C_{0z1}^t - (p_{0z}^{t-1} - u^*) \le \DeficitPast &\iff u^* \le p_{0z}^{t-1} - C_{0z1}^t + \DeficitPast \\
C_{1z0}^t - (p_{z0}^t - u^*) \le \DeficitPast &\iff u^* \le p_{z0}^t - C_{1z0}^t + \DeficitPast \\
C_{1z1}^t - (p_{1z}^{t-1} - p_{z0}^t + u^*) \le \DeficitPast &\iff u^* \ge p_{z0}^t - p_{1z}^{t-1} + C_{1z1}^t - \DeficitPast
\end{align*}
The above inequalities are equivalent to $u^* \in \DeficitOpt$, where
$$
\DeficitOpt= \biggl[ \max \Bigl( C_{0z0}^t - \DeficitPast, p_{z0}^t - p_{1z}^{t-1} + C_{1z1}^t - \DeficitPast \Bigr), \min \Bigl( p_{0z}^{t-1} - C_{0z1}^t + \DeficitPast, p_{z0}^t - C_{1z0}^t + \DeficitPast \Bigr) \biggr].
$$
Therefore, to prove \Cref{eq:opt-deficit-equivalent}, it suffices to prove 
$$\exists u^*\in F_z^t, \text{ and } u^*\in \DeficitOpt$$
Let $G = F_z^t \cap \DeficitOpt$.
We need to prove $G \neq \emptyset$. 
Let $F_z^t = [L_F, U_F], \DeficitOpt = [L_{\DeficitOpt}, U_{\DeficitOpt}]$.
We have
$$G \neq \emptyset \iff \max(L_F, L_{\DeficitOpt}) \le \min(U_F, U_{\DeficitOpt}) \iff
\begin{cases}
    L_F \le U_F,\\
    L_F \le U_{\DeficitOpt},\\
    L_{\DeficitOpt} \le U_F, \\
    L_{\DeficitOpt} \le U_{\DeficitOpt}.
\end{cases}
$$
We verify the inequalities using the consistency constraints $C_{xz0}^t + C_{xz1}^t = C_{xz}^{t-1}$, $C_{0zb}^t + C_{1zb}^t = C_{zb}^t$, and $p_{0z}^{t-1} + p_{1z}^{t-1}= p_z^{t-1} = p_{z0}^t + p_{z1}^t$ in the following:

\begin{itemize}
    \item $L_F \le U_F$. This is equivalent to $F_z^t\neq \emptyset$, which holds by \Cref{lem:mechanism-consistency}.
    
    \item $L_F \le U_{\DeficitOpt}$. This is equivalent to
    $$
    \begin{cases}
        0 \le p_{0z}^{t-1} - C_{0z1}^t + \DeficitPast &\iff   0\le C_{0z}^{t-1} - e_{0z}^{t-1} - C_{0z1}^t  + \DeficitPast \\
        & \iff e_{0z}^{t-1} \le C_{0z0}^t + \DeficitPast , \\
        0 \le p_{z0}^t - C_{1z0}^t + \DeficitPast &\iff   0 \le C_{z0}^{t} - e_{z0}^{t} - C_{1z0}^t + \DeficitPast\\
        & \iff e_{z0}^t \le C_{0z0}^t + \DeficitPast,\\
        p_{z0}^t - p_{1z}^{t-1} \le p_{0z}^{t-1} - C_{0z1}^t + \DeficitPast &\iff C_{0z1}^t \le p_{0z}^{t-1} + p_{1z}^{t-1} - p_{z0}^t + \DeficitPast \\
        & \iff C_{0z1}^t \le p_{z1}^t + \DeficitPast \\
        & \iff C_{0z1}^t \le C_{z1}^t - e_{z1}^t + \DeficitPast\\ 
        &\iff  e_{z1}^t \le C_{1z1}^t + \DeficitPast,\\
        p_{z0}^t - p_{1z}^{t-1} \le p_{z0}^t - C_{1z0}^t + \DeficitPast & \iff C_{1z0}^t - p_{1z}^{t-1} \le \DeficitPast\\
        & \iff C_{1z0}^t + e_{1z}^{t-1} - C_{1z}^{t-1} \le \DeficitPast\\
        &\iff  e_{1z}^{t-1} \le C_{1z1}^t + \DeficitPast.
    \end{cases}
    $$
    Every right hand side in the above inequalities adds a nonnegative true count to $\DeficitPast$. Since the error margins $e_{zb}^t$ and $e_{xz}^{t-1}$ in the left hand sides are all less than or equal to $\DeficitPast$ by \Cref{eq:deficitpast}, all the inequalities hold. 
    \item $L_{\DeficitOpt} \le U_F$. This is equivalent to
    $$
    \begin{cases}
        C_{0z0}^t - \DeficitPast \le p_{0z}^{t-1}, &\iff C_{0z0}^t - \DeficitPast \le C_{0z}^{t-1} - e_{0z}^{t-1}\\
        &\iff e_{0z}^{t-1} \le C_{0z}^{t-1} - C_{0z0}^{t} + \DeficitPast=  C_{0z1}^t + \DeficitPast, \\
        C_{0z0}^t - \DeficitPast \le p_{z0}^t &\iff C_{0z0}^t - \DeficitPast \le C_{z0}^t - e_{z0}^t \\
        &\iff  e_{z0}^t \le C_{1z0}^t + \DeficitPast ,\\
        p_{z0}^t - p_{1z}^{t-1} + C_{1z1}^t - \DeficitPast \le p_{0z}^{t-1}& \iff C_{1z1}^t \le p_{0z}^{t-1} + p_{1z}^{t-1} - p_{z0}^t + \DeficitPast = p_{z1}^t + \DeficitPast \\
        &\iff C_{1z1}^t \le C_{z1}^t - e_{z1}^t + \DeficitPast\\
        &\iff   e_{z1}^t \le C_{0z1}^t + \DeficitPast,\\
        p_{z0}^t - p_{1z}^{t-1} + C_{1z1}^t - \DeficitPast \le p_{z0}^t &\iff C_{1z1}^t - p_{1z}^{t-1} \le \DeficitPast \\
        &\iff C_{1z1}^t - C_{1z}^{t-1} + e_{1z}^{t-1} \le \DeficitPast\\
        &\iff  e_{1z}^{t-1} \le C_{1z0}^t + \DeficitPast.
    \end{cases}
    $$
    Similarly, every right hand side adds a nonnegative true count to $\DeficitPast$, and every left hand side is of the form $e_{zb}^t$ or $e_{xz}^{t-1}$. Thus, all the inequalities hold.
    \item $L_{\DeficitOpt} \le U_{\DeficitOpt}$. This is equivalent to
    $$
    \begin{cases}
        C_{0z0}^t - \DeficitPast \le p_{0z}^{t-1} - C_{0z1}^t + \DeficitPast &\iff  C_{0z}^{t-1} - p_{0z}^{t-1}  \le 2\DeficitPast \\
        &\iff  e_{0z}^{t-1} \le 2 \DeficitPast, \\
        C_{0z0}^t - \DeficitPast \le  p_{z0}^t - C_{1z0}^t + \DeficitPast , &\iff   C_{z0}^t - p_{z0}^t\le 2\DeficitPast \\
        & \iff  e_{z0}^t \le 2\DeficitPast\\
        p_{z0}^t - p_{1z}^{t-1} + C_{1z1}^t - \DeficitPast \le p_{0z}^{t-1} - C_{0z1}^t + \DeficitPast &\iff p_{z0}^t -(p_{1z}^{t-1} + p_{0z}^{t-1}) + C_{z1}^t \le 2\DeficitPast \\
        & \iff -p_{z1}^t + C_{z1}^t \le 2\DeficitPast\\
        &\iff e_{z1}^t \le 2\DeficitPast\\
        p_{z0}^t - p_{1z}^{t-1} + C_{1z1}^t - \DeficitPast \le  p_{z0}^t - C_{1z0}^t + \DeficitPast &\iff  - p_{1z}^{t-1} +  C_{1z}^{t-1}\le 2\DeficitPast \\
        &\iff  e_{1z}^{t-1}\le 2\DeficitPast.
    \end{cases}
    $$
    Every left hand side in the above inequalities is either of the form $e_{zb}^t$ or $e_{xz}^{t-1}$, which are all less than or equal to $\DeficitPast \le 2\DeficitPast$, proving the inequalities.
\end{itemize}
Therefore $G\neq \emptyset$. Every endpoint of $F_z^t$ and $\DeficitOpt$ is an integer, so $G$ contains an integer $u^*$. This value satisfies
$$\max_{x, b \in \bits}\pos{C_{xzb}^t - p_{xzb}^t(u^*)}\le \max(D_{j-1}^t, D_{j-1}^{t-1}).$$
\end{proof}

\begin{lemma}\label{lem:deficit-recursion}
For any $\beta' \in (0, 1)$, every time step $t \ge 2$, pattern length $2 \le j \le \ellt$, subproblem defined by middle block $z \in \bits^{j-2}$, and $r\in\operatorname{supp}(\Past_{j,z}^t)$, conditioned on $\Past_{j,z}^t=r$, with probability at least $1 - \beta'$, 
$$\max_{x,b \in \bits} \pos{e_{xzb}^t} \le \max(D_{j-1}^t, D_{j-1}^{t-1}) + \eta,$$
where $\eta = 2\sqrt{\frac{kT}{\rho}}\ln\frac{n+1}{\beta'}$.
\end{lemma}
\begin{proof}
First suppose that $p_z^{t-1}=0$. By \Cref{lem:mechanism-consistency},
$$
p_{0z}^{t-1}=p_{1z}^{t-1}=p_{z0}^t=p_{z1}^t=0,
$$
and Algorithm \ref{alg:continual} sets $p_{xzb}^t=0$ for all $x,b\in\bits$. Hence
\begin{align*}
\pos{e_{xzb}^t}=C_{xzb}^t\le C_{xz}^{t-1}=e_{xz}^{t-1}\le D_{j-1}^{t-1}.
\end{align*}
Now suppose $p_z^{t-1}\ge1$. Since $F_z^t \subseteq \{0, 1, \dots , n\}$, it contains at most $n+1$ elements. By \Cref{lem:opt-deficit}, $F_z^t$ contains at least one integer with a maximum deficit of at most $\max(D_{j-1}^t, D_{j-1}^{t-1})$.
Therefore, the optimal value of the score function defined for the exponential mechanism satisfies 
$$\max_{u \in F_z^t} q_z(u) \ge -\max(D_{j-1}^t, D_{j-1}^{t-1}).$$
By \Cref{lem:score-sensitivity}, the score function has a sensitivity of $\Delta = 1$. Applying the exponential mechanism accuracy guarantee with $\tau = \ln(1/\beta')$, if the returned value is $\widehat{u}$,
$$\Pr\biggl[q_z(\widehat{u}) \ge \max_{u \in F_z^t} q_z(u) - \frac{2\Delta}{\varepsilon_0}\Bigl(\ln \vert F_z^t\vert + \ln(1/\beta')\Bigr)\biggr] \ge 1-\beta'.$$
Using $\vert F_z^t\vert \le n+1$ and substituting $\varepsilon_0 = \sqrt{\frac{\rho}{kT}}$, the additive error is bounded by
$$\frac{2}{\varepsilon_0} \ln\frac{n+1}{\beta'} = 2\sqrt{\frac{kT}{\rho}} \ln\frac{n+1}{\beta'} = \eta.$$ 
It follows that $q_z(\widehat{u}) \ge -\max(D_{j-1}^t, D_{j-1}^{t-1}) - \eta$. Since the maximum deficit for the subproblem is $-q_z(\widehat{u})$, we have 
$$\max_{x,b \in \bits}\pos{e_{xzb}^t} \le \max(D_{j-1}^t, D_{j-1}^{t-1}) + \eta.$$
\end{proof}

\begin{lemma}\label{lem:surplus-bound}
For every time step $t \ge 2$ and pattern length $2 \le j \le \ellt$, the maximum surplus satisfies 
$$S_j^t \le S_{j-1}^t + D_j^t.$$
\end{lemma}
\begin{proof}
We know that $p_{0zb}^t + p_{1zb}^t = p_{zb}^t$ and $C_{0zb}^t + C_{1zb}^t = C_{zb}^t$. Subtracting these implies
$$e_{0zb}^t + e_{1zb}^t = e_{zb}^t.$$
For $x \in \bits$, let $\bar{x} = 1 - x$. Then $e_{xzb}^t = e_{zb}^t - e_{\bar{x}zb}^t$. The surplus for $xzb$ is bounded by
$$\pos{-e_{xzb}^t} \le \pos{-e_{zb}^t} + \pos{e_{\bar{x}zb}^t}.$$
The first term on the right hand side is a length $j-1$ error at time $t$, meaning $\pos{-e_{zb}^t} \le S_{j-1}^t$. The second term represents the deficit of the other count in the same subproblem, bounded as $\pos{e_{\bar{x}zb}^t}\le D_j^t$. Therefore,
\begin{align*}
 \forall z\in\bits^{j-2},  x,b\in \bits: \pos{-e_{xzb}^t} &\le S_{j-1}^t + D_j^t \\
 \Rightarrow S_j^t &\le S_{j-1}^t + D_j^t.    
\end{align*}
\end{proof}

\begin{proof}[Proof of \Cref{thm:accuracy}]
We apply \Cref{lem:level-1-bounds,lem:deficit-recursion} with
\begin{equation*}
\beta'=\frac{\beta}{nkT}
\qquad\text{and}\qquad
\eta=2\sqrt{\frac{kT}{\rho}}\ln\frac{nkT(n+1)}{\beta}.
\end{equation*}

Algorithm \ref{alg:continual} runs for $T$ rounds. At each round $t$, it evaluates one subproblem for patterns of length $1$. For pattern lengths $j \ge 2$, a subproblem defined by middle block $z \in \bits^{j-2}$ calls the exponential mechanism only if $p_z^{t-1} \ge 1$. Because $\sum_z p_z^{t-1} = n$, the algorithm evaluates at most $n$ subproblems at each pattern length. Denote the number of evaluated subproblems across all time steps by $N_{\max}$. We have
$$N_{\max} \le \sum_{t = 1}^{T} (1 + n(\ellt - 1)) \le T(1 + n(k-1)) \le nkT.
$$
Order the processed subproblems in the order used by the algorithm. Let $E_r$ be the failure event at position $r$, and let $\Past_r$ be the corresponding past-count vector from \Cref{def:past-synthetic-counts}. By \Cref{lem:level-1-bounds,lem:deficit-recursion}, for every $h\in\operatorname{supp}(\Past_r)$,
$$
\Pr[E_r\mid\Past_r=h]\le\beta'.
$$
Therefore, by the law of total probability,
\begin{align*}
\Pr\left[\bigcup_{r=1}^{N_{\max}}E_r\right]
&\le\sum_{r=1}^{N_{\max}}\Pr[E_r]\\
&=\sum_{r=1}^{N_{\max}}\mathbb E\left[\Pr[E_r\mid\Past_r]\right]\\
&\le N_{\max}\beta'\\
&\le\beta.
\end{align*}
We condition on the event that no $E_r$ occurs, which happens with probability at least $1-\beta$.

For any time step $t \ge 1$, \Cref{lem:level-1-bounds} bounds the deficit and the surplus for patterns of length $1$ as $D_1^t \le \eta$. Therefore, the error for patterns of length $1$ is bounded as $\max(D_1^t, S_1^t) \le \eta$. For pattern lengths $j \ge 2$, the maximum deficit for every subproblem $z$ is bounded according to \Cref{lem:deficit-recursion}. Taking the maximum across all subproblems $z$ at pattern length $j$ and time step $t$ implies
\begin{align*}
D_j^t \le \max(D_{j-1}^t, D_{j-1}^{t-1}) + \eta.
\end{align*}
We expand this recursive inequality down to the base case at pattern length $j=1$. At each step, the pattern length $j$ decreases by 1, which adds $\eta$ to the total bound. The recursion ends after at most $j-1$ steps. Therefore, we can inductively prove that
\begin{align*}
D_j^t \le j\eta.
\end{align*}
By \Cref{lem:surplus-bound}, $S_j^t \le S_{j-1}^t + D_j^t$. Thus,
\begin{align*}
S_j^t &\le \sum_{i=1}^j D_i^t \le \sum_{i=1}^j i\eta = \frac{j(j+1)}{2}\eta.
\end{align*}

For every $t\in[T]$ and $\ell\in[\ellt]$, we therefore have
\begin{align*}
\max_{s\in\bits^{\ell}}|p_s^t-C_s^t|
&=\max(D_\ell^t,S_\ell^t)\\
&\le \max\left(\ell\eta,\frac{\ell(\ell+1)}{2}\eta\right)\\
&=\frac{\ell(\ell+1)}{2}\eta\\
&=\ell(\ell+1)\sqrt{\frac{kT}{\rho}}
\ln\frac{n(n+1)kT}{\beta}.
\end{align*}
These bounds hold simultaneously on the same event of probability
at least $1-\beta$.
This completes the proof.
\end{proof}

\begin{remark}
    \label{rem:comparison}
    In \Cref{thm:accuracy}, we have proved that Algorithm~\ref{alg:continual} achieves additive error $O(k^{2.5}\sqrt{T/\rho}\ln(nkT/\beta))$. This implies that our proportions error obeys the following bound:
    \[ \max_{s,t} \bigg\lvert \frac{p_s^t}{n} - \frac{C_s^t}{n}\bigg\rvert \leq O\left(\frac{k^{2}}{n}\sqrt{kT/\rho}\ln\frac{nkT}{\beta}\right).\]
    For comparison, the proportions error bound of \citeauthor{bun2024continual} (Corollary 3.3 in their paper together with \Cref{thm:upperBound} in \Cref{sec:revisiting}) is
    \[ \max_{s,t} \bigg\lvert \frac{p_s^t}{n'} - \frac{C_s^t}{n}\bigg\rvert \leq O\left(\frac{\sqrt{T(k +\ln(T/\beta))/\rho}}{n}\, \bigg(1+\frac{2^k \max_{s,t} C_s^t}{n}\bigg)\right).\]
    In the display above, $n'$ is the inflated synthetic dataset size. For worst-case datasets, i.e. when some pattern is held by a constant fraction of users, we see that (ignoring log terms) our proportions error bound scales as $k^{2.5}$, compared with a $2^k\sqrt{k}$ scaling in the error bound of \citeauthor{bun2024continual}
\end{remark}
\section{Privacy Analysis}
\label{sec:Privacy}

\begin{theorem}\label{thm:privacy}
Generating a synthetic dataset at each time step
according to Algorithm~\ref{alg:continual} is $\rho$-zCDP.
\end{theorem}

\begin{proof}
Let $D$ and $D'$ be neighboring true datasets differing in the row of at most one user.
It suffices to analyze the privacy of releasing the sequence of outputs from the exponential mechanisms in Algorithm \ref{alg:continual} across all time steps, because all later operations are post-processing and do not incur any additional privacy loss.

Order the exponential mechanism calls according to their execution in the algorithm. Fix one call and condition on a fixed set of outcomes of all previous calls. Under this conditioning, all previous synthetic counts are fixed and are the same under $D$ and $D'$. Therefore, the feasible domain of the current exponential mechanism call is identical under $D$ and $D'$.

If all true counts used by the score function of this exponential mechanism are the same under $D$ and $D'$, then the two conditional output distributions are the same. Therefore, their R\'{e}nyi divergence is zero. Otherwise, \Cref{lem:score-sensitivity} shows that the score has sensitivity $1$. The call is $\varepsilon_0$-DP and hence $(\varepsilon_0^2/2)$-zCDP.

Fix a time step $t$.
At level $1$, the swapped user row can affect at most one call. At a level $j\ge2$, the user contributes to one length $j$ pattern in $D$ and one length $j$ pattern in $D'$. These patterns belong to at most two middle blocks. Thus, at time $t$, at most
$$2\ellt-1<2k$$
calls have different true counts under $D$ and $D'$. Over all $T$ time steps, at most $2kT$ calls have nonzero conditional privacy loss.
Therefore, by adaptive composition and $\varepsilon_0=\sqrt{\frac{\rho}{kT}}$, Algorithm \ref{alg:continual} satisfies a zCDP bound of
$$
2kT\cdot\frac{\varepsilon_0^2}{2}
=kT\cdot\frac{\rho}{kT}
=\rho.
$$
\end{proof}

\section{Categorical Data}
\label{sec:categorical}

Suppose that instead of binary updates, each user reports a value $x_i^t\in\Sigma$ at every time
step $t$, where $\Sigma$ is a finite alphabet of size $\alphabetsize > 2$. 
Let $\codebits := \left\lceil\log_2\alphabetsize\right\rceil$ be the total number of binary bits needed to represent the $\alphabetsize$ categories in $\Sigma$.
Similar to the binary data, for every $s\in\Sigma^\ell$ and $t\ge\ell$, we define
\begin{align*}
C_s^t
&:=\left|\left\{i\in[n]:
(x_i^{t-\ell+1},\dots,x_i^t)=s
\right\}\right|,\\
p_s^t
&:=\left|\left\{i\in[n]:
(\widehat{x}_i^{t-\ell+1},\dots,\widehat{x}_i^t)=s
\right\}\right|.
\end{align*}

In this section, we reduce the categorical problem to the binary problem. At each time step $t\in[T]$, we \textit{encode} the category of each user as a binary string of length $\codebits$. We then replace the $n$-dimensional categorical input $D^t$ at time step $t$ with $\codebits$ binary time steps
$\tau\in\{\codebits(t-1)+1,\ldots,\codebits t\}$. At binary time step $\tau$, the input to Algorithm \ref{alg:continual} is the $n$-dimensional binary vector containing, for each user, bit $\tau-\codebits(t-1)$ of that user's encoded category.
Let us call them \textsl{microsteps}. Thus Algorithm \ref{alg:continual} executes $\codebits T$ microsteps in total.
When all $\codebits$ microsteps for time step $t$ have been processed we \textit{decode} the binary synthetic vectors  returned by Algorithm \ref{alg:continual} for the last $\codebits$ microsteps, and turn them back into categories. 
We call each row of the internal binary synthetic dataset a \textit{synthetic row}, which represents the data of one synthetic user. The $\codebits$ bits added to a synthetic row during categorical time step $t$ form its codeword at time $t$.

As accuracy for both the binary and the categorical version of the problem is defined as the maximum absolute value of the error over all patterns of length $k$ and over all time steps, the accuracy analysis for the binary setting with time window length $k\codebits$ leads to an accuracy analysis for the categorical setting with time window length $k$.
After all $\codebits$ microsteps corresponding to categorical time step $t$ have been processed, we release only the decoded categorical vector $\widehat D^t$. Thus, the released stream contains one categorical vector at each categorical time step, and the internal binary vectors are not released.

Note that if $\alphabetsize$ is a power of two, every string in
$\bits^{\codebits}$ can represent one category. Otherwise, some binary strings generated by Algorithm \ref{alg:continual} may not represent any category.
We denote these strings by \textit{invalid codewords} and map every invalid codeword to a fixed category $a_0\in\Sigma$. In the accuracy proof of \Cref{thm:categorical-accuracy}, we bound the number of synthetic rows whose codeword is invalid and their contribution to the error. 

We next define the encoding and decoding maps for both cases.
For $v=v_1\cdots v_{\codebits}\in\bits^{\codebits}$, define
$$\operatorname{val}(v):=\sum_{a=1}^{\codebits}v_a2^{a-1}.$$
Thus, $v_1$
is the least significant bit. For example, when $\codebits=3$, the
strings in increasing order of value are
$
000,100,010,110,001,101,011,111.
$
Define the sets of valid and invalid codewords by
\begin{align}\label{eq:def-valid-invalid-codes}
\begin{split}
V&:=\left\{v\in\bits^{\codebits}:
\operatorname{val}(v)<\alphabetsize\right\},\\
U&:=\left\{v\in\bits^{\codebits}:
\operatorname{val}(v)\ge\alphabetsize\right\}.
\end{split}
\end{align}
Note that $\vert V\vert = \alphabetsize$ and $\vert U \vert = 2^\codebits - \alphabetsize$. Since $\vert V\vert=\alphabetsize$, we can fix an arbitrary bijection between $\Sigma$ and $V$ 
\begin{equation}\label{eq:define-enc}
\operatorname{enc}:\Sigma\to V.
\end{equation}
Also fix one arbitrary category $a_0\in\Sigma$ and define
\begin{equation}\label{eq:define-dec}
\operatorname{dec}(v):=
\begin{cases}
\operatorname{enc}^{-1}(v),&v\in V,\\
a_0,&v\in U.
\end{cases}
\end{equation}
Alternatively, each invalid codeword $v\in U$ could be assigned to a category chosen uniformly at random from $\Sigma$, and our algorithm would work with the same privacy and accuracy guarantees. We map all invalid codewords to $a_0$ for simplicity.

Moreover, for a string $s=s_1\cdots s_\ell\in\Sigma^\ell$, write
$$\operatorname{enc}(s):=\operatorname{enc}(s_1)\cdots
\operatorname{enc}(s_\ell)\in\bits^{\codebits\ell}.$$
Because $\operatorname{enc}$ is injective, encoding preserves the true
pattern counts. For every $s\in\Sigma^\ell$, a true categorical row
has suffix $s$ at time step $t$ if and only if its encoded binary row
has suffix $\operatorname{enc}(s)$ at microstep $\codebits t$.
For a synthetic row, the same equivalence holds only when all
$\ell$ relevant codewords are valid. If one of these codewords is
invalid, it is decoded as $a_0$, and the categorical and binary
pattern counts may differ. We bound the number of such rows in
\Cref{lem:categorical-invalid-codewords}.

Now we present Algorithm \ref{alg:categorical} for generating the categorical synthetic dataset. 

\begin{center}
\begin{algorithm}[H]
\caption{Categorical Continual Mechanism}
\label{alg:categorical}
\SetAlgoLined
\KwIn{Time step $t$, true categorical data stream
$D^t=(x_1^t,\dots,x_n^t)$ arriving at time step $t$, and previous categorical synthetic counts $p_w^{t-1}$.}
\KwOut{Categorical synthetic data
$\widehat D^t=(\widehat x_1^t,\dots,\widehat x_n^t)$.}
\KwParam{Users count $n$, alphabet $\Sigma$, time window
$k$, horizon $T$, zCDP budget $\rho$.}
\BlankLine
$\codebits\leftarrow\left\lceil\log_2\alphabetsize\right\rceil$\;
$K\leftarrow\codebits k$\; $H\leftarrow\codebits T$\;
\BlankLine
\For{$i\in[n]$}{
    $y_{i,1}^t\cdots y_{i,\codebits}^t \leftarrow \operatorname{enc}(x_i^t)$\;
}
\For{$a=1,2,\dots,\codebits$}{
    $\tau\leftarrow\codebits(t-1)+a$\;
    $Y^\tau\leftarrow(y_{1,a}^t,\dots,y_{n,a}^t)$\;
    Run Algorithm \ref{alg:continual} at microstep $\tau$ with input $Y^\tau$, continuing from the binary synthetic data at time
    $\tau-1$, and using parameters $K,H,\rho$\;\label{algline:categorical-binary-call}
    Let
    $\widehat Y^\tau=(\widehat y_1^\tau,\dots,\widehat y_n^\tau)$
    be the output synthetic binary column\;
}
\For{$i\in[n]$}{
    $\widehat x_i^t\leftarrow
    \operatorname{dec}\left(
    \widehat y_i^{\codebits(t-1)+1}\cdots
    \widehat y_i^{\codebits t}
    \right)$\;\label{algline:categorical-decode}
}
\Return $\widehat D^t=(\widehat x_1^t,\dots,\widehat x_n^t)$\;
\end{algorithm}
\end{center}
At categorical time $t$, the algorithm encodes $D^t$ into
$\codebits$ binary columns. For $a\in[\codebits]$, the $a$-th column is
processed at microstep
$\tau(t,a):=\codebits(t-1)+a$. Thus, categorical time $t$ corresponds
to the consecutive microsteps $\codebits(t-1)+1,\dots,\codebits t$.
Algorithm \ref{alg:categorical} runs Algorithm \ref{alg:continual} once at each of these
microsteps, continuing from the binary synthetic data generated at
the previous microstep. All of these runs use binary window length
$K=\codebits k$, binary horizon $H=\codebits T$, and the same global
privacy budget $\rho$. After binary
time $\codebits t$, the algorithm decodes the $\codebits$ new
synthetic bits in each row and releases $\widehat D^t$.

\begin{lemma}\label{lem:categorical-running-time}
The running time of Algorithm \ref{alg:categorical} across all time steps is $O(n\codebits^2kT)$.
\end{lemma}

\begin{proof}
The binary window length is $K=\codebits k$. The proof of
\Cref{lem:running-time} shows that one run of
Algorithm \ref{alg:continual} takes $O(nK)$ time. One run of
Algorithm \ref{alg:categorical} makes $\codebits$ such calls, so their
total running time is
\begin{align*}
O(nK\codebits)=O\left(n(\codebits k)\codebits\right)=O(n\codebits^2k).
\end{align*}
Encoding and decoding one categorical column takes
$O(n\codebits)$ time, which is covered by this bound. Multiplying by
$T$ gives $O(n\codebits^2kT)$ for all categorical time steps.
\end{proof}

\subsection{Accuracy}
We now prove the accuracy guarantee for Algorithm \ref{alg:categorical}. 
Recall that the set $U$ defined in \Cref{eq:def-valid-invalid-codes} is the set of binary strings that do not encode a category, denoted by \textit{invalid codewords}.

Let
$r:=\vert U\vert=2^{\codebits}-\alphabetsize$ be the total number of invalid codewords. Write the binary representation of $r$ as
$r=\sum_{j=0}^{\codebits-1}r_j2^j$, where $r_j\in\bits$, and define
$$ B(r):=\sum_{j=0}^{\codebits-1} r_j(\codebits-j)(\codebits-j+1).$$
When $\alphabetsize$ is a power of two, $r=0$ and $B(r)=0$. Moreover,
$$B(r)\le \sum_{q=1}^{\codebits}q(q+1)
=\frac{\codebits(\codebits+1)(\codebits+2)}{3}
=O(\codebits^3).$$

Recall that Algorithm \ref{alg:categorical} runs
Algorithm \ref{alg:continual} with binary window length
$K=\codebits k$ and horizon $H=\codebits T$. 
Let $\overline C_w^\tau$ and $\overline p_w^\tau$ denote the true and
synthetic counts for a binary pattern $w$ at microstep $\tau\in[H]$.
Define
\begin{align*}
\Gamma
&:=\sqrt{\frac{KH}{\rho}}
\ln\frac{n(n+1)KH}{\beta}\\
&=\codebits
\sqrt{\frac{kT}{\rho}}
\ln\frac{n(n+1)kT\codebits^2}{\beta}.
\end{align*}
Let $\mathcal E_{\mathrm{bin}}$ be the event that
\begin{equation}\label{eq:categorical-binary-accuracy-event}
\left|\overline p_w^\tau-\overline C_w^\tau\right|
\le q(q+1)\Gamma
\end{equation}
holds simultaneously for every $\tau\in[H]$, every
$q\in[\min(K,\tau)]$, and every $w\in\bits^q$. By
\Cref{thm:accuracy},
$$
\Pr[\mathcal E_{\mathrm{bin}}]\ge1-\beta.
$$

\begin{lemma}\label{lem:categorical-invalid-codewords}
Condition on the event $\mathcal E_{\mathrm{bin}}$. For every $t\in[T]$ and $\ell\in[\min(k,t)]$, the number of synthetic rows whose codeword is invalid at one or more of the categorical time steps $t-\ell+1,\dots,t$ is at most $\ell B(r) \Gamma.$
\end{lemma}

\begin{proof}
Fix $t\in[T]$ and $\ell\in[\min(k,t)]$.
If $r=0$, then $U=\emptyset$, $B(r) = 0$, and the lemma statement holds because there is no invalid codeword. 
Suppose that $r>0$.

Our goal is to express the number of invalid codewords using counts of shorter binary patterns. For this, we divide $U$ into groups of the form
$$ \bits^j u_j,$$
where $u_j\in\bits^{\codebits-j}$. Such a group contains all codewords ending in $u_j$. Thus, at a categorical time step $t'$, the total count of the codewords of this group in the synthetic dataset is
$\overline p_{u_j}^{\codebits t'}$. Conditioned on the event $\mathcal E_{\mathrm{bin}}$, we can then prove an upper bound on these counts.

Recall that the invalid codewords have values
$$
\alphabetsize,\alphabetsize+1,\dots,2^{\codebits}-1.
$$
Consider them in decreasing order of their value. We first check whether all codewords ending in $1$ are invalid. If so, they form the group $\bits^{\codebits-1}1$. If some valid codeword ends in $1$, we check the codewords ending in $11$, then those ending in $111$, and so on. We continue until all codewords with the chosen suffix are invalid, and place them in one group.

After removing this group, we repeat the same process starting from the largest remaining invalid codeword. For example, if the first group contains all codewords ending in $1$, then the largest remaining invalid codeword ends in $0$. The suffix $0$ also appears among valid codewords, so we next check $10$, then $110$, and so on, until we find a suffix shared only by the remaining invalid codewords. In general, at each step we consider the suffixes of the largest remaining invalid codeword, starting from its last bit, and extend the suffix until all
codewords ending in it belong to the remaining invalid codewords.

A group of the form $\bits^j u_j$ contains $2^j$ codewords. The binary representation of $r=\vert U\vert$ gives the sizes of the groups.
Write
$$
r=\sum_{j=0}^{\codebits-1}r_j2^j,
$$
and let $j_1>j_2>\cdots>j_v$ be the indices such that $r_{j_h}=1$.
We prove that we can use the group sizes $2^{j_1},\dots,2^{j_v}$ in this order, starting from the largest invalid values. To identify the values in each group, set $b_0:=2^{\codebits}$, and
for every $h\in[v]$, define 
$$b_h:= b_{h-1}- 2^{j_h} = 2^{\codebits}-\sum_{g=1}^h2^{j_g}.$$
Note that the first $h$ groups contain a total of $\sum_{g=1}^h2^{j_g}$ codewords and $b_v=\alphabetsize$.
The values in the $h$-th group are defined as
$$I_h:=\{b_h,b_h+1,\dots,b_{h-1}-1\} = \{b_h,b_h+1,\dots,b_{h} + 2^{j_h} -1\}.$$
Therefore, the intervals $I_1,\dots,I_v$ are disjoint and
\begin{align*}
\bigcup_{h=1}^v I_h
&=\{b_v,b_v+1,\dots,b_0-1\}\\
&=\{\alphabetsize,\alphabetsize+1,\dots,2^{\codebits}-1\}.
\end{align*}
Thus, they partition the values of the invalid codewords in groups of sizes $2^{j_1},\dots,2^{j_v}$.

We next show that each interval $I_h$ corresponds to all codewords with one fixed suffix $u_{j_h}\in \bits^{\codebits - j_h}$.
First consider $I_1$. We have
$$I_1=\{2^{\codebits}-2^{j_1},\dots,2^{\codebits}-1\}.$$
These are the $2^{j_1}$ largest values represented by $\codebits$ bits. Recall that the leftmost bits of a codeword are the least significant bits. Therefore, among the codewords whose values belong to $I_1$, the leftmost $j_1$ bits range over all strings in $\bits^{j_1}$, while the rightmost $\codebits-j_1$ bits are all equal to $1$.
Therefore,
$$
\left\{v\in\bits^{\codebits}: \operatorname{val}(v)\in I_1 \right\} = \bits^{j_1}1^{\codebits-j_1}.
$$
The same idea applies to every interval $I_h$. We identify the codeword with value $b_h$, and then vary its leftmost $j_h$ bits. Since $j_g\ge j_h$ for every $g\le h$, we can write
\begin{align*}
b_h &= 2^{\codebits}-\sum_{g=1}^h2^{j_g}\\
& = 2^{j_h} \left(2^{\codebits-j_h} - \sum_{g=1}^h2^{j_g-j_h} \right).
\end{align*}
Multiplication by $2^{j_h}$ places $j_h$ zeros in the least significant bit positions. Since these positions are written on the left, the codeword with value $b_h$ has the form $ 0^{j_h}u_{j_h}$ for some suffix $u_{j_h}\in\bits^{\codebits-j_h}$.
Note that replacing the leftmost $j_h$ zeros by an arbitrary string produces all values in $I_h$. Equivalently,
$$\left\{ v\in\bits^{\codebits}: \operatorname{val}(v)\in I_h \right\} = \bits^{j_h}u_{j_h}.$$
Since the intervals $I_1,\dots,I_v$ are disjoint and partition the
values of the invalid codewords, the corresponding suffix groups are
also disjoint and give
\begin{equation}\label{eq:invalid-code-decomposition}
\begin{aligned}
U &= \bigcup_{h=1}^v\bits^{j_h}u_{j_h}\\
&= \bigcup_{\substack{0\le j\le\codebits-1\\  r_j=1}}\bits^j u_j.
\end{aligned}
\end{equation}

We use this decomposition to count invalid codewords at one categorical time step. Fix time step $t'\in\{t-\ell+1,\dots,t\},$ and let $N_{t'}$ be the number of synthetic rows whose codeword at time step $t'$ is invalid.

For every $j$ such that $r_j=1$, the set $\bits^j u_j$ contains all codewords ending in $u_j$, and every one of these codewords is invalid. Therefore, no valid codeword can end in $u_j$. Since the true encoded dataset contains only valid codewords and the codeword at categorical time step $t'$ ends at microstep $\codebits\cdot t'$,
$$\overline C_{u_j}^{\codebits\cdot t'}=0.$$

Our main observation is that the total synthetic count of all codewords in $\bits^j u_j$ is given by $\overline p_{u_j}^{\codebits\cdot t'}.$
By \eqref{eq:invalid-code-decomposition}, these are the rows whose codeword belongs to the group $\bits^j u_j$.
Therefore,
\begin{align*}
N_{t'}
&=\sum_{\substack{0\le j\le\codebits-1\\r_j=1}}
\overline p_{u_j}^{\codebits \cdot t'}\\
&=\sum_{\substack{0\le j\le\codebits-1\\r_j=1}}
\left|
\overline p_{u_j}^{\codebits t'}
-\overline C_{u_j}^{\codebits t'}
\right|\\
&\le\sum_{\substack{0\le j\le\codebits-1\\r_j=1}}
(\codebits-j)(\codebits-j+1)\Gamma\\
&=B(r)\Gamma,
\end{align*}
where the last inequality follows from
\Cref{eq:categorical-binary-accuracy-event} for patterns of length
$\codebits-j$.

A synthetic row whose codeword is invalid at one of the categorical time steps $t-\ell+1,\dots,t$ is counted by $N_{t'}$ for at least one $t'\in\{t-\ell+1,\dots,t\}$. Therefore, the number of such rows is at most
$$\sum_{t'=t-\ell+1}^t N_{t'} \le \ell B(r)\Gamma.$$
\end{proof}

\begin{theorem}
\label{thm:categorical-accuracy}
Suppose that Algorithm \ref{alg:categorical} is run at every
categorical time step $t\in[T]$. Then with probability $1-\beta$, for all time steps $t \in [T]$ and all string lengths $\ell\in [\min(k,t)]$,
$$
\max_{s\in\Sigma^\ell}
\left|p_s^t-C_s^t\right|
\le
\codebits\ell\Bigl(
\codebits(\codebits\ell+1)
+ B(r)
\Bigr)
\sqrt{\frac{kT}{\rho}}
\ln\left(
\frac{n(n+1)kT\codebits^2}{\beta}
\right)
.$$
For patterns of length $\ell$, the error scales as
$$
O\left(
\ell(\ln\alphabetsize)^3
(\ell+\ln\alphabetsize)
\sqrt{\frac{kT}{\rho}}
\ln\left(
\frac{nkT\ln\alphabetsize}{\beta}
\right)
\right).
$$
When $\alphabetsize$ is a power of two, $B(r)=0$, and the error scales as
$$
O\left(
\ell^2(\ln\alphabetsize)^3
\sqrt{\frac{kT}{\rho}}
\ln\left(
\frac{nkT\ln\alphabetsize}{\beta}
\right)
\right).
$$
\end{theorem}

\begin{proof}
Condition on the event $\mathcal E_{\mathrm{bin}}$. Fix $t\in[T]$, $\ell\in[\min(k,t)]$, and $s=s_1\cdots s_\ell\in\Sigma^\ell$.
Since every codeword in the true encoded dataset is valid,
\begin{equation}\label{eq:true-categorical-equals-true-encoded}
C_s^t=\overline C_{\operatorname{enc}(s)}^{\codebits t}.
\end{equation}
Consider one synthetic row, and let $w_i\in \bits^\codebits$ be its codeword at time step $t-\ell + i$ for all $i\in [\ell]$. Suppose first that every $w_i$ is valid. Then
$$ \operatorname{dec}(w_i)=s_i \Leftrightarrow w_i=\operatorname{enc}(s_i)$$
for every $i\in[\ell]$. Therefore, the row contributes to $p_s^t$ if and only if it contributes to $\overline p_{\operatorname{enc}(s)}^{\codebits\cdot t}$.

Now suppose that $w_i$ is invalid for at least one $i\in [\ell]$.
Since every codeword in $\operatorname{enc}(s)$ is valid, the binary suffix of the row cannot be $\operatorname{enc}(s)$. Thus, the row does not contribute to $\overline p_{\operatorname{enc}(s)}^{\codebits\cdot t}$.

The row may still contribute to $p_s^t$, since every invalid codeword is decoded as $a_0$. More precisely, it contributes to $p_s^t$ only if $s_i=a_0$ whenever $w_i$ is invalid, and $w_i=\operatorname{enc}(s_i)$ whenever $w_i$ is valid. Therefore, only rows with at least one invalid codeword can contribute differently to $p_s^t$ and $\overline p_{\operatorname{enc}(s)}^{\codebits\cdot t}$. Each such row contributes at most one to the absolute difference between these counts.

By Lemma \ref{lem:categorical-invalid-codewords}, at most $\ell B(r)\Gamma$ rows have an invalid codeword at one of these time steps. Therefore, 
$$ \left| p_s^t- \overline p_{\operatorname{enc}(s)}^{\codebits\cdot t}\right| \le \ell B(r)\Gamma.$$

The binary pattern $\operatorname{enc}(s)$ has length $\codebits\ell$. By \Cref{eq:categorical-binary-accuracy-event},
$$
\left| \overline p_{\operatorname{enc}(s)}^{\codebits t} -\overline C_{\operatorname{enc}(s)}^{\codebits t}\right|\le (\codebits\ell)(\codebits\ell+1)\Gamma.
$$
Therefore, by the triangle inequality and \Cref{eq:true-categorical-equals-true-encoded}, 
\begin{align*}
\left|p_s^t-C_s^t\right|& \le \left|p_s^t -  \overline p_{\operatorname{enc}(s)}^{\codebits t}\right| + \left| \overline p_{\operatorname{enc}(s)}^{\codebits t} - \overline C_{\operatorname{enc}(s)}^{bt} \right| + \left| \overline C_{\operatorname{enc}(s)}^{bt} - C_s^t\right| \\
&\le \ell B(r)\Gamma +(\codebits\ell)(\codebits\ell+1)\Gamma + 0\\
&=\ell\Bigl(\codebits(\codebits\ell+1)+B(r)\Bigr)\Gamma.
\end{align*}
Substituting the definition of $\Gamma$ gives the bound in the theorem statement. Since the binary accuracy event holds with probability at least $1-\beta$, this bound holds simultaneously for every $t$, $\ell$, and $s$ in the theorem statement.
Moreover, using $B(r)=O(\codebits^3)$, we have
$$\codebits\ell\Bigl(\codebits(\codebits\ell+1)+B(r)\Bigr)
=O\left(\codebits^3\ell^2+\codebits^4\ell\right)
=O\left(\ell\codebits^3(\ell+\codebits)\right).
$$
If $\alphabetsize$ is a power of two, then $B(r)=0$, and
$$
\codebits\ell\cdot\codebits(\codebits\ell+1)
=O(\codebits^3\ell^2).
$$
Substituting $\codebits=\Theta(\ln\alphabetsize)$ gives the two asymptotic bounds.
\end{proof}

\subsection{Privacy}

\begin{theorem}
\label{thm:categorical-privacy}
Generating synthetic data according to Algorithm \ref{alg:categorical} at every categorical time step $t\in[T]$ satisfies $\rho$-zCDP.

\end{theorem}

\begin{proof}
Let $D$ and $D'$ be neighboring categorical datasets differing in the complete stream of at most one user. Applying $\operatorname{enc}$ to every value maps $D$ and $D'$ to binary datasets that differ in the complete binary stream of the same user. Thus, the encoded binary datasets are neighboring under the binary neighborhood relation.

Algorithm \ref{alg:categorical} runs one instance of Algorithm \ref{alg:continual} with window length $K=\codebits k$, horizon $H=\codebits T$, and privacy budget $\rho$. By \Cref{thm:privacy}, the complete binary output stream of this instance satisfies $\rho$-zCDP. There is no additional composition over the $\codebits$ bits in one categorical value. These bits are processed as consecutive time steps of the same binary instance, and \Cref{thm:privacy} accounts for all $H=\codebits T$ microsteps.

The released categorical stream is obtained by grouping the $\codebits$ binary entries corresponding to each categorical time step in each synthetic row and applying the fixed map $\operatorname{dec}$ to the resulting codeword. This operation does not read the true data and is post-processing of the binary output
stream. Therefore, Algorithm \ref{alg:categorical} satisfies $\rho$-zCDP.
\end{proof}

\section{Revisiting the Analysis of \texorpdfstring{\cite{bun2024continual}}{BGNZ24}}
\label{sec:revisiting}

 The work \cite{bun2024continual} studies the same setting where at every time step, each user reports a new bit of data. The goal is to continually update a synthetic dataset in a consistent, accurate, and differentially private manner.

 The paper studies two types of queries: \textit{fixed time window queries} and \textit{cumulative time queries}. For a fixed window size $k$, a fixed time window query $q_s^t$ at time $t$ asks for the number of users whose reported data row has a suffix of length $k$ equal to $s$. Cumulative time queries query over the entire history, asking for the count of users who have at least $b$ ones in their row.

 For the algorithm for fixed time window queries, we claim the analysis is not fully correct. In this section, we provide a new and correct accuracy analysis for the Algorithm \ref{algo:bunetal} proposed in \cite{bun2024continual}, proving the same asymptotic accuracy upper bound claimed in the paper. 

\subsection{The Mechanism}\label{subsec:original-algorithm}

The goal of the algorithm is to generate consistent synthetic data such that for every time window of length $k$ and every pattern $s\in \bits^k$, the count of individuals with pattern $s$ in the synthetic dataset closely approximates the count in the original dataset. 

\begin{algorithm}[H]
\caption{Algorithm for synthetic data generation for fixed time window queries from \cite{bun2024continual}}\label{algo:bunetal}
\KwIn{Dataset consisting of $n$ users/streams $(D^1, D^2, \ldots, D^T)$ where $D^t=(x_1^t, \ldots, x_n^t)$ is the vector related to the data produced at time $t$.}
\KwParam{Users count $n$, time window $k$, horizon $T$, noise parameter $\rho_0$, failure probability $\beta$, the number of padding records per bin $\npad$.}
\KwOut{A starting dataset $\widehat{D}^k$ of $n'$ users with $k$ columns. Update vectors $\widehat{D}^{t}=(\widehat{x}_1^{t}, \ldots, \widehat{x}_{n'}^{t})$ for all steps $t>k$.}

\For{$t \gets k$ \KwTo $T$}{
    For every $s\in \bits^k$, calculate the count of individuals that have suffix $(x_i^{t-k+1}, \dots, x_i^{t})$ equal to $s$ as $C_s^t$\;
    Set $\widehat{C}^t_s=C_s^t+\npad+\mathcal{N}_{\mathbb{Z}}(0, \frac{T-k+1}{2\rho_0 })$ with independent noise across bins and times\;
    
    \eIf{$t=k$}{
        Set $p_s^t=\widehat{C}^t_s$ for every $s\in \bits^k$\;
        Output any dataset $\widehat{D}^k$ such that the number of users $i$ that have $(\widehat{x}_i^{1}, \dots, \widehat{x}_i^{k})=s$ is equal to $\widehat{C}^k_s$\;
    }{
        \For{every $z \in \bits^{k-1}$}{
            Set $\Delta_{z}=\frac{1}{2}( p^{t-1}_{0z}+p^{t-1}_{1z}-(\widehat{C}_{z0}^t+\widehat{C}_{z1}^t))$\;
            
            \eIf{$\Delta_{z}$ is not an integer}{
                Sample $b_z \in \{-1/2, 1/2\}$ uniformly at random\;
                Set $p^{t}_{z0}=\widehat{C}_{z0}^t+\Delta_{z}+b_z$ and $p^{t}_{z1}=\widehat{C}_{z1}^t+\Delta_{z}-b_z$\;
            }{
                Set $p^{t}_{z0}=\widehat{C}_{z0}^t+\Delta_{z}$ and $p^{t}_{z1}=\widehat{C}_{z1}^t+\Delta_{z}$\;
            }
            
            Select $p^{t}_{z1}$ indices, denoted by $I_{z1}$ from the index set $I_z = \{i \mid (\widehat{x}_i^{t-k+1}, \ldots, \widehat{x}_i^{t-1}) = z \}$\;
            Update $\widehat{x}_i^{t}\gets 1$ for $i \in I_{z1}$ and $\widehat{x}_i^{t} \gets 0$ if $i \in I_z \setminus I_{z1}$\;        }
        Output $\widehat{D}^{t}$\;
    }
}
\end{algorithm}

 Algorithm~\ref{algo:bunetal} releases its first $k$ synthetic columns at time $t=k$ and one additional column at each subsequent time step.
 To guarantee privacy, it adds independent discrete Gaussian noise with parameter $\sigma^2=(T-k+1)/(2\rho_0)$ to each histogram bin.
 Since each histogram has $\ell_2$-sensitivity $\sqrt{2}$ under replacement adjacency, this choice ensures $2\rho_0$-zCDP by the privacy guarantee of the discrete Gaussian mechanism and composition over the $T-k+1$ releases.
 Throughout our comparisons, we set $\rho_0=\rho/2$.

Algorithm \ref{algo:bunetal} has two phases: computing noisy statistics for the most recent time window of length $k$, and then constructing synthetic data that is approximately consistent with these noisy statistics.

\subsection{Prior Accuracy Analysis}\label{subsubsec:flaws}

We now discuss the main flaws in the accuracy analysis in \cite{bun2024continual}.
Before we begin, we define the variables used in the analysis and in the algorithm's body.

For a pattern $s\in \bits^k$ of length $k$ with prefix $z\in \bits^{k-1}$ of length $k-1$ and time step $t$ such that $k\le t \le T$, \cite{bun2024continual} define quantities $C_s^t$, $\overline{C}_s^t$, $\widehat{C}_s^t$ and $p_s^t$ as follows:
\begin{enumerate}
    \item $C_s^t$ is the true count of data records ending in $s$ at time step $t$.
    \item $\overline{C}_s^t = C_s^t + \npad$ is the true count on the padded dataset.
    \item $\widehat{C}_s^t$ is the noisy count arising from the DP noisy histogram algorithm applied to the padded dataset. It is obtained by adding a random noise to $\overline{C}_s^t$ from a discrete Gaussian distribution $X_s^t \sim \mathcal{N}_{\mathbb{Z}}(0, \sigma^2)$, where $\sigma^2 = \frac{T-k+1}{2\rho_0}$ and $\rho_0$ is a noise parameter. The variables $\{X_s^t\}_{s,t}$ are mutually independent.
    \item $p_s^t$ is the final reported count in the synthetic dataset. It is calculated by taking the noisy count $\widehat{C}_s^t$, adding a value $\Delta z^t$ to ensure consistency constraints, and then adding a rounding component to ensure the result is an integer.
\end{enumerate}
For $t>k$, the specific equations are:
    \begin{align*}
    p_{z0}^t &= \underbrace{\overbrace{C_{z0}^t + \npad}^{\Bar{C}_{z0}^t} + X_{z0}^t}_{\widehat{C}_{z0}^t} + \Delta z^t + b_z^t \chi_z^t\\
    p_{z1}^t &= \underbrace{\overbrace{C_{z1}^t + \npad}^{\Bar{C}_{z1}^t} + X_{z1}^t}_{\widehat{C}_{z1}^t} + \Delta z^t - b_z^t \chi_z^t,
    \end{align*}
    where the adjustment terms are:
    \begin{itemize}
        \item $\Delta z^t$: A consistency term that adjusts the counts based on the previous time step, ensuring that $p_{0z}^{t-1} + p_{1z}^{t-1} = p_{z0}^{t} + p_{z1}^{t}$:
        $$\Delta z^t = \frac{1}{2}(p_{0z}^{t-1} + p_{1z}^{t-1} -( \widehat{C}_{z0}^t  + \widehat{C}_{z1}^t))$$
        \item $b_z^t\chi_z^t$: A rounding term added to ensure integer counts. $\chi_z^t$ is set to $1$ if $\Delta z^t$ is not an integer, and $0$ otherwise. $b_z^t$ is a random variable where $\Pr[b_z^t = \pm \frac{1}{2}] = \frac{1}{2}$. The opposing signs ($\pm b_z^t \chi_z^t$) ensure that the sum $p_{z0}^t +p_{z1}^t$ remains consistent.
    \end{itemize}

    By the definitions above, the error with respect to the padded dataset, would be $p_s^t - \overline{C}_s^t$, denoted by $\theta_s^t$. As mentioned in the paper, $\npad$ is public information, and can be corrected in additional post-processing if the analyst chooses to do so. As shown in the accuracy analysis in \cite{bun2024continual} (the proof of Theorem 3.2) for $t>k$, this error can be presented by a recursive formula as follows:
    \begin{align}\label{eq:error-recursive-z0}
    \begin{split}
        \theta_{z0}^t &= p_{z0}^{t} - \overline{C}_{z0}^{t} \\
        & = (\widehat{C}_{z0}^t + \Delta z^t + b_z^t \chi_z^t) - \overline{C}_{z0}^t\\
        & = (\widehat{C}_{z0}^t - \overline{C}_{z0}^t) + \dfrac{1}{2} (p_{0z}^{t-1} + p_{1z}^{t-1}) -\dfrac{1}{2}\widehat{C}_{z0}^t - \dfrac{1}{2}\widehat{C}_{z1}^t + b_z^t \chi_z^t\\
        & = \dfrac{1}{2}(\widehat{C}_{z0}^t -\overline{C}_{z0}^t) - \dfrac{1}{2}(\overline{C}_{z0}^t + \widehat{C}_{z1}^t) + \dfrac{1}{2}(p_{0z}^{t-1} + p_{1z}^{t-1}) + b_z^t \chi_z^t\\
        & = \dfrac{1}{2}(\widehat{C}_{z0}^t -\overline{C}_{z0}^t) - \dfrac{1}{2}(\widehat{C}_{z1}^t - \overline{C}_{z1}^t) - \dfrac{1}{2}(\overline{C}_{z0}^t + \overline{C}_{z1}^t) + \dfrac{1}{2}(p_{0z}^{t-1} + p_{1z}^{t-1}) + b_z^t \chi_z^t\\
        &= \dfrac{1}{2}(\widehat{C}_{z0}^{t} - \overline{C}_{z0}^{t}) - \dfrac{1}{2}(\widehat{C}_{z1}^t - \overline{C}_{z1}^t) + \dfrac{1}{2}\left(p_{0z}^{t-1} + p_{1z}^{t-1} - (\overline{C}_{0z}^{t-1} + \overline{C}_{1z}^{t-1})\right)  + b_z^t \chi_z^t\\
        &= \dfrac{1}{2}( X_{z0}^t - X_{z1}^t )+ \dfrac{1}{2}(\theta_{0z}^{t-1} + \theta_{1z}^{t-1}) + b_z^t \chi_z^t, 
    \end{split}
    \end{align}
    in which we have used the consistency condition for the padded database: $\overline{C}_{0z}^{t-1} + \overline{C}_{1z}^{t-1} = \overline{C}_{z0}^{t} + \overline{C}_{z1}^t$. 
    Similarly for patterns ending in $1$, we have
    \begin{equation}\label{eq:error-recursive-z1}
        \theta_{z1}^t = \dfrac{1}{2}(X_{z1}^t - X_{z0}^t) + \dfrac{1}{2}(\theta_{0z}^{t-1} + \theta_{1z}^{t-1}) - b_z^t\chi_z^t.
    \end{equation}

    \subsubsection{Variance of the Rounding Terms}
    
    After solving the recursions in equations \eqref{eq:error-recursive-z0} and \eqref{eq:error-recursive-z1} and calculating $\theta_s^t$ as the error, the authors analyze the contributions of the discrete Gaussian terms ($G_s^t$) and the rounding terms ($B_s^t$) separately. Following the induction described above, they define the contribution of the rounding terms in the total error $\theta_s^t$ as
    \begin{equation}\label{eq:Bt}
    B^t = \sum_{i=1}^{\kappa} \sum_{j = 1}^{2^{i-1}} 2^{-i} Y_{i,j}\chi_{i,j},
    \end{equation}
    where $\kappa=\min\{k,t-k\}$ and each $Y_{i,j}$ is either twice a $b_z$ variable or its negative, depending on the corresponding output bit. Therefore, $\Pr[Y_{i,j} = \pm 1] = 1/2$. 
    Equation \eqref{eq:Bt} implies that
    \begin{equation}\label{eq:Bt-correct-bound}
        |B^t| \le \sum_{i=1}^{\kappa} \sum_{j=1}^{2^{i-1}} 2^{-i} = \sum_{i=1}^{\kappa} 2^{-i}\times 2^{i-1}= \dfrac{\kappa}{2}.
    \end{equation}
    In their analysis, the authors claim that $|B^t|\le 1/2$ with probability $1$. This is not correct. For example, assume that $k\ge 2$ and let $T=k+2$. Then
    $$
    B^t=\frac{1}{2}Y_{1,1}\chi_{1,1}+\frac{1}{4}Y_{2,1}\chi_{2,1}+\frac{1}{4}Y_{2,2}\chi_{2,2}.
    $$
    Condition on all random variables sampled through time $k$. Each of $\chi_{2,1}$ and $\chi_{2,2}$ is determined by the parity of a different pair of discrete Gaussian variables sampled at time $k+1$, and these two pairs are independent. Since a discrete Gaussian random variable has non-zero probability on every integer, both parities have non-zero probability. Therefore, the event
    $$\chi_{2,1}=\chi_{2,2}=1$$
    has non-zero probability. Conditioned on this event, the event $Y_{2,1}=Y_{2,2}=1$ has probability $1/4$. Condition on these outcomes. The variable $\chi_{1,1}$ is determined by the parity of a pair of discrete Gaussian variables sampled at time $k+2$. Therefore, the event $\chi_{1,1}=1$ has non-zero probability, and conditioned on this event, $Y_{1,1}=1$ with probability $1/2$. It follows that the event
    $$
    \chi_{1,1}=\chi_{2,1}=\chi_{2,2}=1
    \qquad\text{and}\qquad
    Y_{1,1}=Y_{2,1}=Y_{2,2}=1
    $$
    has non-zero probability. On this event,
    $$
    |B^t|=\frac{1}{2}+\frac{1}{4}+\frac{1}{4}=1.
    $$
    Thus, the simple bound that holds with probability 1 is $|B^t|\le \kappa/2$.

    \subsubsection{The Variance Proxy of Sub-Gaussian Random Variables}
    Recall that a random variable $X$ is sub-Gaussian with variance proxy $\nu$, or $X \in \mathcal{G}(\nu)$, if for all $s\in \mathbb{R}$, its Cumulant Generating Function is at most $s^2\nu/2$, i.e.,
    $$\log \mathbb{E}[e^{sX}] \le \dfrac{s^2\nu}{2}.$$
    Moreover, for $X \sim \SubGaussian(\nu)$, the standard sub-Gaussian tail bound states that for all $\lambda \ge 0$
    \begin{equation}\label{eq:subGaussian-upperbound}
    \Pr[|X| \ge \lambda] \le 2 e^{-\frac{\lambda^2}{2\nu}}.
    \end{equation}
    Note that the right side of Equation \eqref{eq:subGaussian-upperbound} increases with $\nu$. It is also known that if $X \sim \SubGaussian(\nu)$, then $\Var(X) \le \nu$. Thus, we cannot always use $\Var(X)$ instead of $\nu$ in Equation \eqref{eq:subGaussian-upperbound}.

    This is another mistake in the analysis: the authors correctly state that $B^t$ and $G^t$ are both sub-Gaussian random variables. They also assume that $\Var(G^t) = \sigma^2$ and $\Var(B^t) \le 1/4$.
    They then conclude that $G^t + B^t$ is a sub-Gaussian random variable with $\Var(G^t + B^t) \le (\sigma + 1/2)^2$ (which is correct). The mistake is that they apply Equation \eqref{eq:subGaussian-upperbound} to $X= B^t + G^t$, but replace $\nu$ with $(\sigma + 1/2)^2$. As discussed before, this is not correct, because the variance proxy for $B^t + G^t$ might be larger than an upper bound on its variance ($(\sigma + 1/2)^2$).

    A second mistake in this category, which doesn't directly affect the analysis but should be corrected, is the assumption that the variance of a \emph{discrete} Gaussian distribution with scale $\sigma^2$ is exactly $\sigma^2$. More formally, the authors defined $X_s^t \sim \mathcal{N}_{\mathbb{Z}}(0 , \sigma^2)$ for a pattern $s$ as the discrete Gaussian noise to be added to the histogram bins. Later, they calculated the variance of $G^t$ (a weighted sum of these discrete Gaussian noises) by assuming the variance of each noise is $\sigma^2$. This is not accurate, since the variance of a discrete Gaussian random variable is actually smaller than $\sigma^2$, as shown in \cite{canonne2020discrete}. 
    
    However, a discrete Gaussian random variable with mean $0$ and scale $\sigma^2$ is known to be a sub-Gaussian random variable with variance proxy at most $\sigma^2$ \cite{canonne2020discrete}. Therefore, $G^t$ is also a sub-Gaussian random variable, and using the same calculation as in \cite{bun2024continual} for the variance of $G^t$, we can show that $G^t$ has a variance proxy at most $\sigma^2$.

\subsection{New Proof Matching the Previous Upper Bound}
Now we analyze the accuracy of Algorithm \ref{algo:bunetal}, and provide a correct proof for the upper bound claimed in \cite{bun2024continual}. 

\subsubsection{Solving the Recursions}
Following the idea mentioned in \cite{bun2024continual}, we calculate the contribution of rounding terms and discrete Gaussian noise separately.

\begin{definition}
    Let $s = (a_{k}, \dots , a_2, a_1)$ be a given pattern of length $k$ with $a_i \in \bits$, and let $z = (a_k, \dots , a_2)$ be its prefix of length $k-1$. For any $a \in \bits$, define $\sgn_a = 1 - 2a$ (i.e.~, $+1$ if $a=0$ and $-1$ otherwise). Recall that $\chi_z^t$ is 1 when $\Delta z^t$ is not an integer and 0 otherwise. We also define the random variables $Y_z^t = 2b_z^t$, i.e.~a random variable that assumes 1 or -1 with probability $0.5$ each, and $W_z^t = Y_z^t\chi_z^t \in \{-1, 0,1\}$. We can sample $Y_z^t$ independently for every $z$ and $t$, since its value is ignored when $\chi_z^t=0$. By these definitions, $b_z^t\chi_z^t=W_z^t/2$. For simplicity, for any $t'<k$ we define $X_{s'}^{t'}$ as zero, and for any $t'\le k$ we define $\chi_{z'}^{t'}$ and $W_{z'}^{t'}$ as zero. We use the convention $\bits^0=\{\emptyset\}$.
\end{definition}

We first use equations \eqref{eq:error-recursive-z0} and \eqref{eq:error-recursive-z1} to find recursive formulas for the error caused by the rounding terms and the error caused by the discrete Gaussian variables.

\begin{corollary}[of equations \eqref{eq:error-recursive-z0} and \eqref{eq:error-recursive-z1}]\label{cor:recursive-BtGt}
    For $t\in \{k,\dots,T\}$, $s\in \bits^k$, let $s = (a_k,\dots,a_1)$, and $z\in \bits^{k-1}$ and $b\in \bits$ be such that $s = zb$. Let
    \begin{align*}
    B_s^t&= 
    \begin{cases}
        \frac{1}{2}(B_{0z}^{t-1} + B_{1z}^{t-1}) + \sgn_{a_1} \times \frac{1}{2}W_z^t \ \ &\text{ for } t>k,\\
        0 &\text{ for } t\le k,
    \end{cases}\\
    G_s^t&= 
    \begin{cases}
         \frac{1}{2}(G_{0z}^{t-1} + G_{1z}^{t-1}) + \sgn_{a_1} \times \frac{1}{2} (X_{z0}^t - X_{z1}^t) \ \ &\text{ for } t>k,\\
        X_s^k &\text{ for } t= k,\\
        0 & \text{ for } t<k.
    \end{cases}
    \end{align*}
    With these definitions, we have that
    \begin{align*}
        \theta_{s}^t = B_{s}^t + G_{s}^t.
    \end{align*}
    We think of $B_s^t$ as the error from the rounding terms, and $G_s^t$ as the error incurred from the Gaussian noise.
\end{corollary}
\begin{proof}
    For $t<k$, $B_s^t$ and $G_s^t$ are zero by definition. For $t=k$, $p_s^k = \overline{C}_s^k + X_s^k$. Therefore, $B_s^k=0$ and $G_s^k= X_s^k$.
    For $t>k$, the recursive equations for $\theta_s^t$ are given by equations \eqref{eq:error-recursive-z0} and \eqref{eq:error-recursive-z1}. To find a recursive formula for $B_s^t$ and $G_s^t$, we need to find the contribution of the rounding terms and the discrete Gaussian noise in these equations respectively. Therefore Equation \eqref{eq:error-recursive-z0} implies that,
    \begin{align*}
        B_{z0}^t &= \dfrac{1}{2}( 0 - 0) + \dfrac{1}{2}(B_{0z}^{t-1} + B_{1z}^{t-1}) + \dfrac{1}{2}W_z^t\\
        G_{z0}^t &= \dfrac{1}{2}( X_{z0}^t - X_{z1}^t) + \dfrac{1}{2}(G_{0z}^{t-1} + G_{1z}^{t-1}) + 0,
    \end{align*}
    which matches the statement in the Corollary.
    Similarly, $B_{z1}^t$ and $G_{z1}^t$ can be calculated using Equation \eqref{eq:error-recursive-z1}.
\end{proof}

\Cref{lem:solveBt} gives a closed form formula for  $B_s^t$ in the recursive formula from \Cref{cor:recursive-BtGt}.
\begin{lemma}\label{lem:solveBt}
    For any $s = (a_k, \dots, a_2, a_1) \in \bits^k$ and $t\in \{k,\dots,T\}$, 
    $$
    B_s^t = \sum_{i=1}^k \sgn_{a_i} 2^{-i} \times \left( \sum_{L \in \bits^{i-1}}W_{(L, a_k, \dots, a_{i+1})}^{t+1-i}\right).
      $$
\end{lemma}
\begin{proof} 
    Let $z$ be the prefix of $s$ of length $k-1$.
    We prove the equation using induction on $t$. For $t\le k$, the left hand side of the equation is zero by definition. In the right hand side, the indices $t+1-i$ are all at most $k$. Since $W_{z'}^{t'}= 0$ for all $t'\le k$, the right hand side is zero as well. 
    
    For $t>k$, first note that $(0z) = (0, a_k, a_{k-1}, \dots , a_2)$ and $(1z) = (1, a_k, a_{k-1}, \dots , a_2)$. Applying the induction hypothesis for time step $t-1$, we have
    \begin{align*}
        B_{0z}^{t-1} &= \sum_{j = 1}^{k-1} \sgn_{a_{j+1}} 2^{-j} \left(\sum_{L\in \bits^{j-1}} W_{(L, 0, a_{k}, \dots, a_{j+2})}^{t-j} \right) + \sgn_{0} 2^{-k} \left(\sum_{L\in \bits^{k-1}} W_{L}^{t-k} \right)\\
        &= \sum_{i = 2}^{k} \sgn_{a_i} 2^{-i+1} \left( \sum_{L\in\bits^{i-2}} W_{(L,0 , a_{k}, \dots , a_{i+1})}^{t+1-i}\right) +  \sgn_{0} 2^{-k} \left(\sum_{L\in \bits^{k-1}} W_{L}^{t-k} \right).
    \end{align*}
    Similarly for the pattern $(1z)$,
    \begin{align*}
        B_{1z}^{t-1} = \sum_{i = 2}^{k} \sgn_{a_i} 2^{-i+1} \left( \sum_{L\in\bits^{i-2}} W_{(L,1 , a_{k}, \dots , a_{i+1})}^{t+1-i}\right) +  \sgn_{1} 2^{-k} \left(\sum_{L\in \bits^{k-1}} W_{L}^{t-k} \right).
    \end{align*}
    Note that $\sgn_0 = 1$ and $\sgn_1= -1$. Therefore by \Cref{cor:recursive-BtGt},
    \begin{align*}
        B_s^t &= \dfrac{1}{2} \sgn_{a_1} W_z^t + \dfrac{1}{2} (B_{0z}^{t-1} + B_{1z}^{t-1}) \\
        &= \dfrac{1}{2} \sgn_{a_1} W_z^t  + \dfrac{1}{2}\sum_{i = 2}^{k} \sgn_{a_i} 2^{-i+1} \left( \sum_{L\in\bits^{i-2}} W_{(L,1 , a_{k}, \dots , a_{i+1})}^{t+1-i} + W_{(L,0 , a_{k}, \dots , a_{i+1})}^{t+1-i}\right) \\
        &=  \dfrac{1}{2} \sgn_{a_1} W_z^t  + \sum_{i = 2}^{k} \sgn_{a_i} 2^{-i} \left( \sum_{L\in\bits^{i-1}}  W_{(L, a_{k}, \dots , a_{i+1})}^{t+1-i}\right)  \\
        &= \sum_{i = 1}^{k} \sgn_{a_i} 2^{-i} \left( \sum_{L\in\bits^{i-1}}  W_{(L, a_{k}, \dots , a_{i+1})}^{t+1-i}\right) .
    \end{align*}
\end{proof}

\Cref{lem:solveGt} similarly finds a closed formula for $G_s^t$ according to the recursive formula in \Cref{cor:recursive-BtGt}.

\begin{lemma}\label{lem:solveGt}
    For any $s = (a_k, \dots ,a_1) \in \bits^k$ and $t\in \{k,\dots,T\}$, 
    $$G_s^t = \sum_{i=1}^{\kappa} \sgn_{a_i}2^{-i}\left(\sum_{L\in \bits^{i-1}} V_{(L, a_k, \dots, a_{i+1})}^{t+1-i}\right)  
    + 2^{-\kappa}\sum_{L\in \bits^{\kappa}} X_{(L, a_k,\dots, a_{\kappa +1})}^k,
    $$
    where $\kappa = \min\{k , t-k\}$ and $V_{z'}^{t'} = X_{z'0}^{t'} -X_{z'1}^{t'} $ for any $t'>k$ and $z'\in \bits^{k-1}$.
\end{lemma}
\begin{proof}
    For a pattern $s = (a_k,\dots,a_1)$, let $z = (a_k,\dots,a_2)$. We inductively define an auxiliary term $\widehat{G}_s^t$ as follows:
    $$
    \widehat{G}_s^t= 
    \begin{cases}
         \frac{1}{2}(\widehat{G}_{0z}^{t-1} + \widehat{G}_{1z}^{t-1}) + \sgn_{a_1} \times \frac{1}{2} (V_{z}^t) \ \ &\text{ for } t>k,\\
        0 & \text{ for } t\le k.
    \end{cases}
    $$
    According to \Cref{cor:recursive-BtGt}, $\widehat{G}_s^t$ and $B_s^t$ obey the same recursion with different last terms, which are $V_z^t$ and $W_z^t$, respectively.
    We can now follow the induction proof from \Cref{lem:solveBt}. Keeping the terms for which $t+1-i>k$ shows that
    $$
    \widehat{G}_s^t = \sum_{i=1}^{\kappa} \sgn_{a_i}2^{-i} \left( \sum_{L \in \bits^{i-1}} V_{(L, a_k, \dots , a_{i+1})}^{t+1-i} \right).
    $$
    In order to prove the lemma, we need to show that 
    $$G_s^t = \widehat{G}_s^t + 2^{-\kappa}\sum_{L\in \bits^{\kappa}} X_{(L, a_k,\dots, a_{\kappa+1})}^k.$$
    Since $\kappa=t-k$ for $t\le 2k$, the above is equivalent to:
     \begin{equation}\label{eq:ghat}
     G_s^t - \widehat{G}_s^t =
     \begin{cases}
         2^{-(t-k)}\sum_{L\in \bits^{t-k}} X_{(L, a_k,\dots, a_{t-k+1})}^k, \ &\text{ if } t<2k,\\
         2^{-k}\sum_{L\in \bits^{k}} X_{L}^k \ &\text{ if } t\ge 2k.
     \end{cases}
     \end{equation}
    Note that if $t=2k$, the expressions in both cases of Equation \eqref{eq:ghat} are the same.
    For $t=k$, $\kappa = \min \{ k, 0\} = 0$. Therefore we need to show that $G_s^t - 0 = X_s^k$, which is true by \Cref{cor:recursive-BtGt}. 
    In the case that $t\ge k+1$, we prove Equation \eqref{eq:ghat} by induction on $t$. Assume that the statement holds for $t-1\ge k$.
    If $t<2k$, then $t-1< 2k$. By the definition of $\widehat{G}$, \Cref{cor:recursive-BtGt}, and the induction hypothesis,
    \begin{align*}
        G_s^t &=\frac{1}{2}(G_{0z}^{t-1}+ G_{1z}^{t-1}) + \frac{1}{2}\sgn_{a_1}\times V_{z}^t,\\
        \widehat{G}_s^t &=\frac{1}{2}(\widehat{G}_{0z}^{t-1}+ \widehat{G}_{1z}^{t-1}) + \frac{1}{2}\sgn_{a_1}\times V_{z}^t,\\
        \Rightarrow  G_s^t - \widehat{G}_s^t &= \frac{1}{2}\left((G_{0z}^{t-1} - \widehat{G}_{0z}^{t-1}) + (G_{1z}^{t-1} - \widehat{G}_{1z}^{t-1})\right)
    \end{align*}
    We observe that for $b\in \bits$, if $bz = (a'_k,\dots,a'_1)$, then $a'_j = a_{j+1}$ for all $j\in [k-1]$ and $a'_k = b$. If we set $t' = t-1$, then for $L\in \bits^{t'-k}$, $X_{(L,a'_k,\dots,a'_{t'-k+1})}^k = X_{(L,b,a_k,\dots,a_{(t-1)-k+2})}^k$. It follows that
    \begin{align*}
        G_s^t - \widehat{G}_s^t &= \frac{1}{2}\times 2^{-(t-1-k)}\left(\sum_{L\in \bits^{(t-1)-k}} X_{(L, 0, a_k, \dots, a_{(t-1)-k+2})}^k + \sum_{L\in \bits^{t-1-k}} X_{(L, 1, a_k, \dots, a_{(t-1)-k+2})}^k\right)\\
        & = 2^{-(t-k)}\sum_{L\in \bits^{t-k}} X_{(L, a_k, \dots, a_{t-k+1})}^k.
    \end{align*}
    If $t=2k$, the same calculation gives
    $$
    G_s^t-\widehat{G}_s^t=2^{-k}\sum_{L\in\bits^k}X_L^k.
    $$
    If $t>2k$, then $t-1\ge 2k$. Therefore, 
    \begin{align*}
         G_s^t - \widehat{G}_s^t &= \frac{1}{2}\left((G_{0z}^{t-1} - \widehat{G}_{0z}^{t-1}) + (G_{1z}^{t-1} - \widehat{G}_{1z}^{t-1})\right)\\
        &= \frac{1}{2}\times 2^{-k}\left(\sum_{L\in \bits^{k}} X_{L}^k + \sum_{L\in \bits^{k}} X_{L}^k\right)\\
        & = 2^{-k}\sum_{L\in \bits^{k}} X_{L}^k,
    \end{align*}
    which completes the proof.
\end{proof}

\begin{corollary}[of \Cref{lem:solveGt}]\label{cor:solveGt}
    For any $s  \in \bits^k$ and $t\in \{k,\dots,T\}$, let $\kappa=\min\{ k , t-k\}$. There exist mutually independent discrete Gaussian random variables $\widehat{X}_{i, j} \sim \mathcal{N}_\mathbb{Z}(0, \sigma^2)$ for all $i \in [\kappa]$ and $j \in [2^i]$, and $\widehat{X}_{k+1,j}\sim\mathcal{N}_\mathbb{Z}(0,\sigma^2)$ for all $j\in[2^\kappa]$, such that
    $$G_s^t = \sum_{i= 1}^{\kappa} \sgn_{a_i} 2^{-i} \sum_{j=1}^{2^{i}}\widehat{X}_{i,j} + 2^{-\kappa}\sum_{j=1}^{2^{\kappa}} \widehat{X}_{k+1, j}.$$
\end{corollary}
\begin{proof}
Recall that each $X_s^t$ is a discrete Gaussian with mean 0 and scale $\sigma^2$. According to \Cref{lem:solveGt}, $G_s^t$ can be written as two summations as follows:
$$G_s^t = \sum_{i=1}^{\kappa} \sgn_{a_i}2^{-i}\left(\sum_{L\in \bits^{i-1}} V_{(L, a_k, \dots, a_{i+1})}^{t+1-i}\right)  
    + 2^{-\kappa}\sum_{L\in \bits^{\kappa}} X_{(L, a_k,\dots, a_{\kappa +1})}^k.
    $$
Consider the first summand, which is referred to as $\widehat{G}_s^t$ in the proof of \Cref{lem:solveGt}:
$$
\widehat{G}_s^t = \sum_{i=1}^{\kappa} \sgn_{a_i}2^{-i}\left(\sum_{L\in \bits^{i-1}} V_{(L, a_k, \dots, a_{i+1})}^{t+1-i}\right).
$$
Recall that $V_{z'}^{t'} = X_{z'0}^{t'} - X_{z'1}^{t'}$.
For each $i\in[\kappa]$, the inner sum of $G_s^t$ has $2^{i-1}$ terms. Each term is the difference of two independent discrete Gaussian variables. Due to the symmetry of the discrete Gaussian distribution, this difference has the same distribution as the sum of two independent discrete Gaussian variables with zero mean and the same scale $\sigma^2$. All these variables are mutually independent.
Therefore, for each $i\in[\kappa]$, we can write the inner summation as the sum of $2 \times 2^{i-1}$ independent discrete Gaussian random variables, $\widehat{X}_{i,j}$. 
More formally, for each $i\in[\kappa]$ and $j\in [2^{i-1}]$ assume that $L_j$ is the $j$-th element in $\bits^{i-1}$ in the lexicographic ordering. Since 
$$V_{(L_j, a_k, \dots, a_{i+1})}^{t+1-i} = X_{(L_j, a_k, \dots, a_{i+1}, 0)}^{t+1-i}- X_{(L_j, a_k, \dots, a_{i+1}, 1)}^{t+1-i},$$
we can define $\widehat{X}_{i, j}$ and $\widehat{X}_{i, j + 2^{i-1}}$ as follows: 
$$\widehat{X}_{i, j} := X_{(L_j, a_k, \dots, a_{i+1}, 0)}^{t+1-i}, \quad \widehat{X}_{i, j+2^{i-1}} := -X_{(L_j, a_k, \dots, a_{i+1}, 1)}^{t+1-i}.$$
Then,
$$\widehat{G}_s^t = \sum_{i= 1}^{\kappa} \sgn_{a_i} 2^{-i} \sum_{j=1}^{2^{i-1}}(\widehat{X}_{i,j}+\widehat{X}_{i,j+ 2^{i-1}})= \sum_{i= 1}^{\kappa} \sgn_{a_i} 2^{-i} \sum_{j=1}^{2^{i}}\widehat{X}_{i,j}.$$

The second summation in $G_s^t$ is 
$$2^{-\kappa}\sum_{L\in \bits^{\kappa}} X_{(L, a_k,\dots, a_{\kappa +1})}^k,$$
which is the sum of $2^\kappa$ discrete Gaussian random variables of the form $X_{s'}^k$. Note that these random variables are mutually independent and also independent of the terms in $\widehat{G}_s^t$, because $t+1-i > k$ for all $1\le i\le \kappa$. Therefore, the second summation is written as the sum of $2^\kappa$ discrete Gaussian random variables with mean 0 and scale $\sigma^2$ which are mutually independent and independent of the first summation $\widehat{G}_s^t$. More formally, if $L_j$ is the $j$-th element in $\bits^{\kappa}$ for some arbitrary ordering, we define 
$$\widehat{X}_{k+1, j} := X_{(L_j, a_k,\dots, a_{\kappa +1})}^k.$$
Thus,
$$2^{-\kappa}\sum_{L_j\in \bits^{\kappa}} X_{(L_j, a_k,\dots, a_{\kappa +1})}^k= 2^{-\kappa}\sum_{j=1}^{2^{\kappa}} \widehat{X}_{k+1, j},$$
which completes the proof. 
\end{proof}

\subsubsection{Bounding the Total Error}

Now we prove upper bounds on the error of each of $|B|$ and $|G|$, and using that we prove an upper bound on the sum $|\theta| = |B+G| \le |B| + |G|$.

\begin{lemma}\label{lem:upperboundGt}
    For any $t \in \{k,\dots,T\}$, $s\in \bits^k$, $\lambda_G \ge0$, 
    $$\Pr[|G_s^t| \ge \lambda_G] \le 2\exp (-\frac{\lambda_G^2}{4\sigma^2}).$$
\end{lemma}
\begin{proof} Let $\kappa =\min \{k, t-k\}$.
    We first prove that $G_s^t\in \SubGaussian(\sigma^2)$. This implies that $G_s^t\in \SubGaussian(2\sigma^2)$, and the rest follows from Equation \eqref{eq:subGaussian-upperbound}. 
    By \Cref{cor:solveGt}, $G_s^t$ can be written as the weighted sum of discrete Gaussian random variables $\widehat{X}_{i,j} \sim \mathcal{N}_\mathbb{Z}(0, \sigma^2)$. Therefore, $\mathbb{E}[G_s^t] = 0$. Moreover, by \cite{canonne2020discrete}, $\widehat{X}_{i,j} \in\SubGaussian(\sigma^2)$. Therefore, $G_s^t\in \SubGaussian(\nu)$, where $\nu$ can be calculated according to \Cref{cor:solveGt} as follows:
    \begin{align*}
    \nu &= \sum_{i=1}^{\kappa} \sgn_{a_i}^2 2^{-2i} \sum_{j=1}^{2^i} \sigma^2 + 2^{-2\kappa} \sum_{j=1}^{2^{\kappa}}\sigma^2\\
    &= \sum_{i=1}^{\kappa} 2^{-2i}\times 2^i \sigma^2 + 2^{-2\kappa}\times 2^\kappa\sigma^2\\
    &= (\sum_{i=1}^{\kappa} 2^{-i} + 2^{-\kappa})\sigma^2 \\
    &= \sigma^2 \le 2\sigma^2.
    \end{align*}
    Thus $G_s^t \in \SubGaussian(\sigma^2)\subseteq\SubGaussian(2\sigma^2)$, which completes the proof.
\end{proof}

Before we prove an upper bound on $B_s^t$, we need to study the distributions of $W_{z}^{t}$ values according to \Cref{lem:solveBt}.
 Recall that $W_{z}^{t}$ can only assume values -1,  0 or 1.

For this, we need the following definition.
\begin{definition}
    For all $t\in\{k+1,\dots,T\}$, let $\mathcal{H}^{t-1}$ denote the random vector consisting of $X_s^r$ and $p_s^r$ for all $k\le r\le t-1$ and $s\in\bits^k$, and $W_z^r$ and $\Delta z^r$ for all $k<r\le t-1$ and $z\in\bits^{k-1}$.
\end{definition}

\begin{lemma}\label{lem:wt_independence}
    For all $t\in \{k+1,\dots,T\}$ and $h\in \operatorname{supp}(\mathcal{H}^{t-1})$, the random variables $\{W_z^t\}_{z\in \bits^{k-1}}$ are mutually independent conditioned on $\mathcal{H}^{t-1} = h$.
\end{lemma}

\begin{proof}
    Fix $h\in \operatorname{supp}(\mathcal{H}^{t-1})$ and let $z \in \bits^{k-1}$. Recall that $W_z^t = \chi_z^t Y_z^t$, where $Y_z^t \in \{-1, 1\}$ is a Rademacher random variable, and $\chi_z^t \in \bits$ is an indicator.
    We have
    \begin{align*}
        \{\chi_z^t = 0\} \iff &\{\Delta z^t \in \mathbb{Z}\} \\
        \iff & \{p_{0z}^{t-1} + p_{1z}^{t-1} \stackrel{2}{\equiv} \widehat{C}_{z0}^t + \widehat{C}_{z1}^t\}.
    \end{align*}
    Conditioned on $\mathcal{H}^{t-1}=h$, the value $p_{0z}^{t-1}+p_{1z}^{t-1}$ is fixed. Also,
    $$
    \widehat{C}_{z0}^t + \widehat{C}_{z1}^t
    = C_{z0}^t+C_{z1}^t+2\npad+X_{z0}^t+X_{z1}^t.
    $$
    Therefore, conditioned on $\mathcal{H}^{t-1}=h$, the variable $\chi_z^t$ is a deterministic function of the pair $(X_{z0}^t,X_{z1}^t)$.
    The variables $X_{z0}^t , X_{z1}^t$ are drawn from $\mathcal{N}_\mathbb{Z}(0, \sigma^2)$ and are independent of $\mathcal{H}^{t-1}$. Furthermore, for distinct patterns $z, \tilde{z} \in \bits^{k-1}$, the sets of random variables $\{X_{z0}^t, X_{z1}^t\}$ and $\{X_{\tilde{z}0}^t, X_{\tilde{z}1}^t\}$ are disjoint and mutually independent.
    
    Since $W_z^t$ is determined by $\chi_z^t$ and the Rademacher variable $Y_z^t$, which is independent of all other variables, the random variables $\{W_z^t\}_{z\in \bits^{k-1}}$ are mutually independent conditioned on $\mathcal{H}^{t-1}=h$.
\end{proof}

Now we are ready to prove an upper bound on the value of $B_s^t$ with high probability. 

\begin{lemma}\label{lem:upperboundBt}
    For any $t \in \{k+1,\dots,T\}$, $s\in \bits^k$, let $\kappa=\min\{k,t-k\}$. For any values $\lambda_1, \lambda_2, \dots , \lambda_\kappa \ge 0$,
    $$\Pr[|B_s^t| \ge \sum_{i=1}^\kappa 2^{-i}\lambda_i] \le 2 \sum_{i=1}^\kappa \exp \left(\dfrac{-\lambda_i^2}{2^i}\right).$$
\end{lemma}
\begin{proof}
    For a fixed pattern $s\in \bits^k$ and $t\in \{k+1,\dots,T\}$ and any $i\in [\kappa]$ define the $i$-th inner sum of $B_s^t$ as
    $$U_s^{t, i} = \sum_{L\in\bits^{i-1}} W_{(L, a_k,\dots, a_{i+1})}^{t+1-i}.$$
    By \Cref{lem:solveBt} and the definition of $W_z^t$ for $t\le k$, 
    $B_s^t = \sum_{i = 1}^\kappa \sgn_{a_i}2^{-i} U_s^{t, i}$.
    We first prove that $\Pr[|U_s^{t,i}| \ge \lambda_i] \le 2\exp(-\lambda_i^2/2^i)$. The rest will follow by a union bound. 
    By \Cref{lem:wt_independence}, $U_s^{t, i}$ is the sum of $2^{i-1}$ random variables between $+1$ and $-1$, which are mutually independent conditioned on $\mathcal{H}^{t-i}=h_i$. Thus, for any $h_i\in \operatorname{supp}(\mathcal{H}^{t-i})$, Hoeffding's inequality states that
    \begin{equation}\label{eq:hoeffding}
    \Pr\left[\left|U_{s}^{t, i} - \mathbb{E}\left[U_{s}^{t, i}\mid \mathcal{H}^{t-i}=h_i\right]\right|\ge \lambda_i \ \middle|\ \mathcal{H}^{t-i}= h_i\right] \le 2\exp\left(\dfrac{-2\lambda_i^2}{2^{i-1}\times 2^2}\right).
    \end{equation}

    For any $\widehat{z}\in \bits^{k-1}$, since $Y_{\widehat{z}}^{t+1-i}$ is chosen independently from $\chi_{\widehat{z}}^{t+1-i}$  and $\mathcal{H}^{t-i}$, 
    \begin{align*}
        \mathbb{E}[W_{\widehat{z}}^{t+1-i} \mid \mathcal{H}^{t-i}=h_i] &= \mathbb{E}[\chi_{\widehat{z}}^{t+1-i} Y_{\widehat{z}}^{t+1-i}\mid \mathcal{H}^{t-i}=h_i] \\
        &= \mathbb{E}[\chi_{\widehat{z}}^{t+1-i}\mid \mathcal{H}^{t-i}=h_i ] \times \mathbb{E}[Y_{\widehat{z}}^{t+1-i}\mid \mathcal{H}^{t-i}=h_i]=0.
    \end{align*}
    By linearity of expectation this means that $\mathbb{E}[U_{s}^{t, i}\mid (\mathcal{H}^{t-i}= h_i)]=0$. Therefore, \Cref{eq:hoeffding} simplifies to
    $$\Pr\left[\left|U_{s}^{t, i} \right|\ge \lambda_i \mid(\mathcal{H}^{t-i}= h_i)\right] \le 2\exp\left(\dfrac{-\lambda_i^2}{2^{i}}\right).$$
    The above holds for any $h_i \in \operatorname{supp}(\mathcal{H}^{t-i})$. Therefore, it holds independently of the value of $\mathcal{H}^{t-i}$:
    \begin{align*}    
    &\Pr\left[\left|U_{s}^{t, i} \right|\ge \lambda_i \right] \le 2\exp\left(\dfrac{-\lambda_i^2}{2^{i}}\right)\\
    \Rightarrow & \Pr\left[\left|2^{-i}U_{s}^{t, i} \right|\ge 2^{-i}\lambda_i \right] \le 2\exp\left(\dfrac{-\lambda_i^2}{2^{i}}\right)
    \end{align*}
    Since $|B_s^t| \le \sum_{i=1}^{\kappa} |2^{-i} U_{s}^{t, i}|$ by triangle inequality, using union bound,
    $$\Pr\left[|B_s^t| \ge \sum_{i=1}^\kappa 2^{-i}\lambda_i\right] \le \Pr\left[\sum_{i=1}^\kappa |2^{-i}U_s^{t,i}| \ge \sum_{i=1}^\kappa 2^{-i}\lambda_i\right] \le 2\sum_{i=1}^\kappa \exp \left( \dfrac{-\lambda_i^2}{2^i}\right).$$
\end{proof}

Now that we have upper bounds on the error caused by both rounding terms and the discrete Gaussian noises for a single pattern $s$ and time $t$, we can analyze the accuracy of Algorithm \ref{algo:bunetal} for any $s$ and $t$. That is, we prove that with high probability, all the errors $\theta_s^t$ are below a value $\lambda$, as defined in \Cref{thm:upperBound}.

\begin{theorem}\label{thm:upperBound}
    For any $\beta\in \left(0, 1\right)$ the additive error of Algorithm \ref{algo:bunetal} is bounded as 
    $$\Pr\left[\max_{\substack{s\in\bits^k,\\ k\le t\le T}} |\theta_s^t|\ge 2\sqrt{\left(\frac{T}{\rho_0}+9\right)\left(k+ \ln T +\ln(4/\beta)\right)}\right] \le \beta.$$
\end{theorem}

\begin{proof}
    Let $M = k\ln 2 + \ln T + \ln(4/\beta)$.
    Fix $t>k$ and let $\kappa=\min\{k,t-k\}$. For $i\in [\kappa]$, set $\lambda_i = \sqrt{2M}\times 2^{i/2}$. By \Cref{lem:upperboundBt},
    \begin{align}\label{eq:thm1-bt}
    \begin{split}
        \Pr[|B_s^t| \ge \sqrt{2M}\sum_{i=1}^\kappa 2^{-\frac{i}{2}}] &\le 2\sum_{i=1}^\kappa \exp\left( \dfrac{-2M\times 2^i}{2^i}\right) \\
        &= 2\kappa\exp(-2M)\le 2^k \exp(-2M) \\
        &\le 2^k \times \exp(-k\ln 2) \times \exp(-M) = \exp(-M).
    \end{split}
    \end{align}
    Now let $\lambda_G = \sqrt{4\sigma^2M}$. By \Cref{lem:upperboundGt},
    \begin{align}\label{eq:thm1-gt}
        \begin{split}
            \Pr[|G_s^t| \ge \sqrt{4\sigma^2 M}] \le 2\exp\left( \dfrac{-4\sigma^2 M}{4\sigma^2}\right) = 2\exp(-M).
        \end{split}
    \end{align}
    Recall that $|\theta_s^t| = |G_s^t + B_s^t| \le |G_s^t| + |B_s^t|$. Therefore, by the union bound and the triangle inequality, equations \eqref{eq:thm1-bt} and \eqref{eq:thm1-gt} imply that
    \begin{align*}
    \Pr\left[|\theta_s^t| \ge \sqrt{2M}(\sqrt{2\sigma^2} + \sum_{i=1}^\kappa 2^{-i/2})\right]
    &\le 3\exp(-M).
    \end{align*}
    Since $\sum_{i=1}^\kappa 2^{-i/2} < 3$, we have $\sqrt{2\sigma^2} + \sum_{i=1}^\kappa 2^{-i/2} \le \sqrt{2(2\sigma^2 + 9)}$. Therefore, for $t>k$,
    $$\Pr\left[|\theta_s^t| \ge 2\sqrt{M(2\sigma^2+9)}\right]\le 3\exp(-M).$$
    For $t=k$, $B_s^k=0$, and \Cref{lem:upperboundGt} gives the same bound. Thus, for every $k\le t\le T$,
    $$\Pr\left[|\theta_s^t| \ge 2\sqrt{M(2\sigma^2+9)}\right]\le 3\exp(-M) < 4\exp(-M) = \dfrac{\beta}{T\times 2^k}.$$
    By taking a union bound on the above inequality over all possible $T\times 2^k$ histogram bins we have:
    $$\Pr[\max_{\substack{s\in\bits^k,\\ k\le t\le T}}|\theta_s^t| \ge 2\sqrt{M(2\sigma^2+9)}] \le T\times 2^k\dfrac{\beta}{T\times 2^k} = \beta.$$
    Since $k\ln 2\le k$ and $2\sigma^2=(T-k+1)/\rho_0\le T/\rho_0$, we conclude that with probability $1-\beta$, the additive error is at most 
    $$2\sqrt{\left(\frac{T}{\rho_0}+9\right)\left(k+ \ln T +\ln(4/\beta)\right)}.$$
\end{proof}
Assuming that $\beta$ and $\rho_0$ (the noise parameter) are small constants, \Cref{thm:upperBound} implies that the additive error of Algorithm \ref{algo:bunetal} will be at most $O(\sqrt{Tk} + \sqrt{T\ln T})$, which matches the asymptotic upper bound claimed in \cite{bun2024continual}.

\subsection{A Lower Bound for Queries on Shorter Patterns}
\label{subsubsec:shorter-window-lower-bound}

We now show that using the synthetic dataset generated by
Algorithm \ref{algo:bunetal} to answer a query for a pattern of length
$\ell<k$ has an unavoidable factor $2^{(k-\ell)/2}$ in the error for every time step $t\ge k$. 
According to \Cref{thm:accuracy}, our approach in Algorithm \ref{alg:continual}, improves this exponential factor of $2^{(k-\ell)/2}$ to $\ell(\ell + 1)$.

For every $1\le r\le k$ and $u\in\bits^{r}$, define
$p_u^t=\sum_{a\in\bits^{k-r}}p_{au}^t$ and
$\overline{C}_u^t=\sum_{a\in\bits^{k-r}}\overline{C}_{au}^t$.
Since $\overline{C}_{au}^t=C_{au}^t+\npad$, we have
$\overline{C}_u^t=C_u^t+2^{k-r}\npad$. Therefore,
$\theta_u^t=p_u^t-\overline{C}_u^t$ is the error of the publicly
debiased answer for the pattern $u$ according to \cite{bun2024continual}. Also,
\begin{equation}
\label{eq:shorter-window-error}
\theta_u^t
=
\sum_{a\in\bits^{k-r}}\theta_{au}^t.
\end{equation}

\begin{theorem}
\label{thm:shorter-window-probability-lower-bound}
There are constants $c_0,q_0>0$ such that the following holds for
every true dataset. Suppose $\rho_0\le T-k+1$. For every
$1\le\ell<k$, every $z\in\bits^\ell$, and every
$t\in\{k,\dots,T\}$,
$$
\Pr\left[
\left|
p_z^t-\overline{C}_z^t
\right|
\ge
c_0
\sqrt{\frac{2^{k-\ell}(T-k+1)}{\rho_0}}
\right]
\ge
q_0.
$$
\end{theorem}

We use \Cref{lem:shorter-aggregate-errors} below to prove
\Cref{thm:shorter-window-probability-lower-bound}.
Recall from \Cref{cor:recursive-BtGt} that
$\theta_s^t=G_s^t+B_s^t$ for every $s\in\bits^k$.
Let $\sigma^2=(T-k+1)/(2\rho_0)$ and
$\nu=\Var(X_s^t)$.
For every $0\le r\le k$ and $u\in\bits^r$, define
$$\overline{G}_u^t=\sum_{a\in\bits^{k-r}}G_{au}^t,
\qquad\overline{B}_u^t=\sum_{a\in\bits^{k-r}}B_{au}^t.$$
Let $M_r = 2^{k-r}$, and let $\mathcal X$ denote the random variable corresponding to all discrete Gaussian variables used by Algorithm \ref{algo:bunetal}.

\begin{lemma}
\label{lem:shorter-aggregate-errors}
For every $t\in\{k,\dots,T\}$, every $0\le r\le k$, and every
$u\in\bits^r$, the Gaussian error $\overline{G}_u^t$ satisfies
$$\mathbb E[\overline{G}_u^t]=0, \qquad \Var(\overline{G}_u^t)=M_r\nu, \qquad\overline{G}_u^t\in\SubGaussian(M_r\sigma^2),$$
and the rounding error $\overline{B}_u^t$ satisfies
$$\mathbb E[\overline{B}_u^t\mid\mathcal X]=0, \qquad\overline{B}_u^t\in\SubGaussian(M_r/2).$$
Moreover, if $\sigma^2\ge1/2$,
$$
\overline{G}_u^t+\overline{B}_u^t
\in
\SubGaussian(4M_r\sigma^2).
$$
\end{lemma}

\begin{proof}
We prove the statements by induction on $t$.
At time $t=k$, $\overline{G}_u^k$ is the sum of the $M_r$
independent discrete Gaussian random variables $\{X_{au}^k\}_{a\in\bits^{k-r}}$, and
$\overline{B}_u^k=0$. Therefore, all the statements hold at time
$k$.

Fix $t>k$ and suppose that the statements hold at time $t-1$.
First consider $r=0$. By \Cref{cor:recursive-BtGt}, for every
$w\in\bits^{k-1}$,
$$
G_{w0}^t+G_{w1}^t
=
G_{0w}^{t-1}+G_{1w}^{t-1}
$$
and
$$
B_{w0}^t+B_{w1}^t
=
B_{0w}^{t-1}+B_{1w}^{t-1}.
$$
Summing over all $w\in\bits^{k-1}$ gives
$\overline{G}_{\emptyset}^t
=\overline{G}_{\emptyset}^{t-1}$ and
$\overline{B}_{\emptyset}^t
=\overline{B}_{\emptyset}^{t-1}$.
Thus, the statements for $r=0$ follow from the induction hypothesis.

Now let $1\le r\le k$ and write $u=vb$, where
$v\in\bits^{r-1}$ and $b\in\bits$. By
\Cref{cor:recursive-BtGt},
\begin{equation}
\label{eq:shorter-G-recursion}
\overline{G}_u^t
=
\frac{1}{2}\overline{G}_v^{t-1}
+
\frac{\sgn_b}{2}
\sum_{a\in\bits^{k-r}}
\left(
X_{av0}^t-X_{av1}^t
\right),
\end{equation}
and
\begin{equation}
\label{eq:shorter-B-recursion}
\overline{B}_u^t
=
\frac{1}{2}\overline{B}_v^{t-1}
+
\frac{\sgn_b}{2}
\sum_{a\in\bits^{k-r}}W_{av}^t.
\end{equation}
By \Cref{eq:shorter-G-recursion}, 
$$\mathbb E[\overline{G}_u^t]=\frac{1}{2}\mathbb E[\overline{G}_v^{t-1}]
+\frac{\sgn_b}{2} \sum_{a\in\bits^{k-r}}\left(\mathbb E[X_{av0}^t]-\mathbb E[X_{av1}^t]\right)=
0.$$
The two terms in \Cref{eq:shorter-G-recursion} are independent. Since
$M_{r-1}=2M_r$, we have
\begin{align*}
&\Var\left(
\frac{1}{2}\overline{G}_v^{t-1}
\right)
=
\frac{1}{4}M_{r-1}\nu
=
\frac{M_r\nu}{2},\\
&\Var\left(
\frac{\sgn_b}{2}
\sum_{a\in\bits^{k-r}}
(X_{av0}^t-X_{av1}^t)
\right)
=
\frac{1}{4}\cdot 2M_r\nu
=
\frac{M_r\nu}{2}.\\
 & \Rightarrow \Var(\overline{G}_u^t)
=
\frac{M_r\nu}{2}
+
\frac{M_r\nu}{2}
=
M_r\nu.
\end{align*}

By the induction hypothesis,
$$
\frac{1}{2}\overline{G}_v^{t-1}
\in
\SubGaussian\left(
\frac{1}{4}M_{r-1}\sigma^2
\right)
=
\SubGaussian\left(
\frac{M_r\sigma^2}{2}
\right).
$$
The second term in \Cref{eq:shorter-G-recursion} is a weighted sum of
$2M_r$ independent discrete Gaussian variables, each with coefficient
$1/2$ or $-1/2$. Hence,
$$
\frac{\sgn_b}{2}
\sum_{a\in\bits^{k-r}}
(X_{av0}^t-X_{av1}^t)
\in
\SubGaussian\left(
\frac{1}{4}\cdot 2M_r\sigma^2
\right)
=
\SubGaussian\left(
\frac{M_r\sigma^2}{2}
\right).
$$
Since the two terms are independent,
$$
\overline{G}_u^t
\in
\SubGaussian\left(
\frac{M_r\sigma^2}{2}
+
\frac{M_r\sigma^2}{2}
\right)
=
\SubGaussian(M_r\sigma^2).
$$
We next consider the rounding term. Fix
$x\in\operatorname{supp}(\mathcal X)$ and
$h\in\operatorname{supp}(\mathcal H^{t-1})$ such that
$\Pr[\mathcal H^{t-1}=h\mid\mathcal X=x]>0$.
Conditioned on $\mathcal X=x$ and $\mathcal H^{t-1}=h$, every
$\chi_{av}^t$ is fixed, while the variables
$\{Y_{av}^t\}_{a\in\bits^{k-r}}$ are independent Rademacher
variables. Therefore, for every $a\in\bits^{k-r}$,
\begin{align*}
\mathbb E[
W_{av}^t
\mid
\mathcal X=x,\mathcal H^{t-1}=h
]
&=
\mathbb E[
\chi_{av}^tY_{av}^t
\mid
\mathcal X=x,\mathcal H^{t-1}=h
]\\
&=
\chi_{av}^t
\mathbb E[
Y_{av}^t
\mid
\mathcal X=x,\mathcal H^{t-1}=h
]\\
&=
0.
\end{align*}
By \Cref{eq:shorter-B-recursion},
\begin{align*}
\mathbb E[
\overline{B}_u^t
\mid
\mathcal X=x,\mathcal H^{t-1}=h
]
&=
\frac{1}{2}\overline{B}_v^{t-1}
+
\frac{\sgn_b}{2}
\sum_{a\in\bits^{k-r}}
\mathbb E[
W_{av}^t
\mid
\mathcal X=x,\mathcal H^{t-1}=h
]\\
&=
\frac{1}{2}\overline{B}_v^{t-1}.
\end{align*}
Taking expectation over $\mathcal H^{t-1}$ conditioned on
$\mathcal X=x$, and using the induction hypothesis, gives
$$\mathbb E[
\overline{B}_u^t
\mid
\mathcal X=x
]=\frac{1}{2}
\mathbb E[\overline{B}_v^{t-1}\mid \mathcal X=x]=0.
$$
Since this holds for every $x\in\operatorname{supp}(\mathcal X)$,
we have $\mathbb E[\overline{B}_u^t\mid\mathcal X]=0$.

By Hoeffding inequality and \Cref{eq:shorter-B-recursion},
\begin{align*}
\mathbb E\left[e^{\lambda\overline{B}_u^t}\right]
&\le
\exp\left(\frac{M_r\lambda^2}{8}\right)
\mathbb E\left[e^{\lambda\overline{B}_v^{t-1}/2}\right]\\
&\le
\exp\left(\frac{M_r\lambda^2}{8}\right)
\exp\left(\frac{M_r\lambda^2}{8}\right)
=
\exp\left(\frac{M_r\lambda^2}{4}\right).
\end{align*}
Hence,
$\overline{B}_u^t\in\SubGaussian(M_r/2)$.
Now by Cauchy-Schwarz inequality 
\begin{align*}
\mathbb E\left[
e^{\lambda(\overline{G}_u^t+\overline{B}_u^t)}
\right]
&\le
\left(
\mathbb E[e^{2\lambda\overline{G}_u^t}]
\mathbb E[e^{2\lambda\overline{B}_u^t}]
\right)^{1/2}\\
&\le
\exp\left(
\lambda^2M_r
\left(
\sigma^2+\frac{1}{2}
\right)
\right).
\end{align*}
Thus,
$$
\overline{G}_u^t+\overline{B}_u^t
\in
\SubGaussian\left(
2M_r
\left(
\sigma^2+\frac{1}{2}
\right)
\right).
$$
If $\sigma^2\ge1/2$, then
$2M_r(\sigma^2+1/2)\le4M_r\sigma^2$.
This completes the induction.
\end{proof}
Now we are ready to prove \Cref{thm:shorter-window-probability-lower-bound}.

\begin{proof}[Proof of
\Cref{thm:shorter-window-probability-lower-bound}]
Fix $\ell$, $z$, and $t$, and let
$M=2^{k-\ell}$. Since $\rho_0\le T-k+1$,
$$
\sigma^2
=
\frac{T-k+1}{2\rho_0}
\ge
\frac{1}{2}.
$$
We prove the theorem by applying the Paley-Zygmund inequality to
$Y=(\theta_z^t)^2$. By the Paley-Zygmund inequality, for every nonnegative random variable
$Y$ with a finite second moment and every $\alpha\in(0,1)$,
\begin{equation}
\label{eq:shorter-paley-zygmund}
\Pr\left[
Y\ge\alpha\mathbb E[Y]
\right]
\ge
(1-\alpha)^2
\frac{\mathbb E[Y]^2}{\mathbb E[Y^2]}.
\end{equation}
We apply this inequality with $\alpha=1/2$. Since
$
\mathbb E[Y]
=
\mathbb E[(\theta_z^t)^2]
$ and $\mathbb E[Y^2]
=
\mathbb E[(\theta_z^t)^4]$,
we need a lower bound on the second moment of $\theta_z^t$ and an
upper bound on its fourth moment.

We first lower bound the variance $\nu$ of one discrete Gaussian
variable. Let $X\sim\mathcal N_{\mathbb Z}(0,\sigma^2)$ with
$\nu=\Var(X)$. By the definition of the discrete Gaussian distribution,
$$
\Pr[X=x]
=
\frac{1}{Z_\sigma}
\exp\left(
-\frac{x^2}{2\sigma^2}
\right)
$$
for every $x\in\mathbb Z$, where
$$
Z_\sigma
=
\sum_{x\in\mathbb Z}
\exp\left(
-\frac{x^2}{2\sigma^2}
\right).
$$
Since $\mathbb E[X]=0$,
\begin{equation}
\label{eq:nu-definition}
\nu
=
\Var(X)
=
\mathbb E[X^2]
=
\frac{1}{Z_\sigma}
\sum_{x\in\mathbb Z}
x^2
\exp\left(
-\frac{x^2}{2\sigma^2}
\right).
\end{equation}
By \cite{canonne2020discrete},
$$
Z_\sigma
\le
1+\sigma\sqrt{2\pi}
\le
4\sigma.
$$
It remains to lower bound the numerator in
\Cref{eq:nu-definition}. For this, we only consider positive integers
between $\sigma$ and $2\sigma$. Define
$$
A_\sigma
=
\left\{
x\in\mathbb Z_{>0}
:
\sigma\le x\le2\sigma
\right\}.
$$
We first claim that
$|A_\sigma|\ge\sigma/2$.
Recall that $\sigma^2\ge1/2$, so $\sigma\ge1/\sqrt{2}$.

If $\sigma<2$, then $A_\sigma$ contains at least one positive integer.
In fact, if $\sigma\le1$, then $1\in A_\sigma$, while if
$1<\sigma<2$, then $2\in A_\sigma$. Hence,
$$
|A_\sigma|
\ge
1
\ge
\frac{\sigma}{2}.
$$
If $\sigma\ge2$, then
\begin{align*}
|A_\sigma|
&=
\lfloor2\sigma\rfloor-\lceil\sigma\rceil+1\\
&\ge
(2\sigma-1)-(\sigma+1)+1\\
&=
\sigma-1\\
&\ge
\frac{\sigma}{2}.
\end{align*}
Thus, in both cases,
$$
|A_\sigma|
\ge
\frac{\sigma}{2}.
$$
For every $x\in A_\sigma$, we have $x\ge\sigma$ and
$x\le2\sigma$. Therefore,
$$
x^2\ge\sigma^2,
\qquad
\exp\left(
-\frac{x^2}{2\sigma^2}
\right)
\ge
\exp(-2)
=
e^{-2}.
$$
By symmetry, the terms corresponding to $x$ and $-x$ are equal.
Hence,
\begin{align*}
\sum_{x\in\mathbb Z}
x^2
\exp\left(
-\frac{x^2}{2\sigma^2}
\right)
&\ge
2
\sum_{x\in A_\sigma}
x^2
\exp\left(
-\frac{x^2}{2\sigma^2}
\right)\\
&\ge
2|A_\sigma|\sigma^2e^{-2}\\
&\ge
2\left(\frac{\sigma}{2}\right)
\sigma^2e^{-2}\\
&=
\sigma^3e^{-2}.
\end{align*}
Combining this with $Z_\sigma\le4\sigma$ in
\Cref{eq:nu-definition} gives
\begin{equation}
\label{eq:nu-lowerbound}
\nu
=
\frac{1}{Z_\sigma}
\sum_{x\in\mathbb Z}
x^2
\exp\left(
-\frac{x^2}{2\sigma^2}
\right)
\ge
\frac{\sigma^3e^{-2}}{4\sigma}
=
\frac{\sigma^2}{4e^2}.
\end{equation}
We next lower bound the second moment of the total error. By
\Cref{eq:shorter-window-error},
$$
\theta_z^t
=
\overline{G}_z^t+\overline{B}_z^t.
$$
By \Cref{lem:shorter-aggregate-errors},
$\mathbb E[\overline{B}_z^t\mid\mathcal X]=0$.
Also, $\overline{G}_z^t$ is determined by $\mathcal X$. Therefore,
\begin{align*}
\mathbb E[
\theta_z^t
\mid
\mathcal X
]
&=
\overline{G}_z^t
+
\mathbb E[
\overline{B}_z^t
\mid
\mathcal X
]=\overline{G}_z^t\\
\Rightarrow \mathbb E[(\theta_z^t)^2]
&=
\mathbb E\left[
\mathbb E[
(\theta_z^t)^2
\mid
\mathcal X
]
\right]\\
&\ge
\mathbb E\left[
\left(
\mathbb E[
\theta_z^t
\mid
\mathcal X
]
\right)^2
\right]\\
&=
\mathbb E[
(\overline{G}_z^t)^2
].
\end{align*}
By \Cref{lem:shorter-aggregate-errors},
$\mathbb E[\overline{G}_z^t]=0$ and
$\Var(\overline{G}_z^t)=M\nu$. Therefore, using
\Cref{eq:nu-lowerbound},
\begin{equation}
\label{eq:shorter-second-moment-lower-bound}
\mathbb E[(\theta_z^t)^2]
\ge
\mathbb E[
(\overline{G}_z^t)^2
]
=
\Var(\overline{G}_z^t)
=
M\nu
\ge
\frac{M\sigma^2}{4e^2}.
\end{equation}
We next upper bound the fourth moment. By
\Cref{lem:shorter-aggregate-errors},
$$
\theta_z^t
\in
\SubGaussian(V),
\qquad
V=4M\sigma^2.
$$
Thus, by \Cref{eq:subGaussian-upperbound},
\begin{equation}
\label{eq:shorter-error-tail-bound}
\Pr[
|\theta_z^t|\ge u
]
\le
2\exp\left(
-\frac{u^2}{2V}
\right).
\end{equation}
Using the tail integration formula and
\Cref{eq:shorter-error-tail-bound},
\begin{align*}
\mathbb E[(\theta_z^t)^4]
&=
4\int_0^\infty
u^3
\Pr[
|\theta_z^t|\ge u
]
\,du\\
&\le
8\int_0^\infty
u^3
\exp\left(
-\frac{u^2}{2V}
\right)
\,du\\
&=
16V^2\\
&=
256M^2\sigma^4.
\end{align*}
We can now apply the Paley-Zygmund inequality. By
\Cref{eq:shorter-paley-zygmund,eq:shorter-second-moment-lower-bound},
\begin{align*}
\Pr\left[
Y
\ge
\frac{1}{2}\mathbb E[Y]
\right]
&\ge
\frac{1}{4}
\frac{\mathbb E[Y]^2}{\mathbb E[Y^2]}\\
&=
\frac{1}{4}
\frac{
\mathbb E[(\theta_z^t)^2]^2
}{
\mathbb E[(\theta_z^t)^4]
}\\
&\ge
\frac{1}{4}
\frac{
\left(
M\sigma^2/(4e^2)
\right)^2
}{
256M^2\sigma^4
}\\
&=
\frac{1}{16384e^4}.
\end{align*}
On this event,
\begin{align*}
|\theta_z^t|=\sqrt{Y}
&\ge
\sqrt{
\frac{1}{2}\mathbb E[Y]
}\\
&=
\sqrt{
\frac{1}{2}
\mathbb E[
(\theta_z^t)^2
]
}\\
&\ge
\sqrt{
\frac{M\sigma^2}{8e^2}
}\\
&=
\frac{1}{4e}
\sqrt{
\frac{2^{k-\ell}(T-k+1)}{\rho_0}
}.
\end{align*}
Therefore, we can set $c_0=\frac{1}{4e}$ and $q_0=\frac{1}{16384e^4}$.
This completes the proof.
\end{proof}
\section{Experiments}
\label{sec:empirical_full}

For the reader's convenience, this section repeats material from Section 3 so that it can be read independently.

In this section, we compare our algorithms with the fixed time window synthetic data mechanism of \cite{bun2024continual}. We use artificial as well as real world longitudinal datasets with binary as well as categorical alphabets. We first describe the mechanisms, datasets, and parameter choices, and then introduce each evaluation metric and the results.
Throughout the experiments, we use privacy budget $\rho=0.05$ and failure probability $\beta=0.05$. 

\subsection{Mechanisms}

\paragraph{Binary Data Mechanisms.}
On binary datasets, we compare Algorithm \ref{alg:continual}, denoted by \oursbin, with the fixed time window mechanism of \cite{bun2024continual}, denoted by \bgnzbin.
Note that this is a fair comparison as the goal is to compare the accuracy of counts \emph{ achievable by actual datasets}, and not of counts that might be negative and, thus, cannot be represented in a dataset. 
\oursbin generates a synthetic update at every time step. It maintains $n$ synthetic users and generates consistent counts for every pattern length $1\le \ell\le \min(k,t)$.
\bgnzbin releases a synthetic dataset for the histogram of length $k$ patterns. It adds discrete Gaussian noise and nonnegative padding to the histogram bins and uses randomized rounding. We extend the algorithm in the obvious way to obtain the counts of a pattern $s$ of length $\ell<k$: we sum the released counts of the $2^{k-\ell}$ length $k$ patterns that have $s$ as a suffix. 

\paragraph{Categorical Data Mechanisms.}
Let $\Sigma$ be an alphabet of size $\alphabetsize>2$, and let $\codebits=\lceil\log_2\alphabetsize\rceil$. On categorical datasets, we first run Algorithm \ref{alg:categorical}, denoted by \ourscat, which encodes each category as $\codebits$ bits and runs one instance of \oursbin with binary window length $\codebits k$, binary horizon $\codebits T$, and privacy budget $\rho$. After the $\codebits$ binary microsteps corresponding to one categorical time step, it decodes the new synthetic bits and releases a categorical synthetic update. 

\cite{bun2024continual} state that their mechanism and analysis extend to categorical data. We extend their mechanism in two ways: (1) \bgnzdir: We implement the direct extension to the histogram over the $\alphabetsize^k$ patterns in $\Sigma^k$ and denote this mechanism by \bgnzdir. 
At each release $t=k,\ldots,T$, according to Algorithm \ref{algo:bunetal-categorical}, we add independent discrete Gaussian noise and padding to each histogram bin. For each $z\in\Sigma^{k-1}$, we then make the new counts consistent with the number of existing synthetic users ending in $z$. We distribute the discrepancy equally among the $\alphabetsize$ possible next categories and apply randomized rounding to preserve the required sum. Finally, we extend the corresponding synthetic users according to these integer counts.
As in the binary case, we sum for every pattern $s\in\Sigma^\ell$ with $\ell <k$ the released counts of the $\alphabetsize^{k-\ell}$ length $k$ patterns that have $s$ as a suffix. 

(2) \bgnzred: However, there is also a second extension of \bgnzbin for categorical data possible, namely by applying the reduction introduced in Algorithm \ref{alg:categorical} with \bgnzbin as the binary subroutine. We encode each category as $\codebits$ bits, run one instance of \bgnzbin with window length $\codebits k$, horizon $\codebits T$, and privacy budget $\rho$, and decode the synthetic rows after every $\codebits$ microsteps. Invalid codewords are decoded using the mapping defined in \Cref{eq:define-dec}. We call the resulting algorithm \bgnzred.

\begin{algorithm}[H]
\caption{\bgnzdir: direct categorical extension of Algorithm \ref{algo:bunetal} from \cite{bun2024continual}}
\label{algo:bunetal-categorical}

\KwIn{Dataset consisting of $n$ users/streams
$(D^1,D^2,\ldots,D^T)$, where $D^t=(x_1^t,\ldots,x_n^t)$ is the vector related to the data produced at time $t$ and $x_i^t\in\Sigma$.}
\KwParam{Users count $n$, alphabet $\Sigma$ of size $\alphabetsize$, time window $k$, horizon $T$, noise parameter $\rho_0 = \rho/2$, the number of padding records per bin $\npad$.}
\KwOut{A starting dataset $\widehat{D}^k$ of $n'$ users with $k$ columns. Update vectors $\widehat{D}^t=(\widehat{x}_1^t,\ldots,\widehat{x}_{n'}^t)$ for all steps $t>k$.}

\For{$t\gets k$ \KwTo $T$}{
 For every $s\in \Sigma^k$, calculate the count of individuals that have suffix $(x_i^{t-k+1}, \dots, x_i^{t})$ equal to $s$ as $C_s^t$\;
 Set $\widehat{C}^t_s=C_s^t+\npad+\mathcal{N}_{\mathbb{Z}}(0, \frac{T-k+1}{2\rho_0 })$ with independent noise across bins and times\;

 \eIf{$t=k$}{
    Set $p_s^t=\widehat{C}_s^t$
    for every $s\in\Sigma^k$\;

    Output any dataset $\widehat{D}^k$ such that the number
    of users $i$ that have
    $(\widehat{x}_i^1,\ldots,\widehat{x}_i^k)=s$
    is equal to $\widehat{C}_s^t$\;
  }{
    \For{every $z\in\Sigma^{k-1}$}{
      Set
      $\displaystyle
      \Delta_z=\frac{1}{\alphabetsize}
      \left(
        \sum_{a\in\Sigma}p_{az}^{t-1}
        -\sum_{a\in\Sigma}\widehat{C}_{za}^t
      \right)$\;

      \eIf{$\Delta_z$ is not an integer}{
        Set
        $r_z=\alphabetsize
        (\Delta_z-\lfloor\Delta_z\rfloor)$\;

        Sample $S_z\subseteq\Sigma$ uniformly at random
        among all subsets of size $r_z$\;

        Set
        $p_{za}^t=\widehat{C}_{za}^t+
        \lfloor\Delta_z\rfloor+\mathbf{1}\{a\in S_z\}$
        for every $a\in\Sigma$\;
      }{
        Set $p_{za}^t=\widehat{C}_{za}^t+\Delta_z$
        for every $a\in\Sigma$\;
      }

      Select disjoint sets of $p_{za}^t$ indices,
      denoted by $I_{za}$ for each $a\in\Sigma$,
      that partition the index set
      $I_z=\{i\mid
      (\widehat{x}_i^{t-k+1},\ldots,
       \widehat{x}_i^{t-1})=z\}$\;

      Update $\widehat{x}_i^t\gets a$
      for every $a\in\Sigma$ and $i\in I_{za}$\;
    }
    Output $\widehat{D}^t$\;
  }
}
\end{algorithm}

\subsection{Datasets}\label{subsec:datasets}
We study the mechanisms under artificial datasets and real world datasets to measure their accuracy. We use two types of datasets, namely binary and categorical.
We usually use $k=4$ because the running time of all evaluated algorithms depends exponentially in $k$, but for some binary datasets we also use $k=8$ and $k=16.$

\subsubsection{Artificial datasets}
The main reason for using artificial datasets is to compare the mechanisms on datasets with a large number of users and large horizon $T.$
\paragraph{Uniform artificial data.}
We generate each user independently. For every user $i$ and time step $t$, we draw
$x_i^t \sim \operatorname{Bernoulli}(0.5)$
independently. Thus, a user is one generated binary sequence and $x_i^t$ is its generated bit at time step $t$. We use
$  n\in\{200, 2000,10000,50000\}, 
  k\in\{4,8,16\},$ and $
  T\in\{50,100,\ldots,500\}.$

\paragraph{Skewed artificial data}
We generate each user independently. For every user $i$, we first draw
$x_i^1 \sim \operatorname{Bernoulli}(0.8)$. For time steps $t\ge 2$, if $x_i^{t-1} = 0$, we draw $x_i^t \sim \operatorname{Bernoulli}(0.08)$ and if $x_i^{t-1} = 1$, we draw $x_i^t \sim \operatorname{Bernoulli}(0.98)$. This implies that $\Pr[x_i^t = 1] = 0.8$ at every time step, and results in a skewed dataset. We use $n = 10000, k \in\{4, 8, 16\},$ and $T = 500$.

\paragraph{Artificial categorical data.} 
We use the alphabet $\Sigma=\{0,1,2,3\}$ and the data for each user is independently generated from the other users as follows: The initial category is uniform over $\Sigma$. At every later time step, the user remains in the previous category with probability $0.9$ and otherwise moves uniformly to one of the other three categories. Thus, for $a,b\in\Sigma$ and $t\ge 2$,
\begin{align*}
&\Pr[x_i^1=a]=\frac{1}{4},\qquad
\Pr[x_i^t=b\mid x_i^{t-1}=a]=
  \begin{cases}
    0.9, & b=a,\\[2mm]
    \frac{0.1}{3}, & b\neq a.
  \end{cases}
\end{align*}
We use
$ n=2000$, $ k=4$, and $T=500$, except for the categorical \emph{horizon} experiment, where we use
$ T\in\{50,100,\ldots,500\}.$

\subsubsection{Real world datasets.}
\paragraph{Survey of Income and Program Participation.} We use the 2021 Survey of Income and Program Participation (SIPP) \cite{sipp2021}. One row corresponds to one household. For each selected month, \cite{bun2024continual} define the poverty indicator variable as 
$x_i^t=\mathbbm{1}\{(\text{household } i$'s monthly income-to-poverty ratio at month $t) <1\}.$
The income-to-poverty ratio is the household's monthly income divided by its poverty threshold. Thus, $x_i^t=1$ means that the household's income in month $t$ is below its poverty threshold. We treat negative missing-value codes as missing and keep only households with valid observations in all selected months.
The resulting dataset has $n=24038$ households, $T=12$, and pattern length $k=4$.

\paragraph{SmartMeter Energy Consumption Data in London Households.} We use the SmartMeter Energy Consumption Data in London Households from the London Datastore \cite{londonSmartMeter}. The dataset contains half hourly electricity consumption readings from London households. One row corresponds to one household.

For household $i$ and half-hour $t$, let $y_i^t$ denote the household's total electricity consumption during that half-hour. We use January $1$-$31, 2013$ as a calibration period and the first $T=500$ half-hours of February $1$-March $2$, $2013$ as the evaluation period. We keep only households with all $48$ half-hourly readings in both periods and build the following two datasets with $n=200$, $T=500$, and $k=4$: 

\textit{Binary data.} For each household $i$, let
$b_i:=\operatorname{median}\left\{y_i^t:t\text{ is in the calibration period}\right\}.$
For each time step $t$ in the evaluation period, we define
$x_i^t:=\mathbbm{1}\left\{y_i^t>b_i\right\}.$
Thus, $x_i^t=1$ means that household $i$ uses more electricity at time step $t$ than its median consumption during the calibration period. A consumption value equal to the median is assigned the value $0$. We also build this for $k=8$ and $k=16$.

\textit{Categorical data.}
For the categorical version, we use the alphabet
$\Sigma=\{0,1,2,3\}.$ 
For each household $i$, let $q_{i,1}$, $q_{i,2}$, and $q_{i,3}$ be the $25$th, $50$th, and $75$th percentiles of its half-hourly consumption during the calibration period. We use the four categories describing the household's consumption relative to its own calibration distribution. More specifically
\[
  x_i^t=
  \begin{cases}
    0, & y_i^t\leq q_{i,1},\\
    1, & q_{i,1}<y_i^t\leq q_{i,2},\\
    2, & q_{i,2}<y_i^t\leq q_{i,3},\\
    3, & q_{i,3}<y_i^t.
  \end{cases}
\]

\paragraph{ASSISTments Skill-Builder Data.}
We use the ASSISTments 2009-2010 skill-builder dataset collected through the ASSISTments tutoring system \cite{feng2009assessment}, using the corrected version \cite{assistments2009}. The dataset records students' responses to math problems. We order the interactions chronologically for each student. In our binary representation, each row corresponds to one student, and each time step $t$ corresponds to the student's $t$-th response. We set $x_i^t=1$ if the response is marked as correct in the dataset, and $x_i^t=0$ otherwise. We consider two configurations: $T=12$, which has $n=2755$ students, and $T=548$, which has $n=100$ students. For each configuration, we keep students with at least $T$ eligible interactions and keep their first $T$ responses. We use $k=4$ in both configurations.

\paragraph{SEC Insider Transactions.}
We use the four quarterly 2025 releases of the U.S. Securities and Exchange Commission's Insider Transactions Data Sets \cite{secInsiderTransactions}.
Each time step $t$ corresponds to the owner's $t$-th transaction, with $x_i^t=1$ for a purchase and $x_i^t=0$ for a sale.
We keep owners with at least $T=50$ eligible transactions and keep their first $T$ transactions, resulting in $n=200$ and use $k=4$ .

\subsection{Evaluation Metrics}

We run each mechanism for $R=50$ trials on each fixed dataset, using independent mechanism randomness. In our figures we use violin plots to 
show the distribution across the trials.

For a mechanism $\mathcal M$ and trial $r$, we add the subscripts $\mathcal M,r$ to the counting statistics and errors from the preliminaries. In particular, for each pattern $s$
$e_{\mathcal M,r,s}^t=C_s^t-p_{\mathcal M,r,s}^t.$

When the mechanism is clear from the context, we omit the subscript $\mathcal M$. The count $p_{r,s}^t$ includes matches among all synthetic users, including any additional users introduced by the padding for the mechanisms of~\cite{bun2024continual}. Patterns range over $\bits^{\ell}$ for binary data and $\Sigma^\ell$ for categorical data.

To enable the comparison between datasets with different dataset size $n$, we normalize every error measure by $n$. In particular, the normalized error for an individual pattern is
\[
\frac{|p_{r,s}^t-C_s^t|}{n}.
\]
This measures additive count error relative to the original number of users.
It differs from the comparison of synthetic and true proportions in \cite{bun2024continual}, which is defined as
\[
\left|\frac{p_{r,s}^t}{n'_r}-\frac{C_s^t}{n}\right|,
\]
where $n'_r$ is the number of synthetic users released in trial $r$. We call this the \emph{normalized proportions error}. When a mechanism generates more than $n$ synthetic users, the normalized error for an individual pattern can exceed one.

Since \bgnzbin, \bgnzred, and \bgnzdir begin releasing only at time $t=k$, all comparisons use the common release times $t=k,\ldots,T$. 

We use two error measures, one based on the $\ell_\infty$ error and one based on the $\ell_1$ error, described next.

\paragraph{$\ell_\infty$ error.}
For release time $t$, pattern length $\ell$, and trial $r$, we define the $\ell_\infty$ error as the largest normalized absolute count error among all patterns of length $\ell$ at time $t$, i.e.,
\[
 E_{r,\infty}^t(\ell)
:=\frac{1}{n}\max_{s, |s|=\ell}|e_{r,s}^t|, \qquad
\ell_{\infty}(\ell) :=\frac{1}{R}\sum_{r=1}^R
\max_{k\le t\le T}E_{r,\infty}^t(\ell)
\]
We first take the maximum over release times within each trial and then average over trials. This comparison shows how the worst error over time varies with pattern length $\ell$ for a fixed time window length $k$.
We also study how the error of \oursbin and \bgnzbin changes with $T$. We use $R=10$ trials per configuration.
For each horizon $T$, we run each mechanism from scratch and plot $\ell_\infty(k).$

\paragraph{$\ell_1$ error.}
The drawback of the $\ell_\infty$ error is that it cannot distinguish between the setting where \emph{all} patterns have an error $\alpha$ from the setting that exactly \emph{one} pattern has an error $\alpha$ and all others have an error of 0. To compensate for this we also examine the total absolute count error across patterns. For release time $t$, pattern length $\ell$, and trial $r$, define the $\ell_1$ error as
\[
E_{r,1}^t(\ell)
:=\frac{1}{n}\sum_{s,\,|s|=\ell}|e_{r,s}^t|.
\]
This metric sums the normalized errors over all patterns of length $\ell$. For a mechanism that maintains exactly $n$ synthetic users, it lies in $[0,2]$. It can be larger when the synthetic dataset contains additional users.
For each $\ell=1,\ldots,k$, we evaluate
\[
\ell_1(\ell) := \frac{1}{R}\sum_{r=1}^R
\max_{k\le t\le T}E_{r,1}^t(\ell).
\]
We first sum the errors over patterns at each time step, then take the maximum over time steps within each trial, and finally average over trials. The sum includes all patterns of length $\ell$, including patterns that do not occur in the original dataset.

\paragraph{Proportions error.}
For each mechanism and trial $r$, let $n'_r$ be its actual number of users in the synthetic dataset, including padding. Define
\begin{align*}
\widetilde E_{r,\infty}^t(\ell)
&=\max_{s:|s|=\ell}\left|\frac{p_{r,s}^t}{n'_r}-\frac{C_s^t}{n}\right|,\qquad
\widetilde E_{r,1}^t(\ell)
=\sum_{s:|s|=\ell}\left|\frac{p_{r,s}^t}{n'_r}-\frac{C_s^t}{n}\right|.
\end{align*}
For \oursbin, $n'_r=n$. For \bgnzbin, we use the actual users in each trial without subtracting padding. This leads to the following definition:
\begin{align*}
\widetilde \ell_{\infty}(\ell) :=\frac{1}{R}\sum_{r=1}^R
\max_{k\le t\le T}\max_{s:|s|=\ell}\left|\frac{p_{r,s}^t}{n'_r}-\frac{C_s^t}{n}\right|,\qquad
\widetilde \ell_1(\ell) := \frac{1}{R}\sum_{r=1}^R
\max_{k\le t\le T} \sum_{s:|s|=\ell}\left|\frac{p_{r,s}^t}{n'_r}-\frac{C_s^t}{n}\right|.
\end{align*}

\subsection{Results}\label{subsec:results}
\begin{figure*}[!htbp]
\centering
\begin{subfigure}[t]{0.8\textwidth}
\centering
\includegraphics[width=0.8\textwidth]
{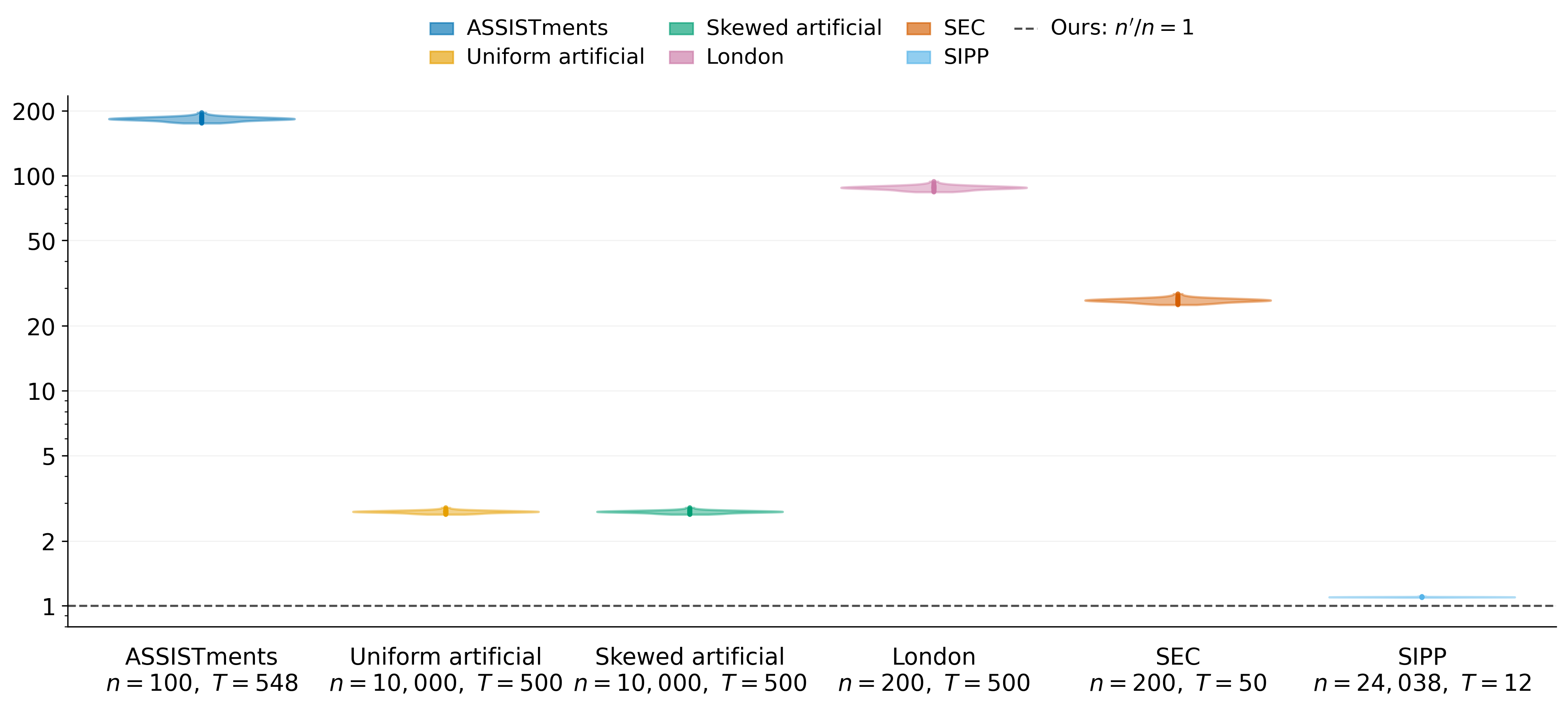}
\caption{$k=4$.}
\label{fig:datasetsize-k4}
\end{subfigure}

\medskip

\begin{subfigure}[t]{0.8\textwidth}
\centering
\includegraphics[width=0.8\textwidth]
{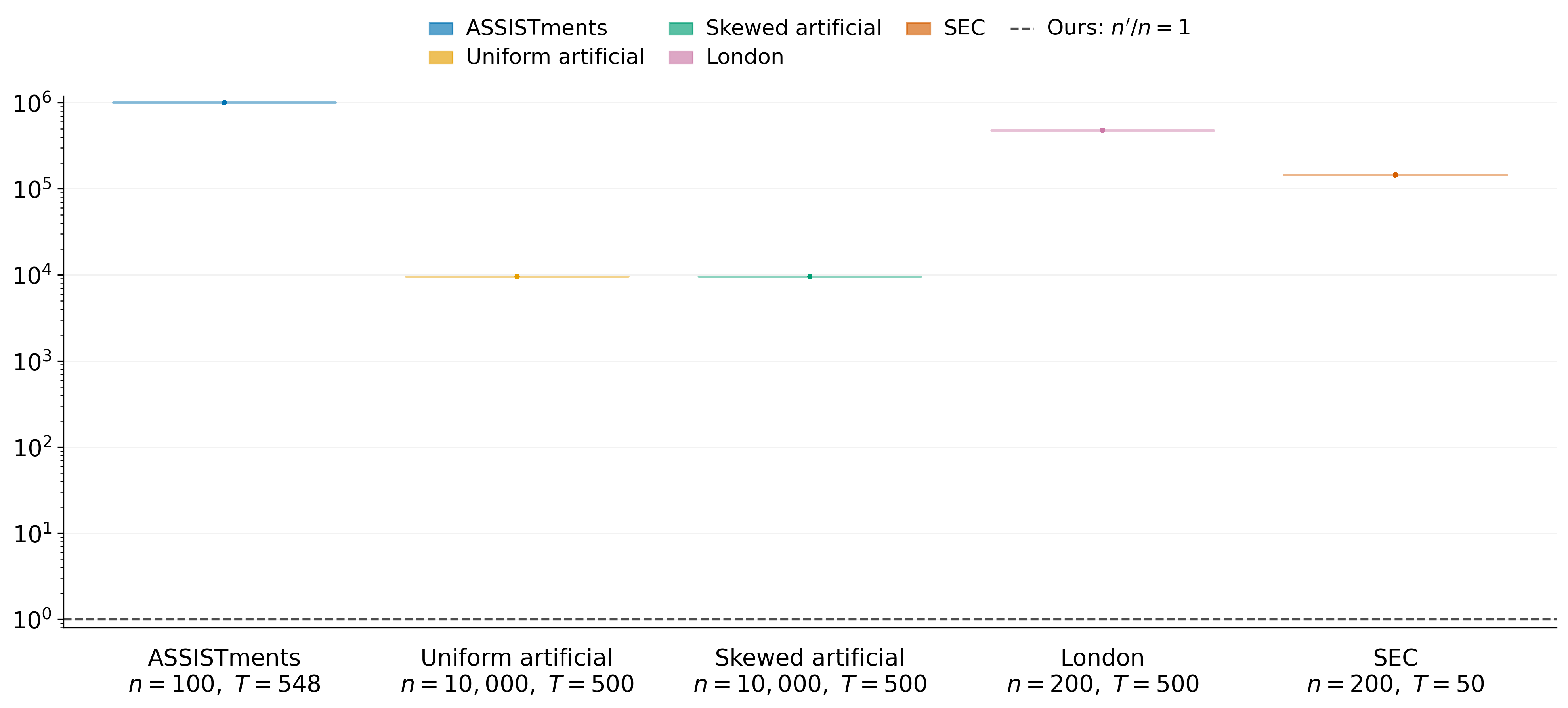}
\caption{$k=16$.}
\label{fig:datasetsize-k16}
\end{subfigure}
\caption{Distribution of the normalized synthetic dataset size for the \bgnzbin mechanism across trials. The horizontal axis identifies each dataset and the corresponding values of $n$ and $T$. The vertical axis uses a logarithmic scale and shows $n'/n$. The dashed line at $n'/n=1$ is the normalized size of the synthetic dataset of \oursbin.}
\label{fig:datasetsize}
\end{figure*}

\paragraph{Size of synthetic dataset.}
Our main goal is to generate a synthetic dataset of the same size as the original dataset. \Cref{fig:datasetsize} shows the relative size of the datasets generated by \bgnzbin vs.~our dataset size. The violin plot shows the different synthetic dataset sizes for different trials on the same input dataset. As can be seen, for $k=4$ and $k=16$, our synthetic datasets are up to a factor of $200$ and $10^6$ smaller, respectively.

\paragraph{$\ell_\infty$ and $\ell_1$ error comparison for all datasets.}
\Cref{tab:experiments-binary-ratios,tab:experiments-categorical-ratios}
give the ratio of the $\ell_\infty$ of our mechanism and the mechanism of~\cite{bun2024continual}, as well as the ratio of $\ell_1$ error for various pattern length, namely
$\ell = k$, $\ell = k/2$, and the maximum over all pattern lengths $1\le\ell\le k$. \Cref{tab:proportions-binary-ratios} gives the corresponding ratios for the proportions error.

For binary datasets, \Cref{tab:experiments-binary-ratios}
shows that for $\ell = k$ the $\ell_\infty$ error of \oursbin is up to a factor of 50 better than \bgnzbin (ASSISTments dataset with $k=16$), while being up to a factor of 2.8 worse (Skewed artificial dataset with $k=16$). For the $\ell_1$ error, \oursbin always clearly outperforms \bgnzbin and can be up to 6 orders of magnitude better (ASSISTments dataset with $k=16$).
We also evaluated the $\ell_\infty$ error for smaller values of $\ell$: For $\ell = k/2$, and when taking the maximum $\ell_\infty$ error over all pattern length $\ell$, \oursbin always clearly outperforms \bgnzbin and can be up to 4, respectively 6, orders of magnitude better (ASSISTments dataset with $k=16$).

For categorical datasets \Cref{tab:experiments-categorical-ratios}
shows that \ourscat always outperforms \bgnzred and \bgnzdir for both the $\ell_\infty$ and the $\ell_1$ error. The improvement for the $\ell_\infty$ error is up to a factor of 20 for $\ell = k$, up to three orders of magnitude for $\ell = k/2$ and for the maximum over all pattern lengths. For the $\ell_1$ error the improvement is even up to four orders of magnitude.

\begin{table*}[!htbp]
\centering
\small
\setlength{\tabcolsep}{6pt}
\renewcommand{\arraystretch}{1.15}
\begin{tabular}{@{}lrrr rrrr@{}}
\toprule
\multicolumn{4}{c}{} & \multicolumn{4}{c}{Ours/BGNZ} \\
\cmidrule(lr){5-8}
Dataset & $n$ & $k$ & $T$
& \shortstack{$\ell_\infty$\\$\ell=k$}
& \shortstack{$\ell_\infty$\\$\ell=k/2$}
& \shortstack{$\ell_\infty$\\$1\le\ell\le k$}
& \shortstack{$\ell_1$\\$\ell=k$} \\
\midrule
ASSISTments & 100 & 16 & 548 & 0.02 & $1.53\times 10^{-4}$ & $1.73\times 10^{-6}$ & $1.99\times 10^{-6}$ \\
ASSISTments & 100 & 4 & 548 & 0.05 & 0.02 & $8.88\times 10^{-3}$ & 0.01 \\
Uniform artificial & 10000 & 16 & 500 & 0.60 & $6.56\times 10^{-3}$ & $9.95\times 10^{-5}$ & $2.07\times 10^{-4}$ \\
Uniform artificial & 10000 & 8 & 500 & 1.22 & 0.15 & 0.03 & 0.05 \\
Uniform artificial & 10000 & 4 & 500 & 1.77 & 0.59 & 0.34 & 0.63 \\
Skewed artificial & 10000 & 16 & 500 & 2.82 & 0.02 & $1.41\times 10^{-4}$ & $2.00\times 10^{-4}$ \\
Skewed artificial & 10000 & 8 & 500 & 2.84 & 0.23 & 0.03 & 0.05 \\
Skewed artificial & 10000 & 4 & 500 & 2.40 & 0.73 & 0.40 & 0.59 \\
London & 200 & 16 & 500 & 0.04 & $3.73\times 10^{-4}$ & $3.77\times 10^{-6}$ & $4.18\times 10^{-6}$ \\
London & 200 & 8 & 500 & 0.09 & $8.01\times 10^{-3}$ & $1.15\times 10^{-3}$ & $1.28\times 10^{-3}$ \\
London & 200 & 4 & 500 & 0.11 & 0.04 & 0.02 & 0.02 \\
SEC & 200 & 16 & 50 & 0.31 & $1.55\times 10^{-3}$ & $1.25\times 10^{-5}$ & $1.38\times 10^{-5}$ \\
SEC & 200 & 4 & 50 & 0.43 & 0.13 & 0.07 & 0.08 \\
SIPP & 24038 & 4 & 12 & 1.27 & 0.37 & 0.22 & 0.44 \\
ASSISTments & 2755 & 4 & 12 & 1.50 & 0.40 & 0.25 & 0.59 \\
\bottomrule
\end{tabular}
\caption{Binary datasets: ratios of the \textbf{$\ell_\infty$ and $\ell_1$ errors} of \oursbin to those of \bgnzbin. The column for $1\le\ell\le k$ maximizes over pattern lengths.}
\label{tab:experiments-binary-ratios}
\end{table*}


\begin{table*}[!htbp]
\centering
\small
\setlength{\tabcolsep}{4pt}
\renewcommand{\arraystretch}{1.15}
\resizebox{\textwidth}{!}{%
\begin{tabular}{@{}lrrr rrrr rrrr@{}}
\toprule
\multicolumn{4}{c}{}
& \multicolumn{4}{c}{Ours/\bgnzred}
& \multicolumn{4}{c}{Ours/\bgnzdir} \\
\cmidrule(lr){5-8}\cmidrule(lr){9-12}
Dataset & $n$ & $k$ & $T$
& \shortstack{$\ell_\infty$\\$\ell=k$}
& \shortstack{$\ell_\infty$\\$\ell=k/2$}
& \shortstack{$\ell_\infty$\\$1\le\ell\le k$}
& \shortstack{$\ell_1$\\$\ell=k$}
& \shortstack{$\ell_\infty$\\$\ell=k$}
& \shortstack{$\ell_\infty$\\$\ell=k/2$}
& \shortstack{$\ell_\infty$\\$1\le\ell\le k$}
& \shortstack{$\ell_1$\\$\ell=k$} \\
\midrule
Artificial & 2000 & 4 & 500 & 0.41 & 0.05 & 0.01 & $8.80\times 10^{-3}$ & 0.62 & 0.08 & 0.02 & 0.01 \\
London & 200 & 4 & 500 & 0.05 & $5.45\times 10^{-3}$ & $1.53\times 10^{-3}$ & $8.84\times 10^{-4}$ & 0.08 & $8.36\times 10^{-3}$ & $2.35\times 10^{-3}$ & $1.37\times 10^{-3}$ \\
\bottomrule
\end{tabular}%
}
\caption{Categorical datasets: ratios of the \textbf{$\ell_\infty$ and $\ell_1$ errors} of \ourscat to those of the corresponding BGNZ baseline.
The all-length columns ($1 \le \ell \le k$) maximize over pattern lengths.}
\label{tab:experiments-categorical-ratios}
\end{table*}

\paragraph{Proportions error.}
\Cref{tab:proportions-binary-ratios} gives the ratios of proportions error on binary datasets. For the real-world datasets, it shows that by this metric, \oursbin has a smaller error than \bgnzbin
when $n'/n$ is small (1-2), it performs similarly
when $n'/n$ is not too large, and performs worse by a factor of $4.3$ on
the ASSISTment dataset with $k=16$, where $n'/n$ is roughly $10^6$. The fact that our algorithm performs worse when $n'$ is much larger than $n$ is not too surprising: When aiming for a good proportions error, a large data set is a great advantage, since the weight of small errors is less. To understand this intuition, consider the example of trying to estimate the ratio 3/5 by drawing random samples from $\{0,1\}$ from some distribution which we can choose: clearly, this is easier when being allowed to use 100 samples, than when using 5.

For artificial data, we can see that our algorithm performs better than \bgnzbin\ for skewed artificial data, while for uniform artificial data, the error ratio is quite high. However, table~\ref{tab:proportions-binary-linf-k-artificial} shows that this is not because our algorithm does worse on the uniform data than on the skewed data (the opposite is true), but because \bgnzbin\ has a very small error specifically for the uniform distribution. This is explainable by the fact that the padding in \bgnzbin\ is also uniform, so it strengthens a uniform ratio.

\begin{table*}[!htbp]
\centering
\small
\setlength{\tabcolsep}{6pt}
\renewcommand{\arraystretch}{1.15}
\captionsetup[subtable]{position=bottom}
\begin{subtable}[t]{\textwidth}
\centering
\begin{tabular}{@{}lrrrr rrrr@{}}
\toprule
\multicolumn{5}{c}{} & \multicolumn{4}{c}{Ours/BGNZ} \\
\cmidrule(lr){6-9}
Dataset & $n'/n$ & $n$ & $k$ & $T$
& \shortstack{$\ell_\infty$\\$\ell=k$}
& \shortstack{$\ell_\infty$\\$\ell=k/2$}
& \shortstack{$\ell_\infty$\\$1\le\ell\le k$}
& \shortstack{$\ell_1$\\$\ell=k$} \\
\midrule
Uniform artificial & 2.74 & 10000 & 4 & 500 & 16.88 & 11.60 & 11.76 & 13.43 \\
Skewed artificial & 2.74 & 10000 & 4 & 500 & 0.77 & 1.01 & 0.83 & 1.00 \\
Uniform artificial & 32.24 & 10000 & 8 & 500 & 65.31 & 31.68 & 21.45 & 10.01 \\
Skewed artificial & 32.24 & 10000 & 8 & 500 & 0.69 & 0.70 & 0.72 & 0.82 \\
Uniform artificial & 9569.88 & 10000 & 16 & 500 & 244.53 & 86.31 & 27.20 & 1.15 \\
Skewed artificial & 9569.88 & 10000 & 16 & 500 & 0.94 & 0.91 & 0.94 & 0.96 \\
\bottomrule
\end{tabular}
\caption{Artificial datasets}
\label{tab:proportions-binary-ratios-artificial-stacked}
\end{subtable}
\par\medskip
\begin{subtable}[t]{\textwidth}
\centering
\begin{tabular}{@{}lrrrr rrrr@{}}
\toprule
\multicolumn{5}{c}{} & \multicolumn{4}{c}{Ours/BGNZ} \\
\cmidrule(lr){6-9}
Dataset & $n'/n$ & $n$ & $k$ & $T$
& \shortstack{$\ell_\infty$\\$\ell=k$}
& \shortstack{$\ell_\infty$\\$\ell=k/2$}
& \shortstack{$\ell_\infty$\\$1\le\ell\le k$}
& \shortstack{$\ell_1$\\$\ell=k$} \\
\midrule
SIPP & 1.10 & 24038 & 4 & 12 & 0.13 & 0.17 & 0.16 & 0.28 \\
ASSISTments & 1.85 & 2755 & 4 & 12 & 0.87 & 0.74 & 0.88 & 1.48 \\
SEC & 26.28 & 200 & 4 & 50 & 1.10 & 1.42 & 1.13 & 1.17 \\
London & 87.79 & 200 & 4 & 500 & 1.14 & 1.46 & 1.24 & 1.29 \\
ASSISTments & 183.38 & 100 & 4 & 548 & 1.64 & 1.82 & 1.73 & 1.73 \\
London & 1563.09 & 200 & 8 & 500 & 1.01 & 1.14 & 1.22 & 1.15 \\
SEC & $1.45\times 10^{5}$ & 200 & 16 & 50 & 1.00 & 1.00 & 1.01 & 1.00 \\
London & $4.78\times 10^{5}$ & 200 & 16 & 500 & 1.04 & 1.01 & 1.20 & 1.00 \\
ASSISTments & $1.00\times 10^{6}$ & 100 & 16 & 548 & 4.23 & 2.82 & 2.04 & 1.00 \\
\bottomrule
\end{tabular}
\caption{Real-world datasets}
\label{tab:proportions-binary-ratios-real-world-stacked}
\end{subtable}
\caption{Binary datasets: ratios of the \textbf{proportions error} of \oursbin to those of \bgnzbin.
The column for $1\le\ell\le k$ maximizes over pattern lengths.
The $n'/n$ column reports $\frac1{50}\sum_{r=1}^{50}n'_r/n$ for \bgnzbin,
using the actual number of synthetic users in each trial.}
\label{tab:proportions-binary-ratios}
\end{table*}

\paragraph{$\ell_\infty$ error for different pattern length $\ell$.}
Our theoretical analysis shows that one of the advantages of our mechanism is that it also has error guarantees for pattern of length $\ell < k$, while there is no such guarantee for the mechanisms of~\cite{bun2024continual}. To evaluate these errors empirically we plot $\max_{k\le t\le T} E_{r,\infty}^t(\ell)$ for all $1 \le \ell \le k.$

\begin{figure*}[!htbp]
\centering
\begin{subfigure}[t]{\textwidth}
\centering
\includegraphics[width=0.48\textwidth]
{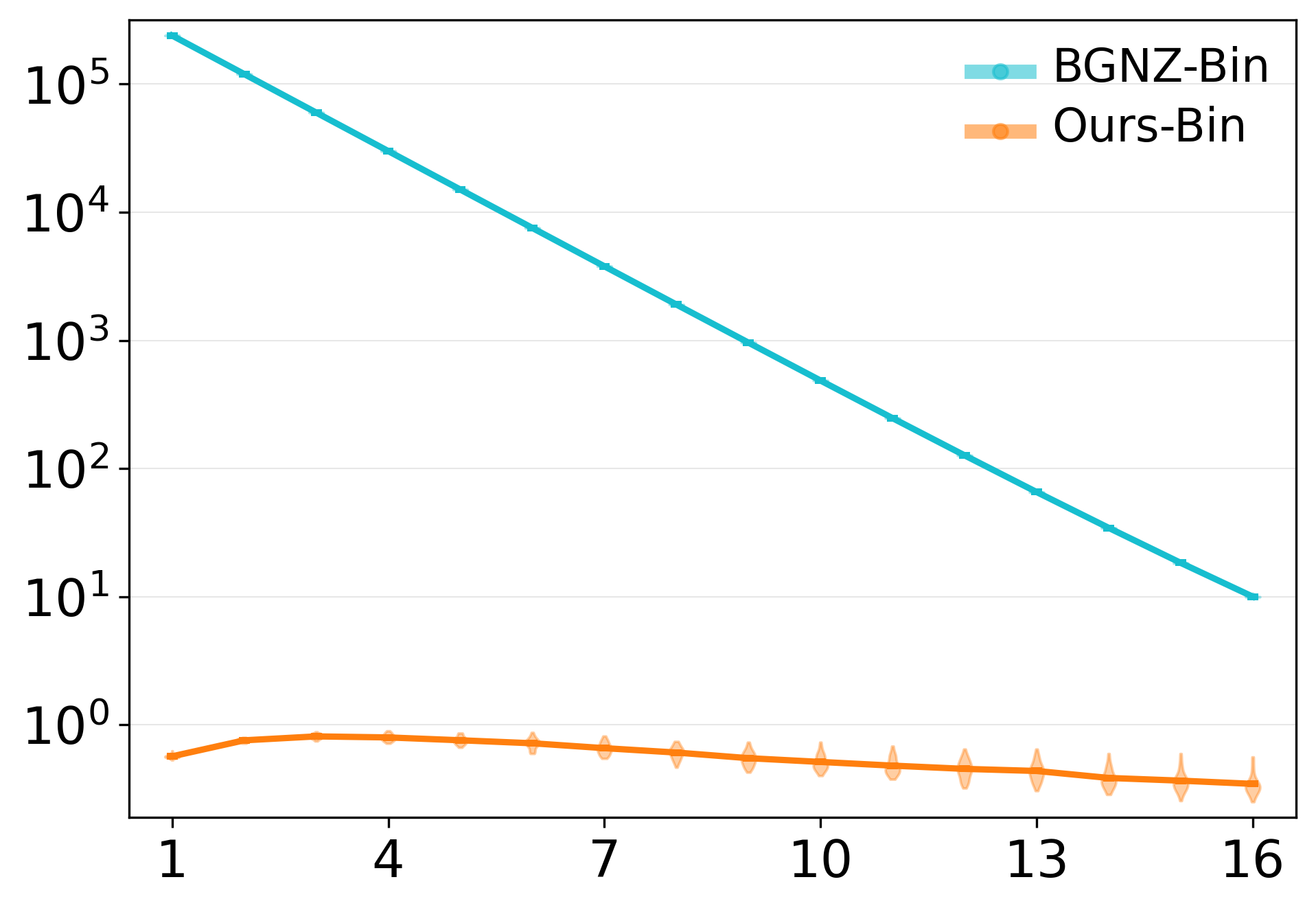}
\hfill
\includegraphics[width=0.48\textwidth]
{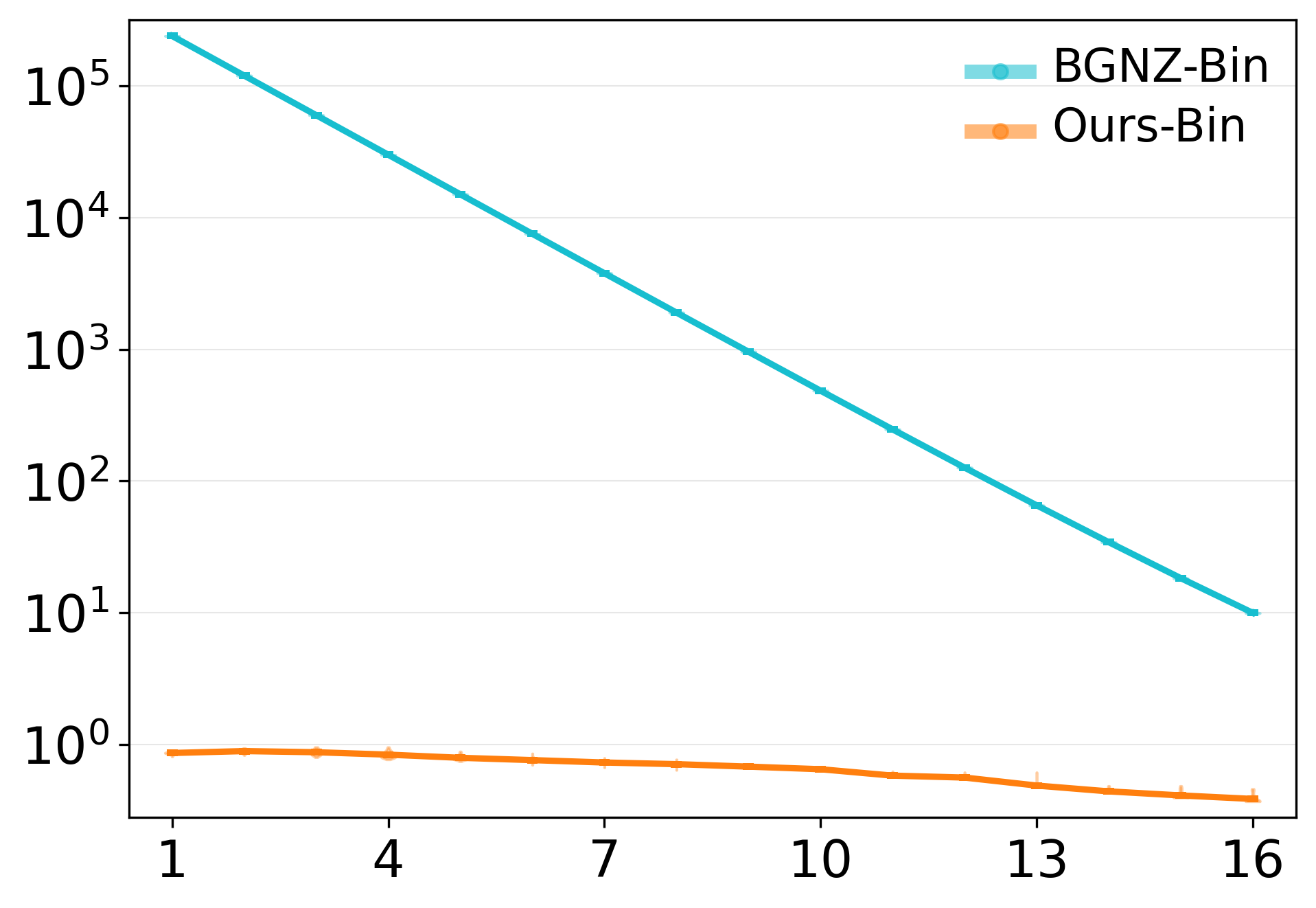}
\caption{Left: Uniform artificial data with $n=200$ and $T=500$. Right: London binary data with $n=200$ and $T=500$.}
\label{fig:linf-length-demo-main}
\label{fig:linf-length-london-bin-main}
\label{fig:linf-length-binary-k16}
\end{subfigure}

\begin{subfigure}[t]{\textwidth}
\centering
\includegraphics[width=0.48\textwidth]
{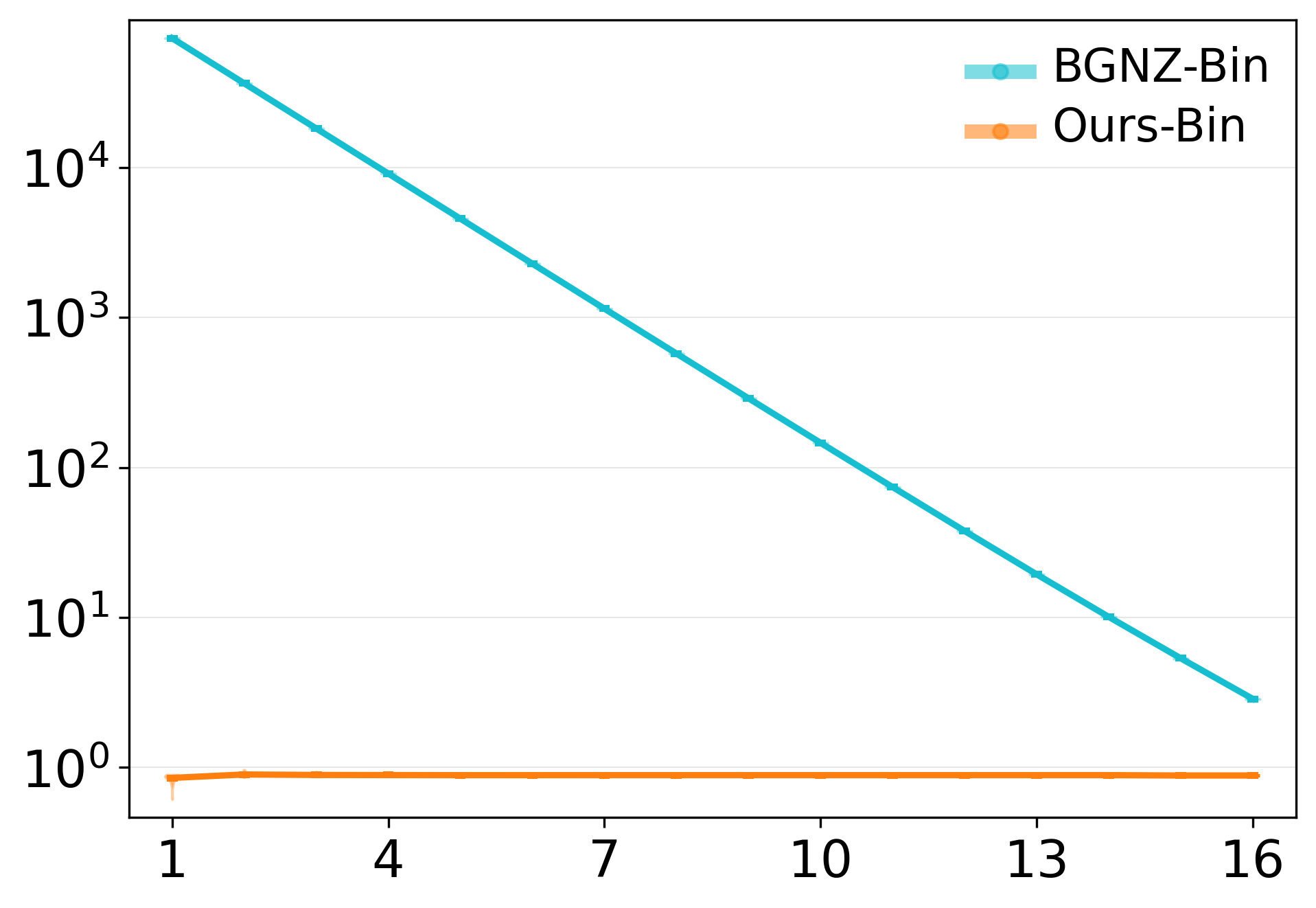}
\hfill
\includegraphics[width=0.48\textwidth]
{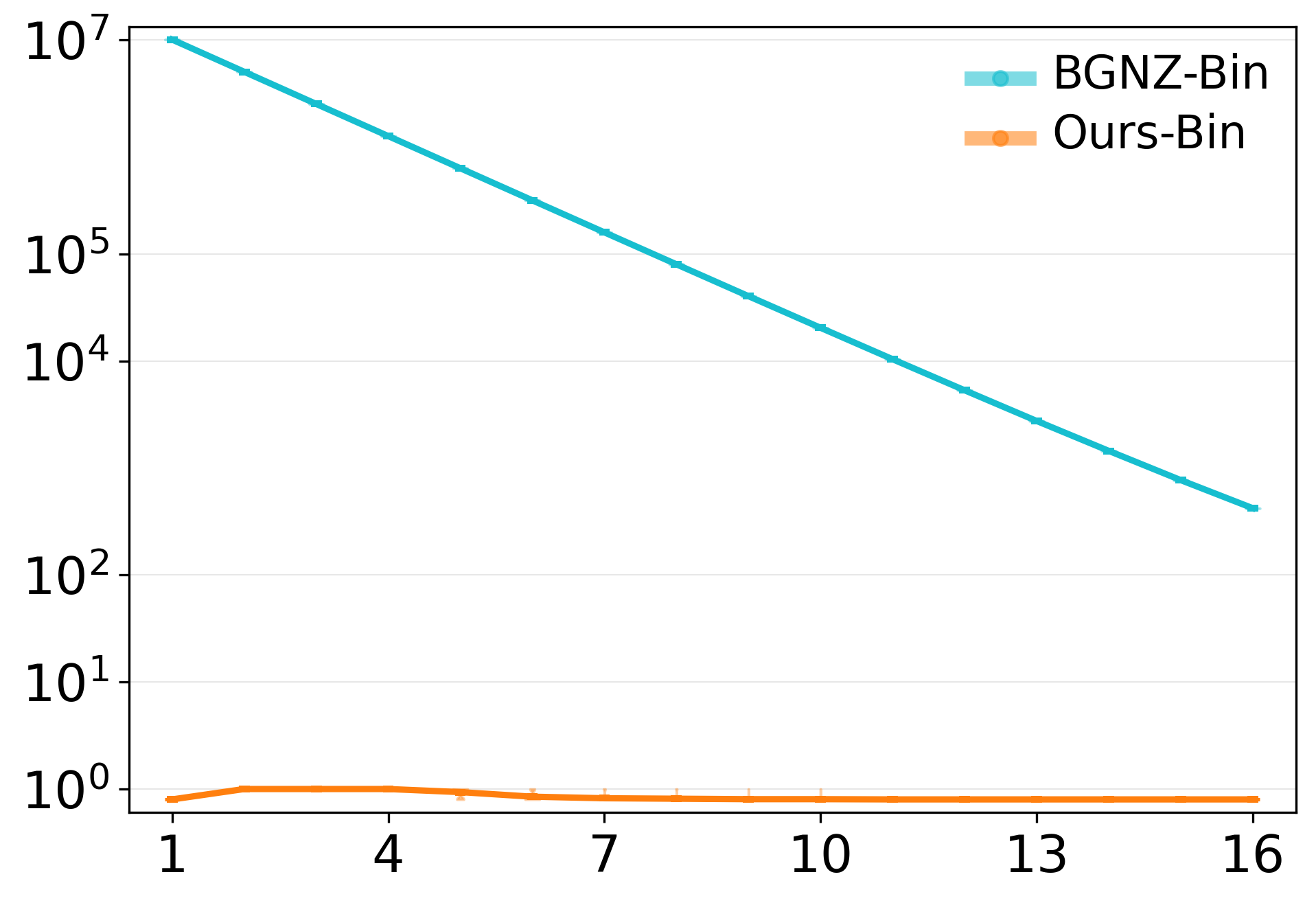}
\caption{SEC configurations. Left: $n=200$ and $T=50$. Right: $n=5$ and $T=548$.}
\label{fig:app-sec-additional-length}
\end{subfigure}
\caption{Normalized $\ell_\infty$ error across pattern lengths on binary datasets with $k=16$. The horizontal axis is the pattern length $\ell$. The vertical axis uses a logarithmic scale and shows $\max_{k\le t\le T}E_{r,\infty}^t(\ell)$, the maximum normalized $\ell_\infty$ error over release times.}
\label{fig:app-pattern-length}
\end{figure*}

\begin{figure*}[!htbp]
\centering
\begin{subfigure}[t]{\textwidth}
\centering
\includegraphics[width=0.32\textwidth]
{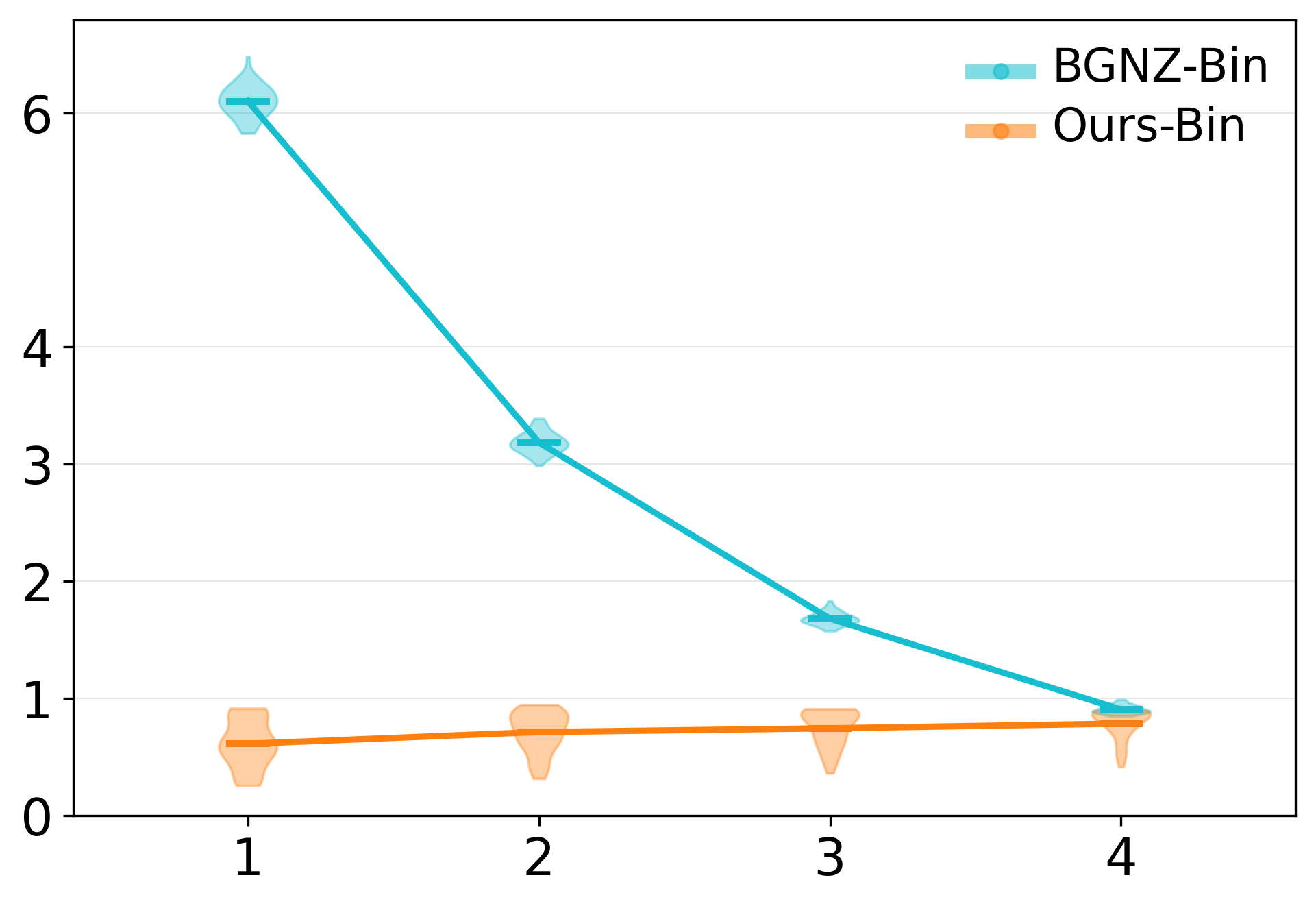}
\hfill
\includegraphics[width=0.32\textwidth]
{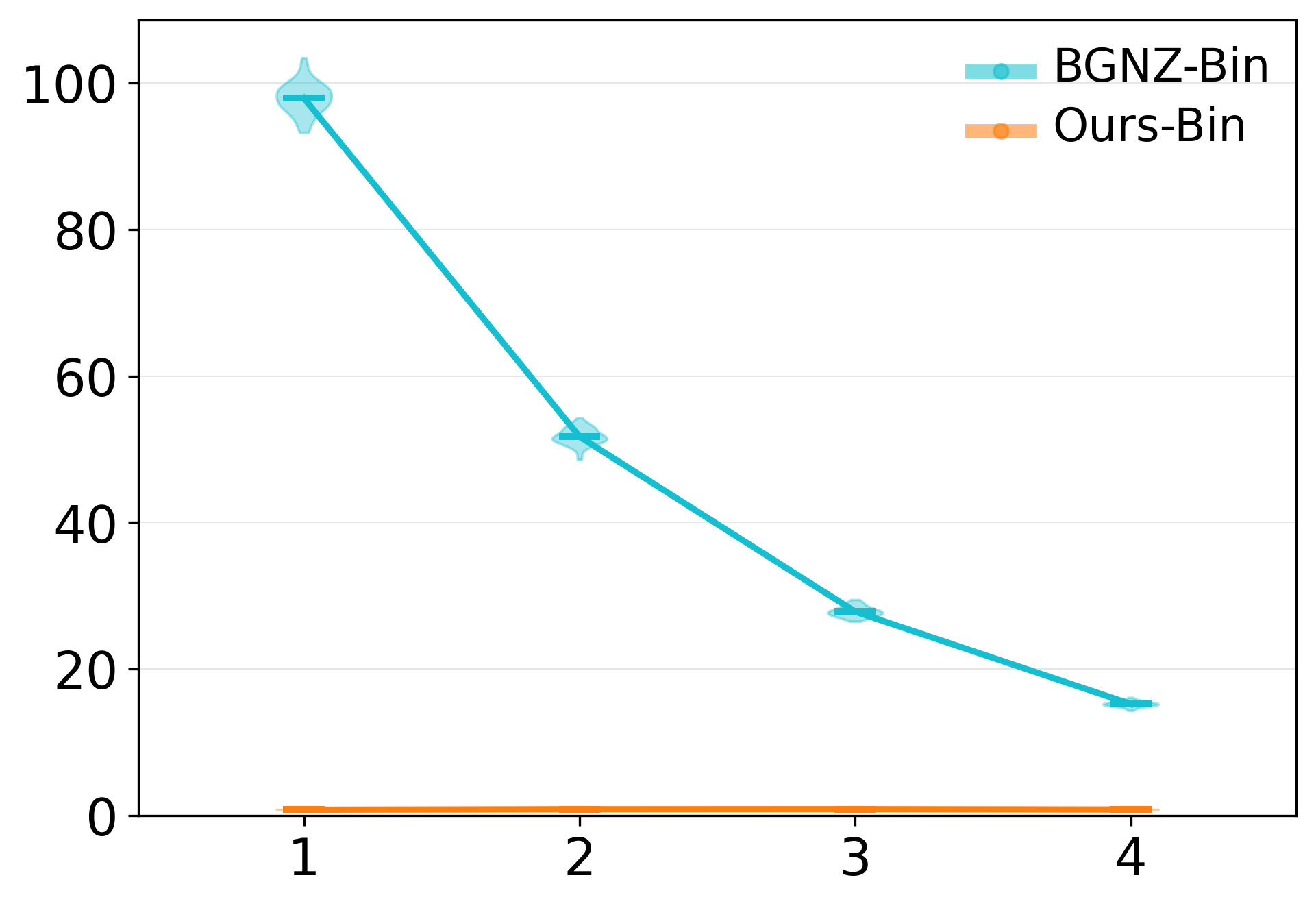}
\hfill
\includegraphics[width=0.32\textwidth]
{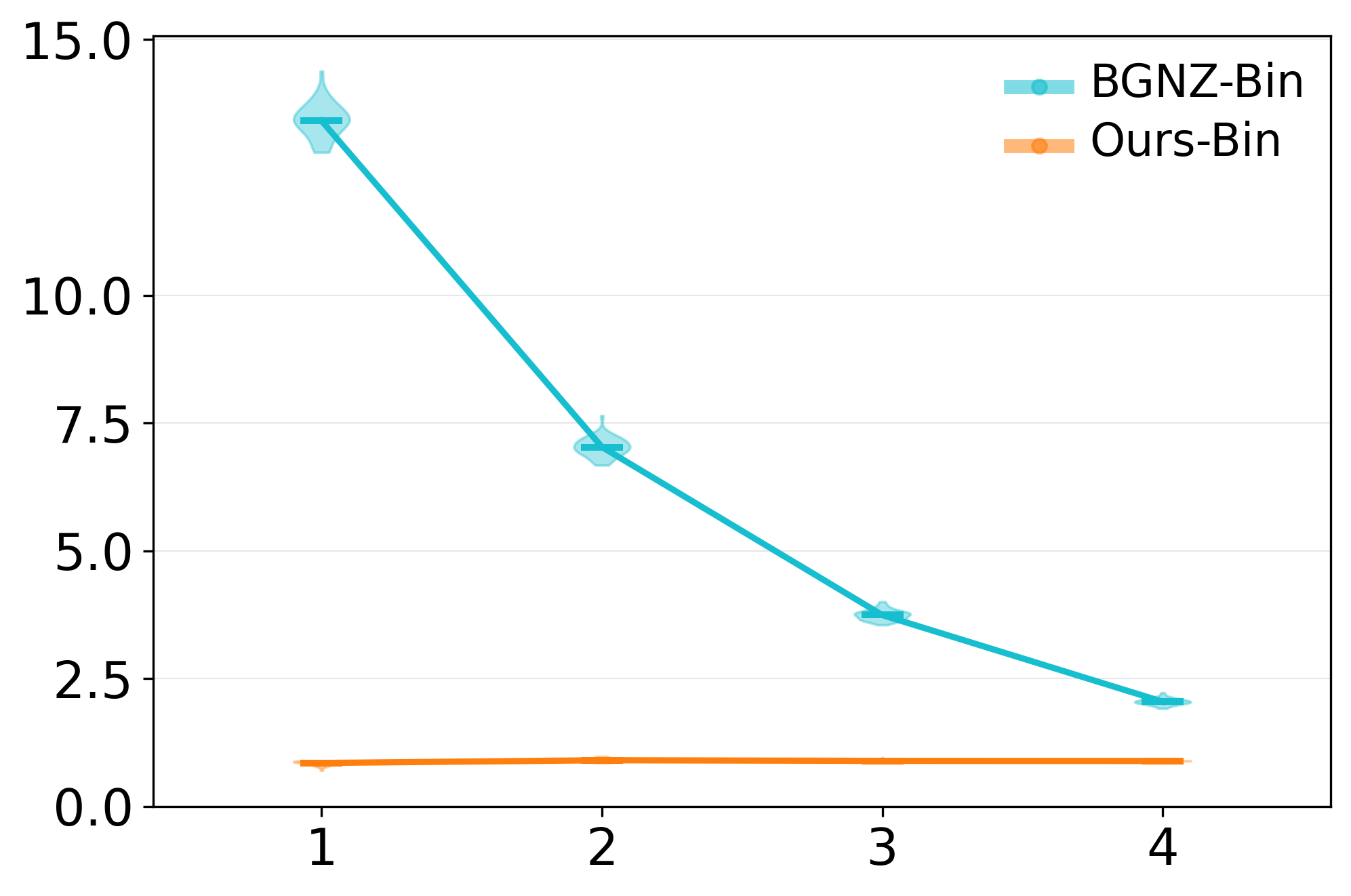}
\caption{Binary data. Left: SIPP with $n=200$ and $T=12$. Middle: ASSISTments with $n=100$ and $T=548$. Right: SEC with $n=200$ and $T=50$.}
\label{fig:linf-length-sipp-main}
\label{fig:linf-length-assist-main}
\label{fig:linf-length-sec-main}
\label{fig:linf-length-binary-k4}
\end{subfigure}

\begin{subfigure}[t]{\textwidth}
\centering
\includegraphics[width=0.48\textwidth]
{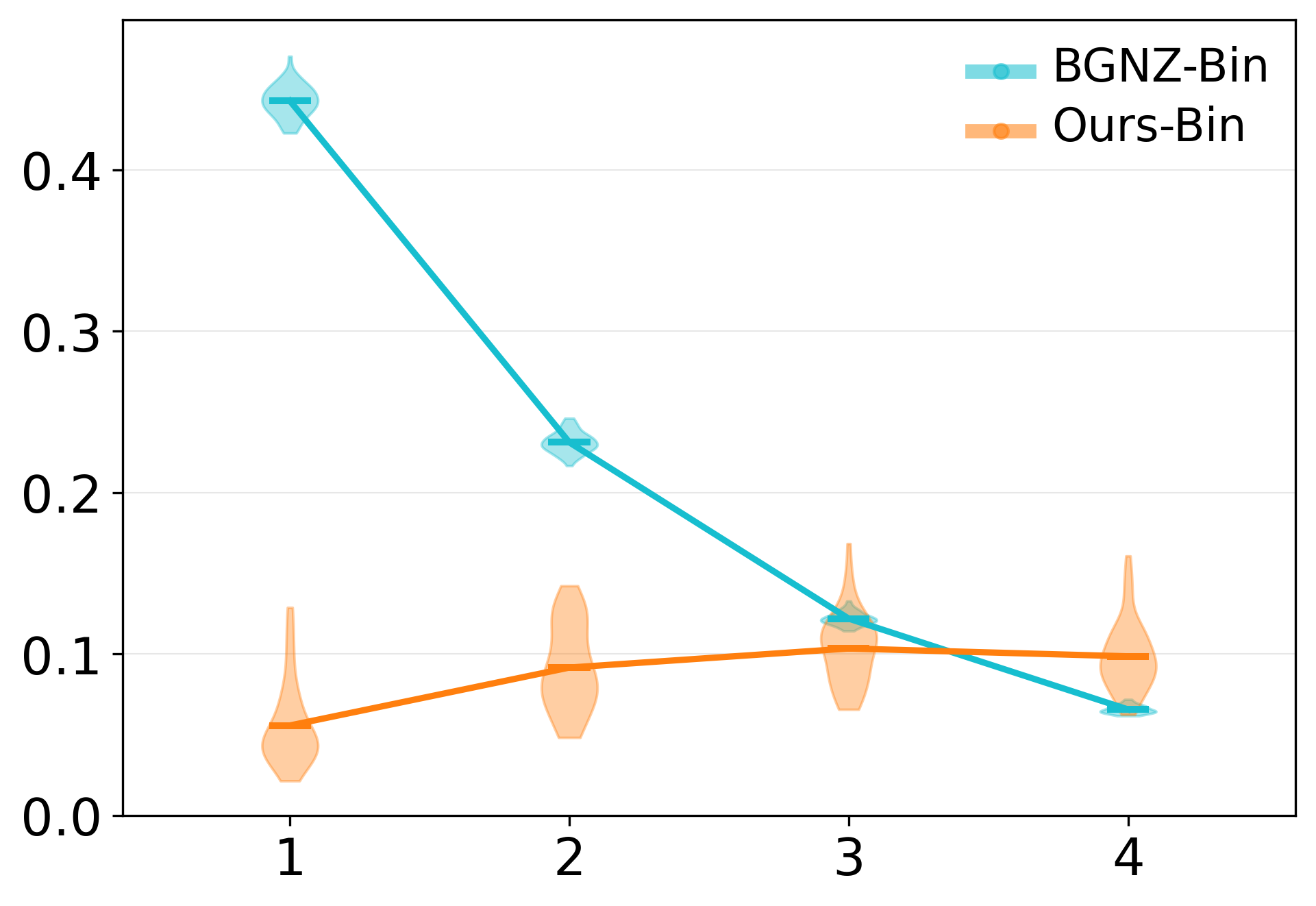}
\hfill
\includegraphics[width=0.48\textwidth]
{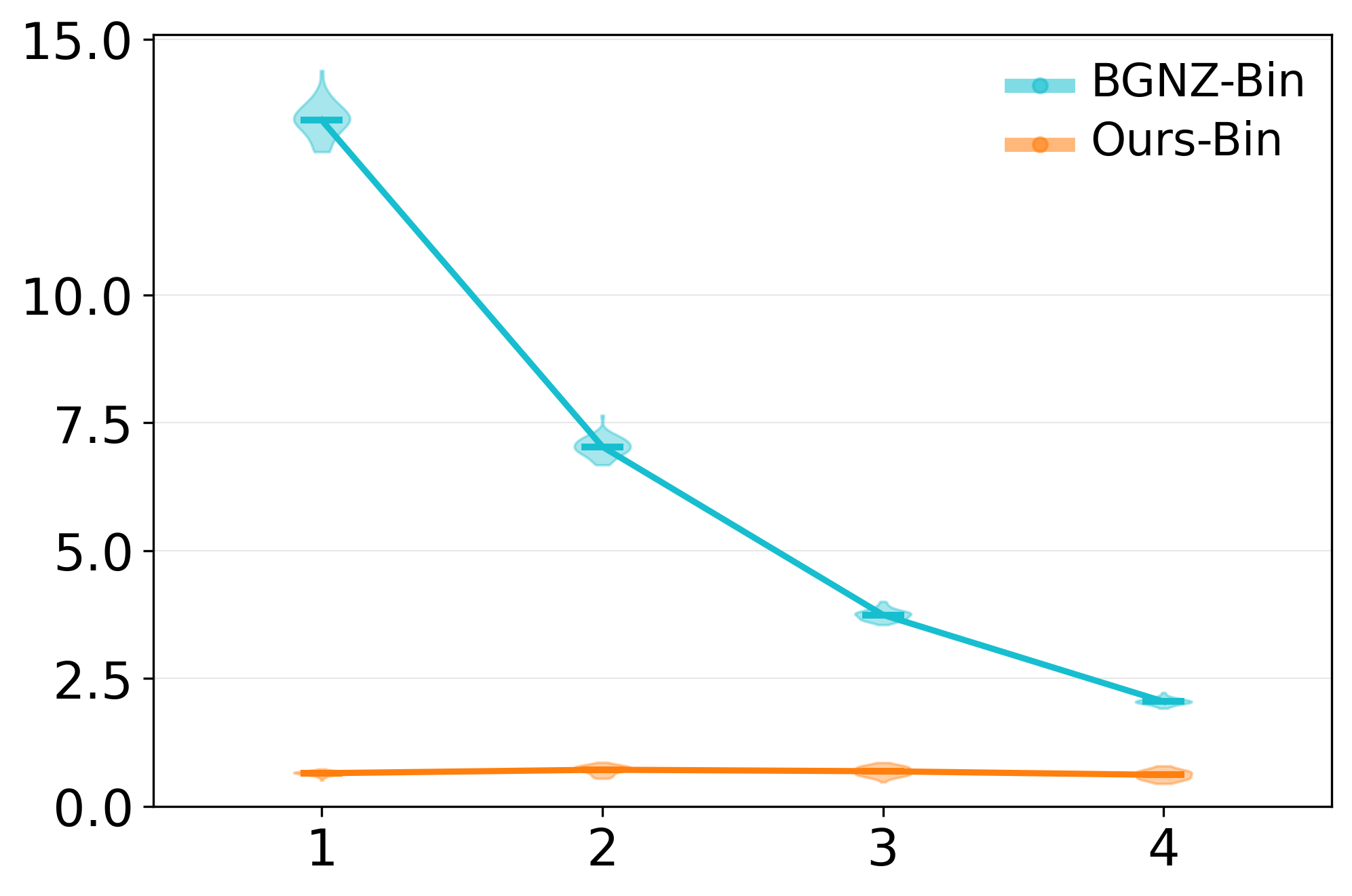}
\caption{ASSISTments configurations. Left: $n=2755$ and $T=12$. Right: $n=200$ and $T=50$.}
\label{fig:app-assist-additional-length}
\end{subfigure}

\begin{subfigure}[t]{\textwidth}
\centering
\includegraphics[width=0.48\textwidth]
{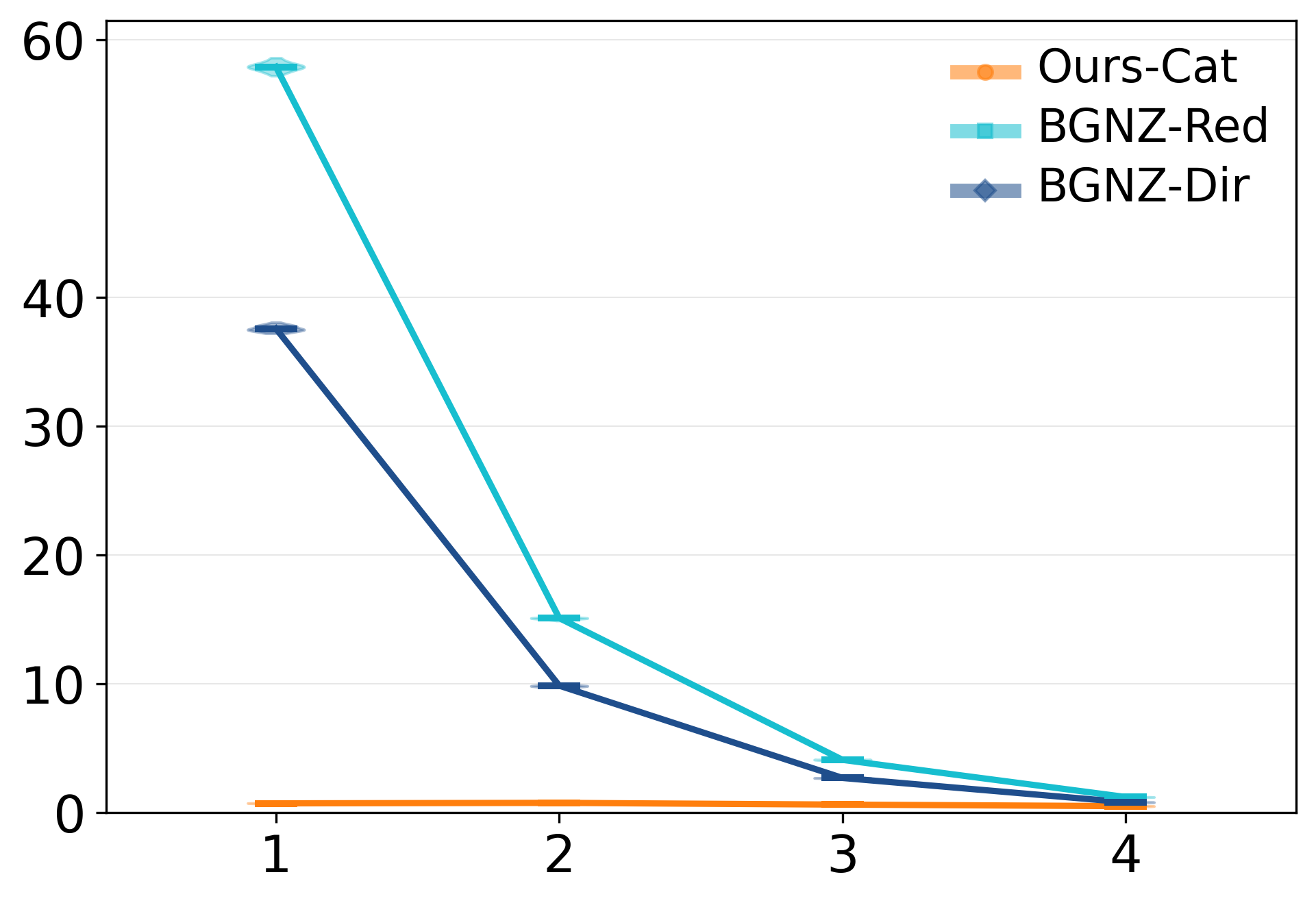}
\hfill
\includegraphics[width=0.48\textwidth]
{experiment-figures-v3/london_smartmeter_categorical/k=4_T=500_n=200/error_trial_violin_vs_string_length_categorical_private_synthetic_data.png}
\caption{Categorical data with $|\Sigma|=4$. Left: artificial categorical data with $n=2000$ and $T=500$. Right: London categorical data with $n=200$ and $T=500$.}
\label{fig:linf-length-categorical-k4}
\end{subfigure}
\caption{Normalized $\ell_\infty$ error across pattern lengths on binary and categorical datasets with $k=4$. The horizontal axis is the pattern length $\ell$. The vertical axis is $\max_{k\le t\le T}E_{r,\infty}^t(\ell)$, the maximum normalized $\ell_\infty$ error over release times.}
\label{fig:app-pattern-length-k4}
\end{figure*}

\Cref{fig:app-pattern-length,fig:app-pattern-length-k4}
show the results on the binary datasets. We group datasets with the same window length $k$ in the same figure and use the same metric and trial aggregation in each of these figures. 
Across all datasets, the $\ell_\infty$ error of \oursbin is much smaller than the error of \bgnzbin for shorter strings, and the error for short strings incurred by \bgnzbin decreases as the pattern length $\ell$ approaches $k$.
The error of \oursbin changes much less with $\ell$ and, thus, the two curves become close for $\ell=k$. Note that the separation is especially large at shorter pattern lengths and that a complete comparison of $\ell = k$ is given in the above tables. 
\Cref{fig:linf-length-categorical-k4} gives the corresponding comparison on the categorical London data and artificial data. 
As can be seen \ourscat has significantly lower error than \bgnzred (up to two orders of magnitude) and than \bgnzdir (up to one order of magnitude) for all pattern lengths less than $k$.

\begin{figure*}[!htbp]
\centering

\begin{subfigure}[t]{\textwidth}
\centering
\includegraphics[width=0.27\textwidth]
{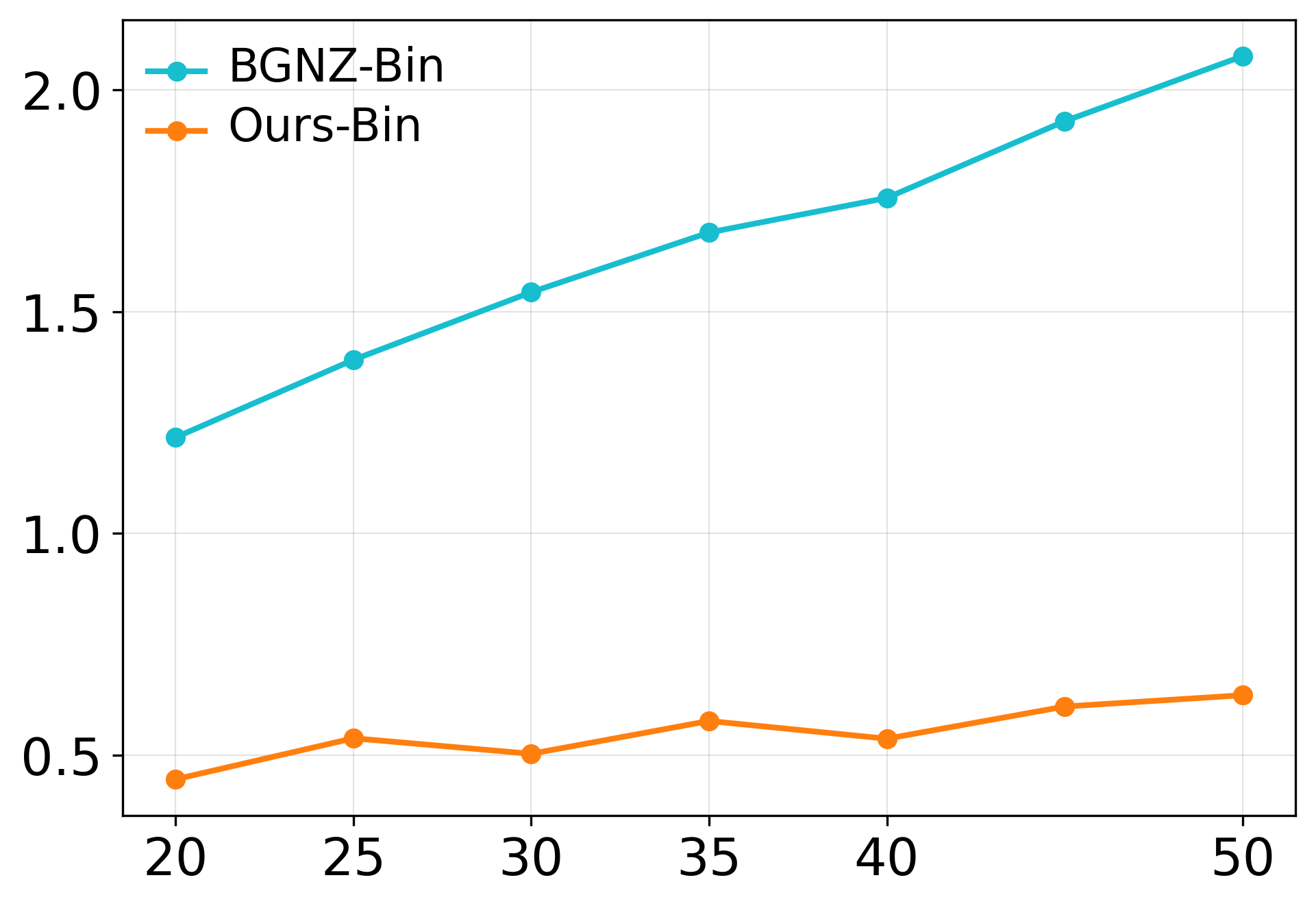}
\hfill
\includegraphics[width=0.27\textwidth]
{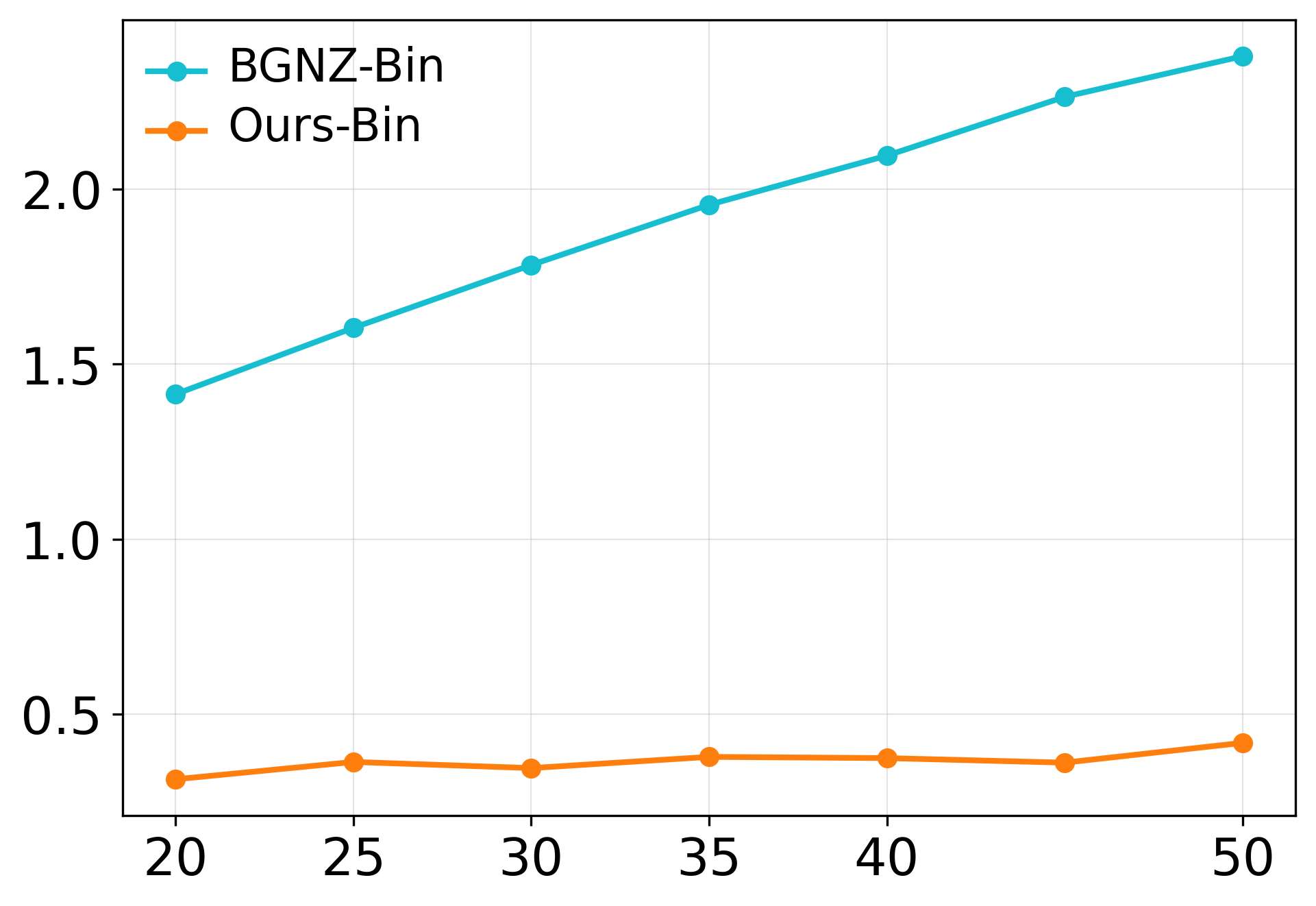}
\hfill
\includegraphics[width=0.27\textwidth]
{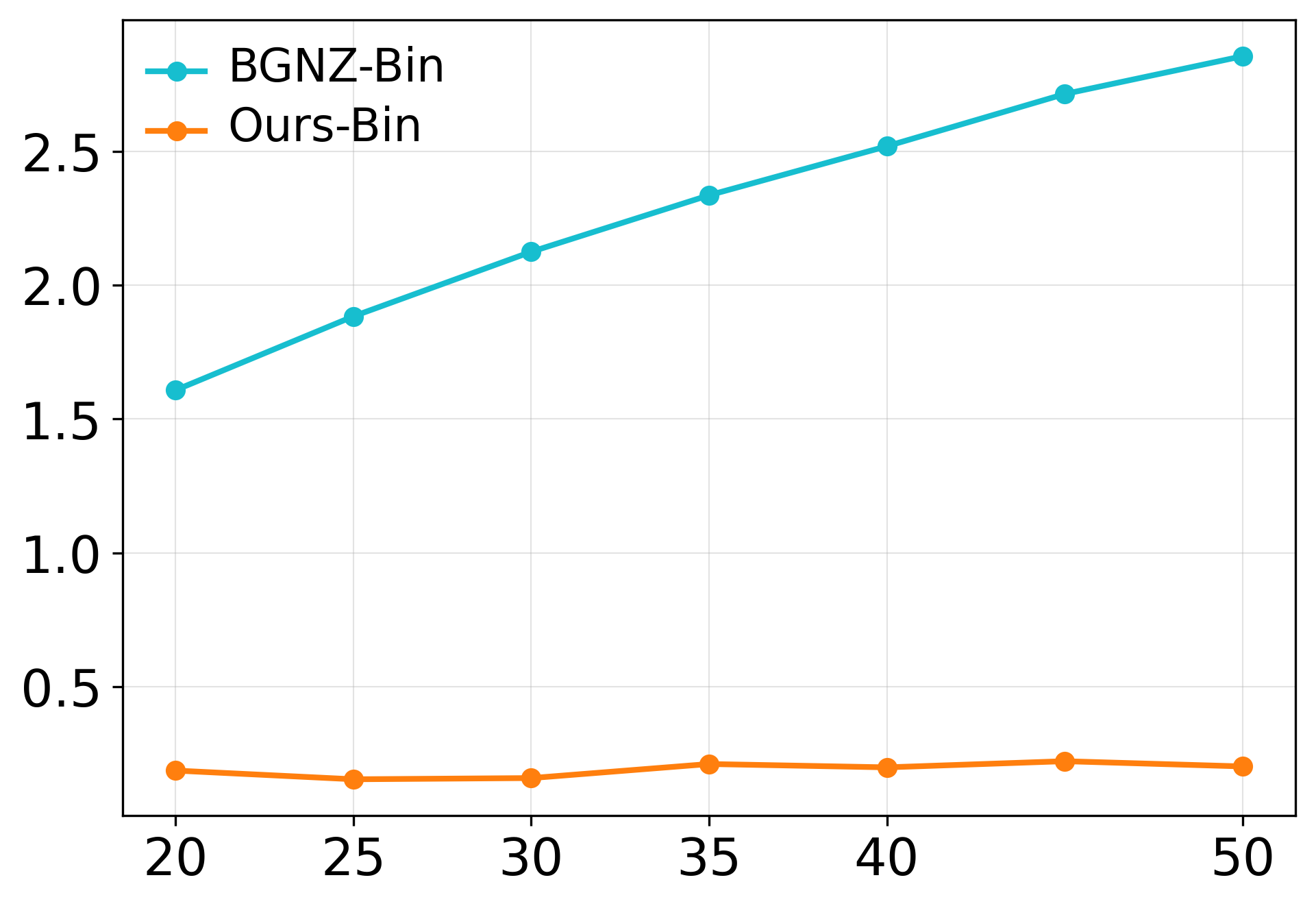}
\caption{Uniform artificial data with $n=200$. From left to right, $k=4,8,16$.}
\label{fig:horizon-demo-binary}
\end{subfigure}

\vspace{0.3em}

\begin{subfigure}[t]{\textwidth}
\centering
\includegraphics[width=0.27\textwidth]
{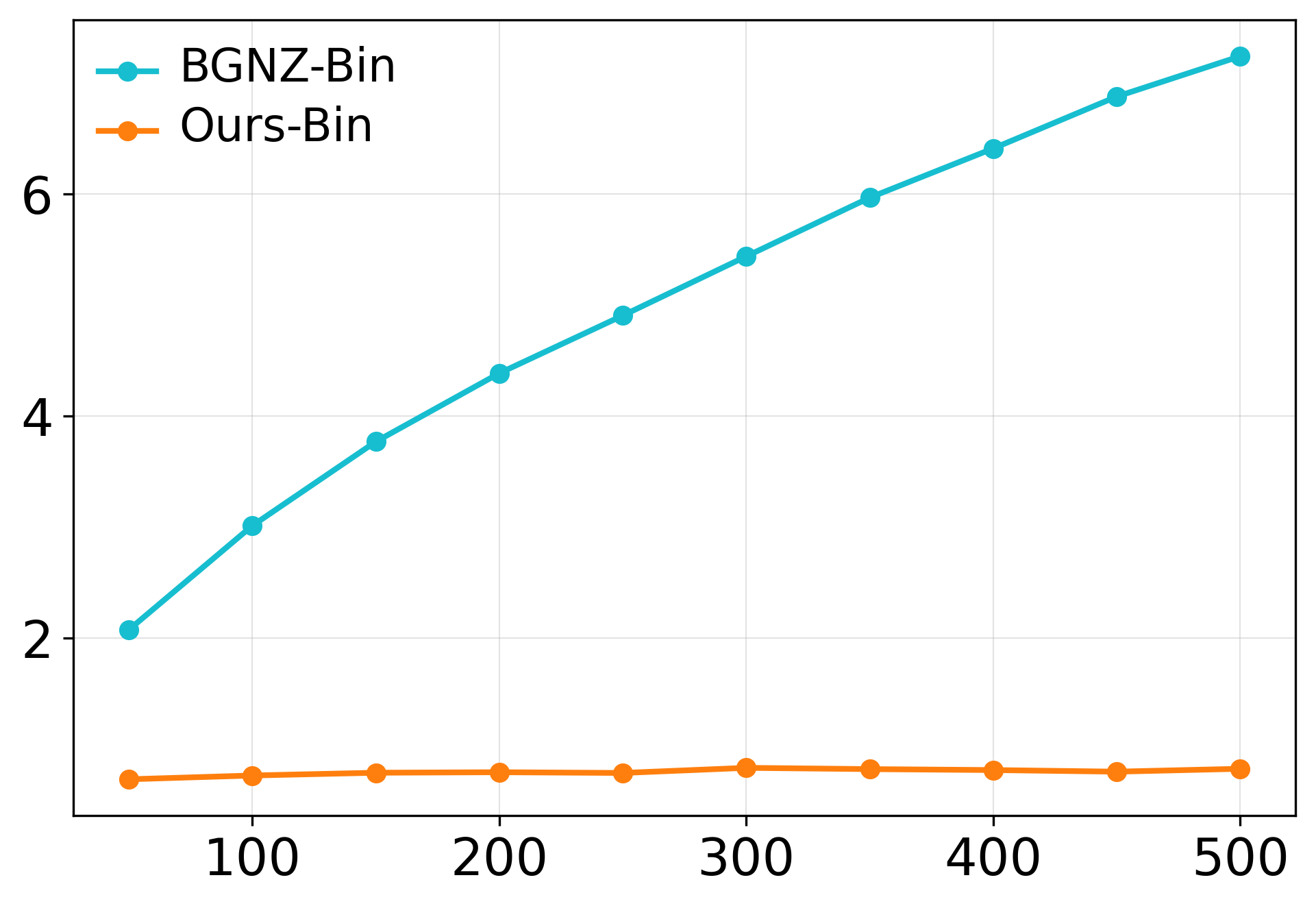}
\hfill
\includegraphics[width=0.27\textwidth]
{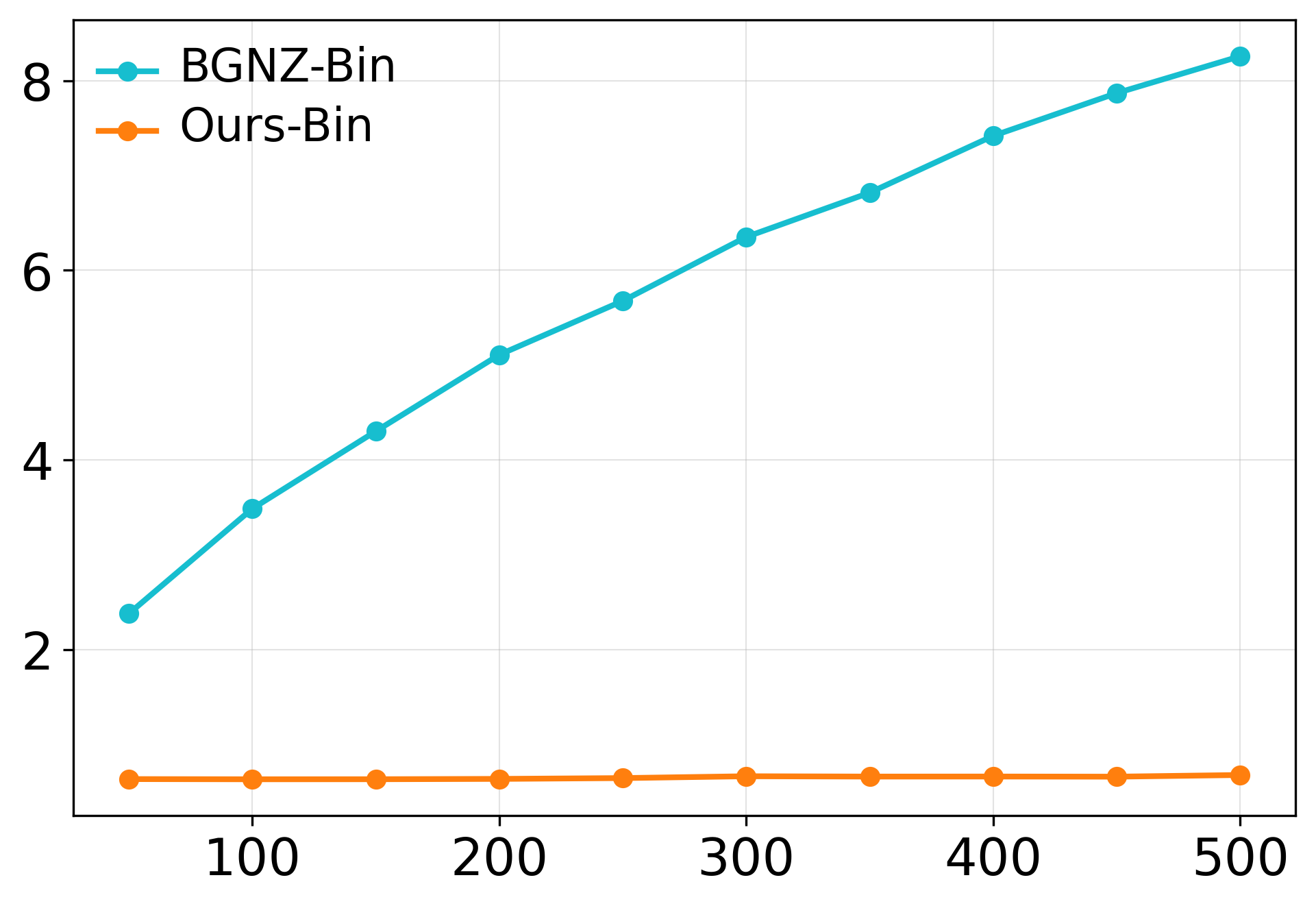}
\hfill
\includegraphics[width=0.27\textwidth]
{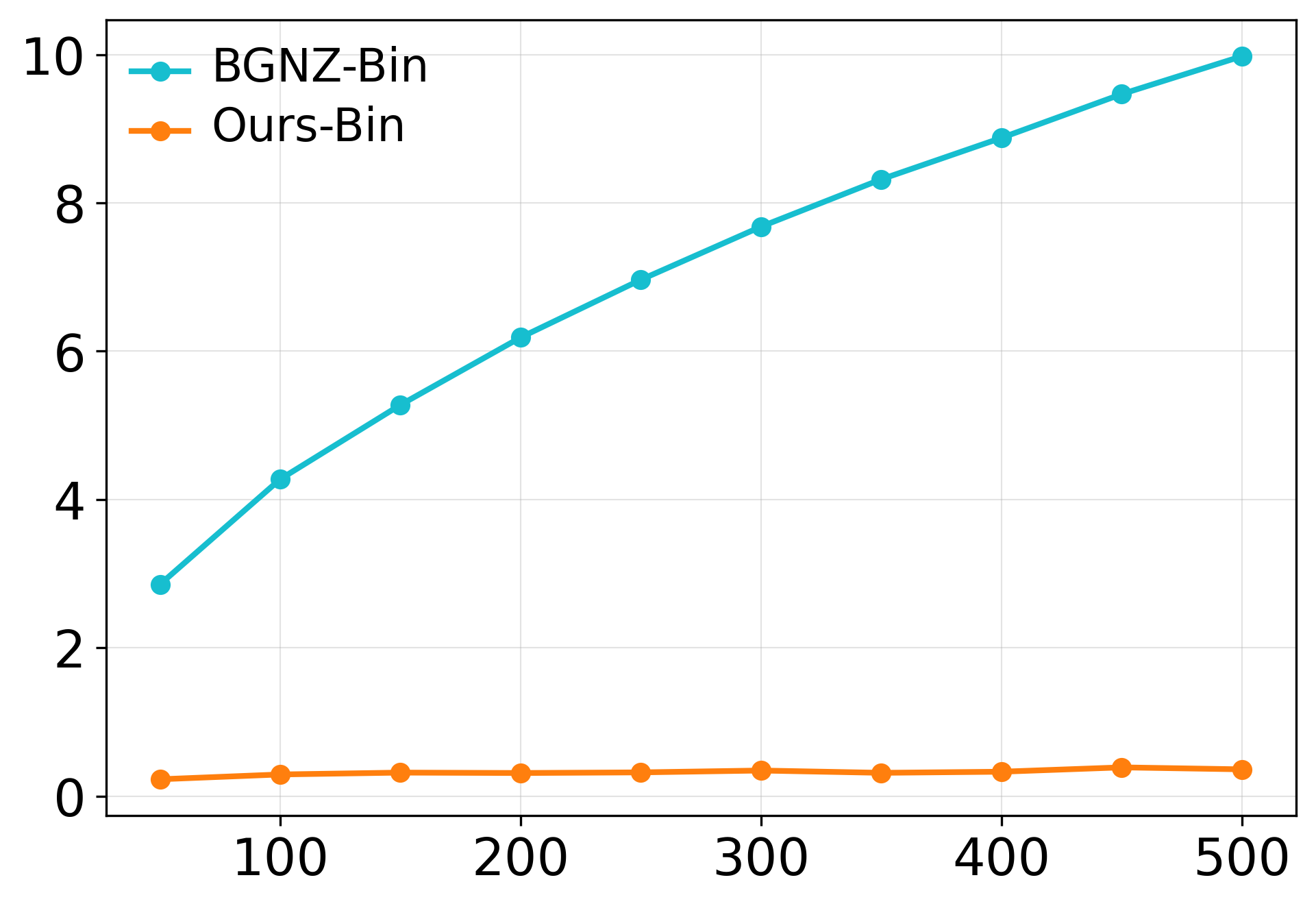}
\caption{London binary data with $n=200$. From left to right, $k=4,8,16$.}
\label{fig:horizon-london-binary}
\end{subfigure}

\vspace{0.3em}

\begin{subfigure}[t]{\textwidth}
\centering
\includegraphics[width=0.27\textwidth]
{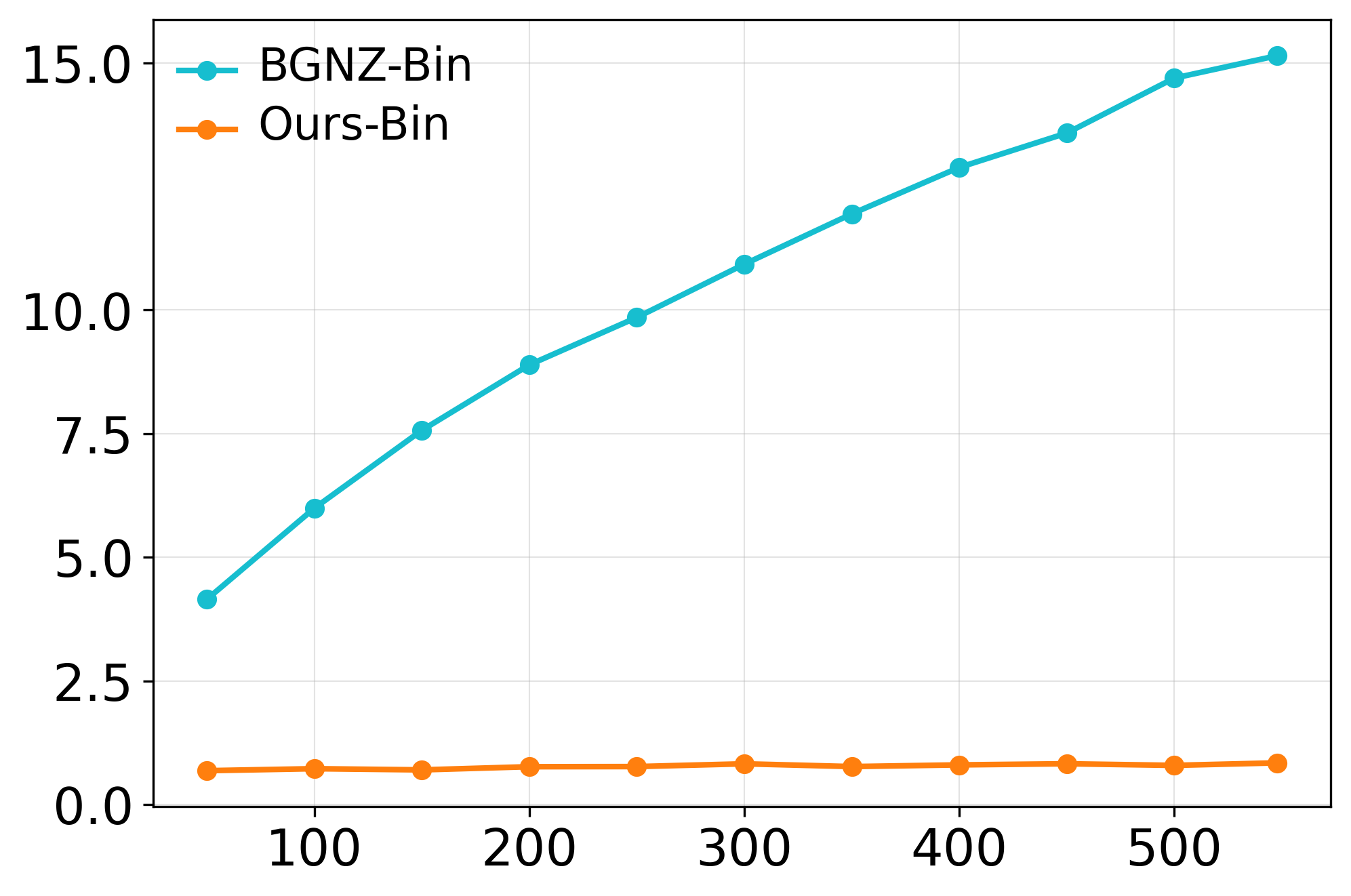}
\hfill
\includegraphics[width=0.27\textwidth]
{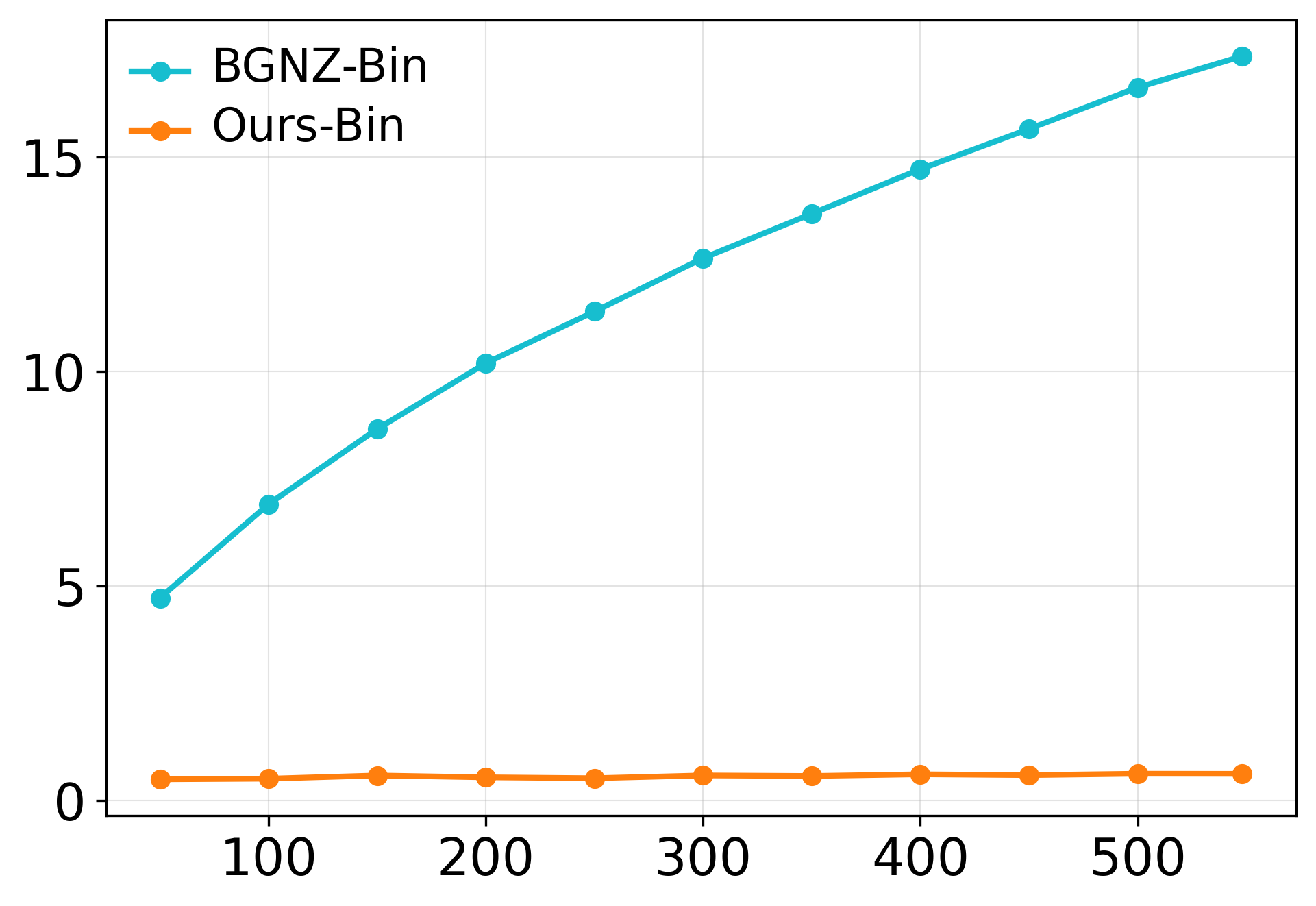}
\hfill
\includegraphics[width=0.27\textwidth]
{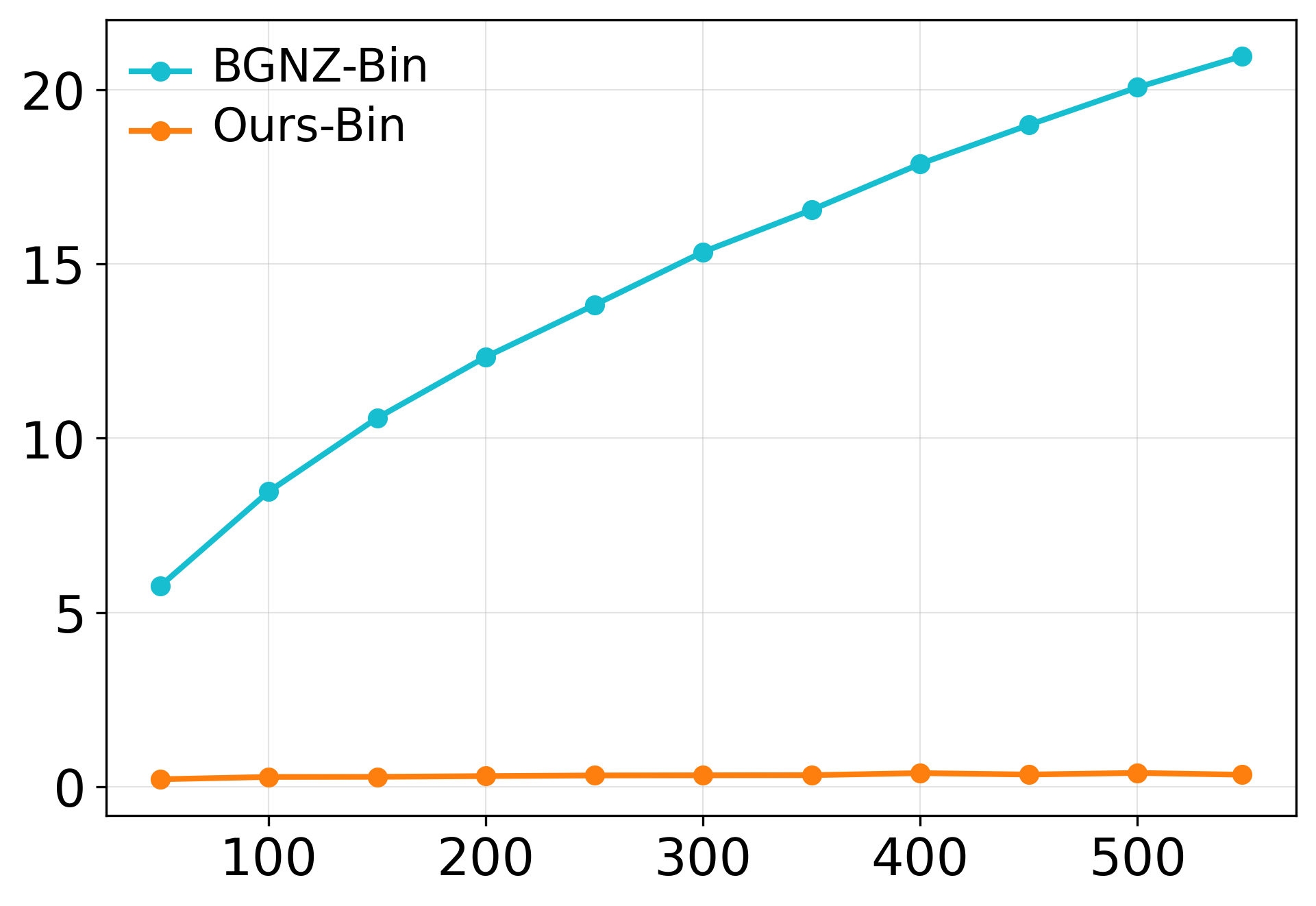}
\caption{ASSISTments with $n=100$. From left to right, $k=4,8,16$.}
\label{fig:horizon-assistments}
\end{subfigure}

\vspace{0.3em}

\begin{subfigure}[t]{\textwidth}
\centering
\includegraphics[width=0.32\textwidth]
{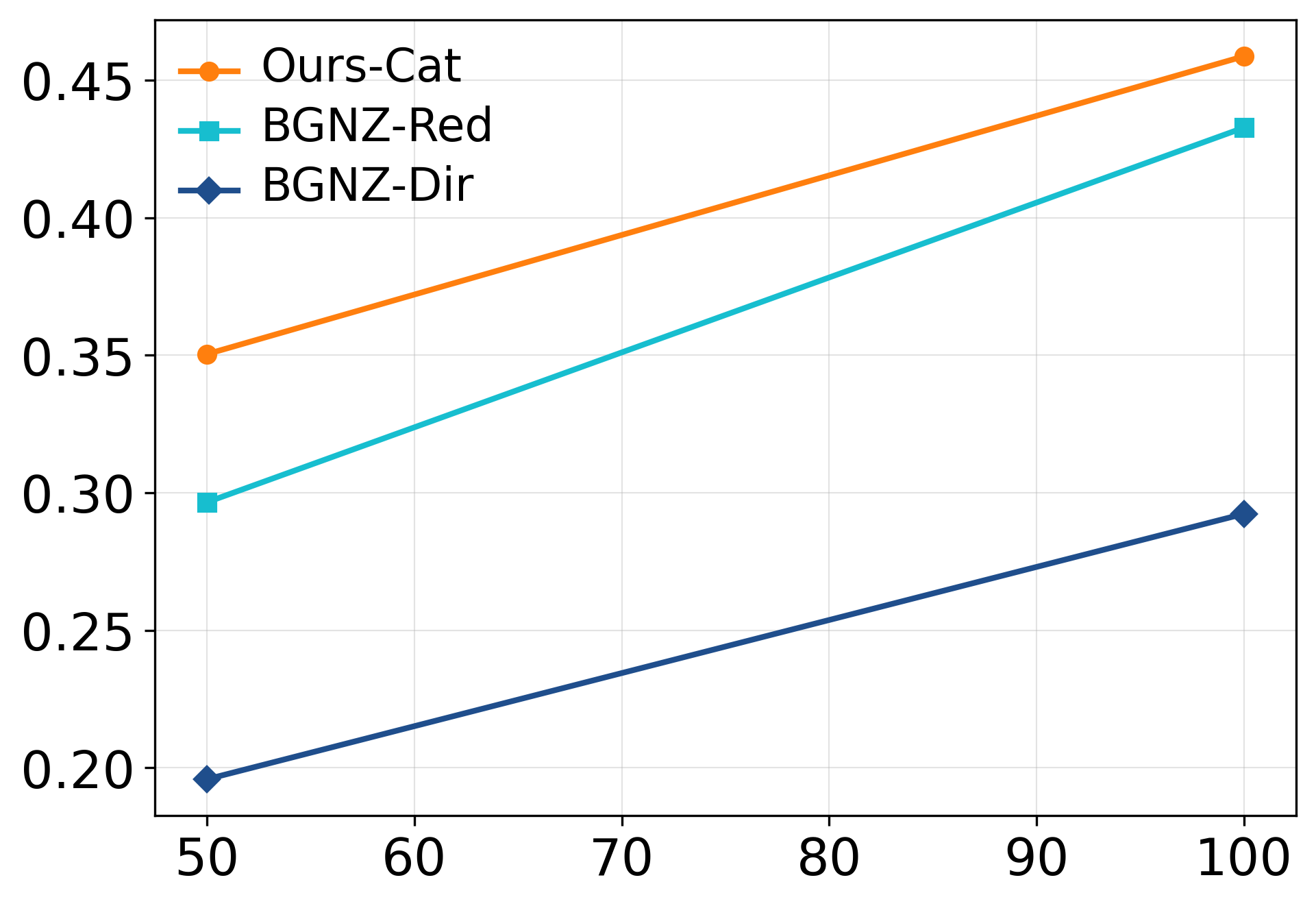}
\hfill
\includegraphics[width=0.32\textwidth]
{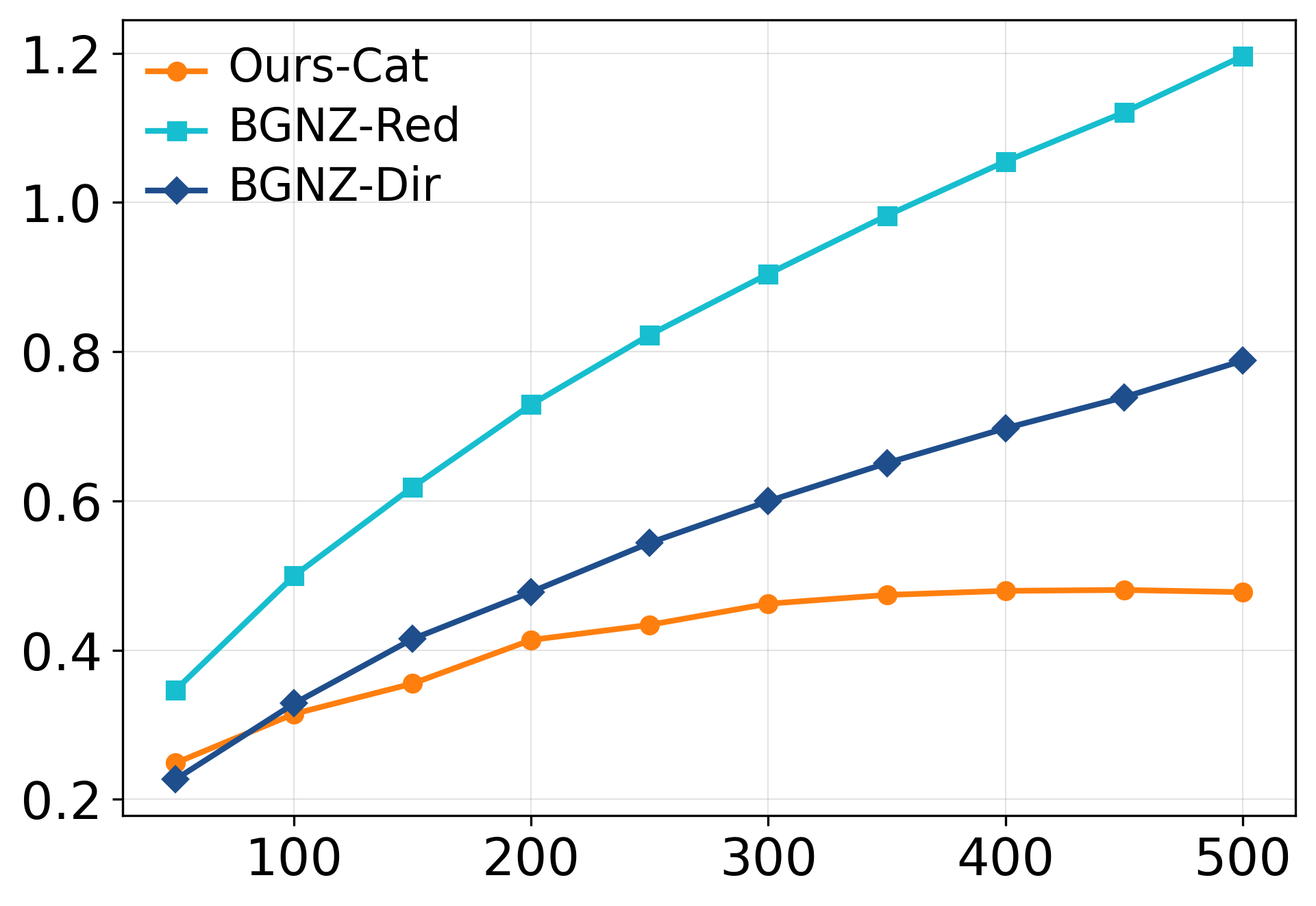}
\caption{Artificial categorical data with $|\Sigma|=4$ and $n=2000$. Left: $k=2$. Right: $k=4$.}
\label{fig:horizon-demo-categorical}
\end{subfigure}

\vspace{0.3em}

\begin{subfigure}[t]{\textwidth}
\centering
\includegraphics[width=0.27\textwidth]
{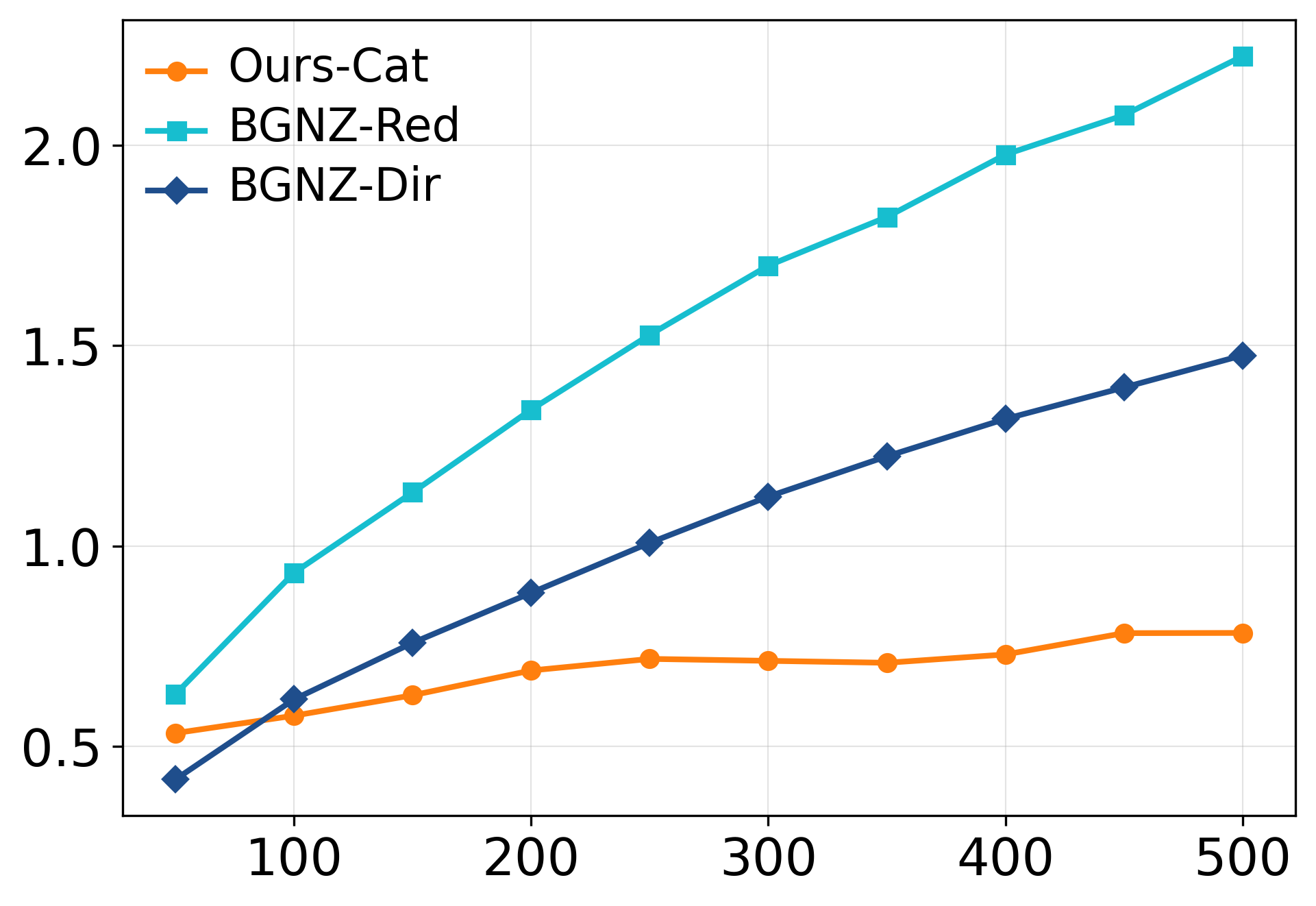}
\hfill
\includegraphics[width=0.27\textwidth]
{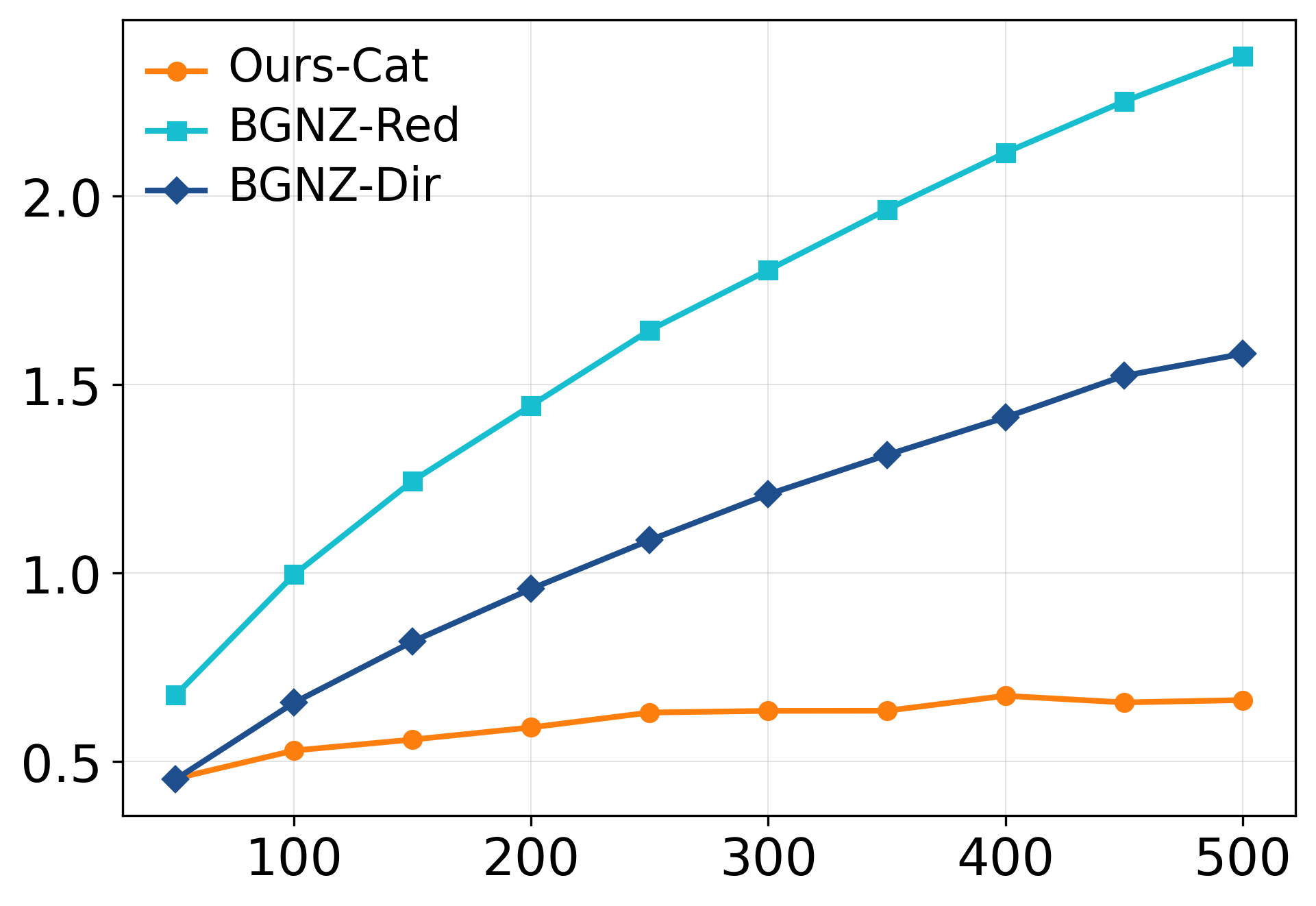}
\hfill
\includegraphics[width=0.27\textwidth]
{experiment-figures-v3/london_smartmeter_categorical/T_scaling/k=4_T=50-500_step=50_n=946/london_smartmeter_categorical_n946_k4_categorical_error_vs_T.png}
\caption{London categorical data with $|\Sigma|=4$ and $n=946$. From left to right, $k=2,3,4$.}
\label{fig:horizon-london-categorical}
\end{subfigure}
\caption{Normalized $\ell_\infty$ error versus horizon $T$ on binary and categorical datasets. The horizontal axis is the horizon $T$. The vertical axis is $\frac{1}{R}\sum_{r=1}^R\max_{k\le t\le T}E_{r,\infty}^t(k)$.}
\label{fig:app-horizon}
\label{fig:app-horizon-binary}
\label{fig:app-horizon-categorical}
\end{figure*}

\paragraph{Dependence on the time horizon $T$.}
\Cref{fig:horizon-demo-binary,fig:horizon-london-binary,fig:horizon-assistments}
compare the $\ell_\infty$ error for $\ell = k$ of \oursbin and \bgnzbin across horizons.
\Cref{fig:horizon-demo-categorical,fig:horizon-london-categorical}
show the corresponding comparison of \ourscat, \bgnzred, and \bgnzdir. 
Each plot shows the mean across trials of the maximum error over release times for patterns of length $k$ for a specific $n$ and $k$. In both settings the error of our algorithm increases only slowly with $T$ and flattening off as $T$ becomes larger, while to error \bgnzbin, \bgnzred, and \bgnzdir increase much faster. Thus, the larger $T$, the better our mechanisms perform. The reason is that our $\ell_{\infty}$ error is always bounded by 1, which leads to an asymptotic error growth of about $\min\{n,k\sqrt{T}\}$.
In contrast, \bgnzbin, \bgnzred, and \bgnzdir add padding which grows $\sqrt{T}$ and, thus, their $\ell_{\infty}$ error also grows with $\sqrt{T}$, leading to a total error growth roughly linear in $T$.

\begin{figure*}[!htbp]
\centering
\begin{subfigure}[t]{\textwidth}
\centering
\includegraphics[width=0.32\textwidth]
{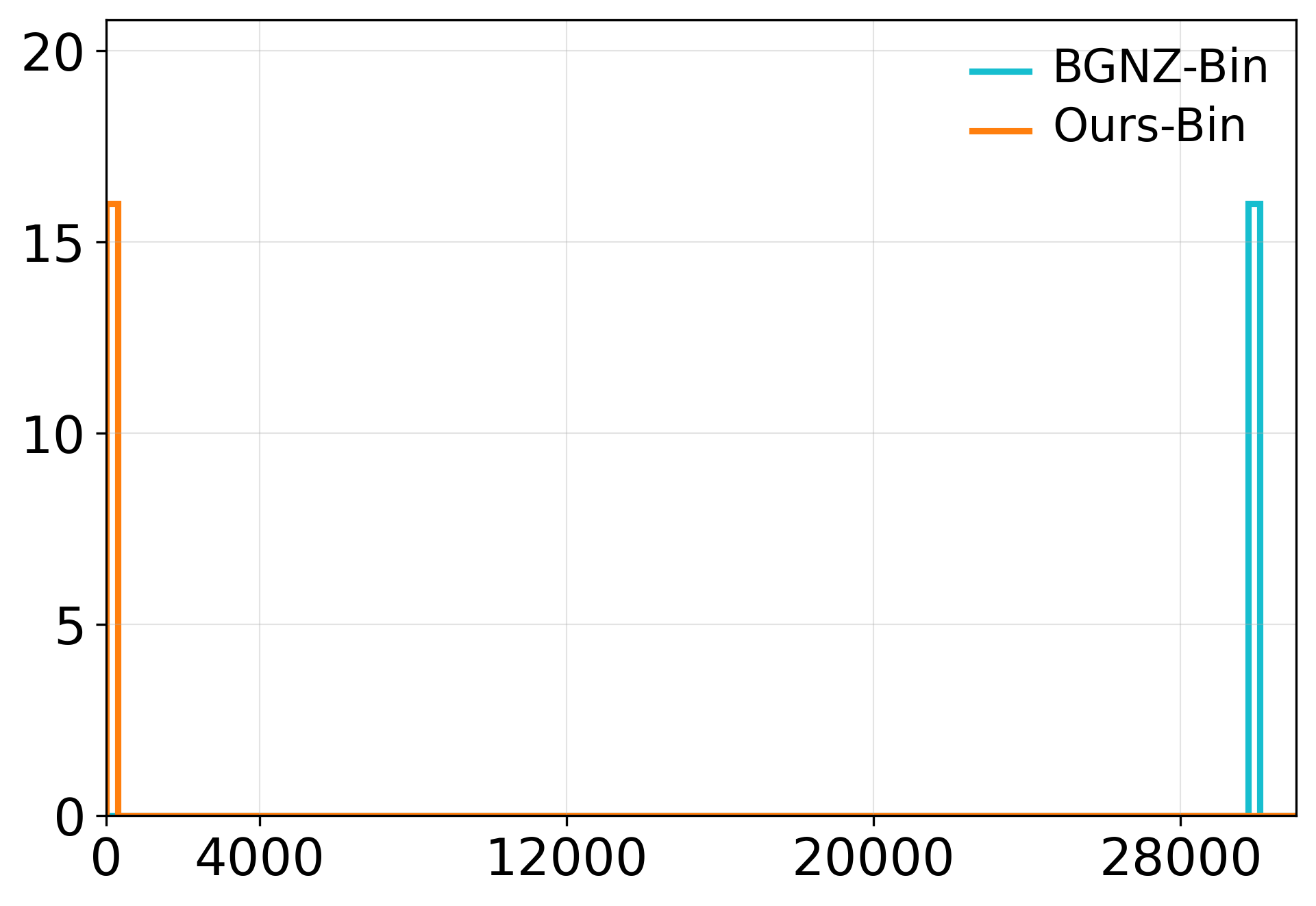}
\hfill
\includegraphics[width=0.32\textwidth]
{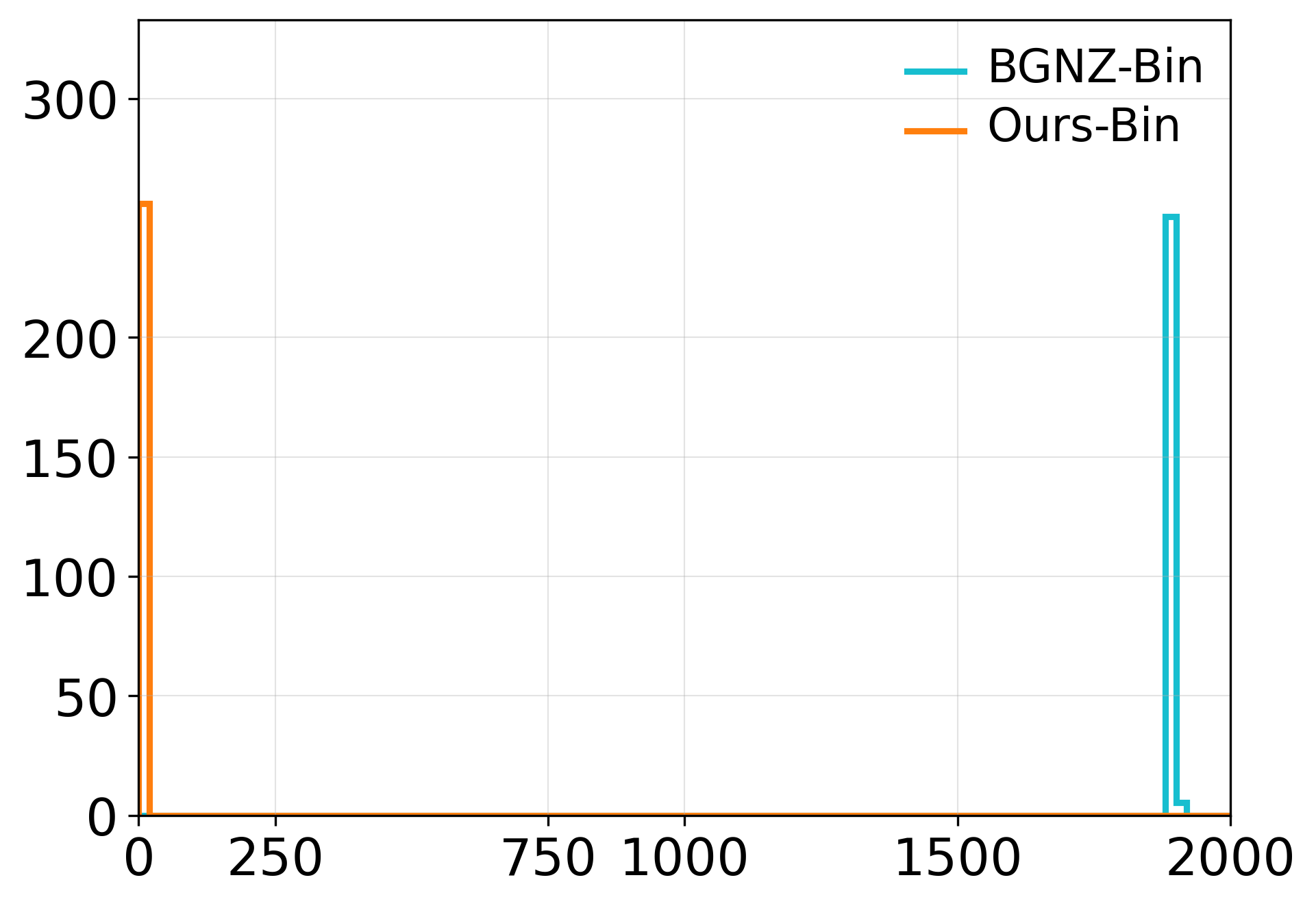}
\hfill
\includegraphics[width=0.32\textwidth]
{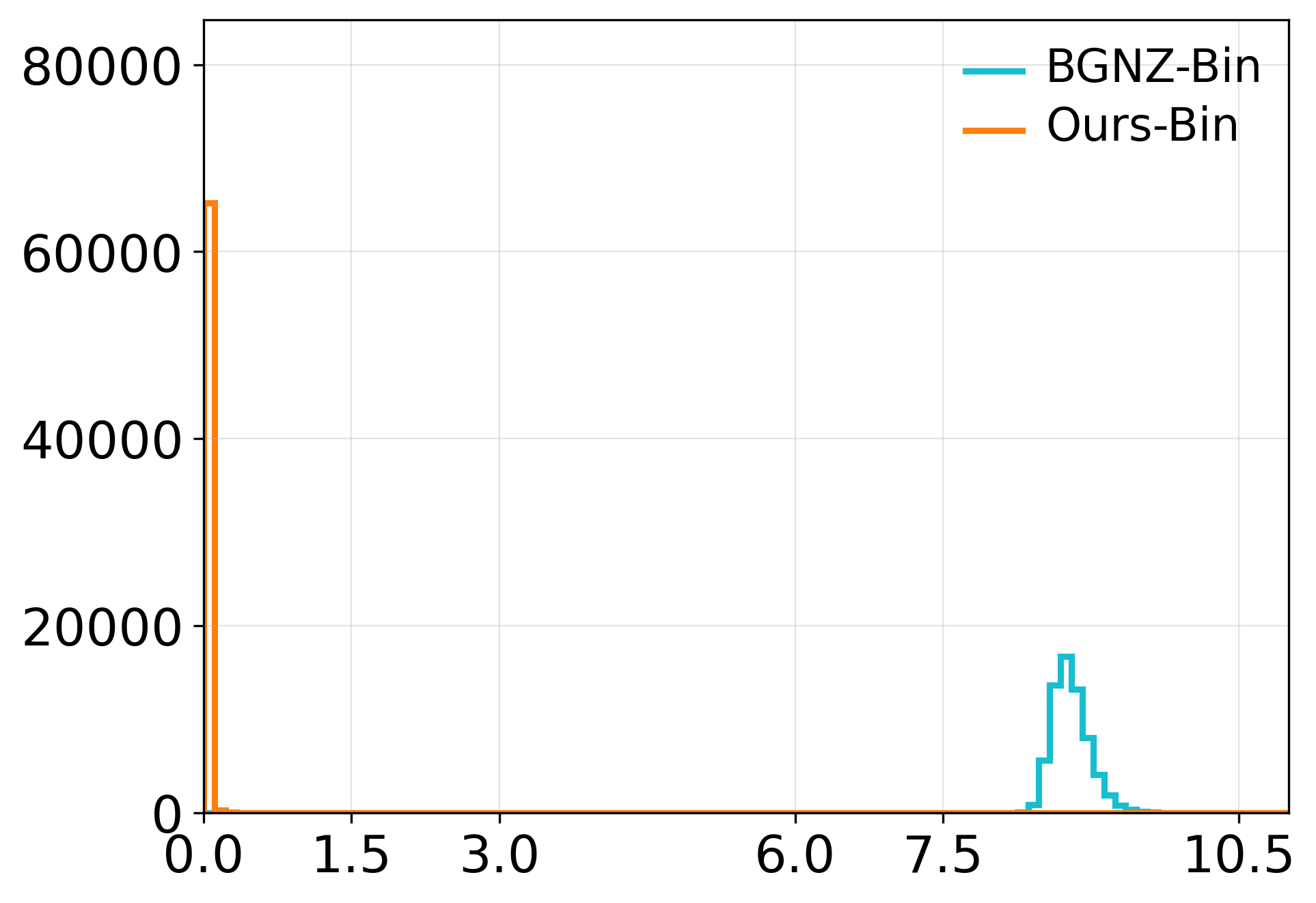}
\caption{Uniform artificial data: $n=200$, $T=500$, $k=16$. From left to right, $\ell=4,8,16$.}
\label{fig:dist-demo-main}
\end{subfigure}
\vspace{0.6em}
\begin{subfigure}[t]{\textwidth}
\centering
\includegraphics[width=0.32\textwidth]
{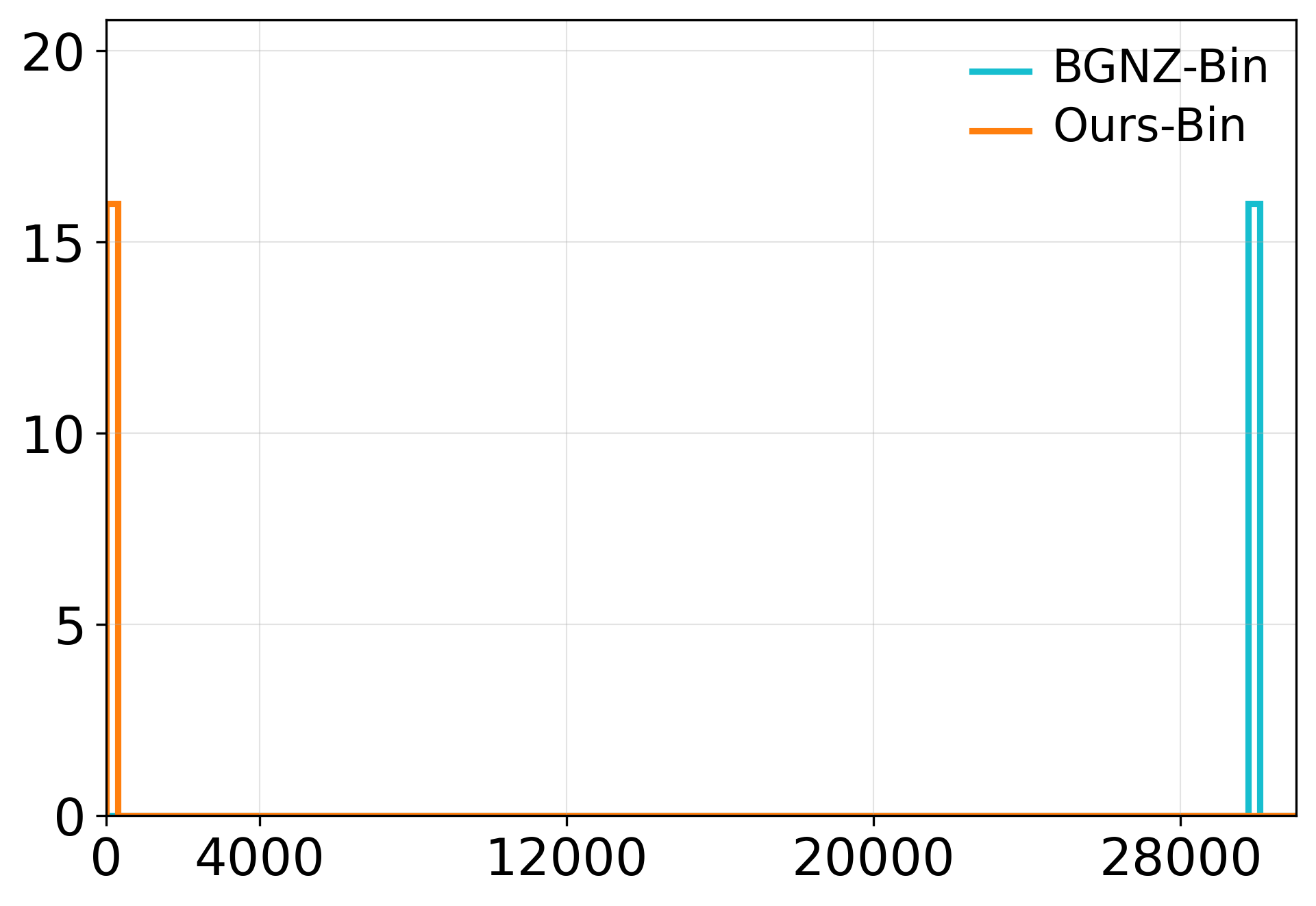}
\hfill
\includegraphics[width=0.32\textwidth]
{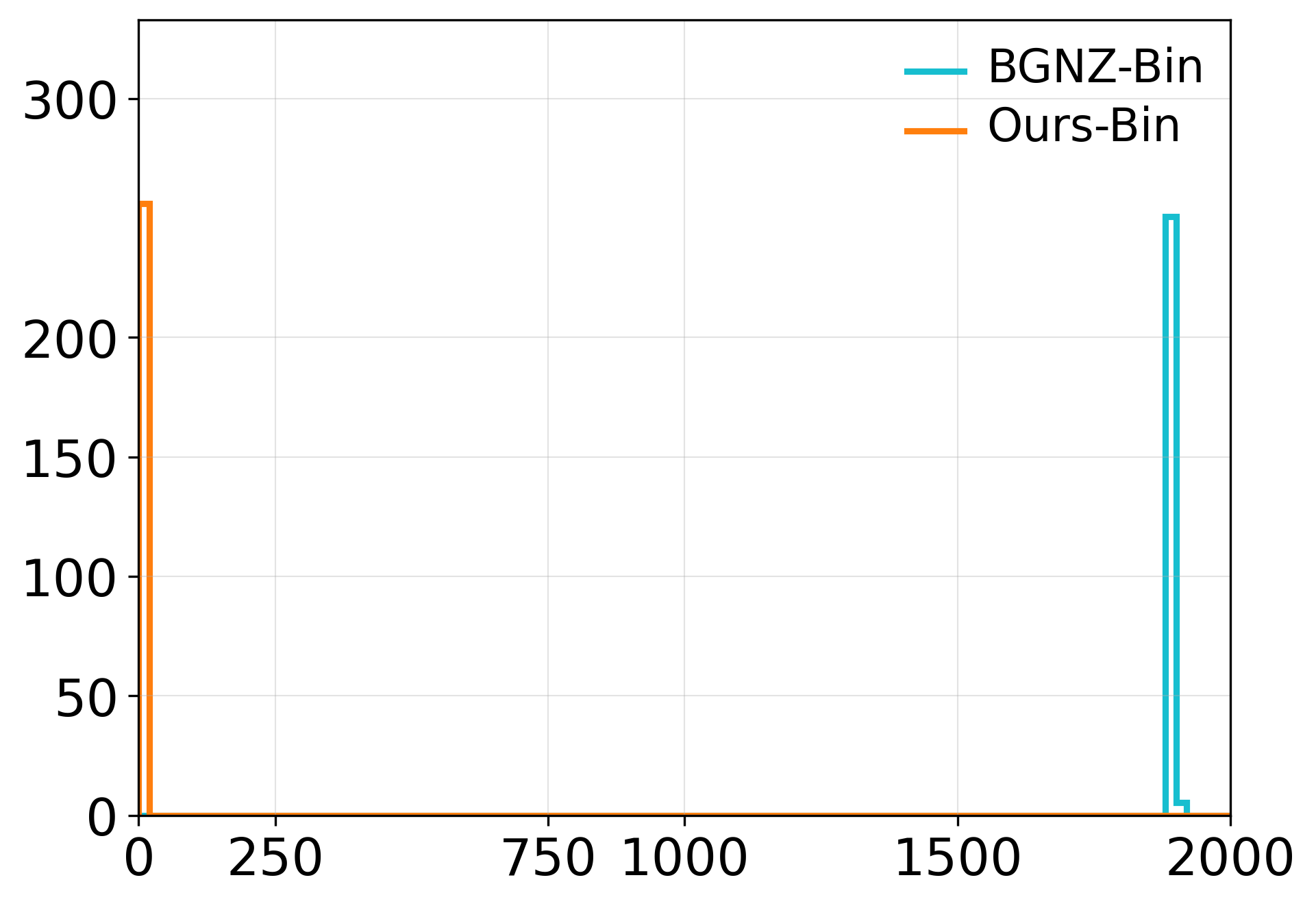}
\hfill
\includegraphics[width=0.32\textwidth]
{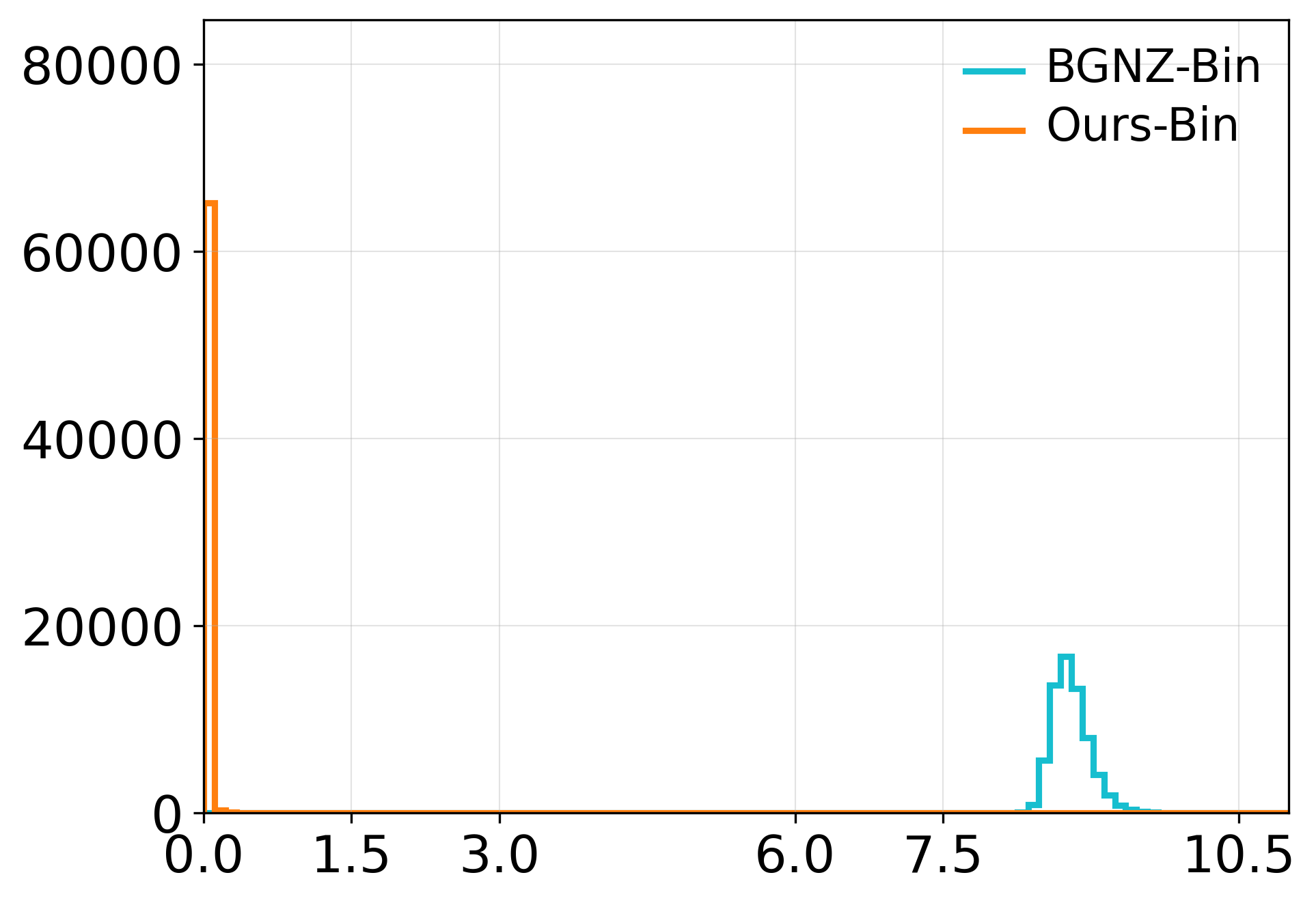}
\caption{London binary data: $n=200$, $T=500$, $k=16$. From left to right, $\ell=4,8,16$.}
\label{fig:dist-london-bin-main}
\end{subfigure}
\vspace{0.6em}
\begin{subfigure}[t]{\textwidth}
\centering
\includegraphics[width=0.32\textwidth]
{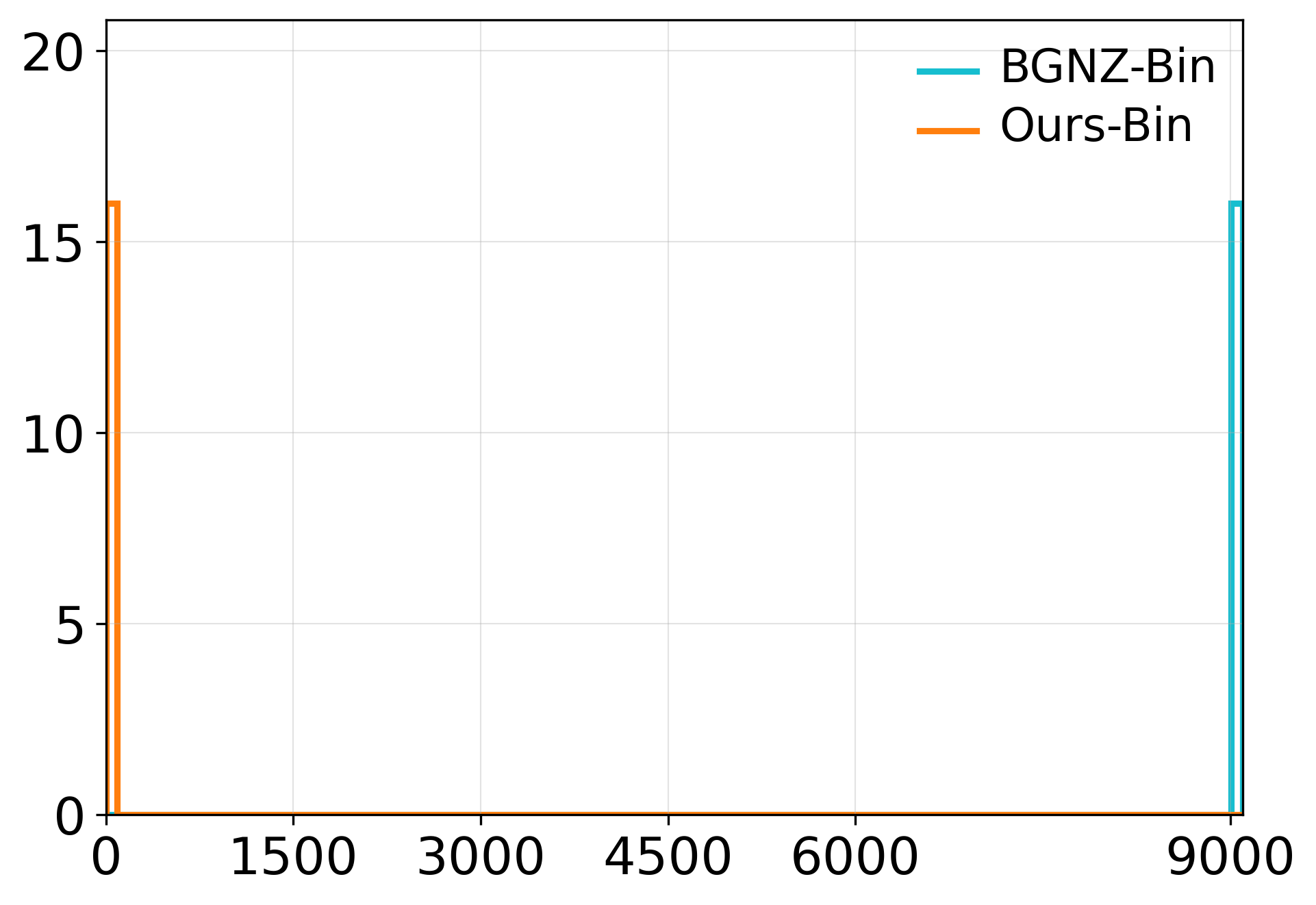}
\hfill
\includegraphics[width=0.32\textwidth]
{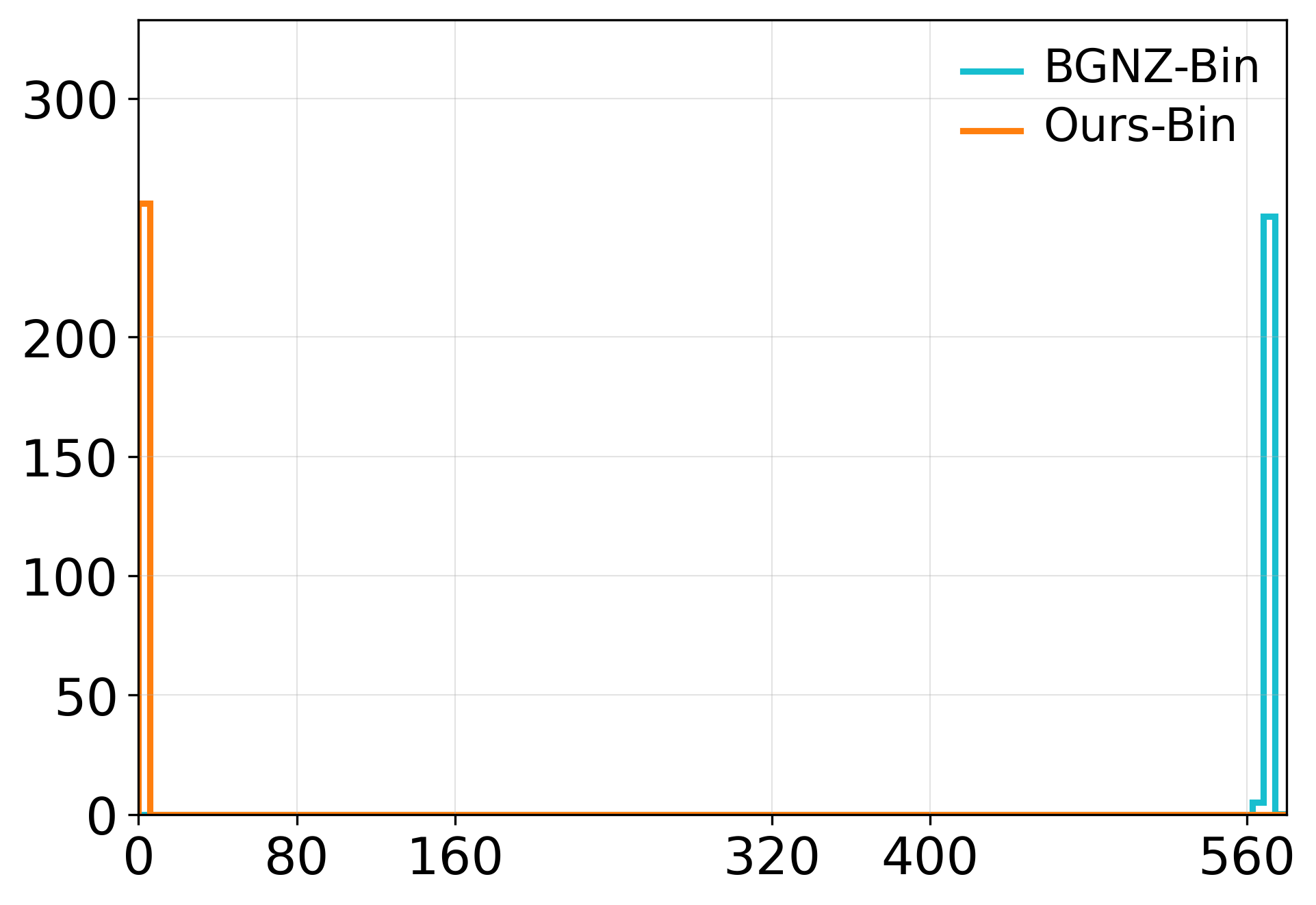}
\hfill
\includegraphics[width=0.32\textwidth]
{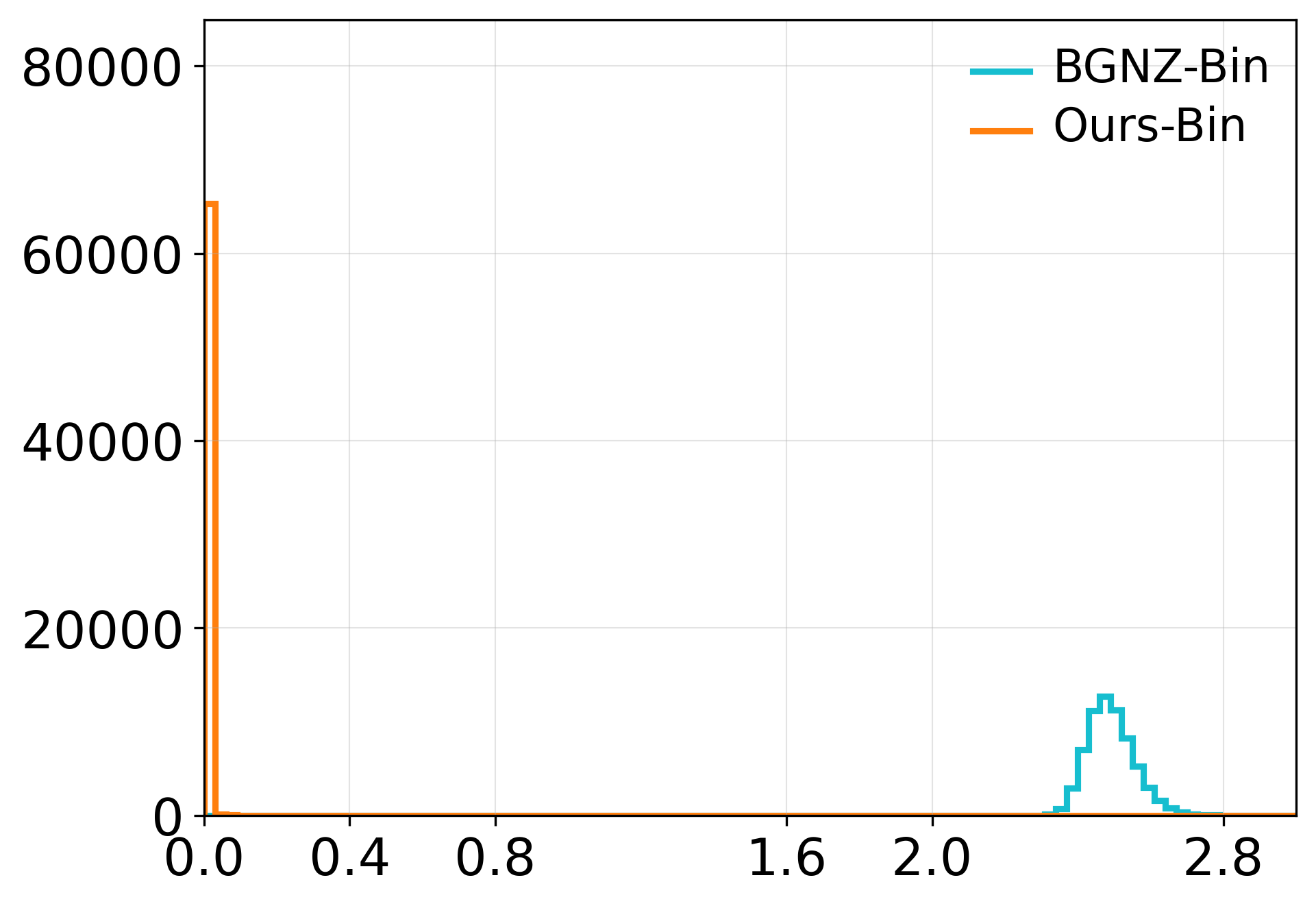}
\caption{SEC: $n=200$, $T=50$, $k=16$. From left to right, $\ell=4,8,16$.}
\label{fig:app-sec-k16-t50-distributions}
\end{subfigure}
\vspace{0.6em}
\begin{subfigure}[t]{\textwidth}
\centering
\includegraphics[width=0.32\textwidth]
{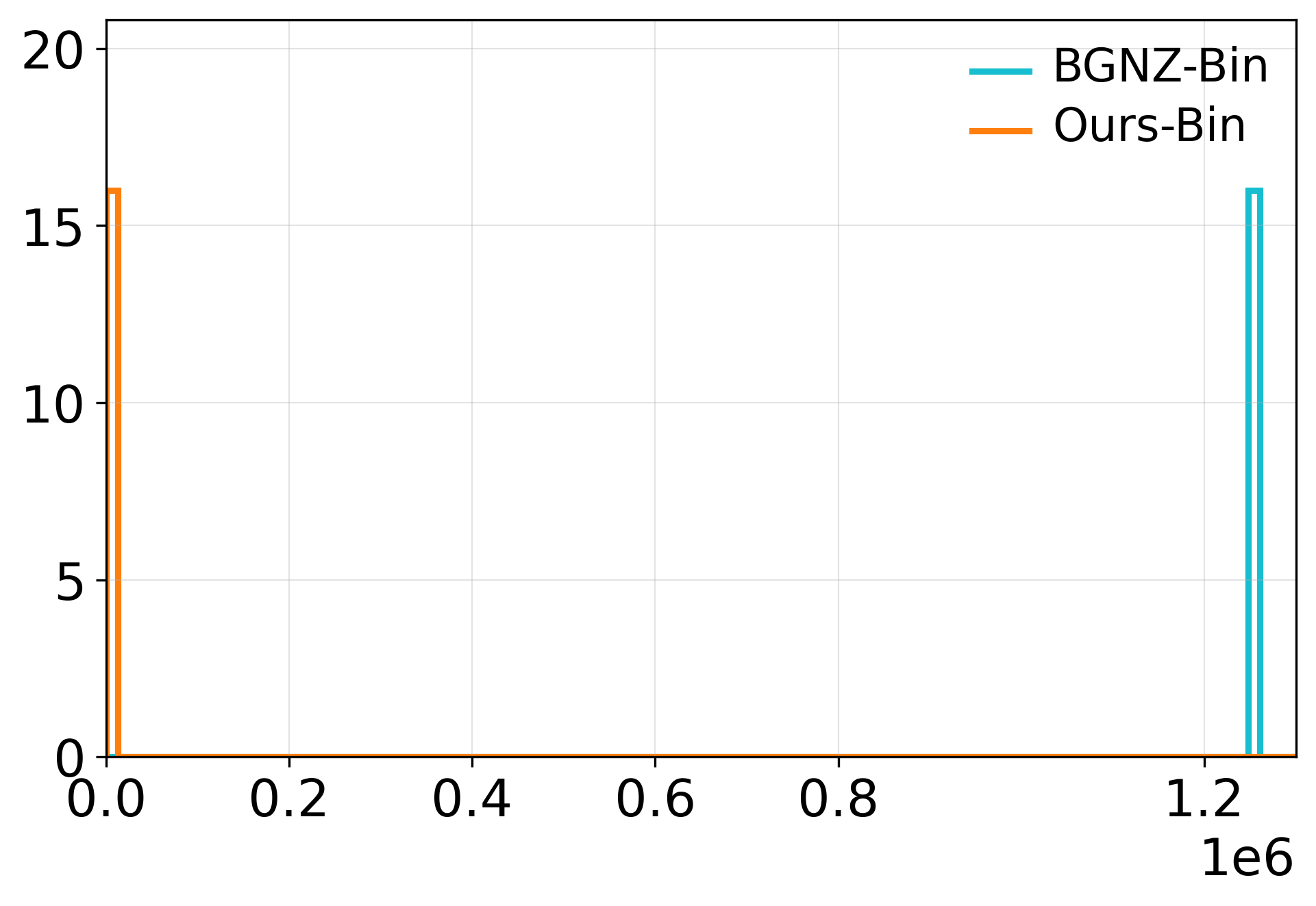}
\hfill
\includegraphics[width=0.32\textwidth]
{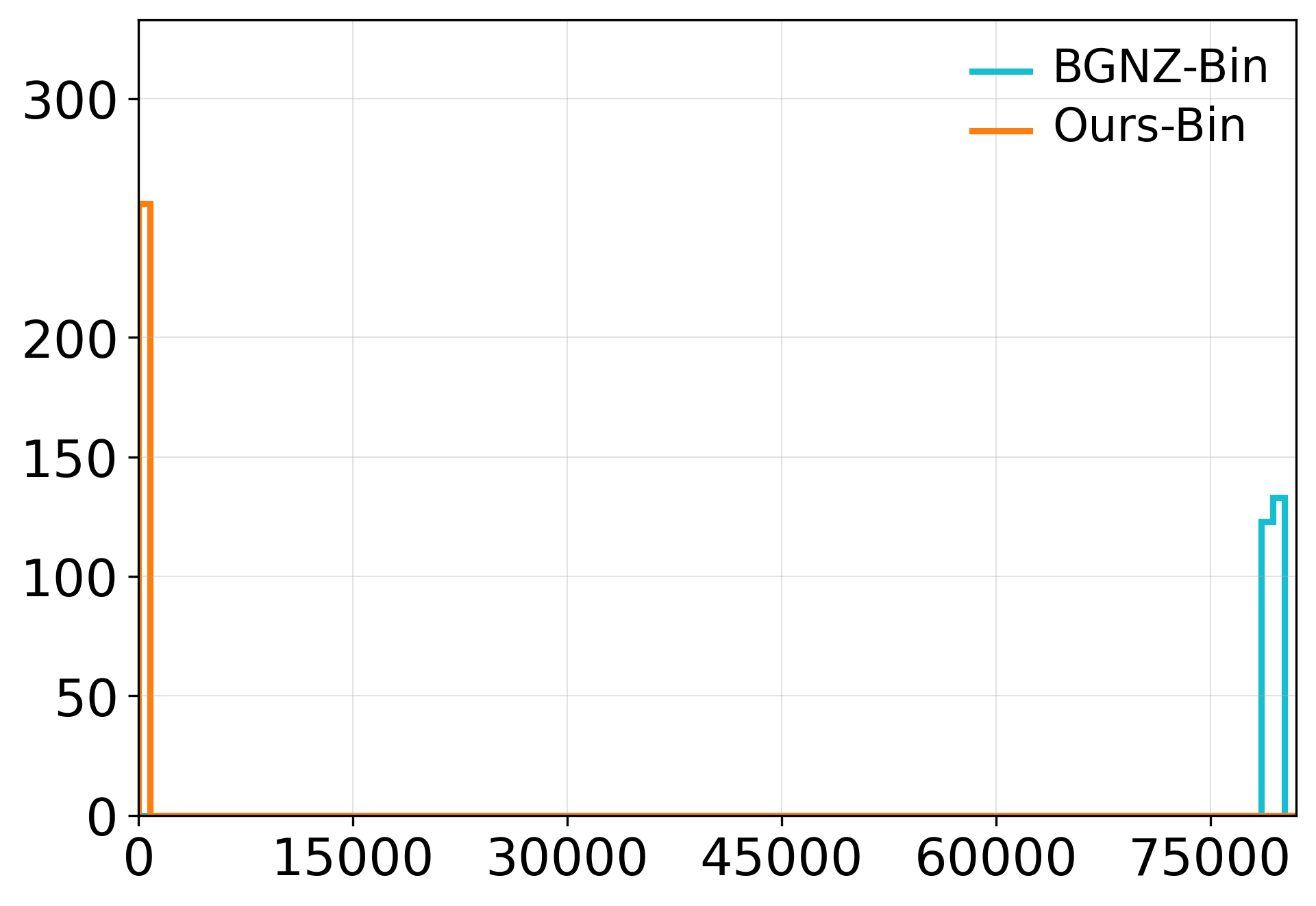}
\hfill
\includegraphics[width=0.32\textwidth]
{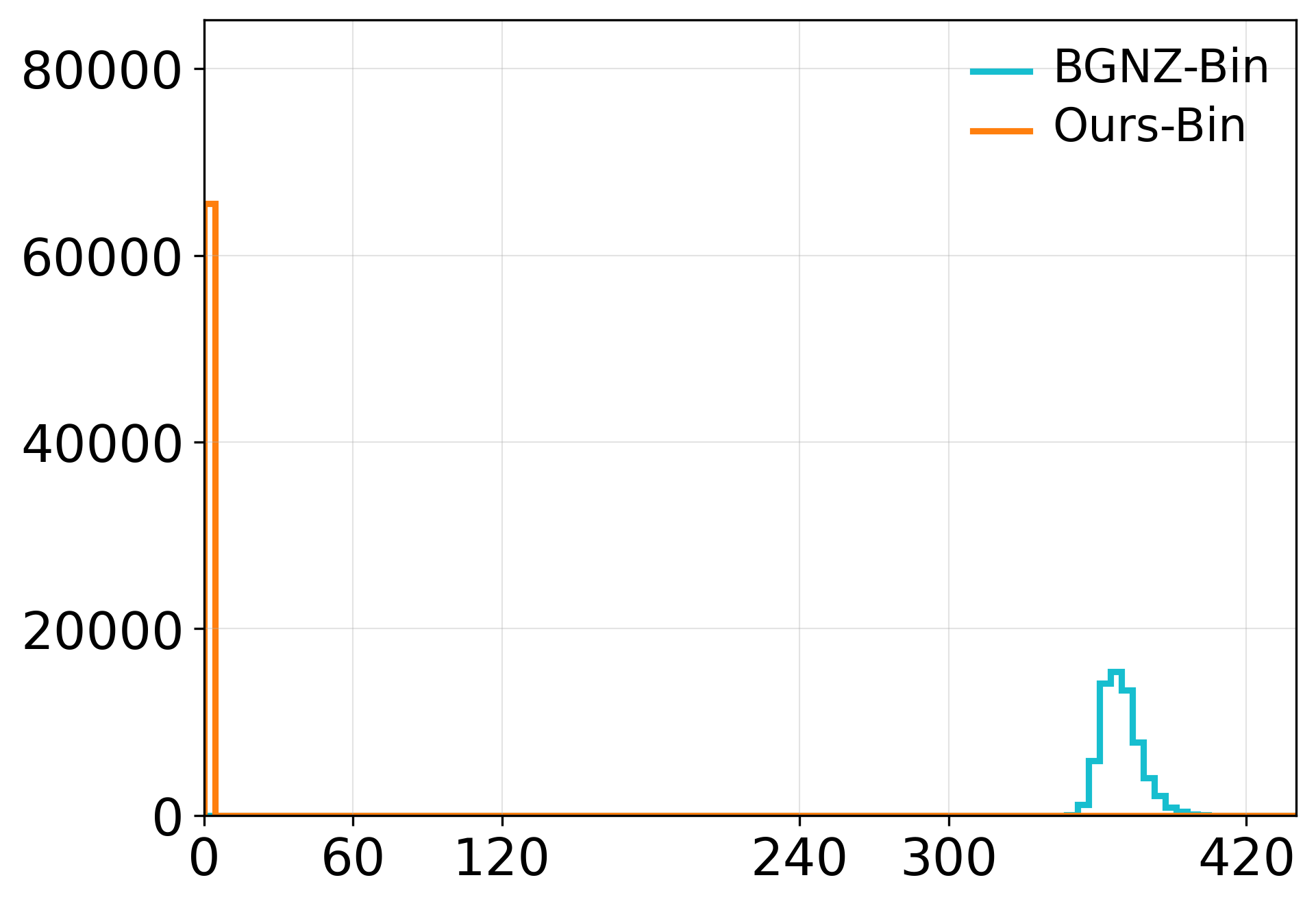}
\caption{SEC: $n=5$, $T=548$, $k=16$. From left to right, $\ell=4,8,16$.}
\label{fig:app-sec-k16-t548-distributions}
\end{subfigure}
\caption{Error distributions for binary configurations with $k=16$. The horizontal axis gives intervals of $\max_{k\le t\le T}|e_{r,s}^t|/n$. The vertical axis is the mean number of patterns in each interval across trials.}
\label{fig:app-dist-k16}
\end{figure*}

\begin{figure*}[!htbp]
\centering
\begin{subfigure}[t]{\textwidth}
\centering
\includegraphics[width=0.32\textwidth]
{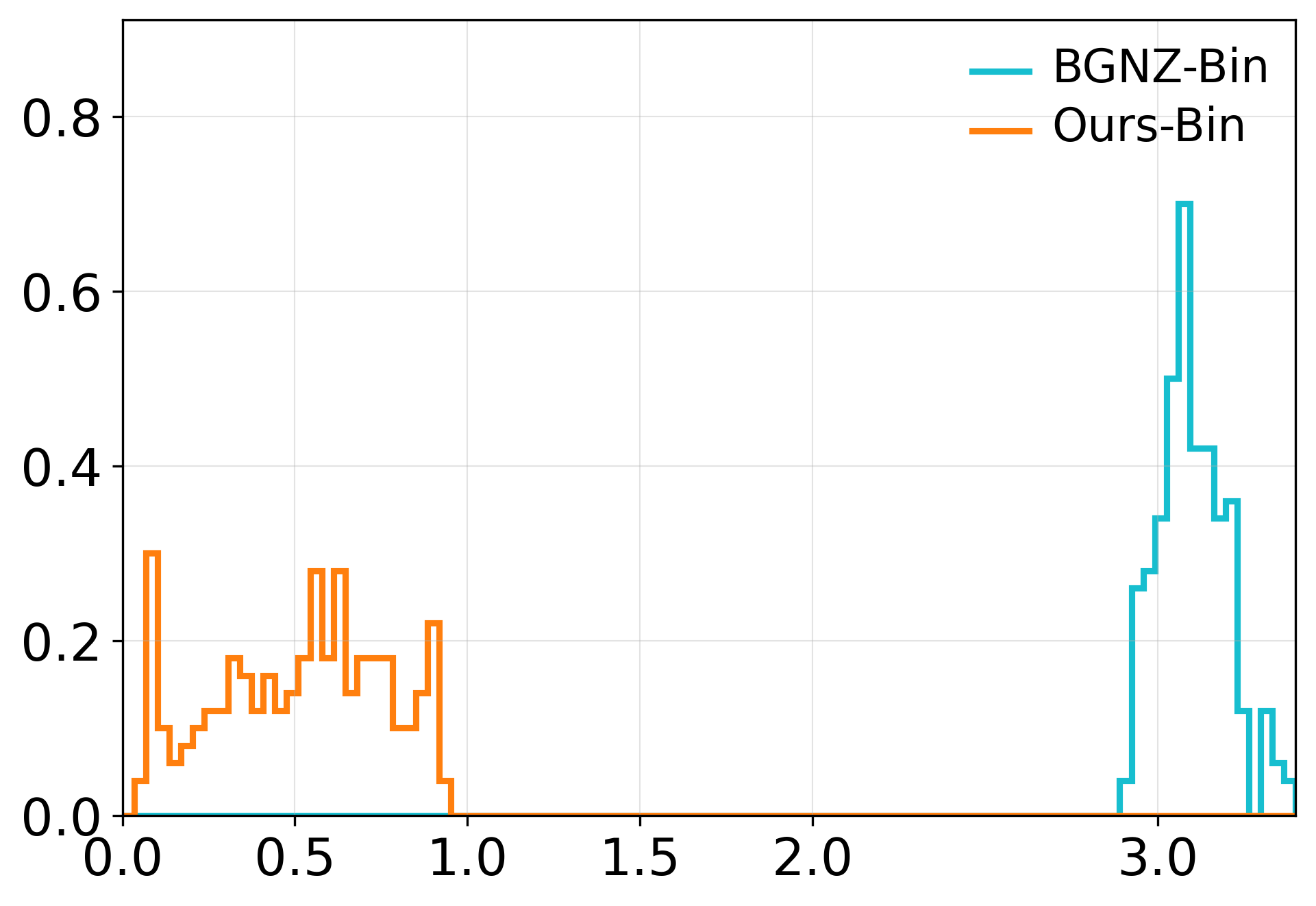}
\hfill
\includegraphics[width=0.32\textwidth]
{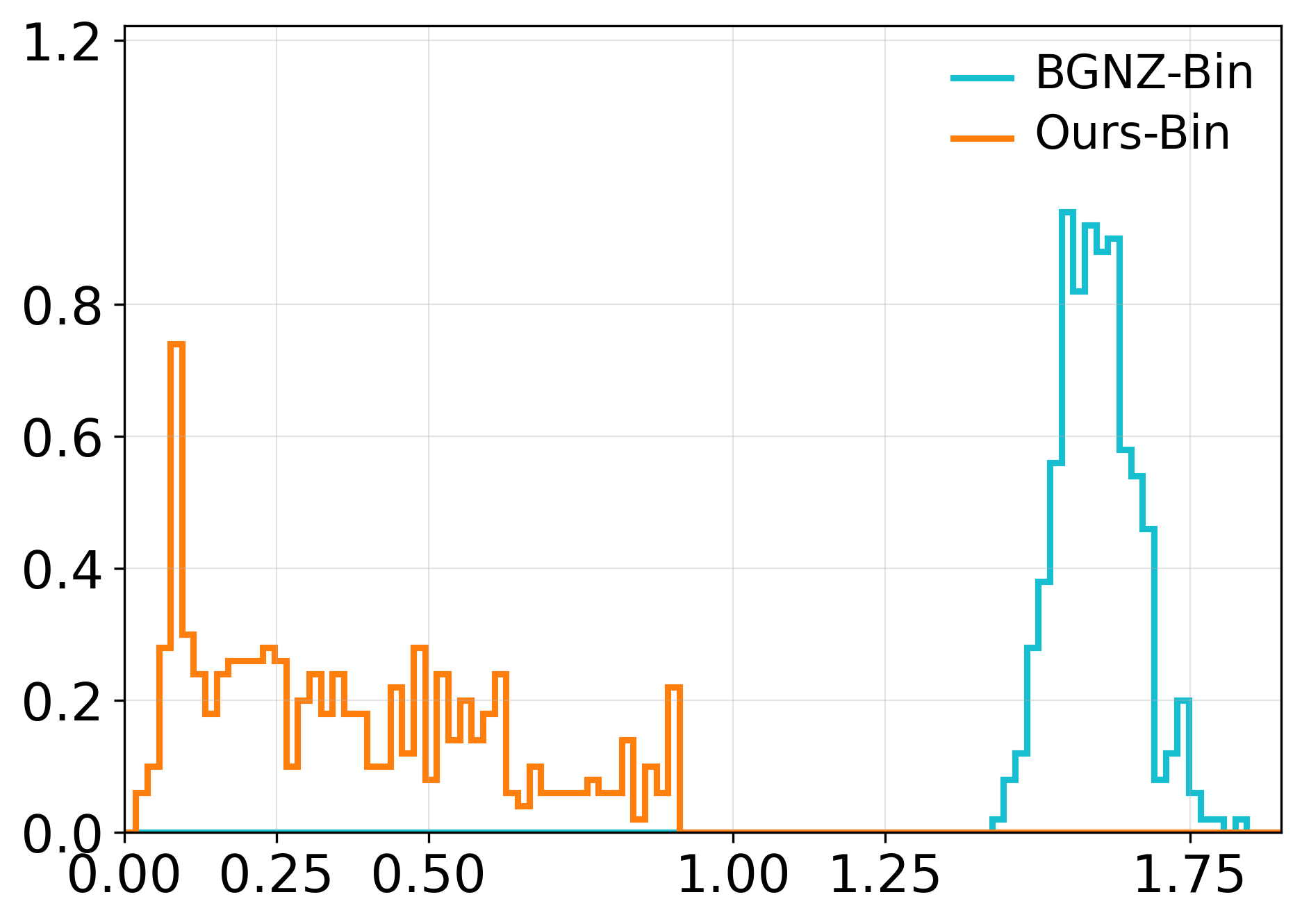}
\hfill
\includegraphics[width=0.32\textwidth]
{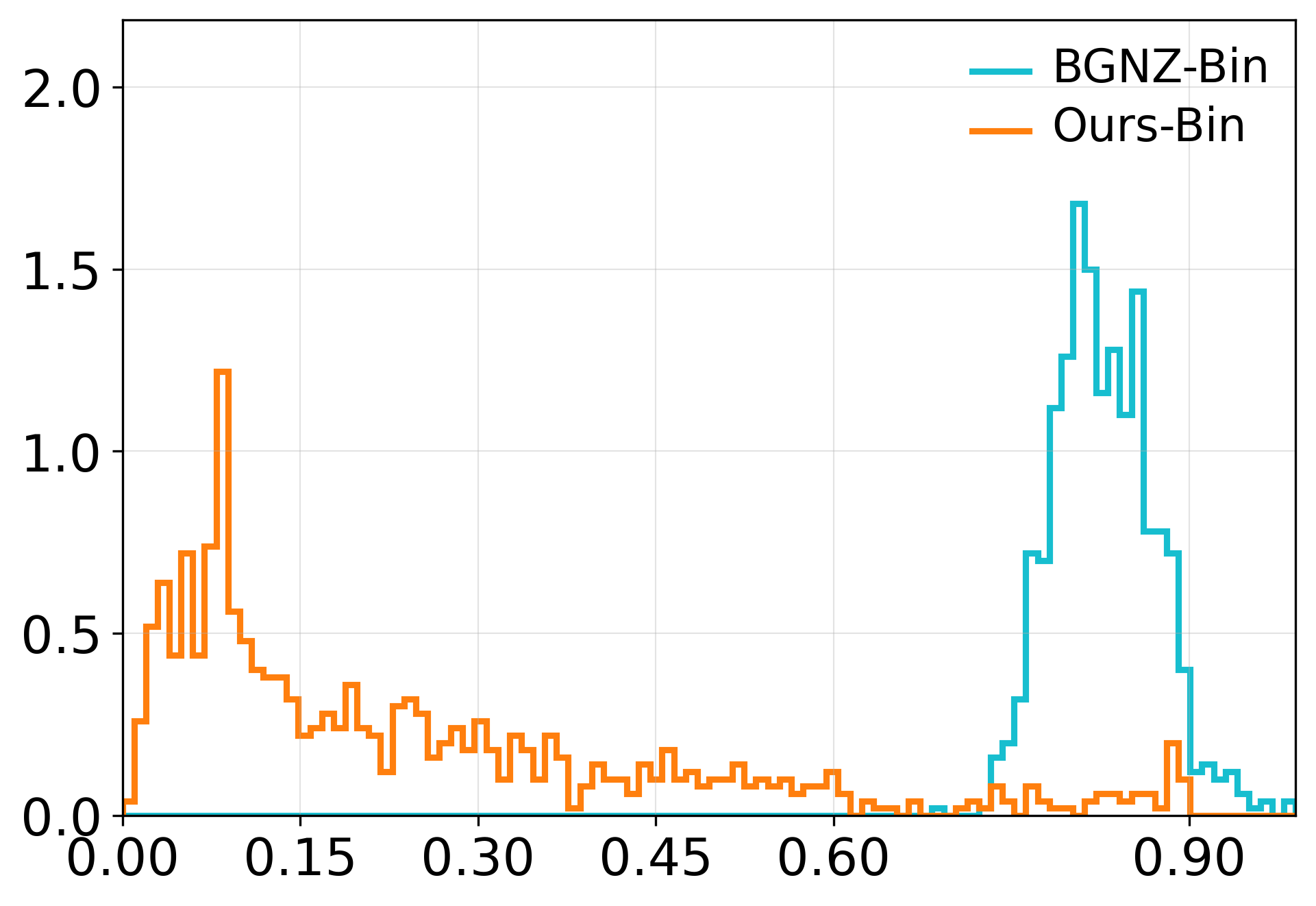}
\caption{SIPP: $n=200$, $T=12$, $k=4$. From left to right, $\ell=2,3,4$.}
\label{fig:dist-sipp-main}
\end{subfigure}
\vspace{0.6em}
\begin{subfigure}[t]{\textwidth}
\centering
\includegraphics[width=0.32\textwidth]
{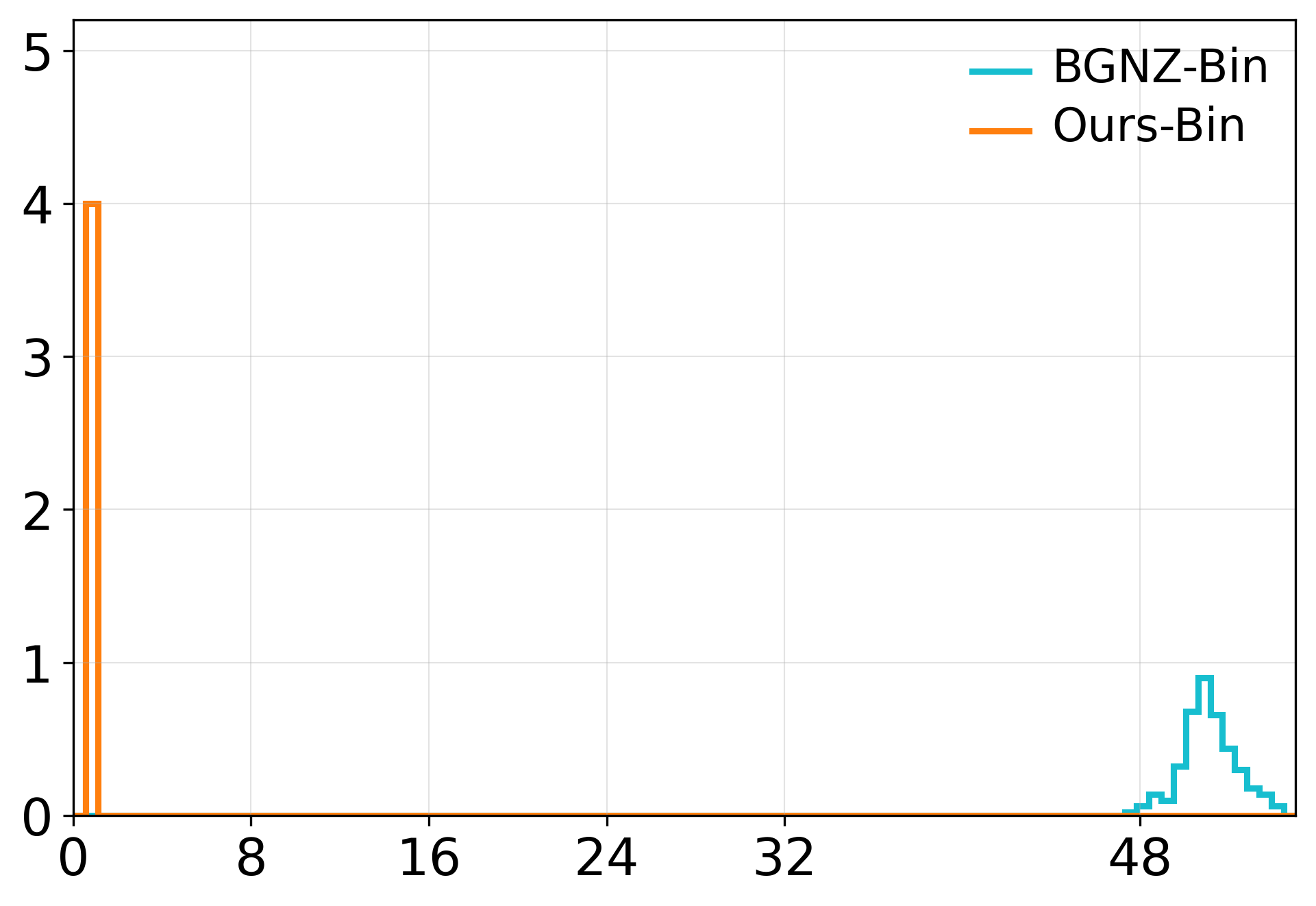}
\hfill
\includegraphics[width=0.32\textwidth]
{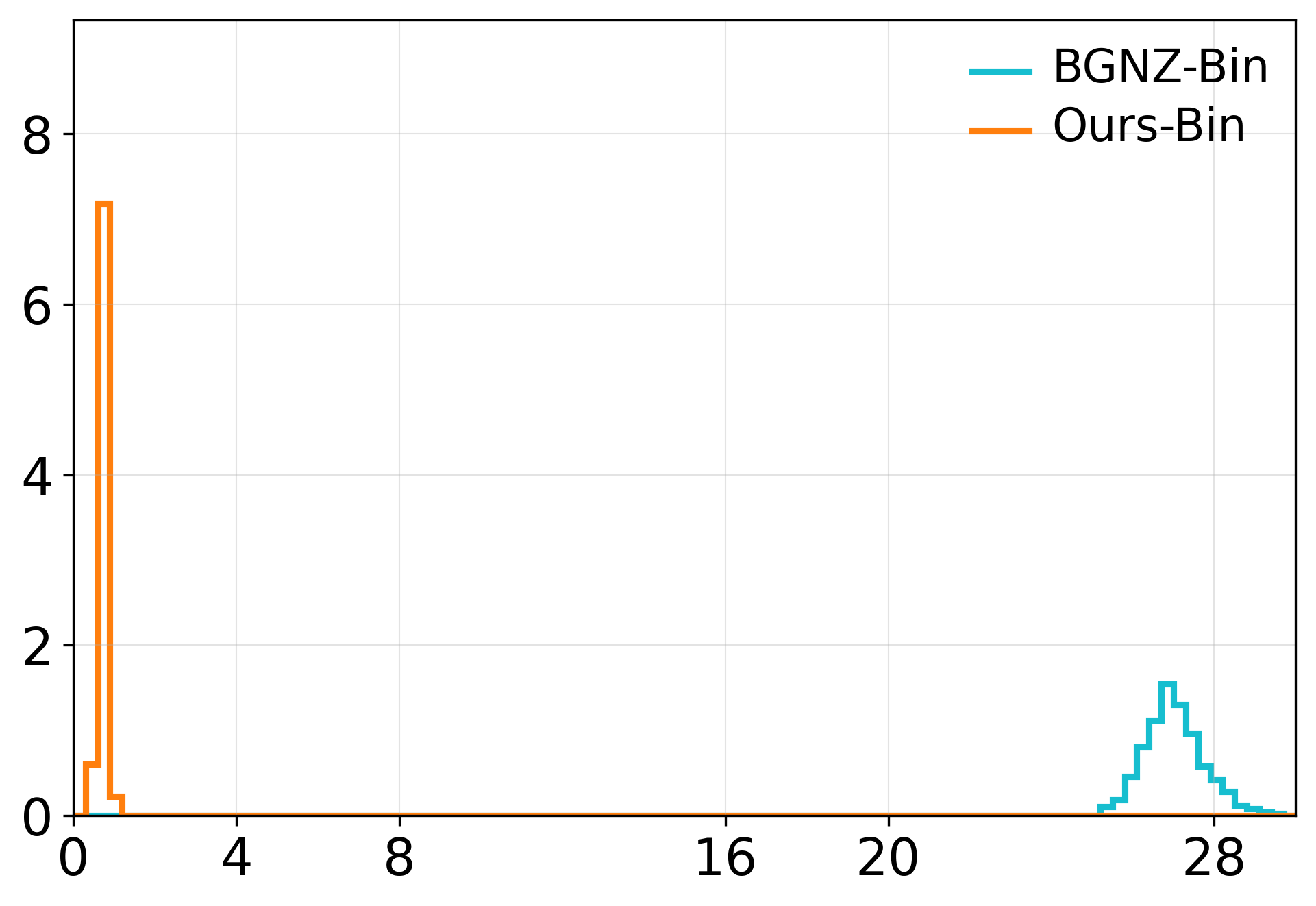}
\hfill
\includegraphics[width=0.32\textwidth]
{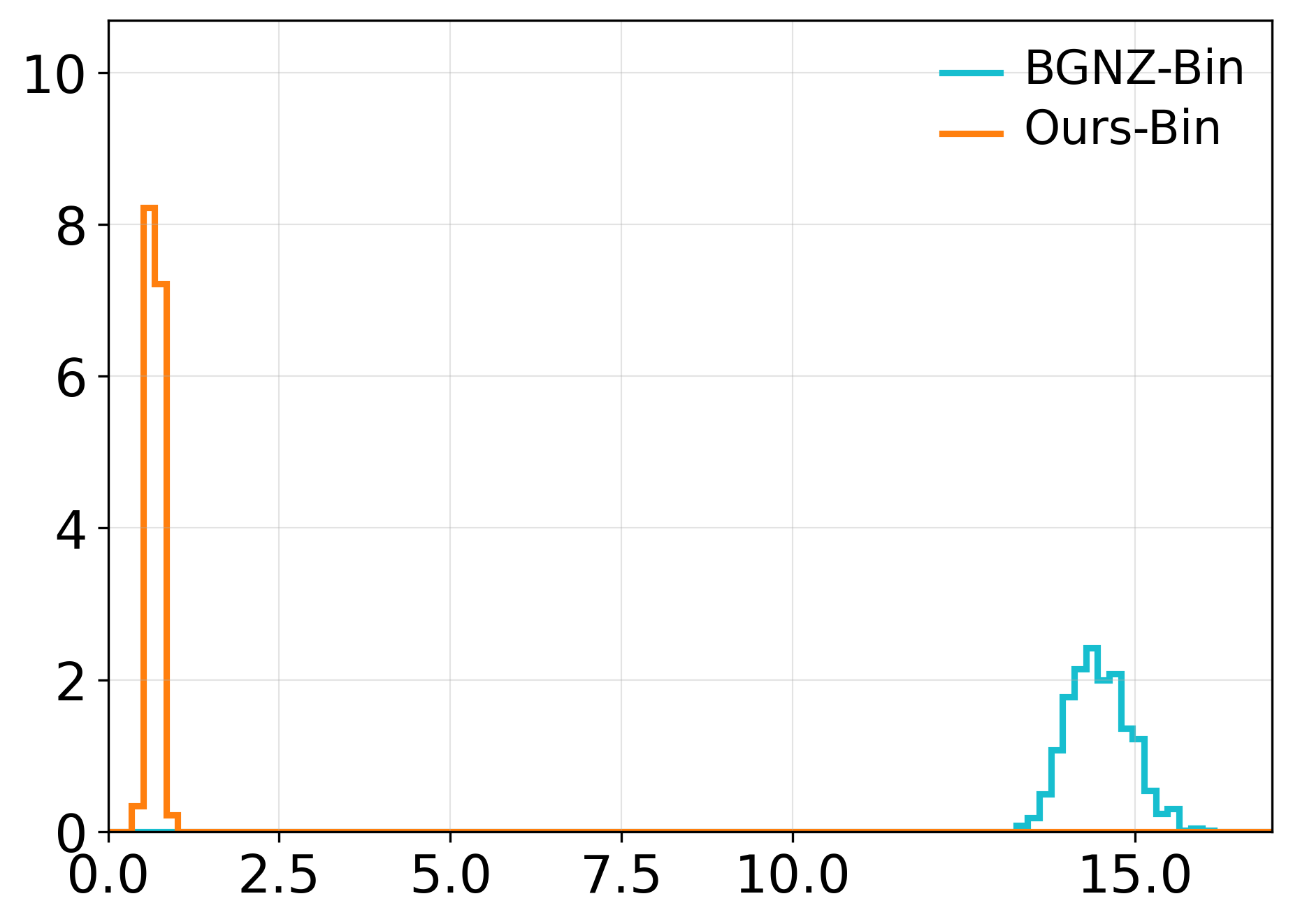}
\caption{ASSISTments: $n=100$, $T=548$, $k=4$. From left to right, $\ell=2,3,4$.}
\label{fig:dist-assist-main}
\end{subfigure}
\vspace{0.6em}
\begin{subfigure}[t]{\textwidth}
\centering
\includegraphics[width=0.32\textwidth]
{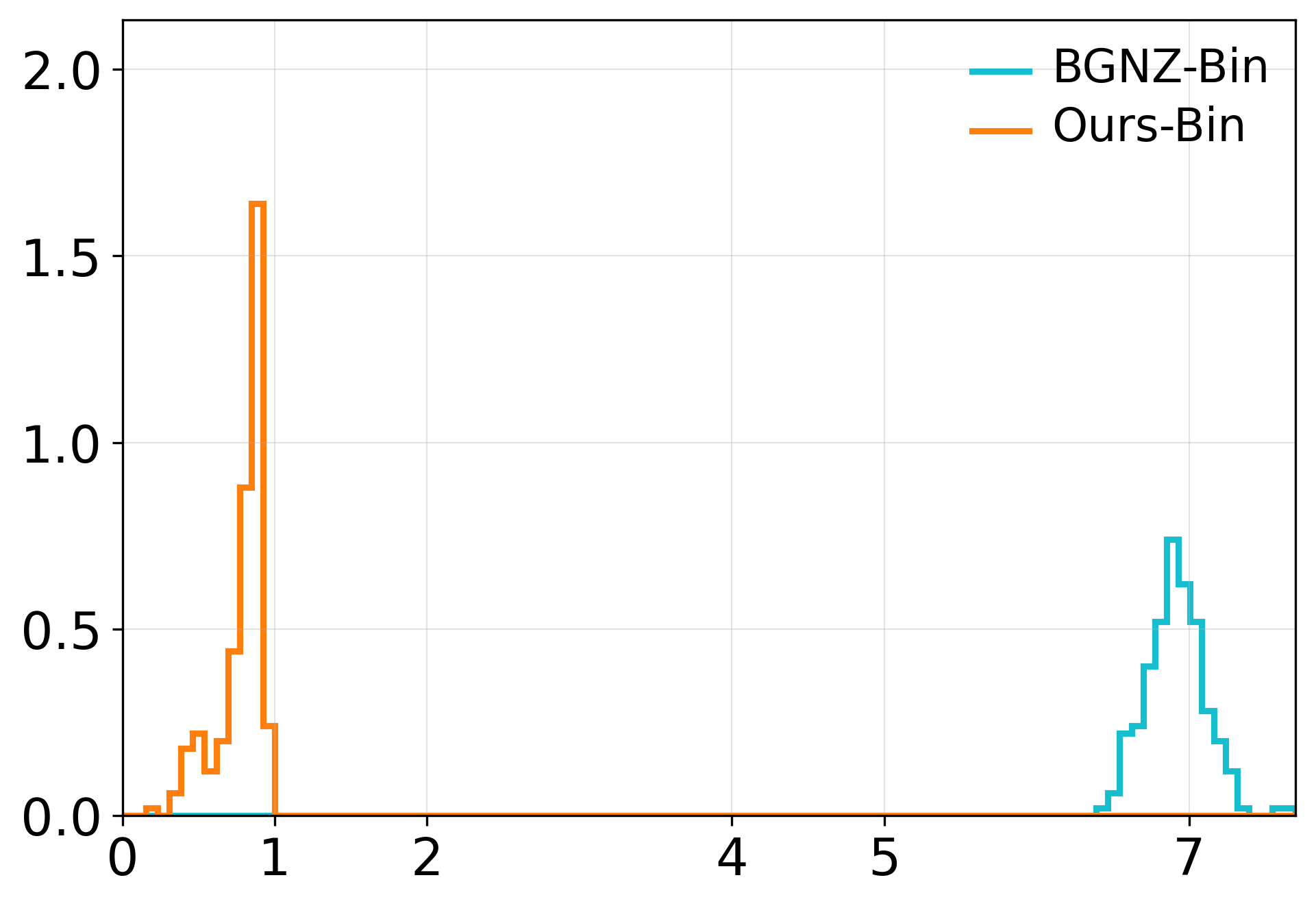}
\hfill
\includegraphics[width=0.32\textwidth]
{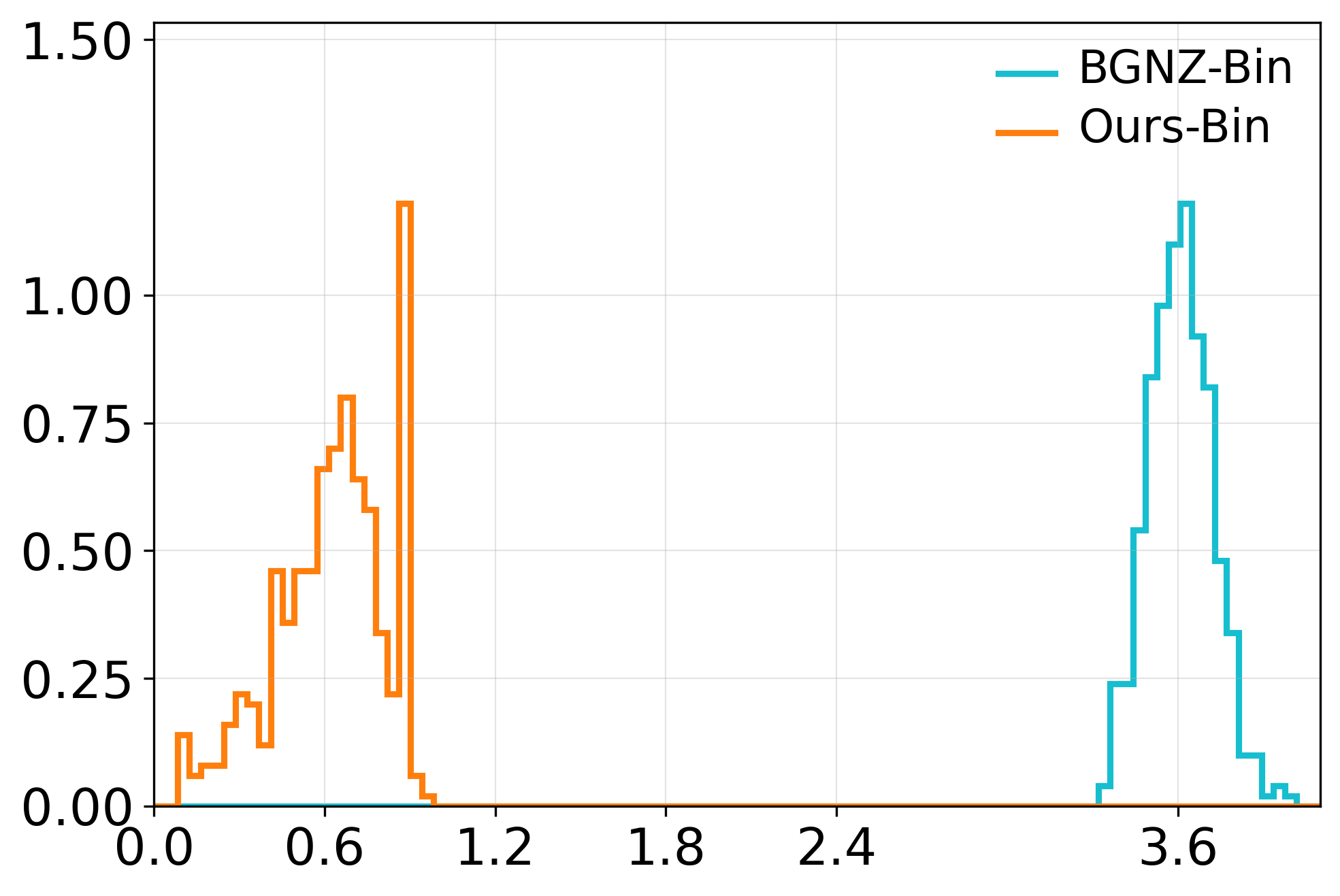}
\hfill
\includegraphics[width=0.32\textwidth]
{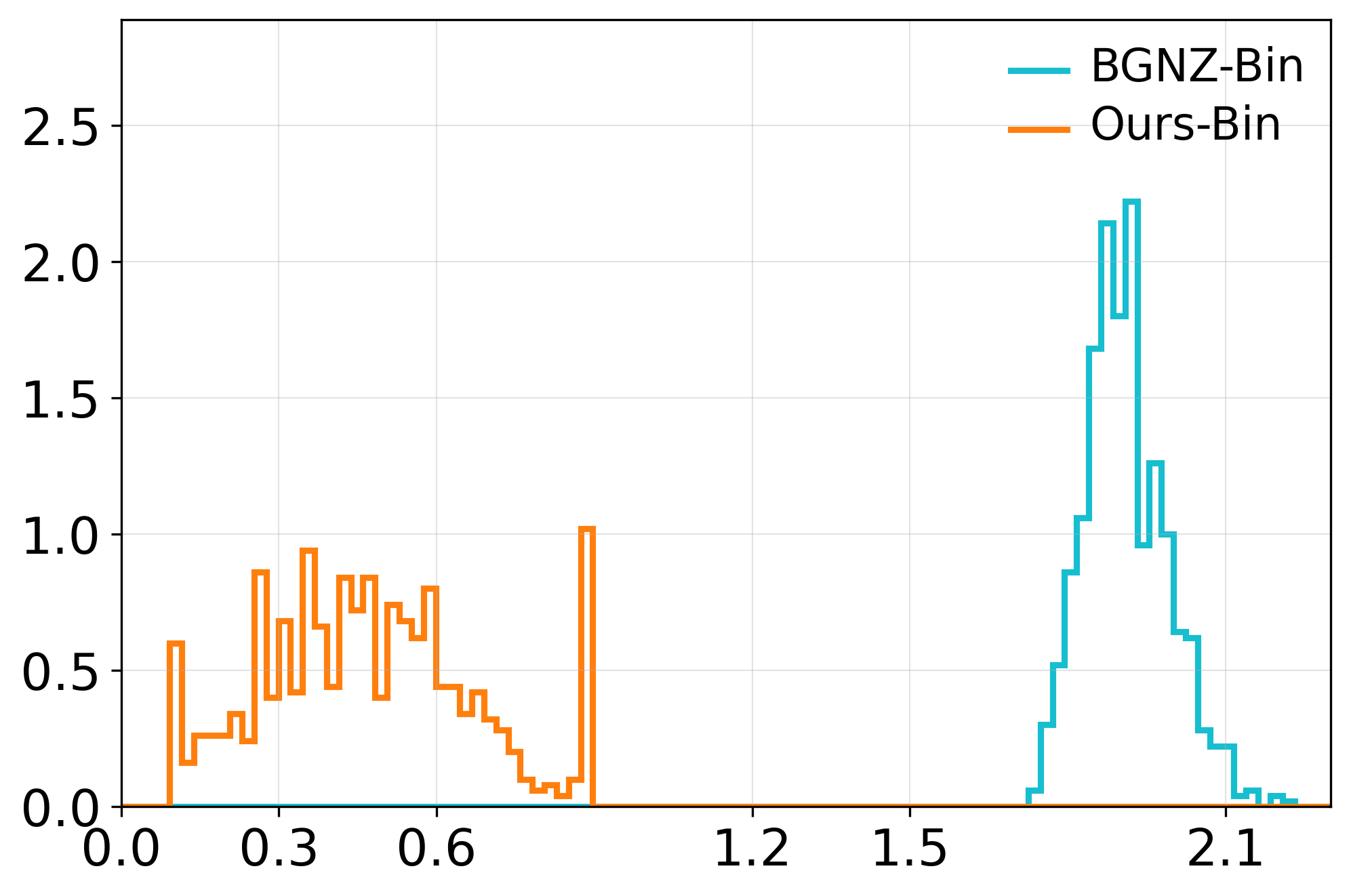}
\caption{SEC binary data: $n=200$, $T=50$, $k=4$. From left to right, $\ell=2,3,4$.}
\label{fig:dist-sec-main}
\end{subfigure}
\caption{Error distributions for binary configurations with $k=4$. The horizontal axis gives intervals of $\max_{k\le t\le T}|e_{r,s}^t|/n$. The vertical axis is the mean number of patterns in each interval across trials.}
\label{fig:app-dist-k4-main}
\end{figure*}

\begin{figure*}[!htbp]
\centering
\begin{subfigure}[t]{\textwidth}
\centering
\includegraphics[width=0.32\textwidth]
{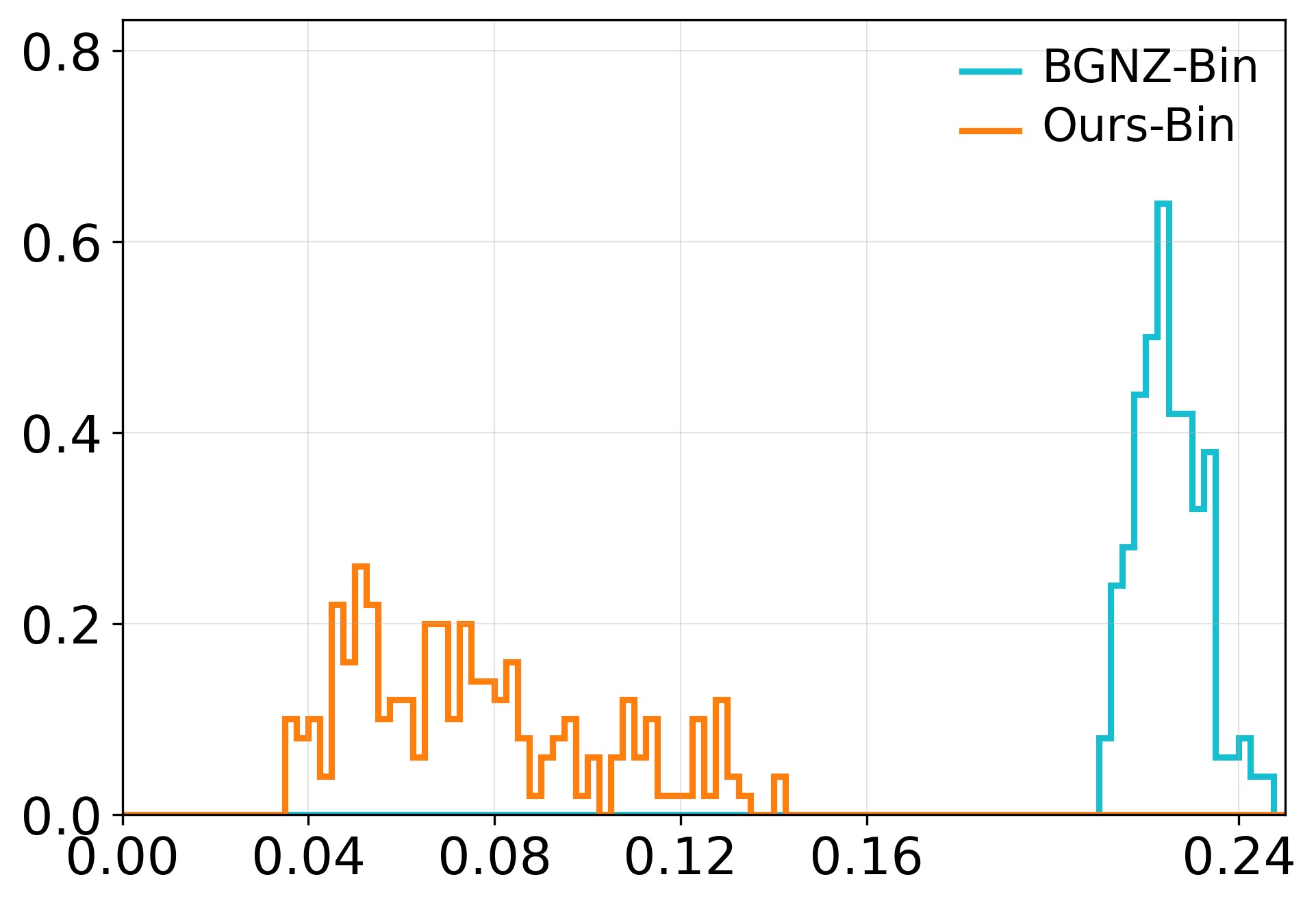}
\hfill
\includegraphics[width=0.32\textwidth]
{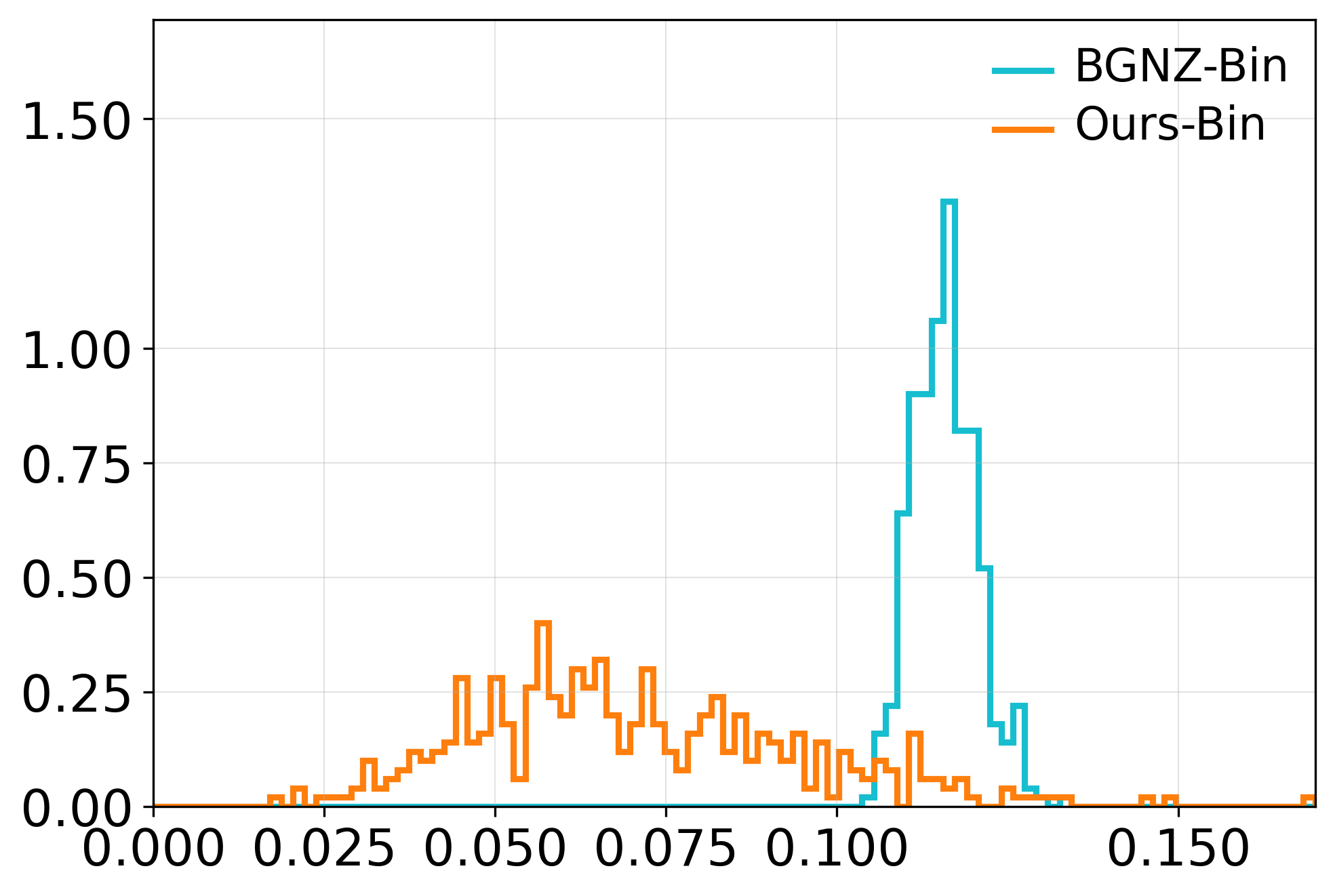}
\hfill
\includegraphics[width=0.32\textwidth]
{experiment-figures-v3/assistments_2009_2010_binary/k=4_T=12_n=2755/error_pattern_distribution_ell_4_ours_vs_private_synthetic_data.png}
\caption{ASSISTments: $n=2755$, $T=12$, $k=4$. From left to right, $\ell=2,3,4$.}
\label{fig:app-assist-t12-distributions}
\end{subfigure}
\vspace{0.6em}
\begin{subfigure}[t]{\textwidth}
\centering
\includegraphics[width=0.32\textwidth]
{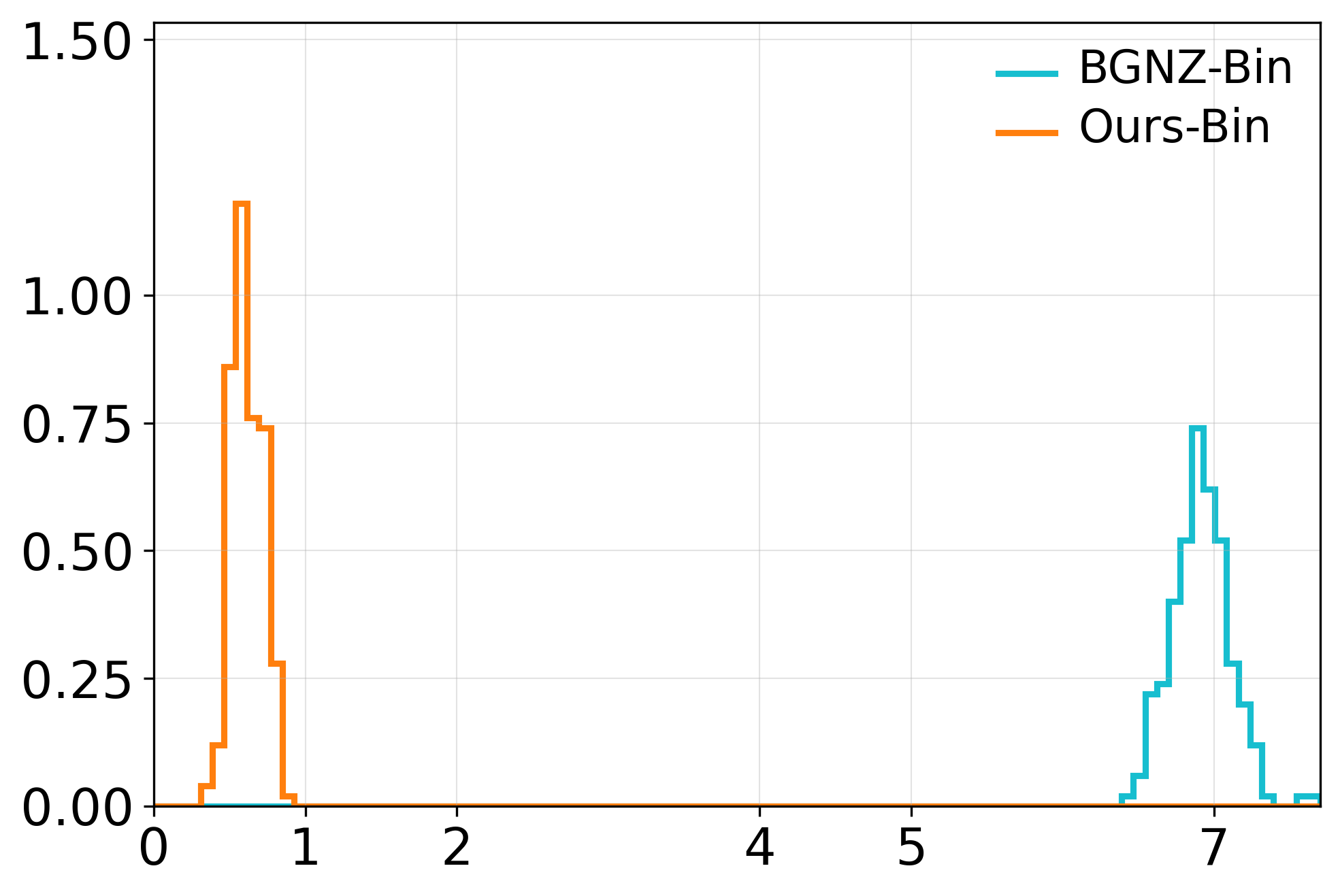}
\hfill
\includegraphics[width=0.32\textwidth]
{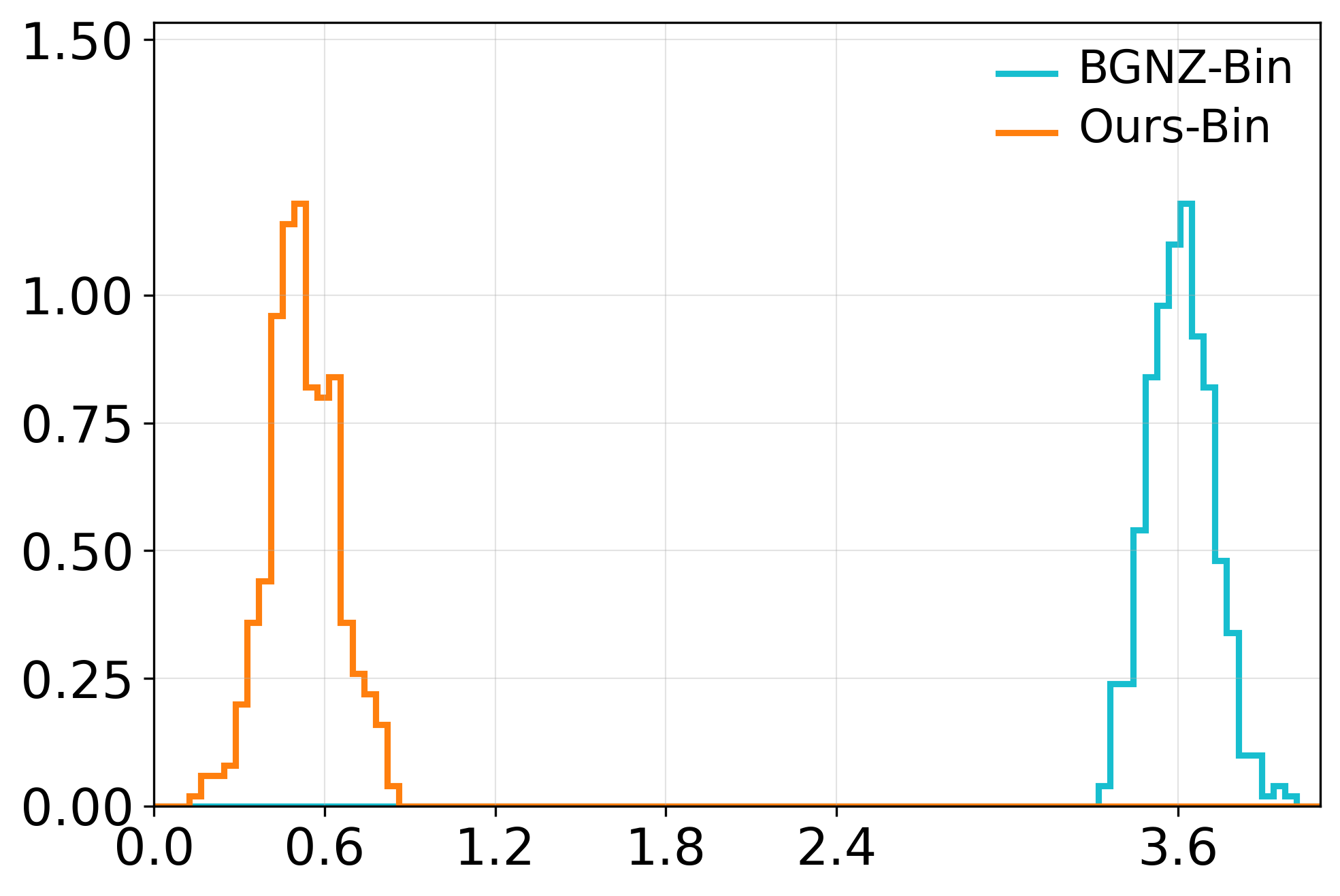}
\hfill
\includegraphics[width=0.32\textwidth]
{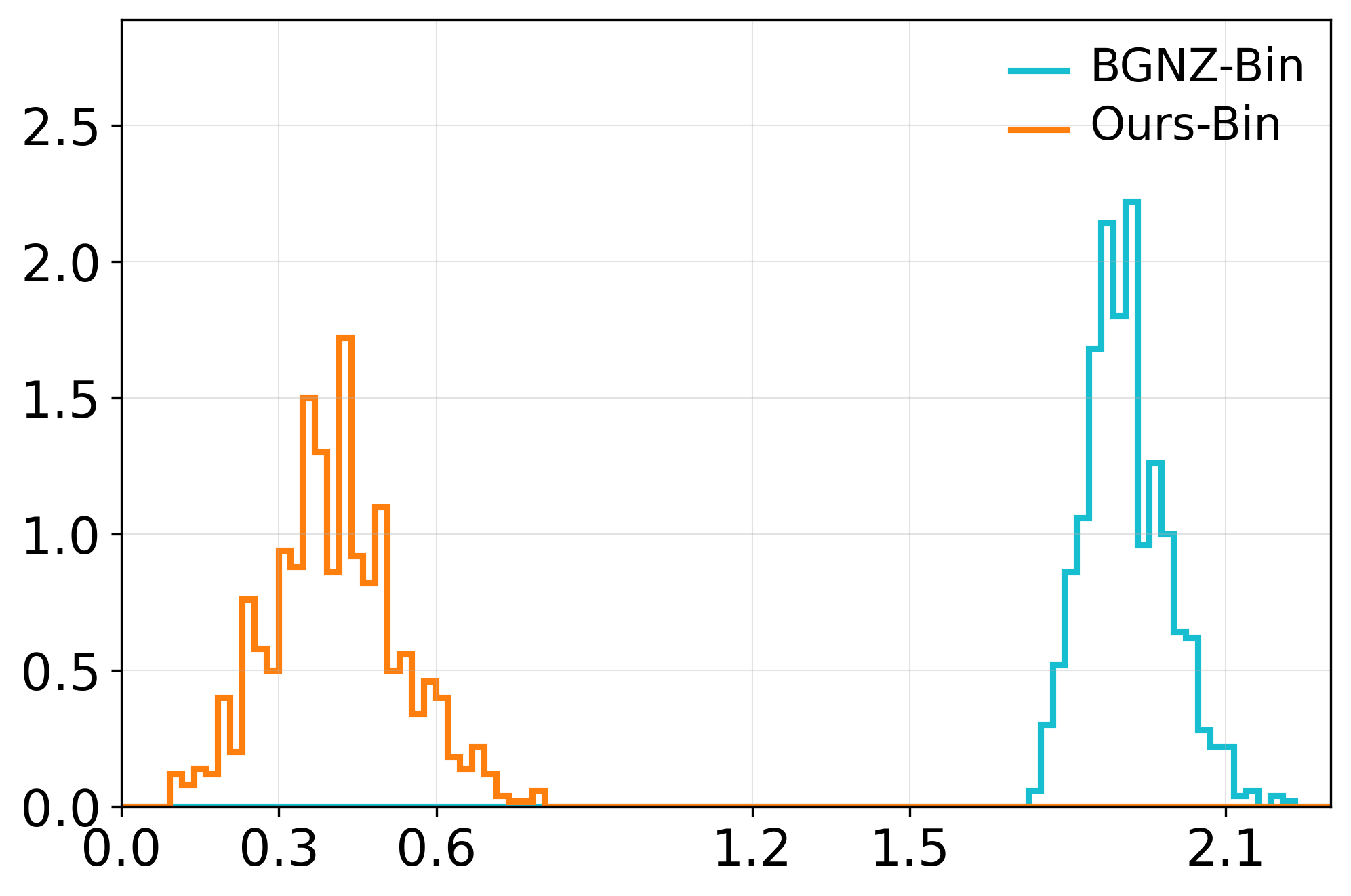}
\caption{ASSISTments: $n=200$, $T=50$, $k=4$. From left to right, $\ell=2,3,4$.}
\label{fig:app-assist-t50-distributions}
\end{subfigure}
\vspace{0.6em}
\begin{subfigure}[t]{\textwidth}
\centering
\includegraphics[width=0.32\textwidth]
{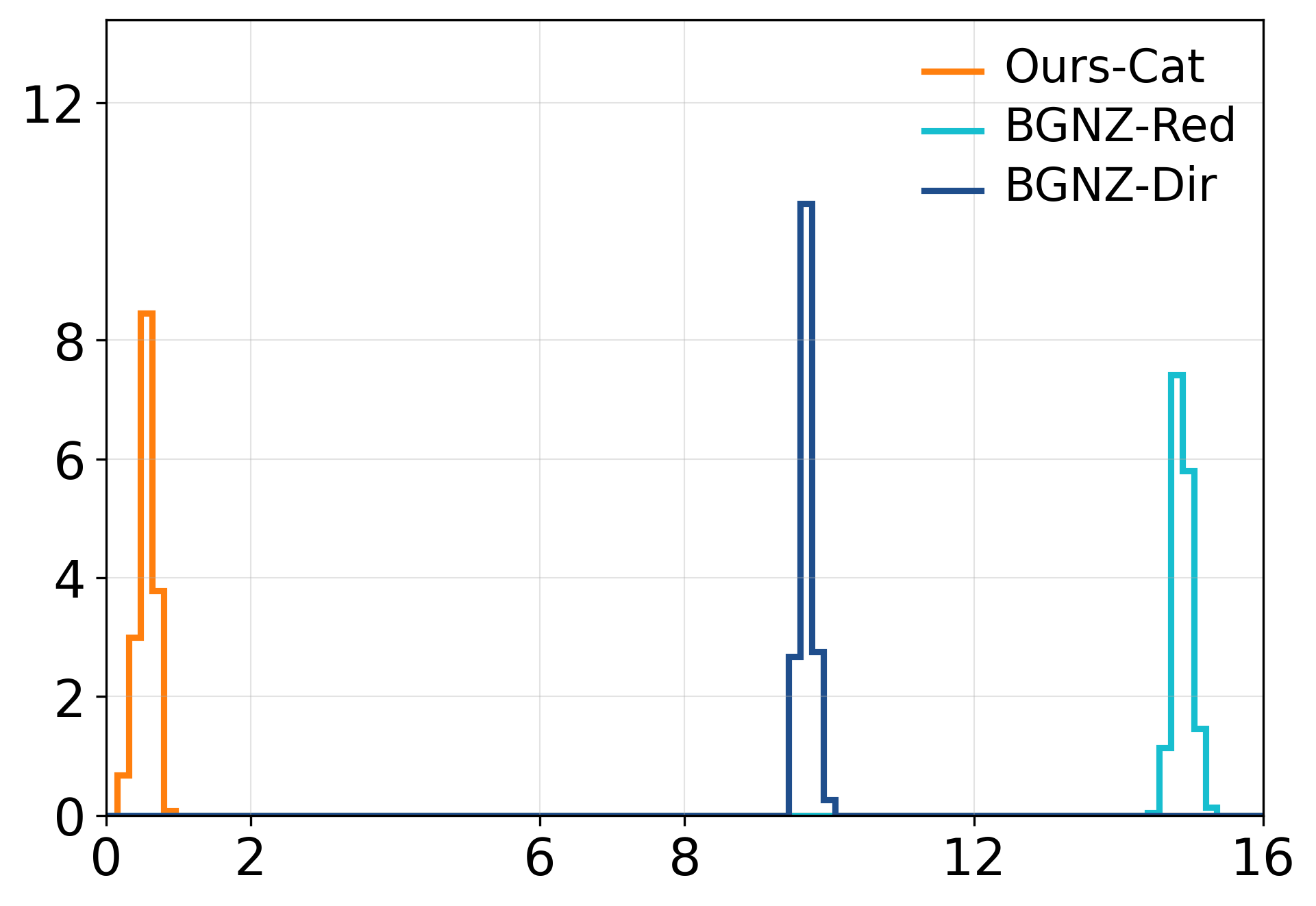}
\hfill
\includegraphics[width=0.32\textwidth]
{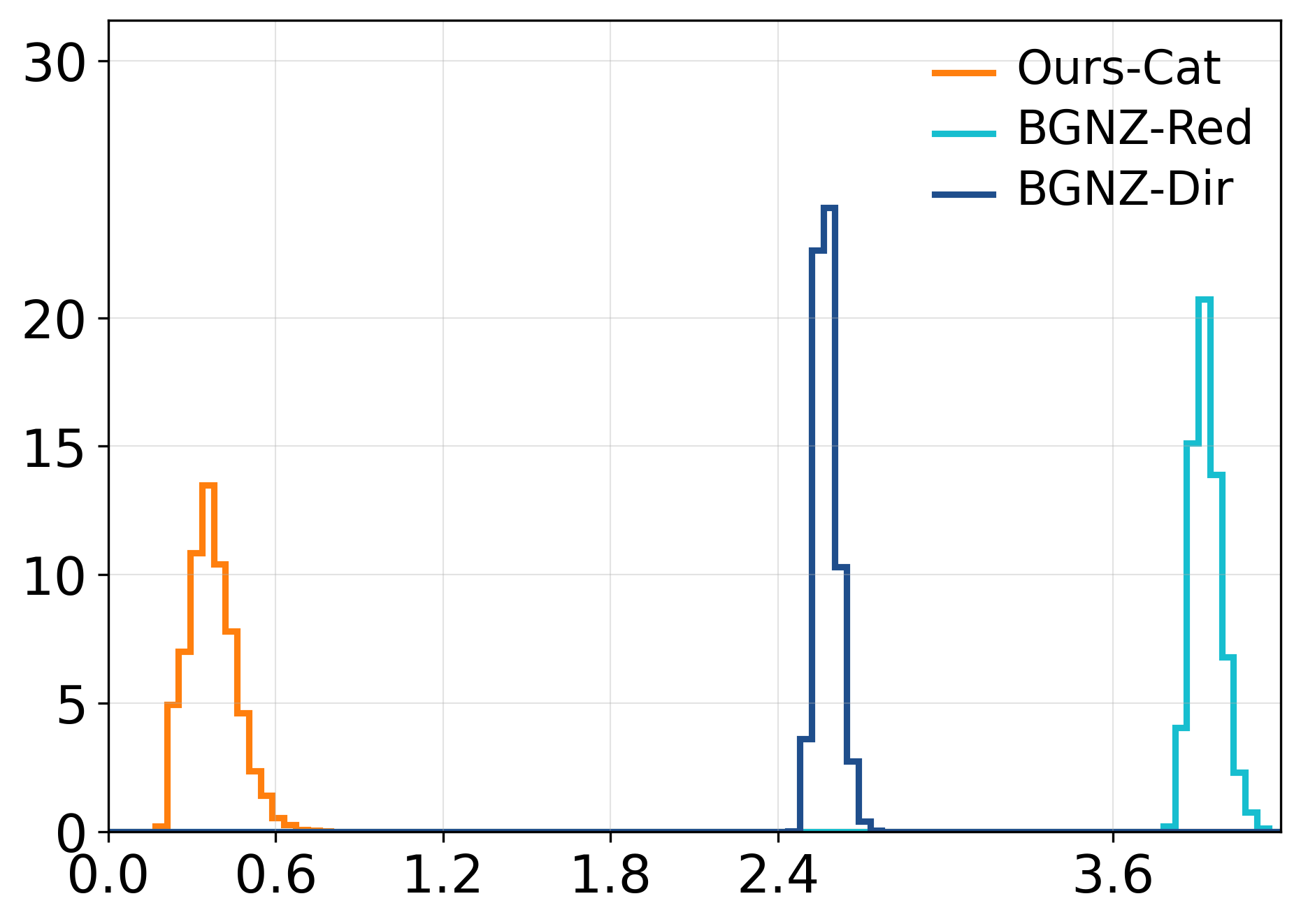}
\hfill
\includegraphics[width=0.32\textwidth]
{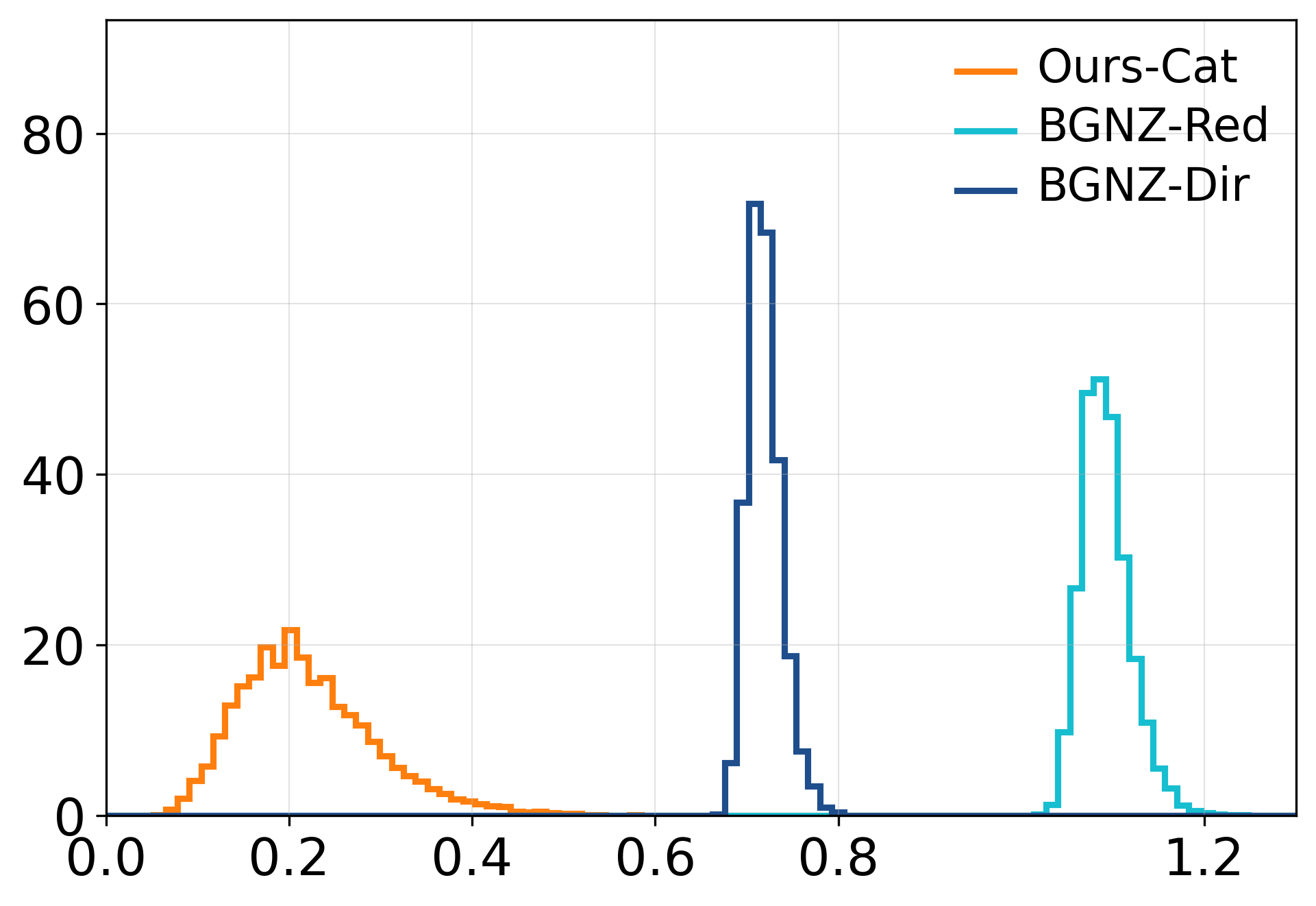}
\caption{Artificial categorical data: $|\Sigma|=4$, $n=2000$, $T=500$, $k=4$. From left to right, $\ell=2,3,4$.}
\label{fig:dist-demo-cat-main}
\end{subfigure}
\vspace{0.6em}
\begin{subfigure}[t]{\textwidth}
\centering
\includegraphics[width=0.32\textwidth]
{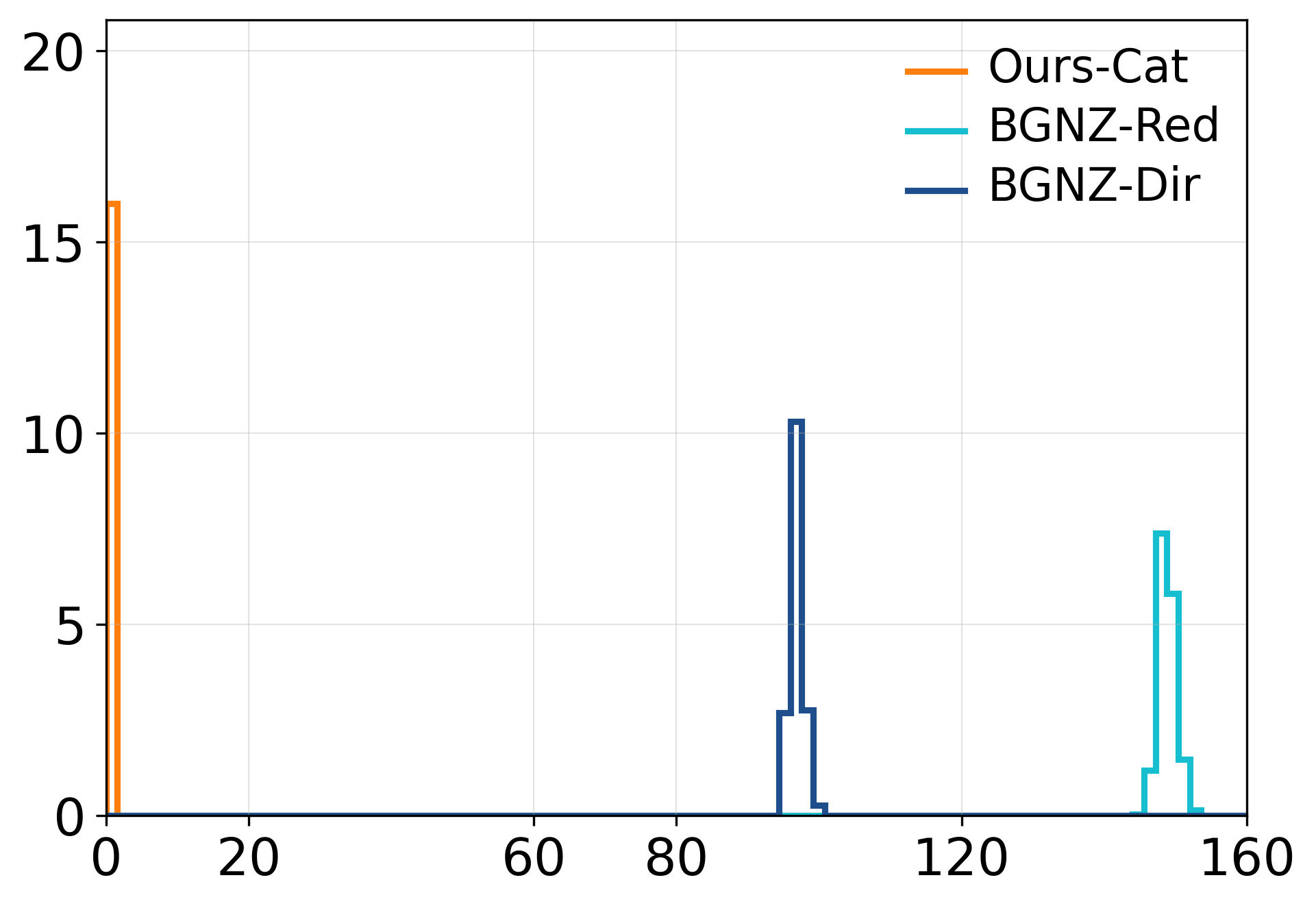}
\hfill
\includegraphics[width=0.32\textwidth]
{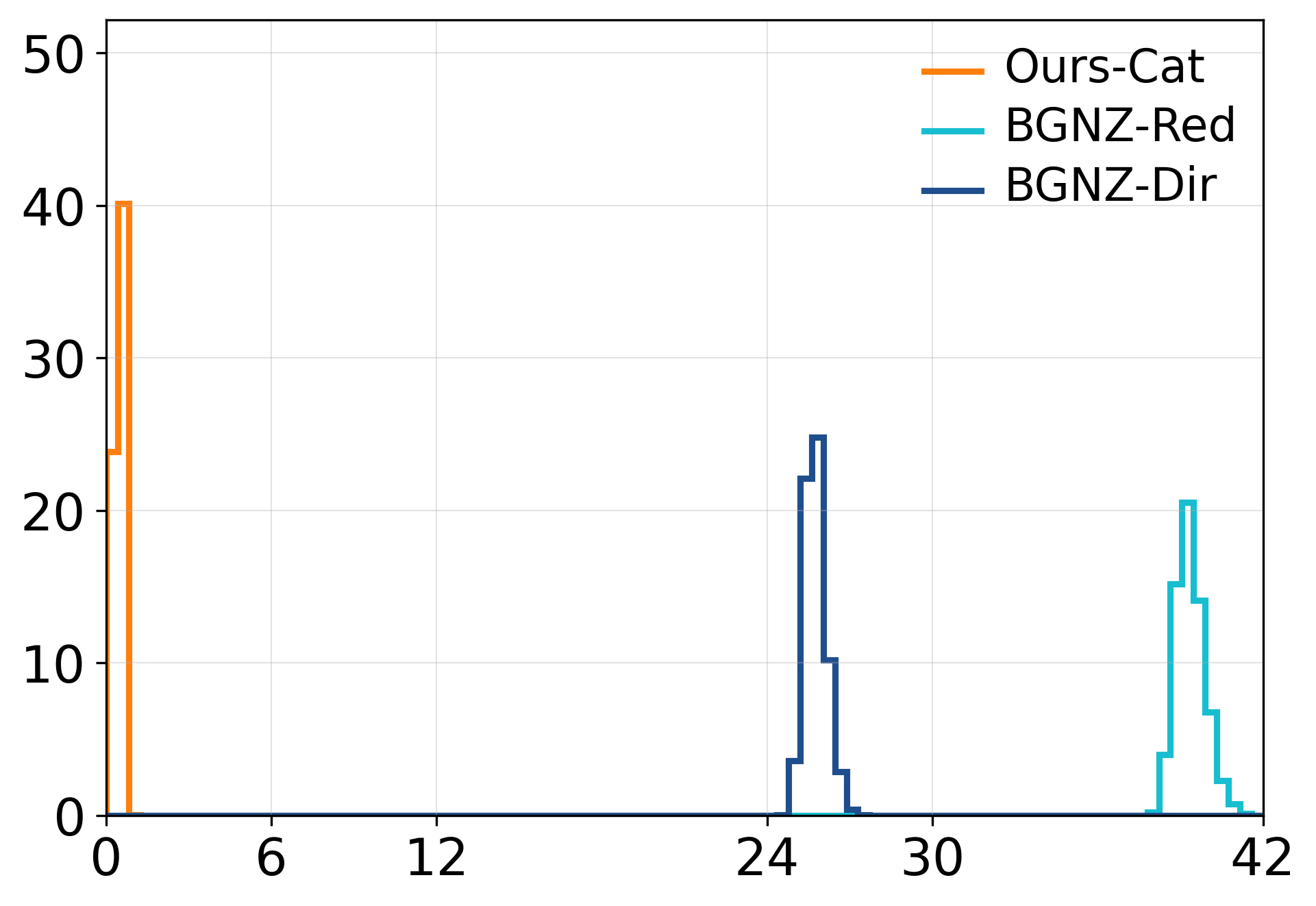}
\hfill
\includegraphics[width=0.32\textwidth]
{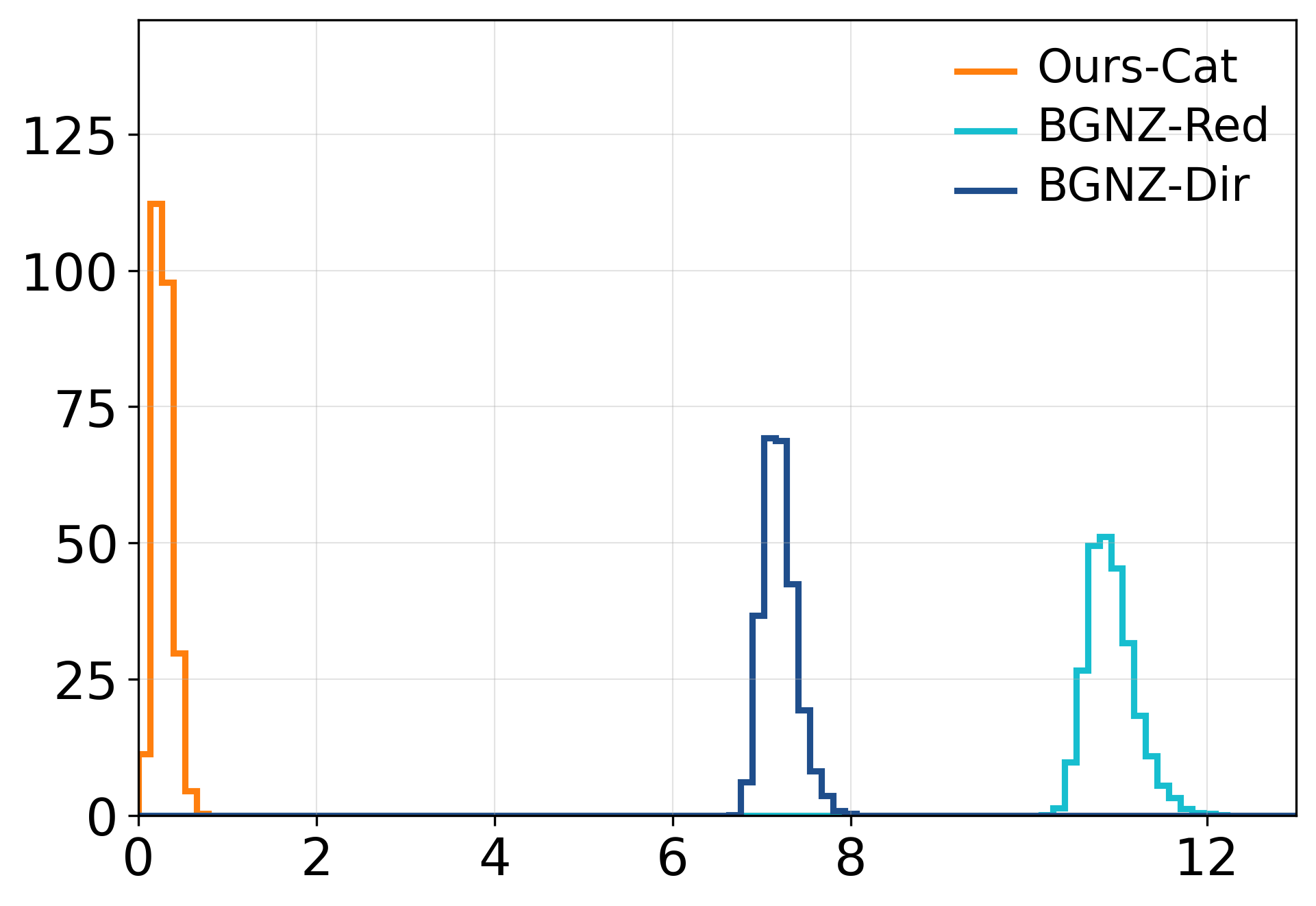}
\caption{London categorical data: $|\Sigma|=4$, $n=200$, $T=500$, $k=4$. From left to right, $\ell=2,3,4$.}
\label{fig:dist-london-cat-main}
\end{subfigure}
\caption{Error distributions for configurations with $k=4$. The horizontal axis gives intervals of $\max_{k\le t\le T}|e_{r,s}^t|/n$. The vertical axis is the mean number of patterns in each interval across trials.}
\label{fig:app-dist-k4-additional}
\end{figure*}

\paragraph{Error distribution over patterns}
To better understand the much better performance of our algorithms than the algorithms of~\cite{bun2024continual} we next look at the errors of the individual patterns. For each pattern $s$, we first compute its maximum normalized absolute value of the error, partition, the error range into intervals, and count the number of patterns for each error interval. The vertical axis gives the mean across trials number of patterns with error falling in each interval.
\Cref{fig:dist-demo-main,fig:dist-sipp-main,fig:dist-london-bin-main,fig:dist-assist-main,fig:dist-sec-main} 
show the resulting distribution of number of patterns per error interval for the binary datasets. They show that the errors of \oursbin are concentrated at much smaller error values than those of \bgnzbin. This is true for all datasets studied here.
\Cref{fig:dist-demo-cat-main,fig:dist-london-cat-main} show the corresponding distributions for the artificial and London categorical datasets. For both the pattern errors of \ourscat are concentrated at smaller values than those of both categorical baselines. The distribution of \bgnzbin, \bgnzdir, and \bgnzred is very spiky as most patterns have an error close to the padding value $\npad$, which shows up in $\ell_{\infty}$ as spike at the value $\npad/n.$
This explains the strong performance of our mechanisms for the $\ell_1$ error metric.

\paragraph{Running time.}
Recall that the asymptotic running time of our mechanism is $O(nkT)$, while the one of~\cite{bun2024continual} is $O(nT + 2^k \sqrt{k} T^{1.5} \log T).$ As none clearly dominates the other, it is especially interesting to measure the running time of the mechanisms on the real world datasets. 
\Cref{fig:runtime-binary-k16} shows that the value of $k$ is essential in determining which mechanism is faster: With binary data for $k=4$ and $k=8$ \bgnzbin is up to a factor of 24 faster, while for $k=16$ \oursbin is up to a factor of 3 faster.
For categorical data with $k=2$ \bgnzred and \ourscat are close and \bgnzdir is faster. For $k=3$ \bgnzdir and \ourscat are close and \bgnzred is slower, and for $k=4$ \ourscat is faster than both (by up to a factor of $15$ over \bgnzred and $3$ over \bgnzdir). This is not surprising: The mechanisms of~\cite{bun2024continual} consider all patterns at each time step and, thus, their running time grows linearly in $2^k$. Our algorithm only iterates over patterns that actually exist in the original dataset and, thus, its running time for each time step only grows at most linearly in $\min(n,2^k)$. 

\clearpage
\subsection{Tables and Plots}
This section contains the additional experimental results. We plot more configurations for the error across pattern lengths, the distribution of the errors across patterns, and the running time.

\subsubsection{Proportions error}
We compare the proportion errors of \oursbin and \bgnzbin on artificial and real world binary datasets. \Cref{tab:proportions-binary-linf-k,tab:proportions-binary-linf-half-k,tab:proportions-binary-linf-all} report the $\ell_\infty$ proportion error for $\ell=k$, $\ell=k/2$, and over all pattern lengths $1\le\ell\le k$, respectively. \Cref{tab:proportions-binary-l1-k} reports the $\ell_1$ proportion error for $\ell=k$. Each table gives the errors of both mechanisms and their ratio, with ratios below $1$ indicating smaller error for \oursbin.

\begin{table*}[!htbp]
\centering
\small
\setlength{\tabcolsep}{6pt}
\renewcommand{\arraystretch}{1.15}
\captionsetup[subtable]{position=bottom}
\begin{subtable}[t]{\textwidth}
\centering
\begin{tabular}{@{}lrrrr rrr@{}}
\toprule
Dataset & $n'/n$ & $n$ & $k$ & $T$ & Ours & BGNZ & Ours/BGNZ \\
\midrule
Uniform artificial & 2.74 & 10000 & 4 & 500 & 0.26 & 0.02 & 16.88 \\
Skewed artificial & 2.74 & 10000 & 4 & 500 & 0.35 & 0.45 & 0.77 \\
Uniform artificial & 32.24 & 10000 & 8 & 500 & 0.20 & $3.12\times 10^{-3}$ & 65.31 \\
Skewed artificial & 32.24 & 10000 & 8 & 500 & 0.47 & 0.68 & 0.69 \\
Uniform artificial & 9569.88 & 10000 & 16 & 500 & 0.12 & $4.87\times 10^{-4}$ & 244.53 \\
Skewed artificial & 9569.88 & 10000 & 16 & 500 & 0.56 & 0.60 & 0.94 \\
\bottomrule
\end{tabular}
\caption{Artificial datasets}
\label{tab:proportions-binary-linf-k-artificial}
\end{subtable}
\par\medskip
\begin{subtable}[t]{\textwidth}
\centering
\begin{tabular}{@{}lrrrr rrr@{}}
\toprule
Dataset & $n'/n$ & $n$ & $k$ & $T$ & Ours & BGNZ & Ours/BGNZ \\
\midrule
SIPP & 1.10 & 24038 & 4 & 12 & $9.58\times 10^{-3}$ & 0.07 & 0.13 \\
ASSISTments & 1.85 & 2755 & 4 & 12 & 0.10 & 0.11 & 0.87 \\
SEC & 26.28 & 200 & 4 & 50 & 0.89 & 0.81 & 1.10 \\
London & 87.79 & 200 & 4 & 500 & 0.83 & 0.73 & 1.14 \\
ASSISTments & 183.38 & 100 & 4 & 548 & 0.81 & 0.49 & 1.64 \\
London & 1563.09 & 200 & 8 & 500 & 0.71 & 0.71 & 1.01 \\
SEC & $1.45\times 10^{5}$ & 200 & 16 & 50 & 0.89 & 0.89 & 1.00 \\
London & $4.78\times 10^{5}$ & 200 & 16 & 500 & 0.39 & 0.37 & 1.04 \\
ASSISTments & $1.00\times 10^{6}$ & 100 & 16 & 548 & 0.34 & 0.08 & 4.23 \\
\bottomrule
\end{tabular}
\caption{Real-world datasets}
\label{tab:proportions-binary-linf-k-real-world}
\end{subtable}
\caption{Binary datasets: $\ell_\infty$ proportion error for patterns of length $\ell=k$.}
\label{tab:proportions-binary-linf-k}
\end{table*}

\begin{table*}[!htbp]
\centering
\small
\setlength{\tabcolsep}{6pt}
\renewcommand{\arraystretch}{1.15}
\captionsetup[subtable]{position=bottom}
\begin{subtable}[t]{\textwidth}
\centering
\begin{tabular}{@{}lrrrr rrr@{}}
\toprule
Dataset & $n'/n$ & $n$ & $k$ & $T$ & Ours & BGNZ & Ours/BGNZ \\
\midrule
Uniform artificial & 2.74 & 10000 & 4 & 500 & 0.29 & 0.03 & 11.60 \\
Skewed artificial & 2.74 & 10000 & 4 & 500 & 0.36 & 0.36 & 1.01 \\
Uniform artificial & 32.24 & 10000 & 8 & 500 & 0.32 & 0.01 & 31.68 \\
Skewed artificial & 32.24 & 10000 & 8 & 500 & 0.48 & 0.68 & 0.70 \\
Uniform artificial & 9569.88 & 10000 & 16 & 500 & 0.25 & $2.89\times 10^{-3}$ & 86.31 \\
Skewed artificial & 9569.88 & 10000 & 16 & 500 & 0.63 & 0.70 & 0.91 \\
\bottomrule
\end{tabular}
\caption{Artificial datasets}
\label{tab:proportions-binary-linf-half-k-artificial}
\end{subtable}
\par\medskip
\begin{subtable}[t]{\textwidth}
\centering
\begin{tabular}{@{}lrrrr rrr@{}}
\toprule
Dataset & $n'/n$ & $n$ & $k$ & $T$ & Ours & BGNZ & Ours/BGNZ \\
\midrule
SIPP & 1.10 & 24038 & 4 & 12 & $9.75\times 10^{-3}$ & 0.06 & 0.17 \\
ASSISTments & 1.85 & 2755 & 4 & 12 & 0.09 & 0.12 & 0.74 \\
SEC & 26.28 & 200 & 4 & 50 & 0.90 & 0.64 & 1.42 \\
London & 87.79 & 200 & 4 & 500 & 0.90 & 0.61 & 1.46 \\
ASSISTments & 183.38 & 100 & 4 & 548 & 0.85 & 0.47 & 1.82 \\
London & 1563.09 & 200 & 8 & 500 & 0.84 & 0.74 & 1.14 \\
SEC & $1.45\times 10^{5}$ & 200 & 16 & 50 & 0.89 & 0.89 & 1.00 \\
London & $4.78\times 10^{5}$ & 200 & 16 & 500 & 0.71 & 0.71 & 1.01 \\
ASSISTments & $1.00\times 10^{6}$ & 100 & 16 & 548 & 0.61 & 0.22 & 2.82 \\
\bottomrule
\end{tabular}
\caption{Real-world datasets}
\label{tab:proportions-binary-linf-half-k-real-world}
\end{subtable}
\caption{Binary datasets: $\ell_\infty$ proportion error for patterns of length $\ell=k/2$.}
\label{tab:proportions-binary-linf-half-k}
\end{table*}

\begin{table*}[!htbp]
\centering
\small
\setlength{\tabcolsep}{6pt}
\renewcommand{\arraystretch}{1.15}
\captionsetup[subtable]{position=bottom}
\begin{subtable}[t]{\textwidth}
\centering
\begin{tabular}{@{}lrrrr rrr@{}}
\toprule
Dataset & $n'/n$ & $n$ & $k$ & $T$ & Ours & BGNZ & Ours/BGNZ \\
\midrule
Uniform artificial & 2.74 & 10000 & 4 & 500 & 0.31 & 0.03 & 11.76 \\
Skewed artificial & 2.74 & 10000 & 4 & 500 & 0.37 & 0.45 & 0.83 \\
Uniform artificial & 32.24 & 10000 & 8 & 500 & 0.41 & 0.02 & 21.45 \\
Skewed artificial & 32.24 & 10000 & 8 & 500 & 0.50 & 0.70 & 0.72 \\
Uniform artificial & 9569.88 & 10000 & 16 & 500 & 0.48 & 0.02 & 27.20 \\
Skewed artificial & 9569.88 & 10000 & 16 & 500 & 0.68 & 0.72 & 0.94 \\
\bottomrule
\end{tabular}
\caption{Artificial datasets}
\label{tab:proportions-binary-linf-all-artificial}
\end{subtable}
\par\medskip
\begin{subtable}[t]{\textwidth}
\centering
\begin{tabular}{@{}lrrrr rrr@{}}
\toprule
Dataset & $n'/n$ & $n$ & $k$ & $T$ & Ours & BGNZ & Ours/BGNZ \\
\midrule
SIPP & 1.10 & 24038 & 4 & 12 & 0.01 & 0.07 & 0.16 \\
ASSISTments & 1.85 & 2755 & 4 & 12 & 0.11 & 0.13 & 0.88 \\
SEC & 26.28 & 200 & 4 & 50 & 0.91 & 0.81 & 1.13 \\
London & 87.79 & 200 & 4 & 500 & 0.90 & 0.73 & 1.24 \\
ASSISTments & 183.38 & 100 & 4 & 548 & 0.87 & 0.50 & 1.73 \\
London & 1563.09 & 200 & 8 & 500 & 0.91 & 0.75 & 1.22 \\
SEC & $1.45\times 10^{5}$ & 200 & 16 & 50 & 0.90 & 0.89 & 1.01 \\
London & $4.78\times 10^{5}$ & 200 & 16 & 500 & 0.90 & 0.75 & 1.20 \\
ASSISTments & $1.00\times 10^{6}$ & 100 & 16 & 548 & 0.87 & 0.43 & 2.04 \\
\bottomrule
\end{tabular}
\caption{Real-world datasets}
\label{tab:proportions-binary-linf-all-real-world}
\end{subtable}
\caption{Binary datasets: $\ell_\infty$ proportion error over all pattern lengths $1\le\ell\le k$.}
\label{tab:proportions-binary-linf-all}
\end{table*}

\begin{table*}[!htbp]
\centering
\small
\setlength{\tabcolsep}{6pt}
\renewcommand{\arraystretch}{1.15}
\captionsetup[subtable]{position=bottom}
\begin{subtable}[t]{\textwidth}
\centering
\begin{tabular}{@{}lrrrr rrr@{}}
\toprule
Dataset & $n'/n$ & $n$ & $k$ & $T$ & Ours & BGNZ & Ours/BGNZ \\
\midrule
Uniform artificial & 2.74 & 10000 & 4 & 500 & 1.09 & 0.08 & 13.43 \\
Skewed artificial & 2.74 & 10000 & 4 & 500 & 1.02 & 1.03 & 1.00 \\
Uniform artificial & 32.24 & 10000 & 8 & 500 & 1.58 & 0.16 & 10.01 \\
Skewed artificial & 32.24 & 10000 & 8 & 500 & 1.45 & 1.77 & 0.82 \\
Uniform artificial & 9569.88 & 10000 & 16 & 500 & 1.98 & 1.72 & 1.15 \\
Skewed artificial & 9569.88 & 10000 & 16 & 500 & 1.91 & 1.99 & 0.96 \\
\bottomrule
\end{tabular}
\caption{Artificial datasets}
\label{tab:proportions-binary-l1-k-artificial}
\end{subtable}
\par\medskip
\begin{subtable}[t]{\textwidth}
\centering
\begin{tabular}{@{}lrrrr rrr@{}}
\toprule
Dataset & $n'/n$ & $n$ & $k$ & $T$ & Ours & BGNZ & Ours/BGNZ \\
\midrule
SIPP & 1.10 & 24038 & 4 & 12 & 0.04 & 0.15 & 0.28 \\
ASSISTments & 1.85 & 2755 & 4 & 12 & 0.50 & 0.34 & 1.48 \\
SEC & 26.28 & 200 & 4 & 50 & 1.99 & 1.70 & 1.17 \\
London & 87.79 & 200 & 4 & 500 & 1.89 & 1.46 & 1.29 \\
ASSISTments & 183.38 & 100 & 4 & 548 & 1.84 & 1.06 & 1.73 \\
London & 1563.09 & 200 & 8 & 500 & 2.00 & 1.73 & 1.15 \\
SEC & $1.45\times 10^{5}$ & 200 & 16 & 50 & 2.00 & 2.00 & 1.00 \\
London & $4.78\times 10^{5}$ & 200 & 16 & 500 & 2.00 & 2.00 & 1.00 \\
ASSISTments & $1.00\times 10^{6}$ & 100 & 16 & 548 & 2.00 & 2.00 & 1.00 \\
\bottomrule
\end{tabular}
\caption{Real-world datasets}
\label{tab:proportions-binary-l1-k-real-world}
\end{subtable}
\caption{Binary datasets: $\ell_1$ proportion error for patterns of length $\ell=k$.}
\label{tab:proportions-binary-l1-k}
\end{table*}

\clearpage

\subsubsection{Error across Pattern Lengths}
For each pattern length $\ell$, the plots show the distribution across trials of the maximum normalized $\ell_\infty$ error over release times. The horizontal axis is the pattern length $\ell$, and the vertical axis is $\max_{k\le t\le T}E_{r,\infty}^t(\ell)$.

\clearpage
\subsubsection{Error Distributions}

For each pattern length, the horizontal axis partitions the maximum over time normalized absolute count error into intervals. The vertical axis is the mean number of patterns in each interval across $50$ trials.

\clearpage 

\subsubsection{Dependence on the Time Horizon \texorpdfstring{$T$}{T}}

Each plot reports $\frac{1}{R}\sum_{r=1}^R \max_{k\le t\le T}E_{r,\infty}^t(k)$
as a function of the horizon $T$, with $R=10$ trials.

\clearpage 

\subsubsection{Running Time}
\label{sec:additional-runtime-results}

Each plot reports the duration of one complete mechanism trial as a
function of the horizon. The horizontal axis is the horizon $T$ and
the vertical axis is running time in seconds. We run each mechanism
for $10$ trials at each horizon.

\begin{figure*}[!htbp]
\centering

\begin{subfigure}[t]{\textwidth}
\centering
\includegraphics[width=0.32\textwidth]
{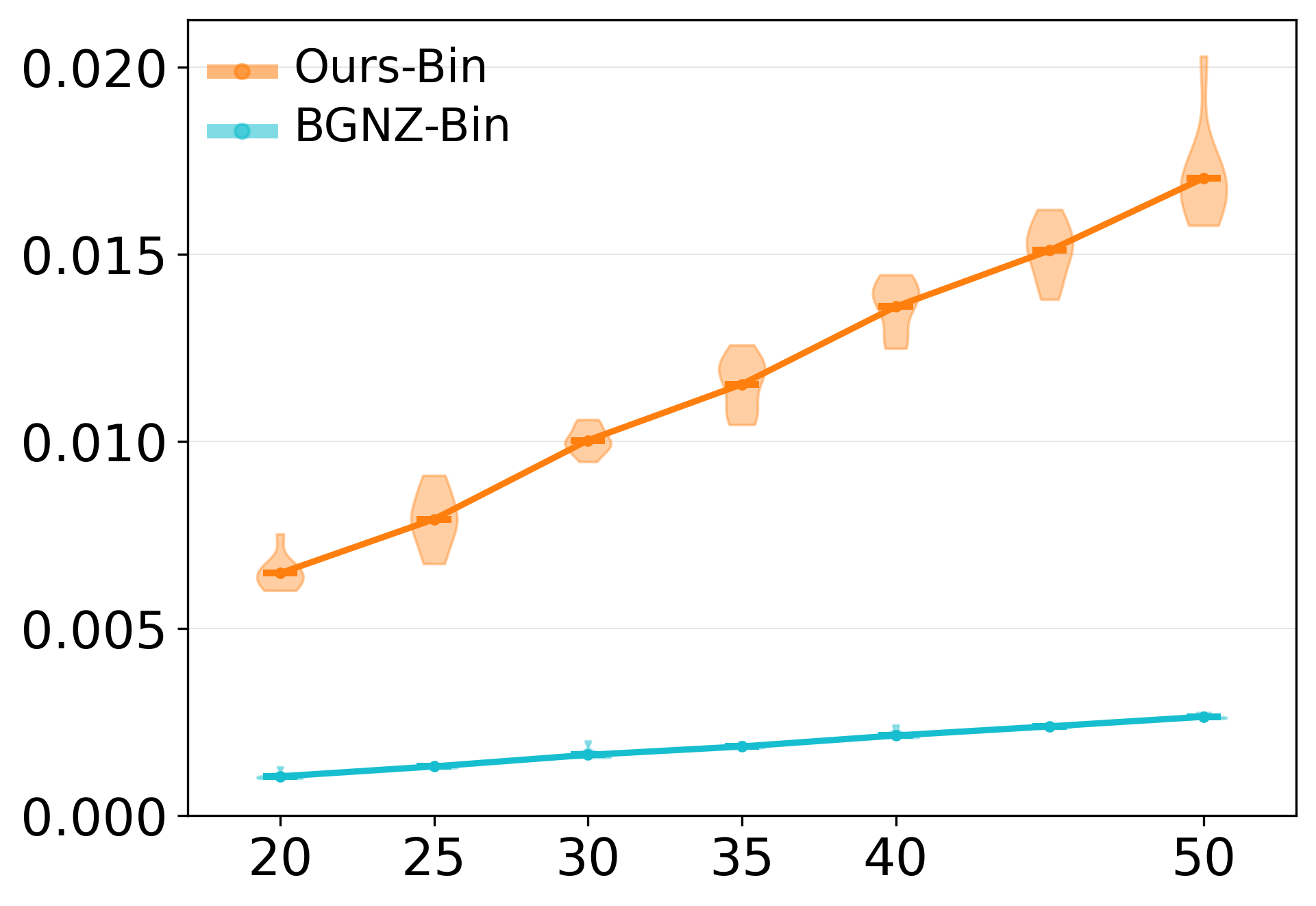}
\hfill
\includegraphics[width=0.32\textwidth]
{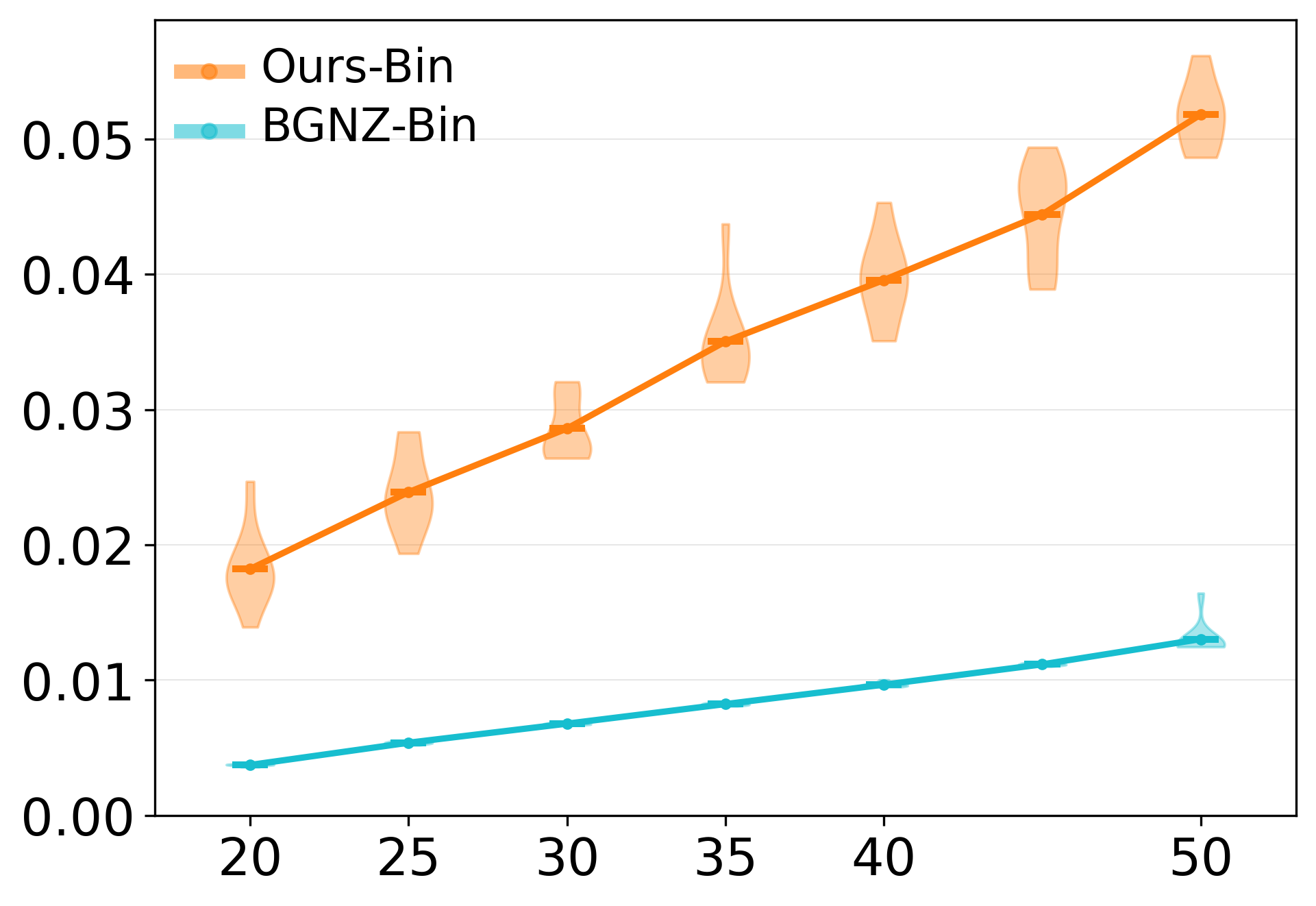}
\hfill
\includegraphics[width=0.32\textwidth]
{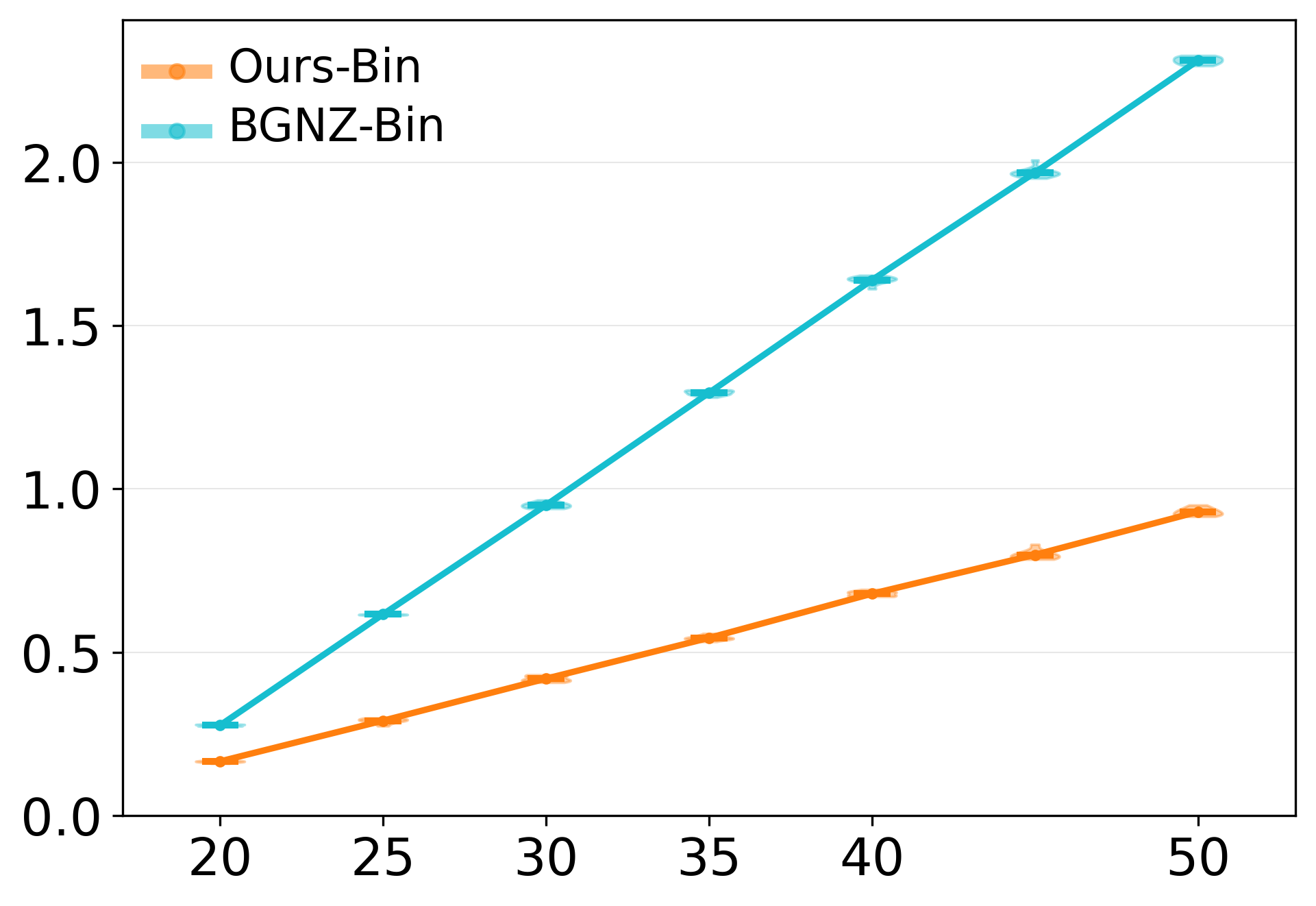}
\caption{Uniform artificial data with $n=200$. From left to right,
$k=4,8,16$.}
\label{fig:app-runtime-demo-binary-n200}
\end{subfigure}

\vspace{0.3em}

\begin{subfigure}[t]{\textwidth}
\centering
\includegraphics[width=0.45\textwidth]
{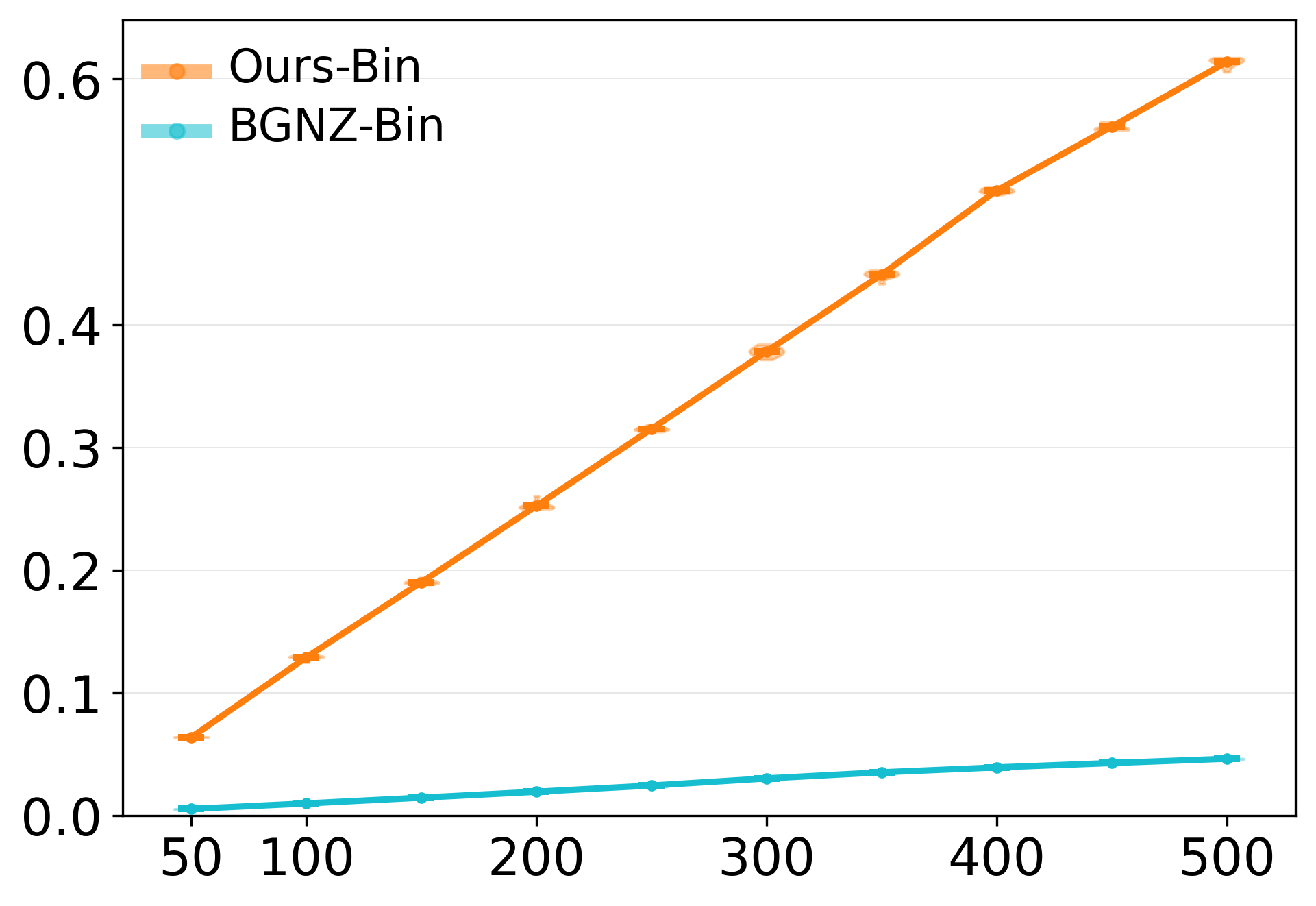}
\hfill
\includegraphics[width=0.45\textwidth]
{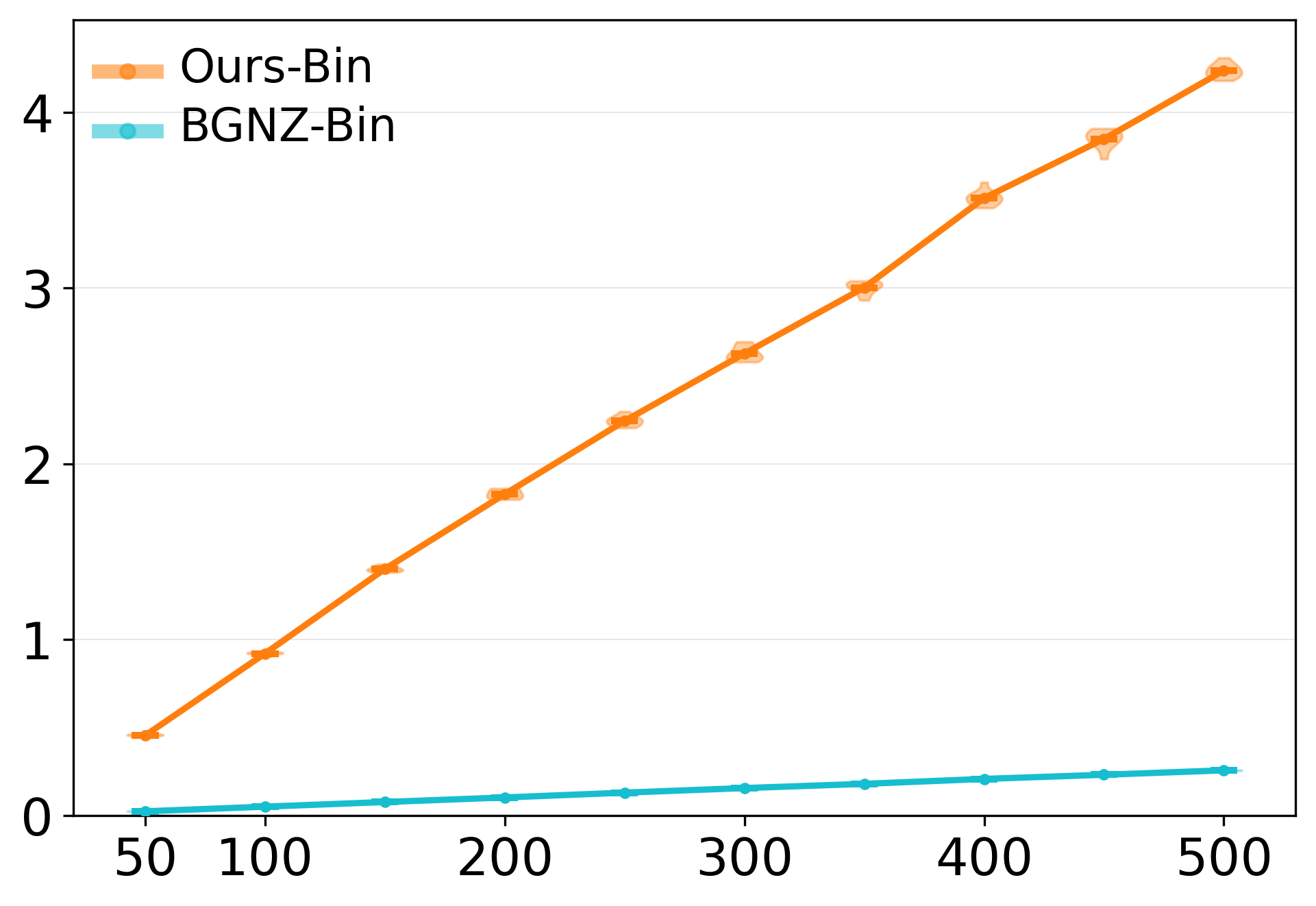}
\caption{Uniform artificial data with $n=10000$. Left: $k=4$. Right:
$k=8$.}
\label{fig:app-runtime-demo-binary-n10000}
\end{subfigure}

\vspace{0.3em}

\begin{subfigure}[t]{\textwidth}
\centering
\includegraphics[width=0.32\textwidth]
{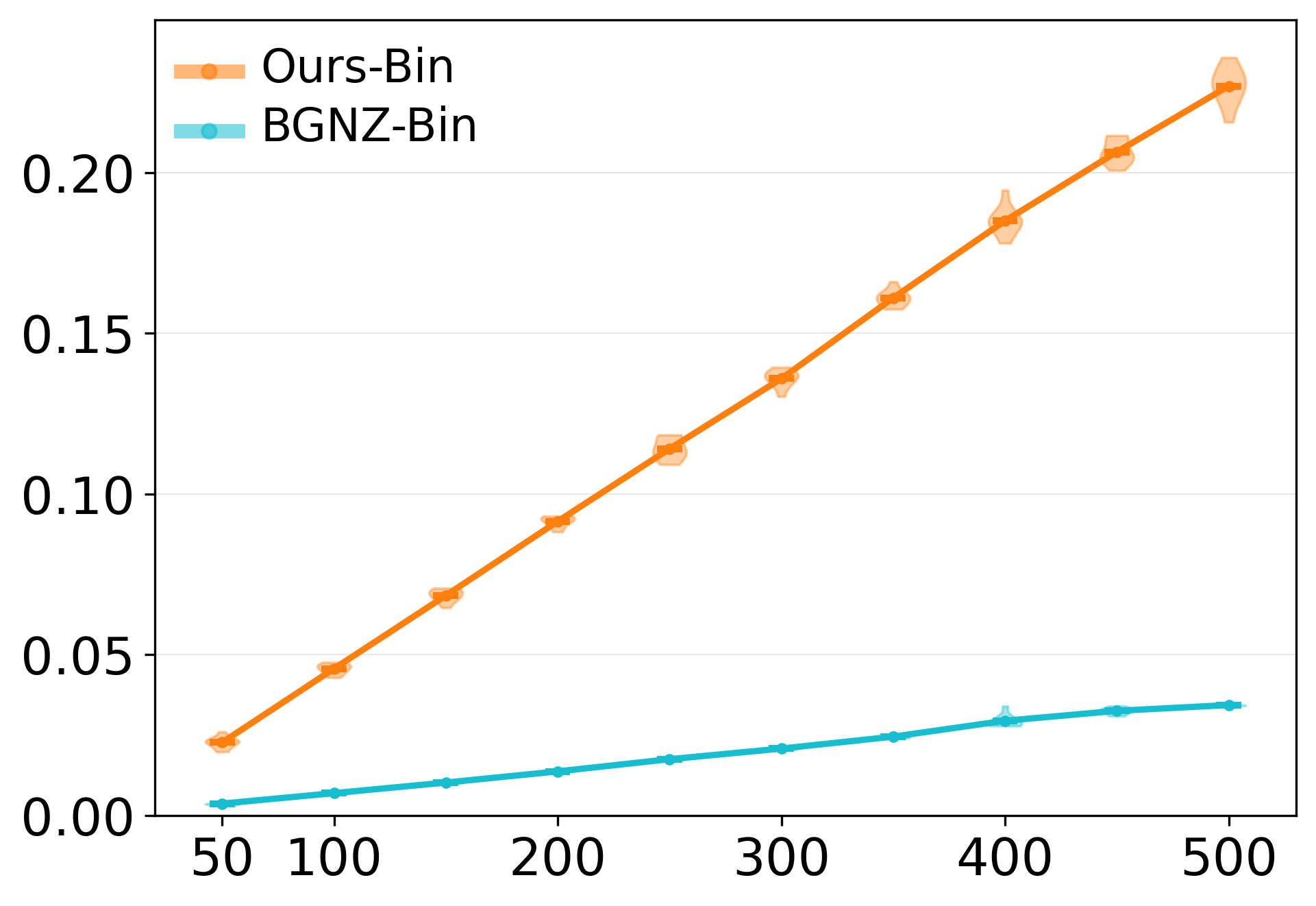}
\hfill
\includegraphics[width=0.32\textwidth]
{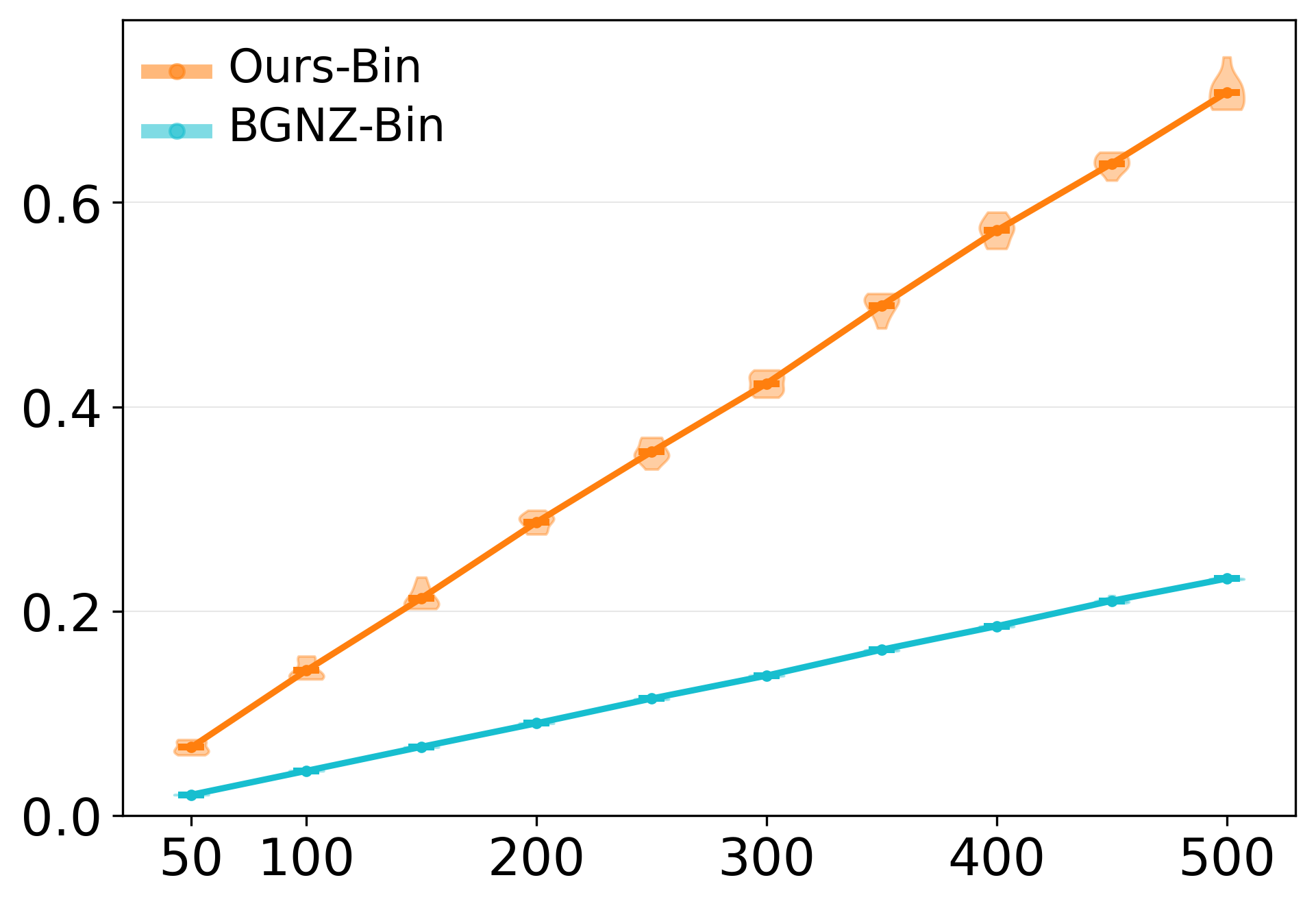}
\hfill
\includegraphics[width=0.32\textwidth]
{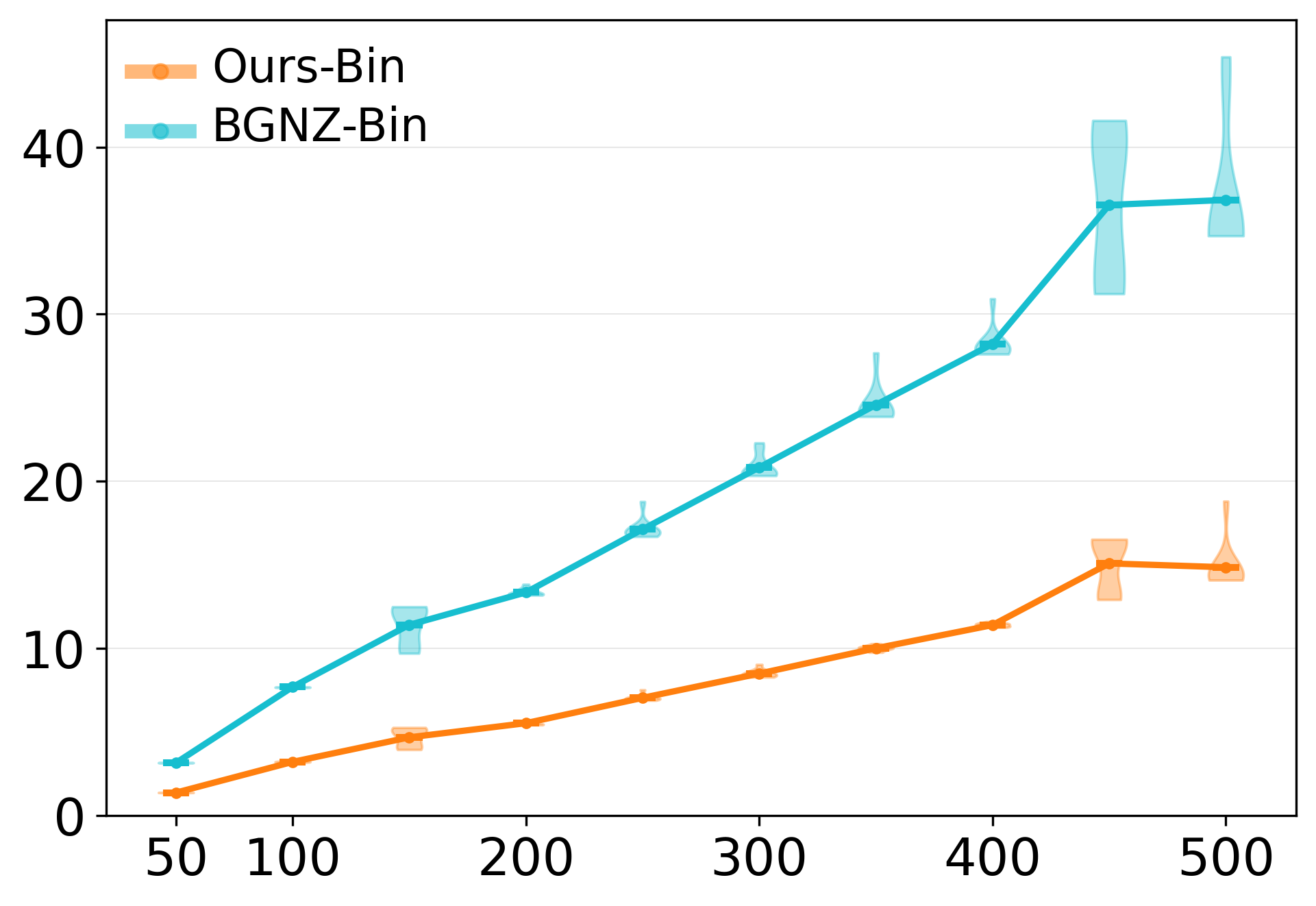}
\caption{London binary data with $n=200$. From left to right,
$k=4,8,16$.}
\label{fig:app-runtime-london-binary}
\label{fig:runtime-london-binary-k16}
\end{subfigure}

\vspace{0.3em}

\begin{subfigure}[t]{\textwidth}
\centering
\includegraphics[width=0.32\textwidth]
{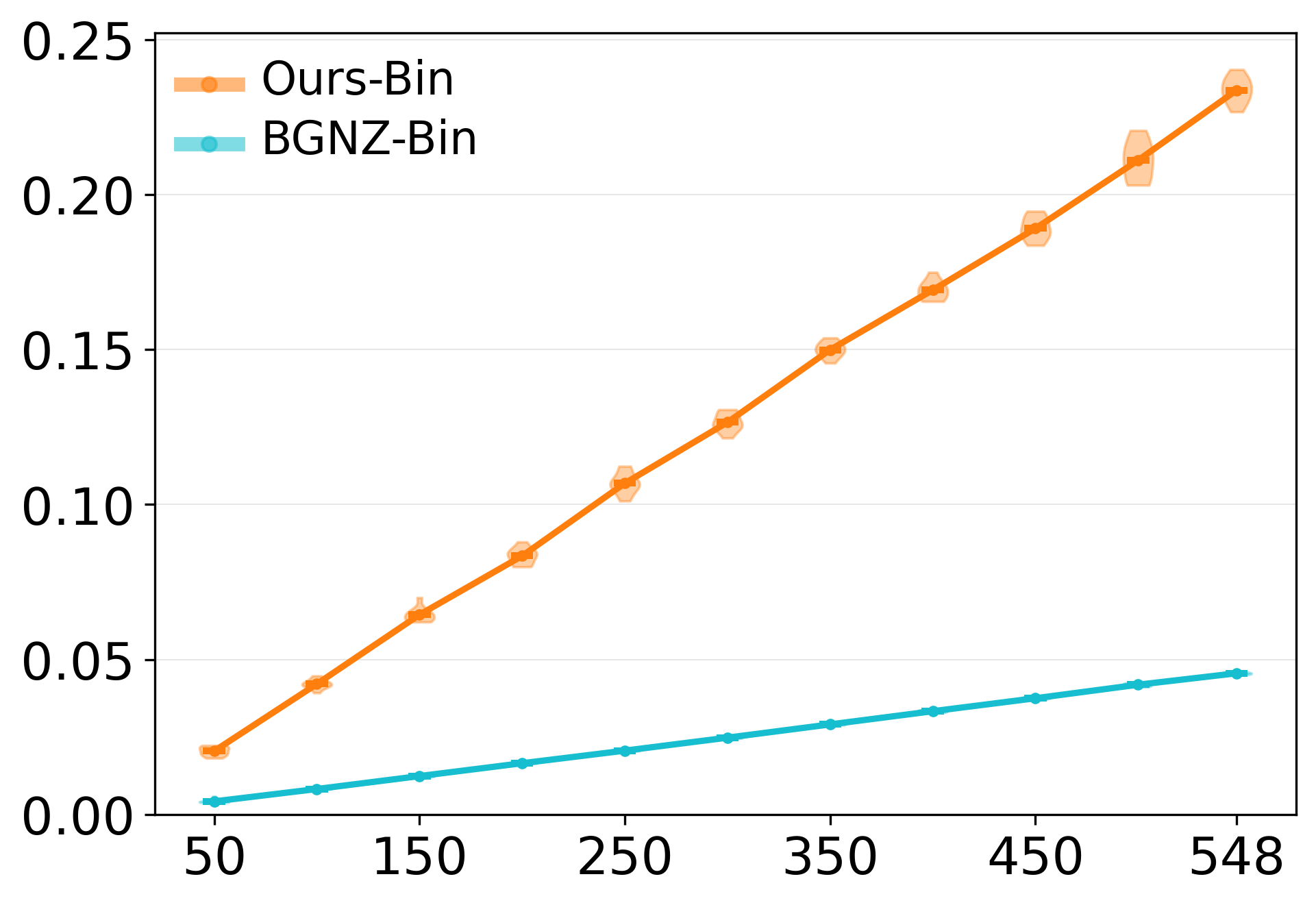}
\hfill
\includegraphics[width=0.32\textwidth]
{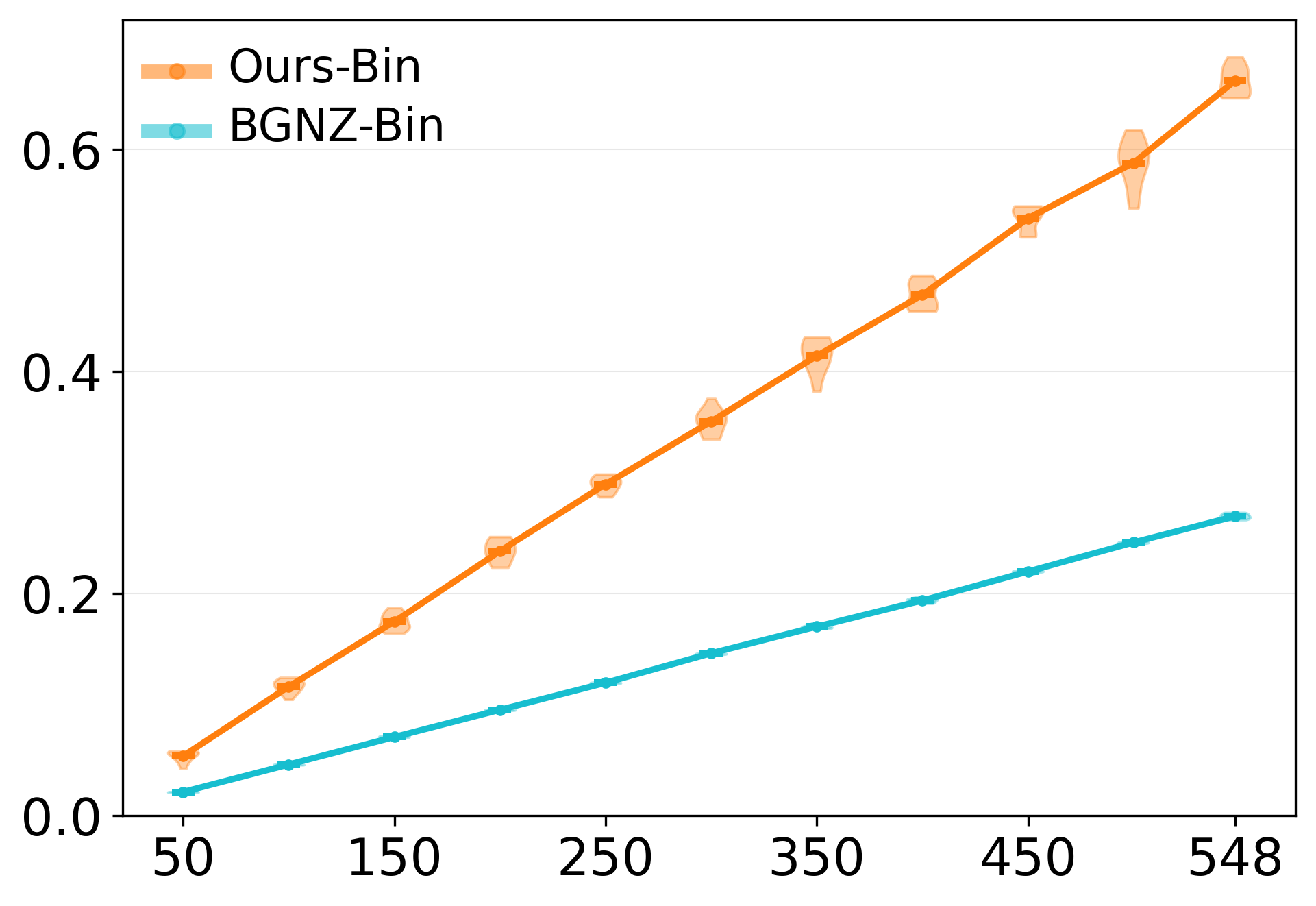}
\hfill
\includegraphics[width=0.32\textwidth]
{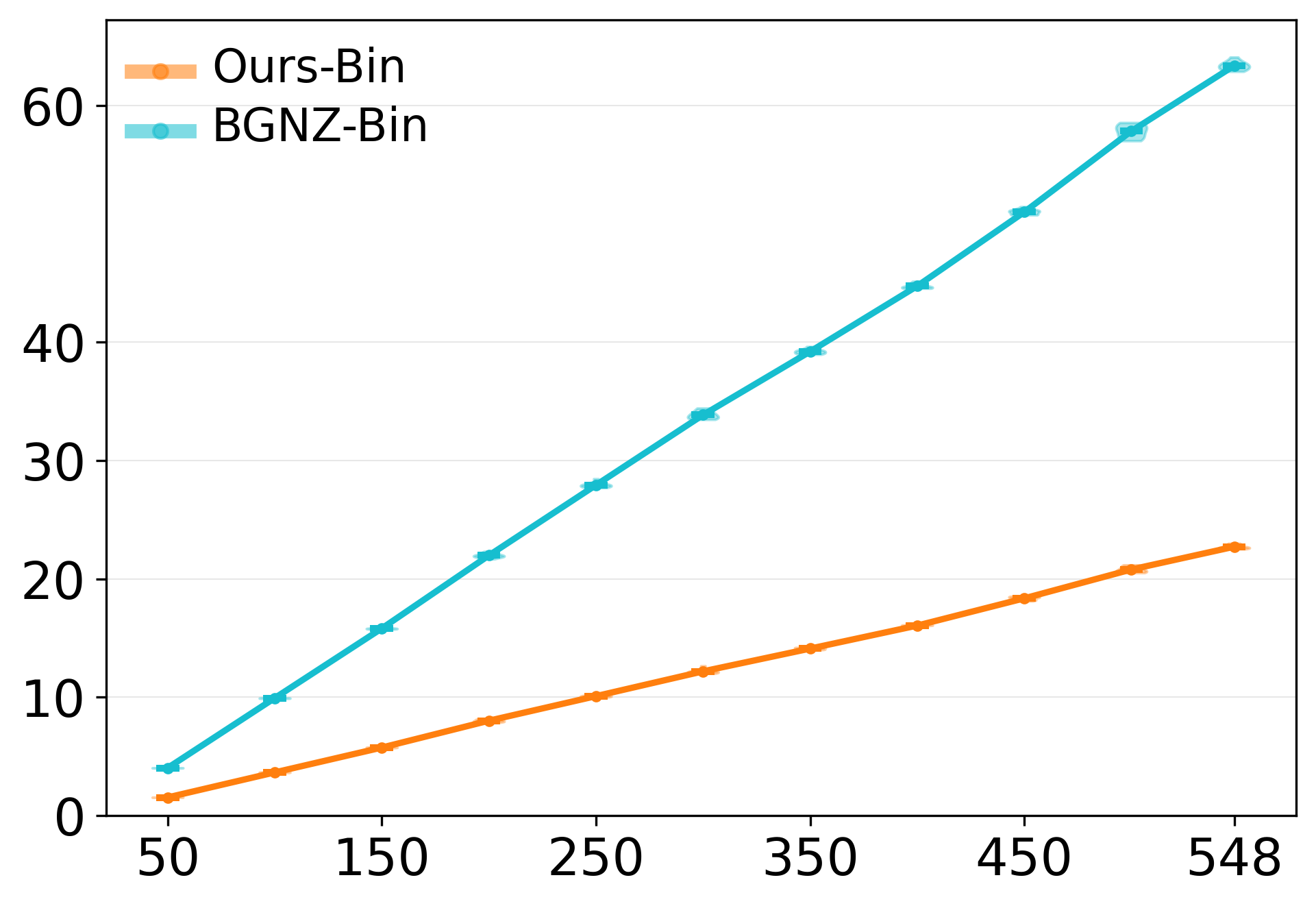}
\caption{ASSISTments with $n=100$. From left to right, $k=4,8,16$.}
\label{fig:app-runtime-assistments}
\label{fig:runtime-assistments-binary-k16}
\end{subfigure}

\caption{Running time of the evaluated mechanisms. The horizontal axis
is the horizon $T$ and the vertical axis is running time in seconds.
Each mechanism is run for $10$ trials at each horizon.}
\label{fig:app-runtime}
\label{fig:app-runtime-binary}
\label{fig:runtime-binary-k16}
\end{figure*}

\begin{figure*}[!htbp]
\ContinuedFloat
\centering

\begin{subfigure}[t]{\textwidth}
\centering
\includegraphics[width=0.32\textwidth]
{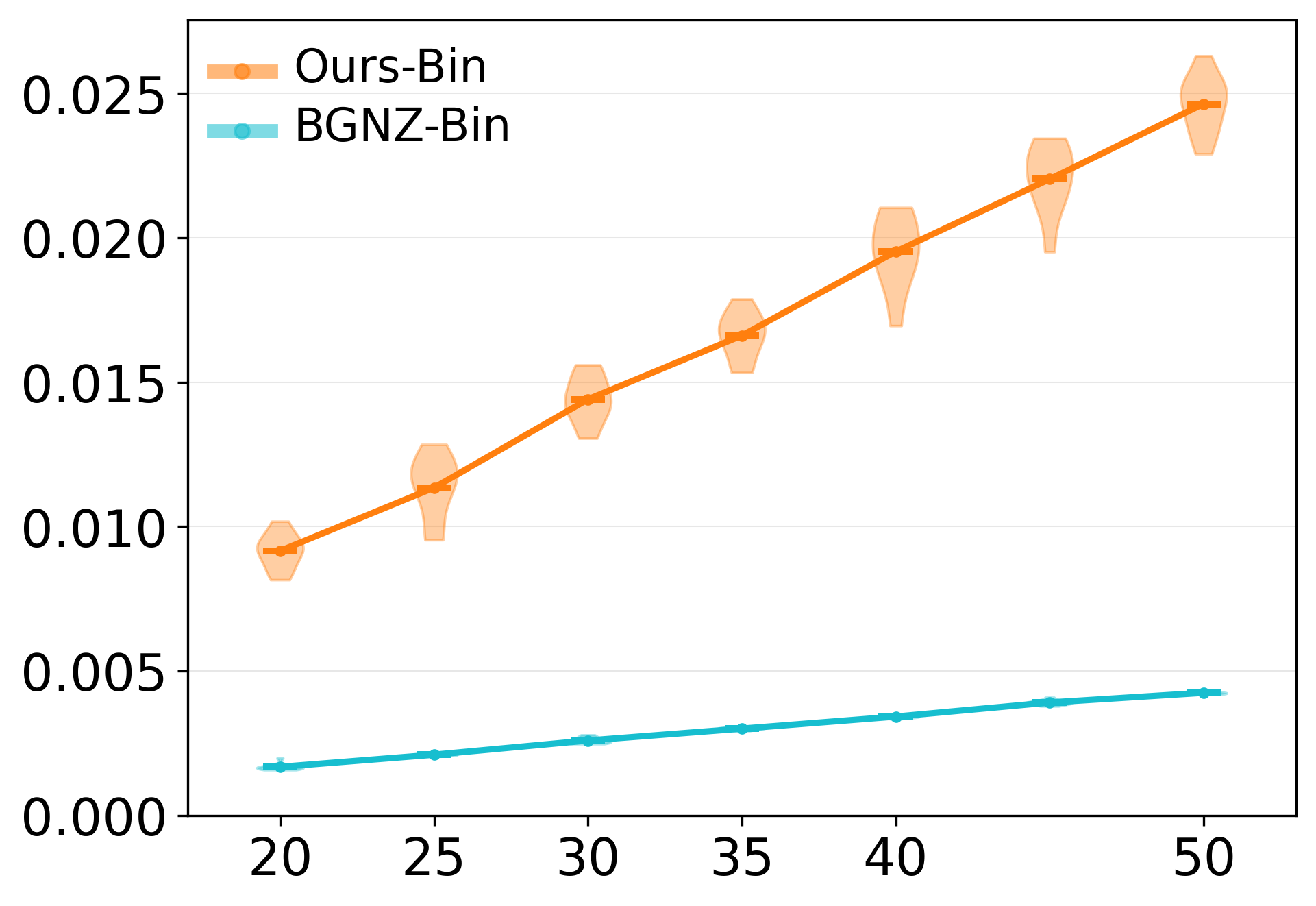}
\hfill
\includegraphics[width=0.32\textwidth]
{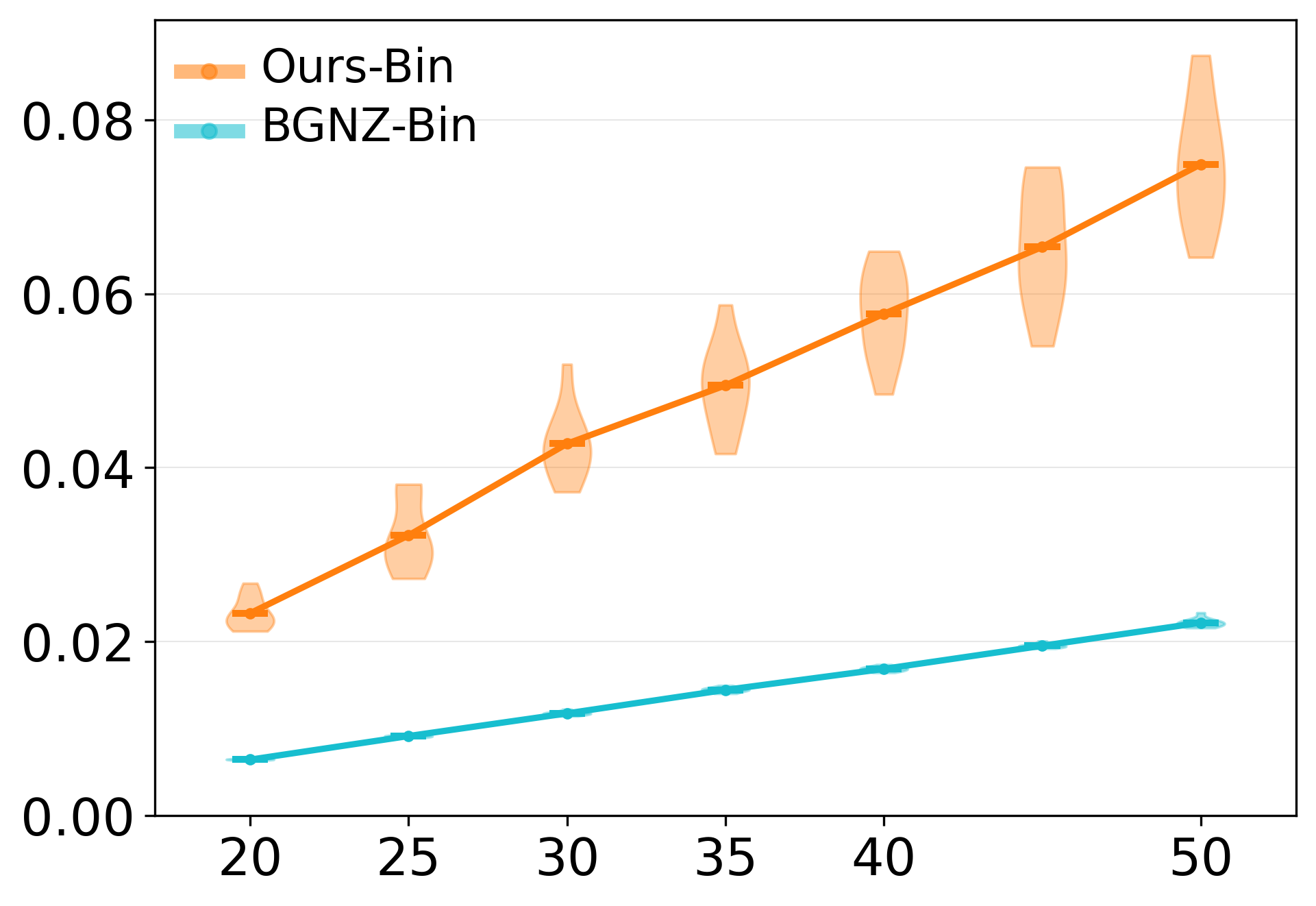}
\hfill
\includegraphics[width=0.32\textwidth]
{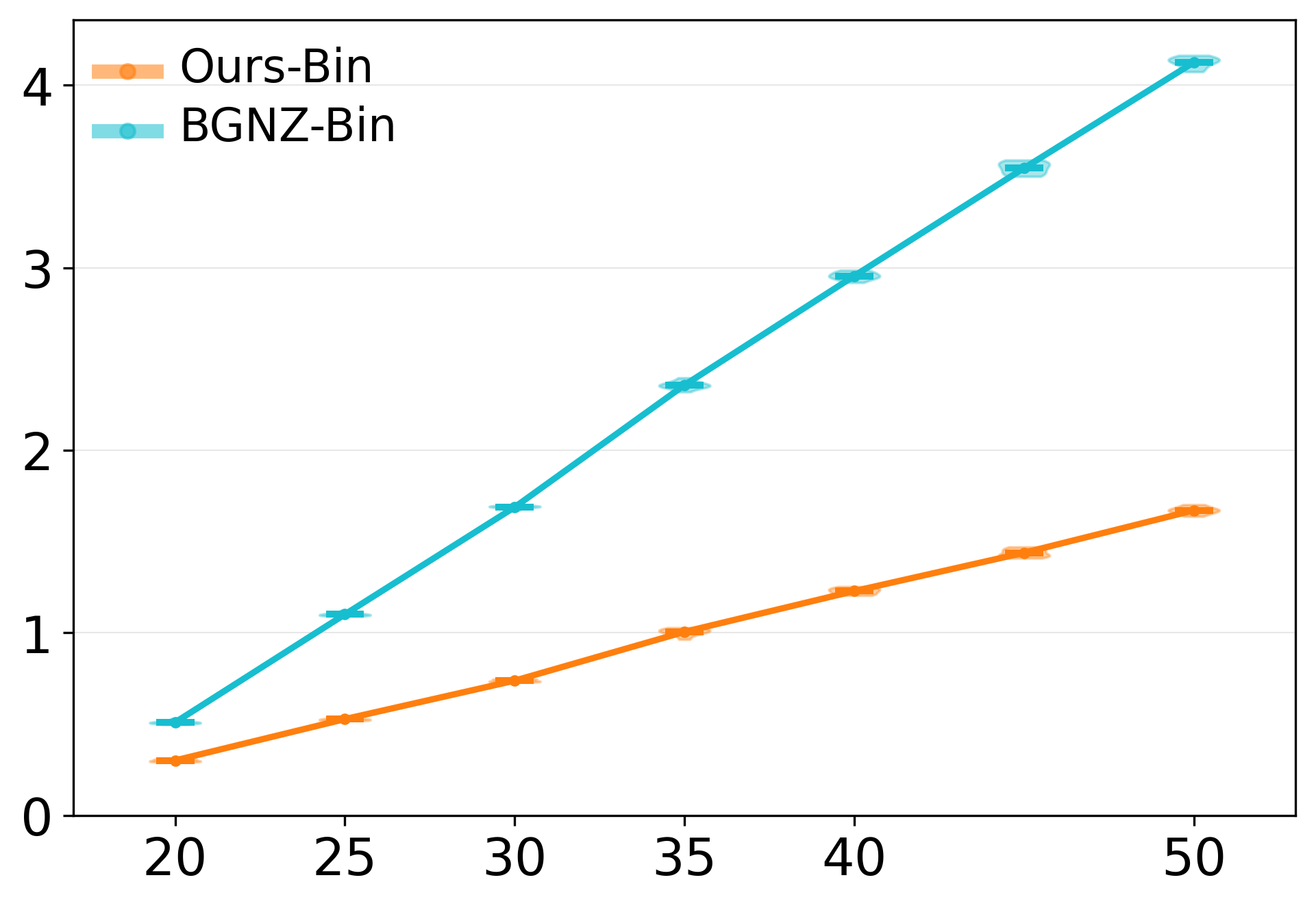}
\caption{SEC binary data with $n=200$. From left to right,
$k=4,8,16$.}
\label{fig:app-runtime-sec}
\end{subfigure}

\vspace{0.3em}

\begin{subfigure}[t]{\textwidth}
\centering
\includegraphics[width=0.45\textwidth]
{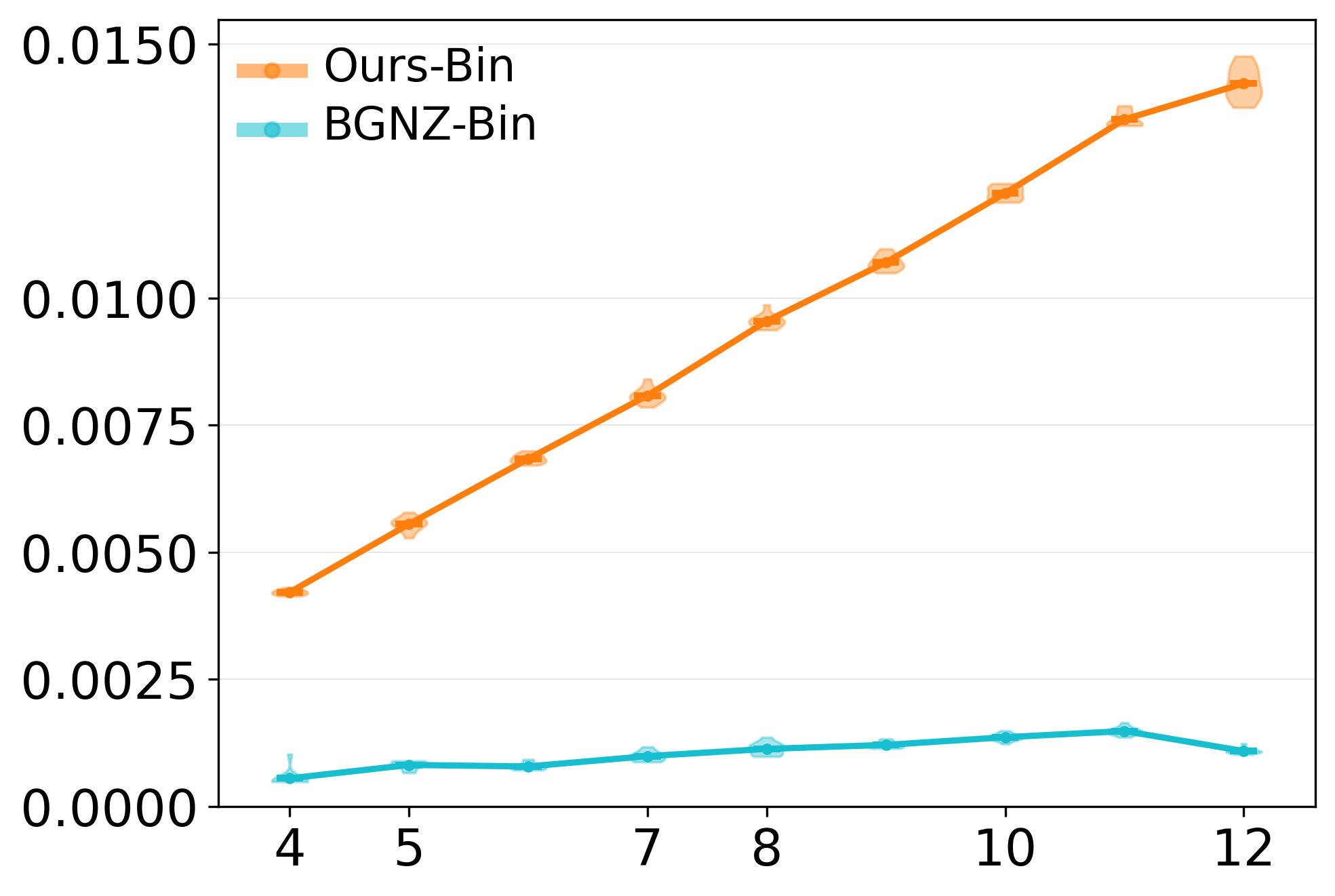}
\hfill
\includegraphics[width=0.45\textwidth]
{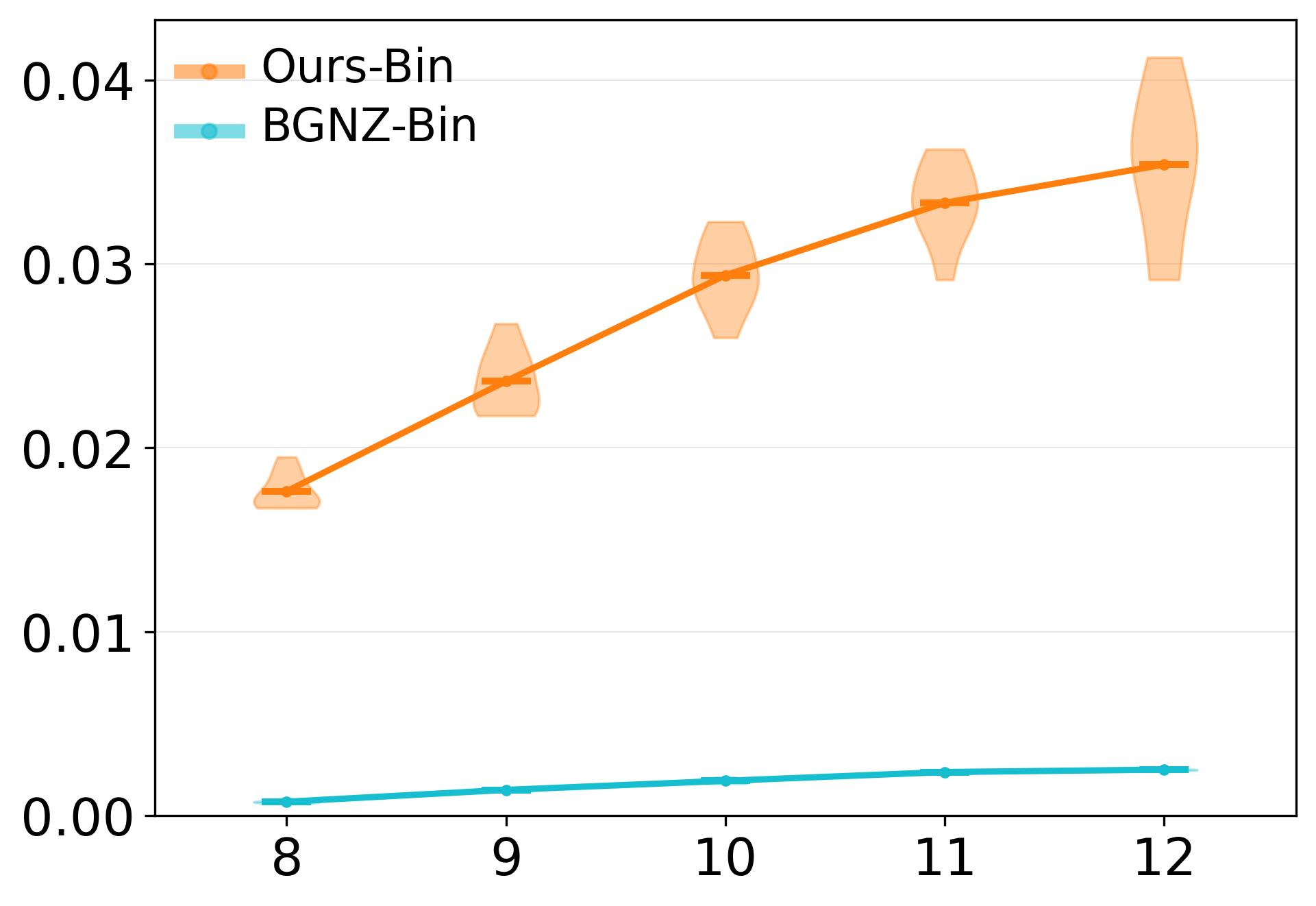}
\caption{SIPP with $n=24038$. Left: $k=4$. Right: $k=8$.}
\label{fig:app-runtime-sipp}
\end{subfigure}

\vspace{0.3em}

\begin{subfigure}[t]{\textwidth}
\centering
\includegraphics[width=0.27\textwidth]
{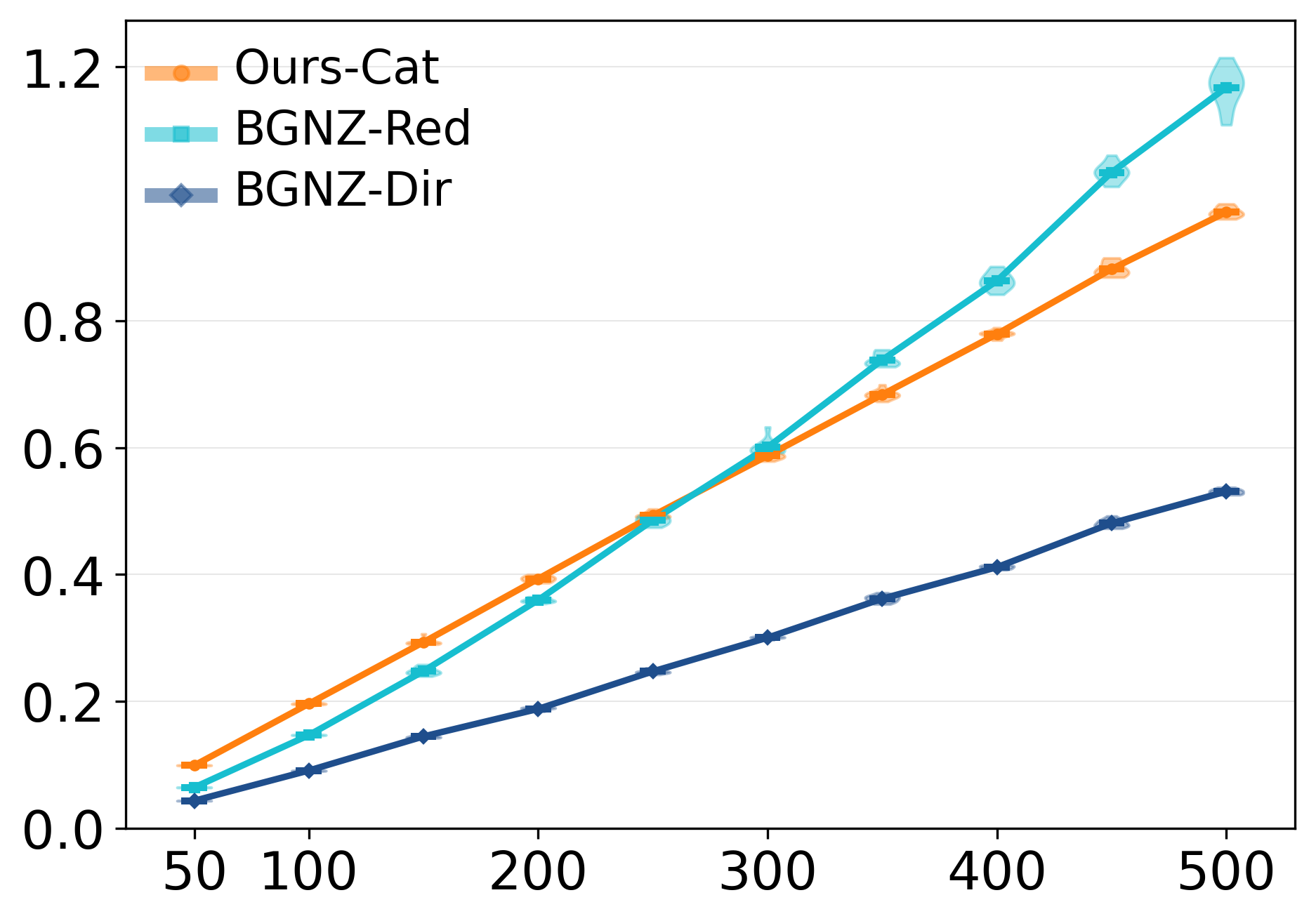}
\hfill
\includegraphics[width=0.27\textwidth]
{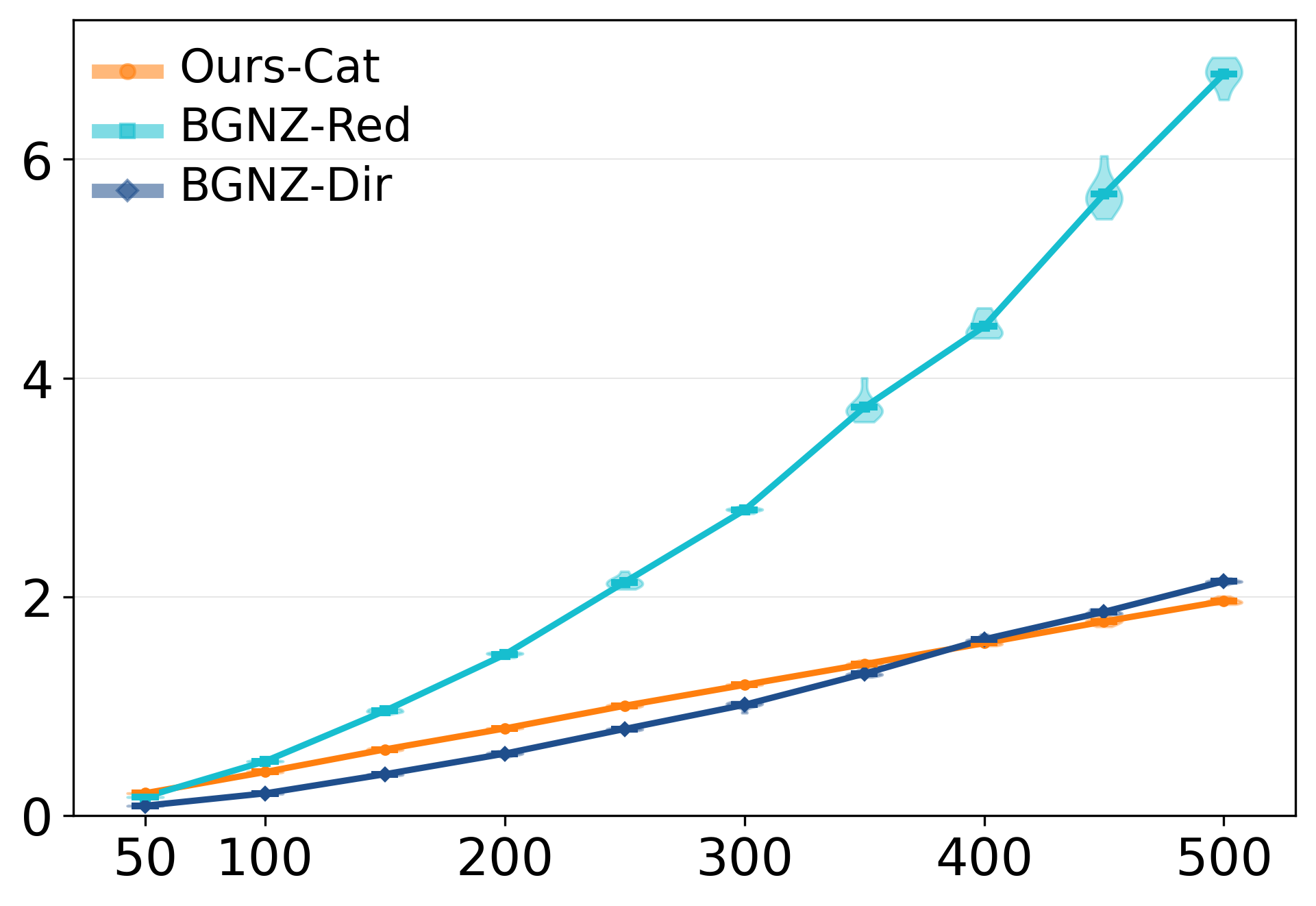}
\hfill
\includegraphics[width=0.27\textwidth]
{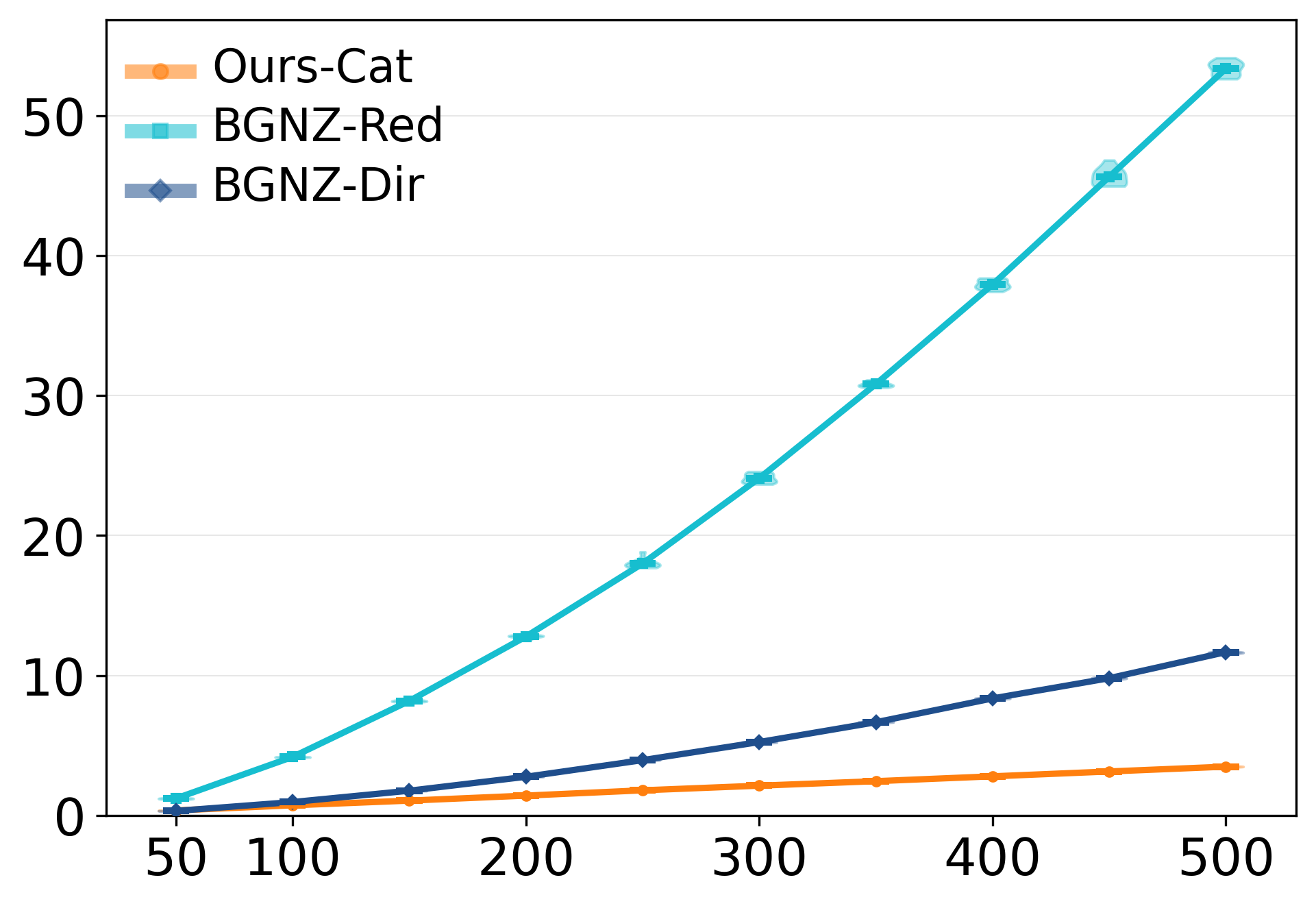}
\caption{London categorical data with $|\Sigma|=4$ and $n=946$.
From left to right, $k=2,3,4$.}
\label{fig:app-runtime-london-categorical}
\label{fig:runtime-london-categorical-k4}
\end{subfigure}

\caption{Running time of the evaluated mechanisms, continued. The
horizontal axis is the horizon $T$ and the vertical axis is running
time in seconds. Each mechanism is run for $10$ trials at each
horizon.}
\label{fig:app-runtime-categorical}
\end{figure*}

\clearpage

\end{document}